\documentclass{paper}

\usepackage[T1]{fontenc}
\usepackage{lmodern}
\usepackage{fullpage,float,amsmath,amsfonts,amssymb,amsthm,aliascnt}
\IfFileExists{keytheorems.sty}{\usepackage{keytheorems}}{}
\usepackage{url,graphicx,xcolor,tikz,circuitikz,pgfplots}
\usepackage{tabularx,multirow,multicol,hhline,tablefootnote}
\usepackage{etoolbox,clipboard,authblk,titlesec,setspace,titletoc,tocloft}
\usepackage{enumitem,xparse,xspace}
\usepackage[backend=biber,sortcites=true,maxnames=1000]{biblatex}
\usepackage[toc,page]{appendix}
\usepackage[margin=0pt,font={small},labelfont={bf},labelsep=colon,format=plain]{caption}
\usepackage[left]{lineno}
\usepackage[mathscr]{eucal}
\usepackage[ruled,vlined]{algorithm2e}
\DontPrintSemicolon

\usepackage[hidelinks]{hyperref}
\usepackage[capitalise,nameinlink]{cleveref}

\makeatletter 
\let\original@algocf@latexcaption\algocf@latexcaption
\long\def\algocf@latexcaption#1[#2]{%
  \@ifundefined{NR@gettitle}{%
    \def\@currentlabelname{#2}%
  }{%
    \NR@gettitle{#2}%
  }%
  \original@algocf@latexcaption{#1}[{#2}]%
}
\makeatother 

\usetikzlibrary{fadings}
\usetikzlibrary{patterns}
\usetikzlibrary{shadows.blur}
\usetikzlibrary{shapes}
\usetikzlibrary{positioning}
\usetikzlibrary{arrows.meta}
\usetikzlibrary{calc}

\tikzset{
  emulator figure/.style={
    font=\small,
    waves/.store in=\routewaves,
    waves=4,
    arrow scale/.store in=\arrowscale,
    arrow scale=1,
    vertex/.style={
      circle,draw,fill=white,
      minimum size=#1,inner sep=1pt
    },
    lab/.style={
      font=\footnotesize,inner sep=1pt
    },
    highlight/.style={
      draw=##1!80!black,
      line width=.8pt,
      line cap=round,
      preaction={
        draw=##1,
        draw opacity=.18,
        line width=4pt,
        line cap=round
      }
    },
    route/.style={
      highlight=blue!55!cyan
    },
    missing/.style={
      highlight=red
    },
    shortcut/.style={
      route,
      dash pattern=on 3pt off 2pt
    },
    plain shortcut/.style={
      dash pattern=on 3pt off 2pt,
      line width=##1
    },
    plain shortcut/.default=.65pt,
    pathpart/.style={
      draw=black!75,
      line width=.7pt,
      line cap=round
    },
    sample/.style={
      vertex,fill=blue!7
    },
    top sample/.style={
      vertex,fill=orange!17,
      draw=orange!65!black
    },
    marked/.style={
      vertex,
      fill=yellow!65!orange!30!white
    },
    changed/.style={
      lab,
      fill=yellow!65!orange,
      fill opacity=.30,
      text=black,
      text opacity=1,
      rounded corners=1.4pt,
      inner xsep=2.4pt,
      inner ysep=1.5pt
    },
    bunch/.style={
      draw=orange!70!black,
      draw opacity=.75,
      line width=.55pt,
      fill=orange!65!yellow,
      fill opacity=.19
    },
    upper/.style={
      out=54,in=126,looseness=1.05
    },
    lower/.style={
      out=-54,in=-126,looseness=1.05
    },
    outerarc/.style={
      out=86,in=94,looseness=1.02
    }
  },
  emulator figure/.default=4mm
}

\newcommand{\drawsubroute}[4][route]{%
  \path (#2) -- #4 (#3);
  \draw[#1,line join=round]
    let \p1=(#2), \p2=(#3),
        \n1={veclen(\x2-\x1,\y2-\y1)},
        \n2={atan2(\y2-\y1,\x2-\x1)}
    in [shift={(\p1)},rotate=\n2]
    plot[domain=0:1,
         samples/.expanded=\fpeval{16*\routewaves+1},
         variable=\t]
      ({\t*\n1},{1.32pt*sin(360*\routewaves*\t)});
}

\newcommand{\drawsubpath}[4][\routewaves]{%
  \begin{scope}
    \edef\wavewidth{\fpeval{.144/#1}}
    \path (#2.east) --
      node[lab,midway,below=3pt] {$#4$} (#3.west);
    \foreach \j in {1,...,#1}{
      \path (#2.east) --
        coordinate[pos=\fpeval{(\j-.5)/#1}] (up-\j)
        coordinate[pos=\fpeval{\j/#1}] (down-\j)
        (#3.west);
    }
    \draw[pathpart] (#2.east)
      foreach \j in {1,...,#1}{
        .. controls +(\wavewidth,.062)
        and +(-\wavewidth,.062)
        .. (up-\j)
        .. controls +(\wavewidth,-.062)
        and +(-\wavewidth,-.062)
        .. (down-\j)
      };
  \end{scope}%
}

\newcommand{\deletionarrow}[4][]{%
  \begin{scope}[
    #1,
    line width=.65pt,
    line cap=round,
    line join=round
  ]
    \def\ap(##1,##2){(\fpeval{#2+\arrowscale*(##1)},%
                      \fpeval{#3+\arrowscale*(##2)})}%
    \draw[fill=white]
      \ap(-.900,.085)
      .. controls \ap(-.460,.060)
      and \ap(.048,.060) .. \ap(.394,.080)
      .. controls \ap(.504,.086)
      and \ap(.551,.079) .. \ap(.504,.135)
      .. controls \ap(.460,.184)
      and \ap(.430,.234) .. \ap(.518,.201)
      .. controls \ap(.636,.157)
      and \ap(.834,.058) .. \ap(.886,.014)
      .. controls \ap(.903,0)
      and \ap(.903,0) .. \ap(.886,-.014)
      .. controls \ap(.834,-.058)
      and \ap(.636,-.157) .. \ap(.518,-.201)
      .. controls \ap(.430,-.234)
      and \ap(.460,-.184) .. \ap(.504,-.135)
      .. controls \ap(.551,-.079)
      and \ap(.504,-.086) .. \ap(.394,-.080)
      .. controls \ap(.048,-.060)
      and \ap(-.460,-.060) .. \ap(-.900,-.085);

    \node[font=\footnotesize] at \ap(0,.54)
      {delete $\paren{#4}$};
  \end{scope}%
}

\pgfplotsset{width=10cm,compat=1.9}
\usepgfplotslibrary{external}

\def\titlename{}
\def\authorsnames{}

\def\squiggylinescale{0.08}
\def\squiggylinedist{0.6}
\def\squiggylinerange{3.2}

\def\checkmark{\tikz\fill[scale=0.4](0,.35) -- (.25,0) -- (1,.7) -- (.25,.15) -- cycle;}

\definecolor{turquoise}{RGB}{64,224,208}
\definecolor{salmon}{RGB}{250,128,114}

\newcommand{\floor}[1]{\left\lfloor #1 \right\rfloor}
\newcommand{\ceil}[1]{\left\lceil #1 \right\rceil}
\newcommand{\paren}[1]{\left( #1 \right)}
\newcommand{\bracke}[1]{\left[ #1 \right]}
\newcommand{\bracce}[1]{\left\{ #1 \right\}}

\newcommand{\abs}[1]{\left| #1 \right|}

\newcommand{\tabref}[1]{\autoref{tab:#1}}
\newcommand{\secref}[1]{\hyperref[#1]{Section~\ref*{#1}}}
\newcommand{\appref}[1]{\hyperref[#1]{Appendix~\ref*{#1}}}
\newcommand{\thmref}[1]{\protect\autoref{thm:#1}}
\newcommand{\thmrefs}[2]{Theorems~\ref{thm:#1}--\ref{thm:#2}}
\newcommand{\lemref}[1]{\hyperref[lem:#1]{Lemma~\ref*{lem:#1}}}
\newcommand{\algref}[1]{\hyperref[alg:#1]{Algorithm~\ref*{alg:#1}}}

\newcommand{\cncref}[1]{\protect\hyperref[cnc:#1]{Conclusion~\ref*{cnc:#1}}}
\newcommand{\corref}[1]{\protect\hyperref[cor:#1]{Corollary~\ref*{cor:#1}}}
\newcommand{\figref}[1]{\autoref{fig:#1}}
\newcommand{\remref}[1]{\protect\hyperref[rem:#1]{Remark~\ref*{rem:#1}}}
\newcommand{\obvref}[1]{\hyperref[obv:#1]{Observation~\ref*{obv:#1}}}
\newcommand{\clmref}[1]{\hyperref[clm:#1]{Claim~\ref*{clm:#1}}}
\newcommand{\stpref}[3]{\hyperref[alg:#1_#2]{\textit{#3}}}
\newcommand{\prbref}[1]{\hyperref[prb:#1]{Problem~\ref*{prb:#1}}}
\newcommand{\defref}[1]{\hyperref[def:#1]{Definition~\ref*{def:#1}}}
\newcommand{\queref}[1]{\hyperref[que:#1]{Question~\ref*{que:#1}}}
\newcommand{\exmref}[1]{\hyperref[exm:#1]{Example~\ref*{exm:#1}}}
\newcommand{\eqnref}[1]{\hyperref[eqn:#1]{Equation~(\ref*{eqn:#1})}}

\ExplSyntaxOn
\NewDocumentCommand{\querefs}{m}
  {
    Questions\nobreakspace

    \seq_set_from_clist:Nn \l_tmpa_seq {#1}
    \seq_map_indexed_inline:Nn \l_tmpa_seq
      {
        \int_compare:nNnT {##1} > {1} {,~}

        \hyperref[que:##2]{\ref*{que:##2}}
      }
  }
\ExplSyntaxOff

\NewDocumentCommand\mmin{mgg}{\displaystyle \min\IfNoValueTF{#2}{}{_{#2}}\IfNoValueTF{#3}{}{^{#3}}\bracce{#1}}

\NewDocumentCommand\mmax{mgg}{\displaystyle \max\IfNoValueTF{#2}{}{_{#2}}\IfNoValueTF{#3}{}{^{#3}}\bracce{#1}}

\NewDocumentCommand\mprod{mgg}{\displaystyle \prod\IfNoValueTF{#2}{}{_{#2}}\IfNoValueTF{#3}{}{^{#3}}{#1}}

\NewDocumentCommand\msum{mgg}{\displaystyle \sum\IfNoValueTF{#2}{}{_{#2}}\IfNoValueTF{#3}{}{^{#3}}{#1}}

\NewDocumentCommand\mcup{mgg}{\displaystyle \bigcup\IfNoValueTF{#2}{}{_{#2}}\IfNoValueTF{#3}{}{^{#3}}{#1}}

\NewDocumentCommand\mcap{mgg}{\displaystyle \bigcap\IfNoValueTF{#2}{}{_{#2}}\IfNoValueTF{#3}{}{^{#3}}{#1}}

\newcommand{\textoverline}[1]{\={#1}}

\NewDocumentCommand\case{mg}
    {%
    \ensuremath{\textbf{Case (#1\IfNoValueTF{#2}{}{$_#2$})}}%
    }

\NewDocumentCommand\notcase{mg}
    {%
    \ensuremath{\textbf{Case (\textoverline{#1}\IfNoValueTF{#2}{}{$_#2$})}}%
    }

\newcommand{\midline}{\,\middle| \,\,}

\DeclareMathOperator*{\argmin}{arg\,min}

\newcommand{\qoute}[1]{``#1''}
\newcommand{\minrow}[2]{#2 & #1\\}
\newcommand{\mincases}[2][.5\arraycolsep]{%
  \min\left\{
    \begin{array}{@{\hspace{#1}}l@{\quad}l@{}}
      #2
    \end{array}
  \right.%
}

\newcommand{\squiggly}{
\begin{tikzpicture}
    {
    \draw[domain=-\squiggylinedist:0,smooth,variable=\x,scale=\squiggylinescale] plot({\x},{0.75+sin(4*0 r)});

    \draw[domain=0:\squiggylinerange,smooth,variable=\x,scale=\squiggylinescale] plot({\x},{0.75+sin(4*\x r)});

    \draw[domain=\squiggylinerange:\squiggylinerange+\squiggylinedist,smooth,variable=\x,scale=\squiggylinescale] plot({\x},{0.75+sin(4*\squiggylinerange r)});
    }
\end{tikzpicture}
}

\newcommand{\straight}{
\begin{tikzpicture}
    {
    \draw[domain=-\squiggylinedist:-\squiggylinedist+0.0001,smooth,variable=\x,scale=\squiggylinescale] plot({\x},{-0.25+sin(4*\squiggylinerange r)});

    \draw[domain=-\squiggylinedist+0.0001:\squiggylinerange+\squiggylinedist,smooth,variable=\x,scale=\squiggylinescale] plot({\x},{0.75+sin(4*\squiggylinerange r)});
    }
\end{tikzpicture}
}

\newcommand{\fatrightarrow}
{
    \begin{tikzpicture}
        \draw[-{Triangle[width=6pt,length=6pt]}, line width=2pt](0,0) -- (0.3, 0);
    \end{tikzpicture}
}

\newcommand{\hollowrightarrow}
{
    \begin{tikzpicture}
        \node[draw, single arrow,
              minimum height=1pt, minimum width=1pt,
              single arrow head extend=4pt,
              anchor=west, rotate=0] at (0,-2) {};
    \end{tikzpicture}
}

\newcommand{\ubrace}[2]{{\underbrace{#1}_{#2}}}

\newcommand{\textubrace}[2]{%
  \ubrace{#1}{%
    \mbox{\scriptsize\begin{socgtabular}{@{}c@{}}#2\end{socgtabular}}%
  }%
}

\newcommand{\rightabovearrow}[2]{\overset{#2}{\overrightarrow{#1}}}
\newcommand{\leftabovearrow}[2]{\overset{#2}{\overleftarrow{#1}}}
\newcommand{\sizeindex}[2]{\abs{#1}_{#2}}

\ifdefined\socgtabular\else
  \let\socgtabular\tabular
  
\fi

\newcommand{\dashuline}[1]
{
  \tikz[baseline=(X.base)]
  {
    \node[inner sep=0pt] (X) {#1};
    \draw[dash pattern=on 2pt off 2pt] (X.south west) -- (X.south east);
  }
}

\NewDocumentCommand{\cluster}{mg}{
  \IfNoValueTF{#2}
    {
      C\paren{#1}
    }
    {
      C_{#2}\paren{#1}
    }
}

\NewDocumentCommand\specball{mmg}{%
  ball\paren{#1,#2\IfValueT{#3}{,#3}}%
}

\ExplSyntaxOn

\cs_new:Npn \ballformatvar:n #1 { S\sb{#1} }

\cs_new_protected:Npn \ballformatarg:n #1
  {
    \regex_match:nnTF
      { \A (?:[0-9ijk]|\c{ell}) (?:[0-9ijk+\-]|\c{ell})* \Z } {#1}
      { \ballformatvar:n{#1} }
      { #1 }
  }

\NewDocumentCommand \ball {mmg}
  {
    ball\paren{#1,\ballformatarg:n{#2}\IfValueT{#3}{,\ballformatarg:n{#3}}}
  }

\ExplSyntaxOff

\newcommand{\onepluseps}{1+\varepsilon}

\NewDocumentCommand\ccase{mg}{\underline{\case{#1}\IfValueTF{#2}{{#2}}{}}:}

\newcommand{\expectation}[1]{\mathbb{E}\bracke{#1}}

\NewDocumentCommand{\level}{omm}{
  \IfNoValueTF{#1}
    {
      \ell_{#2}(#3)
    }
    {
      \ell_{#2}^{(#1)}(#3)
    }
}

\NewDocumentCommand{\levelh}{omm}{
  \IfNoValueTF{#1}
    {
      {\hat \ell}_{#2}(#3)
    }
    {
      {\hat \ell}_{#2}^{\paren{#1}}(#3)
    }
}
\NewDocumentCommand{\levelt}{omm}{
  \IfNoValueTF{#1}
    {
      \widetilde{\ell}_{#2}(#3)
    }
    {
      \widetilde{\ell}_{#2}^{(#1)}(#3)
    }
}

\NewDocumentCommand\onolog{g}{\displaystyle \widetilde{O}\IfNoValueTF{#1}{}{\paren{#1}}}

\NewDocumentCommand\weight{ggg}{\displaystyle \mathbf{w} \IfValueTF{#2}{\IfValueTF{#3}{_{#2,#3}}{_{#2}}}{\IfValueTF{#3}{_{#3}}{}}\IfValueTF{#1}{\paren{#1}}{}}

\NewDocumentCommand\dist{ggg}{\displaystyle \delta \IfValueTF{#2}{\IfValueTF{#3}{_{#2,#3}}{_{#2}}}{\IfValueTF{#3}{_{#3}}{}}\IfValueTF{#1}{\paren{#1}}{}}

\NewDocumentCommand\hopdist{mmgg}{\displaystyle \delta^{(#2)} \IfValueTF{#3}{\IfValueTF{#4}{_{#3,#4}}{_{#3}}}{\IfValueTF{#4}{_{#4}}{}}\paren{#1}}

\NewDocumentCommand{\auxpiv}{om}{
  \IfNoValueTF{#1}
    {
      \tilde{p}\paren{#2}
    }
    {
      \tilde{p}_{#1}\paren{#2}
    }
}

\NewDocumentCommand{\piv}{om}{
  \IfNoValueTF{#1}
    {
      p\paren{#2}
    }
    {
      p_{#1}\paren{#2}
    }
}

\NewDocumentCommand{\bunch}{mg}{
  \IfNoValueTF{#2}
    {
      B\paren{#1}
    }
    {
      B_{#2}\paren{#1}
    }
}

\NewDocumentCommand{\onediveps}{o}{
  \IfNoValueTF{#1}
    {
      \frac{1}{\varepsilon}
    }
    {
      \frac{1}{\varepsilon^{#1}}
    }
}

\newcommand{\bigo}[1]{O\paren{#1}}

\newcommand{\subpol}{o\paren{1}}

\theoremstyle{plain}

\newtheorem{theorem}{Theorem}[section]

\newcommand*{\sharedtheorem}[3]{%
  \newaliascnt{#1}{theorem}%
  \newtheorem{#1}[#1]{#2}%
  \aliascntresetthe{#1}%
  \csdef{#1autorefname}{#2}%
  \crefname{#1}{#2}{#3}%
  \Crefname{#1}{#2}{#3}%
}

\sharedtheorem{lemma}{Lemma}{Lemmas}
\sharedtheorem{remark}{Remark}{Remarks}
\sharedtheorem{claim}{Claim}{Claims}
\sharedtheorem{corollary}{Corollary}{Corollaries}
\sharedtheorem{conclusion}{Conclusion}{Conclusions}
\sharedtheorem{observation}{Observation}{Observations}
\sharedtheorem{example2}{Example}{Examples}
\sharedtheorem{definition}{Definition}{Definitions}

\newtheorem{question}{Question}

\crefname{problem}{Problem}{Problems}
\crefname{question}{Question}{Questions}
\Crefname{problem}{Problem}{Problems}
\Crefname{question}{Question}{Questions}

\makeatletter

\NewDocumentEnvironment{mainresultbody}{m +b}{%
  \label{mainresult:#1}%
  \clipboard{mainresult:#1}{#2}%
  \if@filesw
    \immediate\write\@auxout{%
      \string\clipboard{mainresult:#1}{\unexpanded{#2}}}%
  \fi
  #2%
}{}

\makeatother

\newcommand{\mainresultheading}{}

\newtheorem{mainresult}{Theorem}

\crefname{mainresult}{Theorem}{Theorems}
\Crefname{mainresult}{Theorem}{Theorems}

\newtheorem*{mainresultcopy}{\mainresultheading}

\newcommand{\showmainresult}[1]{%
  \begingroup
  \renewcommand{\mainresultheading}{%
    \hyperref[mainresult:#1]{Theorem~\ref*{mainresult:#1}}}%
  \begin{mainresultcopy}
    \leavevmode\Paste{mainresult:#1}%
  \end{mainresultcopy}%
  \endgroup
}

\newcommand*{\settitlename}[1]{\title{#1}\def\titlename{#1}}

\newcommand*{\addauthor}[2]{%
  \author[#2]{#1}%
  \ifdefempty{\authorsnames}
    {\def\authorsnames{#1}}
    {\appto\authorsnames{, #1}}%
}

\renewcommand{\keywords}[1]{\def\keywordnames{#1}}

\settitlename{Introducing Decremental Emulators with Local Heaviest Edges}

\addauthor{Eden Koveshi}{1,$\S$}
\addauthor{Ariel Sapir}{1,$\propto$}

\affil[1]{Department of \href{https://cs.biu.ac.il/en}{Computer Science and Artificial Intelligence}, Bar-Ilan University}

\affil[$\S$]{\href{mailto:eden.koveshi@live.biu.ac.il}{eden.koveshi@live.biu.ac.il}}

\affil[$\propto$]{{\href{mailto:sapirar@biu.ac.il}{sapirar@biu.ac.il}}\enspace\textbar\enspace
  \href{https://ariel.sapir.ac/}{ariel.sapir.ac}}

\date{\today}


\hypersetup{
  pdftitle={\titlename},
  pdfauthor={\authorsnames},
  pdfsubject={Dynamic graph algorithms},
  pdfkeywords={\keywordnames}
}

\makeatletter

\def\@maketitle{%
  \newpage
  \null
  \vskip 2em%
  \begin{center}%
  \let \footnote \thanks
    \parbox{.78\linewidth}
    {\centering\huge\sffamily\bfseries\@title\par}\par%
    \vskip 1.5em%
    {\large
      \lineskip .5em%
      \begin{tabular}[t]{c}%
        \@author
      \end{tabular}\par}%
    \vskip 1em
    {\large \@date}
  \end{center}
  \par
  \vskip 1.5em}

\makeatother

\renewenvironment{abstract}{%
  \begin{center}
    \bfseries\sffamily\Large\abstractname
  \end{center}
  \quotation
}{\endquotation}

\titleformat*{\section}{\Large\bfseries\sffamily}
\titleformat*{\subsection}{\large\bfseries\sffamily}

\dottedcontents{section}[1.5em]{}{1.3em}{.6em}

\setlistdepth{5}
\renewlist{itemize}{itemize}{5}

\setlist[itemize,1]{label=\scalebox{1.6}[1.0]{$\blacklozenge$}}

\setlist[itemize,2]{label=\scalebox{0.9}[1.3]{$\blacktriangleright$}}

\setlist[itemize,3]{label=\textbf{\scalebox{0.9}[1.2]{\fatrightarrow}}}

\setlist[itemize,4]{label=\textbf{\scalebox{0.666}[0.47]{\hollowrightarrow}}}

\setlist[itemize,5]{label=\textbf{\scalebox{0.9}[1.2]{$>$}}}

\begin{document}

\pagenumbering{gobble}

\let\originalleft\left
\let\originalright\right

\renewcommand{\left}{\mathopen{}\mathclose\bgroup\originalleft}
\renewcommand{\right}{\aftergroup\egroup\originalright}

\setlength{\textfloatsep}{8pt}


\maketitle

\begin{abstract}
\small

We present the first decremental emulators for weighted undirected graphs
with an additive stretch that depends on $W_{i}$, the weight of the $i^{\textnormal{th}}$
heaviest edge on any shortest path between two vertices at any current 
time. After each update, we maintain the emulator edges and their weights.

For every  fixed $\varepsilon>0$, we maintain a
$\left(1+\varepsilon,2W_{1}\right)$-emulator of size
$\tilde O\left(n^{\frac{3}{2}}\right)$ in
$\tilde O\left(mn^{\frac{1}{2}+o\left(1\right)}\right)$ total update time.
At size $\tilde O\left(n^{\frac{4}{3}}\right)$, we maintain both a
$\left(1+\varepsilon,4W_{1}\right)$-emulator in
$\tilde O\left(mn^{\frac{2}{3}+o\left(1\right)}\right)$ total update time
and a $\left(1+\varepsilon,4W_{1}+2W_{2}\right)$-emulator in
$\tilde O\left(n^{\frac{7}{3}}\right)$ total update time.
At size $\tilde O\left(n^{\frac{5}{4}}\right)$, we maintain a
$\left(3+\varepsilon,4W_{1}\right)$-emulator in
$\tilde O\left(\min\left\{n^{\frac{9}{4}},
\left(m+n\right)n^{\frac{1}{2}}\right\}\right)$ total update time.

We then generalize our results for $k\geq 5$ to a family of emulators of size
$\tilde O\left( n^{1+\frac{1}{k}}\right)$, whose total update time is $\tilde O\left(m n^{\frac{2}{k}+o\left(1\right)} + n^{2+o\left(1\right)}\right)$ and stretch is:
$$
\left(
2\cdot\left\lfloor\frac{k}{2}\right\rfloor-1+\varepsilon,\,
2\cdot\left\lceil\frac{k}{2}\right\rceil\cdot W_{1}
+\max\left\{0,2\cdot\left\lceil\frac{k}{2}\right\rceil-4\right\}
\cdot W_{2}
\right)
$$

Our constructions adapt the following static results to the decremental setting: the $+2W_{1}$-spanner of Elkin, Gitlitz and Neiman [SWAT'22], the $+4W_{1}$-emulator of Elkin, Gitlitz and Neiman [DISC'21] and the $\left(2\cdot\left\lfloor\frac{k}{2}\right\rfloor-1,2\cdot\left\lceil\frac{k}{2}\right\rceil\cdot W_{1}+\max\left\{0,2\cdot\left\lceil\frac{k}{2}\right\rceil-4\right\}\cdot W_{2}\right)$-emulator family of Roditty and Sapir [ISAAC'26]. 

\end{abstract}

\begin{quote}
\vspace{4pt}
\footnotesize
\textbf{AI Disclosure.}
We used OpenAI's ChatGPT (GPT-6.2) and Google's Gemini for Students
to assist with the preparation of figures and the editing of the text.
All mathematical results and proofs were obtained by the human authors
without any AI assistance. 
\end{quote}

\setstretch{1.2}

\newpage

\tableofcontents

\newpage
\pagenumbering{arabic}

\section{Introduction}\label{introduction}

\emph{Spanners} and \emph{emulators} approximately preserve the
distances in a graph using a sparse set of edges.
An $\paren{\alpha,\beta}$-emulator of a weighted undirected graph
$G=\paren{V,E,\weight}$ is a weighted undirected graph
$H=\paren{V,F,\weight_{H}}$ such that, for every pair of vertices
$u,v\in V$:
$$
\dist{u,v}{H}\in
\bracke{\dist{u,v}{G},\alpha\cdot\dist{u,v}{G}+\beta}
$$
For a spanner, we additionally require that $F\subseteq E$ and
$\weight_{H}\paren{x,y} =\weight \paren{x,y}$ for any $\paren{x,y}\in F$. The main goal in that static setting is to obtain a sparse edge set while keeping both the
\emph{multiplicative stretch} $\alpha$ and the \emph{additive stretch}
$\beta$ small. The secondary goal is to present fast construction
algorithms. 

When $\beta=0$, we refer to the stretch as a \emph{multiplicative}
$\alpha$-stretch, when $\alpha=1$, we refer to it as an
\emph{additive} $+\beta$-stretch and when $\alpha=\onepluseps$ for
a small $\varepsilon>0$, we refer to it as a \emph{nearly-additive}
$\paren{\onepluseps,\beta}$-stretch.

In dynamic graphs, the edge set or the edge weights change over
time. After each update, the spanner or emulator must maintain the
same $\paren{\alpha,\beta}$-stretch for the current graph. An update can
change the distance between the endpoints of an emulator edge even
when neither endpoint is incident to the updated edge. Therefore, one
needs to maintain both the edges of the emulator and their current
weights.

We study the \emph{decremental setting}, in which $G$ undergoes
edge deletions or edge weight increases at any time $t>0$.
After each update, we maintain the edges of $H$ and their weights.
We bound the stretch, the size of $H$ and the \emph{total update time}
over the entire update sequence.
Other notable settings are the \emph{incremental setting}, where edges
are inserted into $G$ or edge weights are decreased, and the
\emph{fully dynamic setting}, where both types of updates can occur.

In an unweighted graph, a constant additive stretch $+\beta$, where
$\beta=c\in\mathbb{N}$, allows a path from $u$ to $v$ to use at most
$c$ more edges than a shortest path $u\squiggly v$. In a weighted
graph, the same guarantee can be used to force an approximation to be the exact distance.
Indeed, multiply all edge weights by a large enough constant to guarantee there are no two paths whose difference in weight is smaller than $c$. Hence, any path
from $u$ to $v$ of weight  $\delta_{H}\paren{u,v}\leq \delta_{G}\paren{u,v}+c$ is
already a shortest path $u\squiggly v$. 

A natural weighted analogue is therefore an additive stretch of
$+c\cdot W_{\max}$, where $W_{\max}$ is the maximum edge weight in
$G$. Yet, a single heavy edge can make such a stretch uninformative
for many pairs of vertices. This motivates measuring the additive
stretch in terms of a shortest path $u\squiggly v$ between $u$ and
$v$. Let $W_{i}\paren{u\squiggly v}$ denote the weight of the
$i^{\textnormal{th}}$ heaviest edge on this path, or simply $W_{i}$
when the path is clear from context.

While the original definition was present nearly three decades ago \cite{CohZwi1997}, only in recent years has it gained popularity in distance-related problems (e.g. \cite{RodSap2025,KovRodSap2026,SahYe2024, KadRodVas2026}). Specifically, several unweighted emulators and spanners
have been extended to weighted graphs~\cite{AhmBodSahKobSpe2020,ElkGitNei2022,ElkGitNei2023,Tzalik2026,LaLe2024,AhmBodHamKobSpe2021}.For example, Ahmed, Bodwin, Sahneh, Kobourov and
Spence~\cite{AhmBodSahKobSpe2020} obtained a $+2W_{\max}$-spanner of
size $\onolog{n^{\frac{3}{2}}}$. Elkin, Gitlitz and
Neiman~\cite{ElkGitNei2022} improved it to $+2W_{1}$ with the same
size bound. They also obtained a $+4W_{1}$-emulator of size
$\onolog{n^{\frac{4}{3}}}$ in a separate work~\cite{ElkGitNei2023}.
Roditty and Sapir~\cite{RodSap2026} generalized these results to a
family of emulators of size $\onolog{n^{1+\frac{1}{k}}}$ and stretch
$
\paren{
2\cdot\floor{\frac{k}{2}}-1,\,
2\cdot\ceil{\frac{k}{2}}\cdot W_{1}
+\mmax{0,2\cdot\ceil{\frac{k}{2}}-4}\cdot W_{2}
}
$, where $k\in\mathbb{N}$ determines the tradeoff between size and stretch.

\begin{figure}[H]
\centering
\begin{tikzpicture}[
  emulator figure=4mm,
  scale=1,
  arrow scale=1
]

\foreach \p/\dx in {L/0,R/4.8}{
  \begin{scope}[xshift=\dx cm]
    \node[vertex] (\p-u) at (0,0)    {$u$};
    \node[vertex] (\p-v) at (2,0)    {$v$};
    \node[vertex] (\p-a) at (1,.72)  {$a$};
    \node[vertex] (\p-b) at (1,-.72) {$b$};
  \end{scope}
}

\draw[route]
  (L-u) -- node[lab,above left]  {$1$} (L-a)
        -- node[lab,above right] {$4$} (L-v);

\draw
  (L-u) -- node[lab,below left]  {$3$} (L-b)
        -- node[lab,below right] {$3$} (L-v);

\deletionarrow{3.4}{0}{a,v}

\draw (R-u) --
  node[lab,above left] {$1$} (R-a);

\draw[route]
  (R-u) -- node[lab,below left]  {$3$} (R-b)
        -- node[lab,below right] {$3$} (R-v);

\node at (1,-1.3)
  {$\delta_{G,t-1}\paren{u,v}=5,\quad W_{1,t-1}=4$};

\node at (5.8,-1.3)
  {$\delta_{G,t}\paren{u,v}=6,\quad W_{1,t}=3$};

\end{tikzpicture}

\caption{Current shortest path between $u$ and $v$ at time $t-1$ and $t$.
Deleting $\paren{a,v}$ increases the distance from $5$ to $6$,
yet tightens the additive stretch $+2W_{1}$ from $\bracke{5,13}$ to $\bracke{6,12}$.}
\label{fig:monotonictyChallenge}
\end{figure}
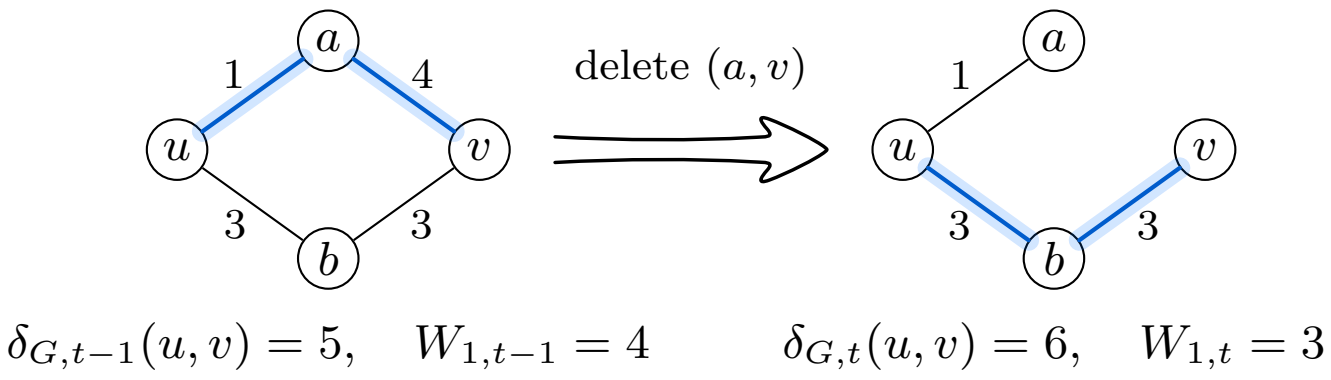

While these results extend unweighted constructions to weighted
graphs, they remain static. Moving to weighted decremental graphs
introduces an immediate complication. A single edge deletion can
increase $\dist{u,v}{G}$ while decreasing $W_{1}\paren{u\squiggly v}$, forcing the emulator stretch bound to tighten (See: \figref{monotonictyChallenge}). 

\begin{question}
\label{que:withAdditiveStretch}
Which $\paren{\alpha,\beta W_{1}}$-emulators of a decremental
weighted graph can we maintain, and in what total update time?
\end{question}

An interesting case is that of additive emulators. In the
static setting, Abboud and Bodwin~\cite{AbbBod2017} showed that
any constant $+\beta$-emulator for unweighted graphs requires
$\tilde \Omega\paren{n^{\frac{4}{3}}}$ edges. Since $W_{1}=1$
in unweighted graphs, this rules out a $+cW_{1}$-emulator of size
$\onolog{n^{1+\frac{1}{k}}}$ for any fixed $c>0$ and $k\geq 4$.
The only remaining cases are $k=2$ and $k=3$, for which Elkin,
Gitlitz and Neiman~\cite{ElkGitNei2023,ElkGitNei2022} obtained
a $+2W_{1}$-spanner and a $+4W_{1}$-emulator, respectively.

When moving to the decremental setting, it is common (e.g. \cite{HenKriNan2016,BerHenProVasWei2021,KovRodSap2026}) for the multiplicative stretch to slightly increase by a factor of $1+\varepsilon$, for a small $\varepsilon>0$. An additive stretch in the static setting would therefore become a nearly-additive stretch in the decremental setting. We therefore focus 
\queref{withAdditiveStretch} for the near-additive case.

\begin{question}
\label{que:nearlyAdditive}
At sizes $\onolog{n^{\frac{3}{2}}}$ and
$\onolog{n^{\frac{4}{3}}}$, which near-additive emulators and
spanners can we maintain, and in what total update time?
\end{question}

At these two sizes, we obtain a
$\paren{\onepluseps,2W_{1}}$-emulator and a
$\paren{\onepluseps,4W_{1}+2W_{2}}$-emulator, respectively.
Roditty and Sapir~\cite{RodSap2026} extended the static
$+2W_{1}$-spanner~\cite{ElkGitNei2022} and
$+4W_{1}$-emulator~\cite{ElkGitNei2023} of Elkin, Gitlitz and
Neiman to smaller sizes by allowing a multiplicative stretch
greater than $1$. This raises the following question:

\begin{question}
\label{que:decrementalFamily}
Can we maintain a decremental emulator of size
$\onolog{n^{1+\frac{1}{k}}}$ with the same additive stretch as
the static emulator family of Roditty and Sapir~\cite{RodSap2026},
while increasing its multiplicative stretch by at most
$\varepsilon$? Can we do so in total update time matching, up
to a subpolynomial factor, their static construction time?
\end{question}

\subsection{Our Results}\label{res}

\begin{table}[t]
\centering
\small
\setlength{\tabcolsep}{2.5pt}
\renewcommand{\arraystretch}{1.85}
\resizebox{\linewidth}{!}{%
\begin{tabular}{|c|c|c|c|c|c|c|c|c|}
\hline
\multirow{2}{*}{\shortstack{\textbf{Multiplicative}\\\textbf{Stretch}}} &
\multirow{2}{*}{\shortstack{\textbf{Additive}\\\textbf{Stretch}}} &
\multirow{2}{*}{\textbf{Size}} &
\multirow{2}{*}{\shortstack{\textbf{Expected Total}\\
                            \textbf{Update Time}}} &
\multicolumn{3}{c|}{\textbf{Answers to}} &
\multirow{2}{*}{\textbf{Section}} &
\multirow{2}{*}{\textbf{Theorem}} \\
\cline{5-7}
 & & & & \queref{withAdditiveStretch} & \queref{nearlyAdditive}
       & \queref{decrementalFamily} & & \\
\hline
$\onepluseps$ & $2W_{1}$
 & $\onolog{n^{\frac{3}{2}}}$
 & $\onolog{mn^{\frac{1}{2}}+n^{\frac{3}{2}+\subpol}}$
 & $\checkmark$ & $\checkmark$ &
 & \secref{+2W1} & \thmref{+2W1:unbounded} \\
\hline

$\onepluseps$ & $4W_{1}$
 & $\onolog{n^{\frac{4}{3}}}$
 & $\onolog{mn^{\frac{2}{3}+\subpol}}$
 & $\checkmark$ & $\checkmark$ &
 & \secref{+6W1} & \remref{+6W1:sparse} \\
\hline

$\onepluseps$ & $4W_{1}+2W_{2}$
 & $\onolog{n^{\frac{4}{3}}}$
 & $\onolog{n^{\frac{7}{3}}}$
 & $\checkmark$ & $\checkmark$ &
 & \secref{+6W1} & \thmref{+6W1:unbounded} \\
\hline

$3+\varepsilon$ & $4W_{1}$
 & $\onolog{n^{\frac{5}{4}}}$
 & $\onolog{\paren{m+n}n^{\frac{1}{2}}}$
 & $\checkmark$ & &
 & \secref{(3,6W1)} & \remref{(3,6W1):sparse} \\
\hline

$3+\varepsilon$ & $4W_{1}$
 & $\onolog{n^{\frac{5}{4}}}$
 & $\onolog{n^{\frac{9}{4}}}$
 & $\checkmark$ & &
 & \secref{(3,6W1)} & \thmref{(3,6W1):unbounded} \\
\hline
$2\cdot\floor{\frac{k}{2}}-1+\varepsilon$ &
 \raisebox{0pt}[\dimexpr\height+3pt\relax][\dimexpr\depth+3pt\relax]{%
 $\begin{gathered}
    2\cdot\ceil{\frac{k}{2}}\cdot W_{1}\\
    {}+\mmax{0,2\cdot\ceil{\frac{k}{2}}-4}\cdot W_{2}
  \end{gathered}$}
 & $\onolog{n^{1+\frac{1}{k}}}$
 & $\onolog{mn^{\frac{2}{k}+\subpol}+n^{2+\subpol}}$
 & $\checkmark$ &  & $\checkmark$
 & \secref{gen} & \thmref{gen:unbounded} \\
\hline
\end{tabular}
}
\caption{Our specific and general emulators: stretches, sizes and total update times. All are for decremental weighted graphs.}
\label{tab:ours}
\end{table}

In all of our results, we assume polynomially bounded positive
integer weights and an oblivious adversary. Our first construction
matches both the additive stretch and the size of the static
$+2W_{1}$-spanner of Elkin, Gitlitz and Neiman~\cite{ElkGitNei2022}:

\begin{mainresult}
\label{thm:+2W1:unbounded}
\begin{mainresultbody}{+2W1:unbounded}
Let $G=\paren{V,E,\weight}$ be a weighted
undirected graph undergoing edge deletions and let
$\varepsilon\in\paren{0,1}$.  \algref{+2W1_unbounded} maintains
a $\paren{\onepluseps,2W_{1}}$-emulator $H$ of expected size
$\onolog{n^{\frac{3}{2}}}$ in
$\onolog{\frac{mn^{\frac{1}{2}}+ n^{\frac{3}{2}+o\paren{1}}}{\varepsilon^{7}}}$ expected
total update time. Over all updates, the expected number of distinct edges to ever be present
in $H$ is $\onolog{\frac{n^{\frac{3}{2}}}{\varepsilon^6}}$.
\end{mainresultbody}
\end{mainresult}

At size $\onolog{n^{\frac{4}{3}}}$, we give two constructions.
Our first construction matches the additive stretch of the static
$+4W_{1}$-emulator of Elkin, Gitlitz and Neiman~\cite{ElkGitNei2023}
in $\onolog{mn^{\frac{2}{3}+o\paren{1}}}$ expected total update time
(See: \remref{+6W1:sparse}).
At the cost of a slightly larger additive stretch, we obtain a
second construction whose expected total update time matches
their static construction time:

\begin{mainresult}
\label{thm:+6W1:unbounded}
\begin{mainresultbody}{+6W1:unbounded}
Let $G=\paren{V,E,\weight}$ be a weighted undirected graph
undergoing edge deletions and let $\varepsilon\in\paren{0,1}$ where $\frac{1}{\varepsilon}\leq\log^{O\paren{1}}{n}$.
\algref{+6W1_unbounded} maintains a
$\paren{\onepluseps,4W_{1}+2W_{2}}$-emulator $H$ of expected size
$\onolog{n^{\frac{4}{3}}}$ in
$\onolog{n^{\frac{7}{3}}\cdot\log W_{\max}}$ expected
total update time. Over all updates, the expected number of distinct
edges to ever be present in $H$ is $\onolog{n^{\frac{4}{3}}}$.
\end{mainresultbody}
\end{mainresult}

These constructions answer \queref{nearlyAdditive} at both sizes.
Allowing a multiplicative stretch greater than one reduces the size
even further. 
At size $\onolog{n^{\frac{5}{4}}}$, we give two
$\paren{3+\varepsilon,4W_{1}}$-emulators. Both match
the size and additive stretch of the static
$\paren{3,4W_{1}}$-emulator of Roditty and
Sapir~\cite{RodSap2026}.
For fixed $\varepsilon$, our first construction matches
their static construction time, whereas our second
construction takes $\onolog{\paren{m+n}n^{\frac{1}{2}}}$
expected total update time
(See: \remref{(3,6W1):sparse}).

\begin{mainresult}
\label{thm:(3,6W1):unbounded}
\begin{mainresultbody}{(3,6W1):unbounded}
Let $G=\paren{V,E,\weight}$ be a weighted undirected graph
undergoing edge deletions and let $\varepsilon\in\paren{0,1}$.
\algref{(3,6W1)_unbounded} maintains a
$\paren{3+\varepsilon,4W_{1}}$-emulator $H$ of expected size
$\onolog{n^{\frac{5}{4}}}$ in
$\onolog{\frac{n^{\frac{9}{4}}}{\varepsilon^{10}} \cdot\log W_{\max}}$
expected total update time. Over all updates, the expected
number of distinct edges to ever be present in $H$ is
$\onolog{\frac{n^{\frac{5}{4}}}{\varepsilon}}$.
\end{mainresultbody}
\end{mainresult}

We then generalize our results for $k\geq 5$, extending the family
of static emulators of Roditty and Sapir~\cite{RodSap2026} to the
decremental setting:

\begin{mainresult}
\label{thm:gen:unbounded}
\begin{mainresultbody}{gen:unbounded}
Let $G=\paren{V,E,\weight}$ be a weighted undirected graph
undergoing edge deletions,  $\varepsilon\in\paren{0,1}$ and
 $5\leq k\in\bigo{\sqrt{\log n}}$.
\algref{gen_unbounded} maintains an $
\paren{
2\cdot\floor{\frac{k}{2}}-1+\varepsilon,\,
2\cdot\ceil{\frac{k}{2}}\cdot W_{1}
+\mmax{0,2\cdot\ceil{\frac{k}{2}}-4}\cdot W_{2}
}
$-emulator $H$ of expected size
$\onolog{kn^{1+\frac{1}{k}}}$ in
$\onolog{\frac{k^{8k+8}n^{o\paren{1}}}{\varepsilon^{2k+2}}
         \cdot\paren{mn^{\frac{2}{k}}+n^{2}}
         \cdot\log W_{\max}}$ expected total update time.
Over all updates, the expected number of distinct edges to ever
be present in $H$ is
$\onolog{\frac{k^{4}}{\varepsilon}\cdot n^{1+\frac{1}{k}}}$.
\end{mainresultbody}
\end{mainresult}

For example, for $k=5$, we obtain a
$\paren{3+\varepsilon,6W_{1}+2W_{2}}$-emulator
of size $\onolog{n^{\frac{6}{5}}}$. At the same size, Roditty and Sapir~\cite{RodSap2026}
presented a static $\paren{3,6W_{1}+2W_{2}}$-emulator. This comparison extends to any $k\geq 5$ such that
$k\in\bigo{\sqrt{\log n}}$. In \thmref{gen:unbounded} we match
the size and additive stretch of their general static construction,
increasing the multiplicative stretch by only an arbitrarily small
$\varepsilon>0$. 
Our expected
total update time matches their construction time  up to a
subpolynomial factor, answering \queref{decrementalFamily}.
We summarize our results in \tabref{ours}.

\subsection{Related Results}\label{related}

\noindent\quad\textbf{Static unweighted graphs.}
Aingworth, Chekuri, Indyk and Motwani~\cite{AinCheIndMot1999}
obtained a $+2$-spanner of size $\onolog{n^{\frac{3}{2}}}$, and
Dor, Halperin and Zwick~\cite{DorHalZwi2000} obtained a
$+4$-emulator of size $\onolog{n^{\frac{4}{3}}}$.
Chechik~\cite{Chechik2013} obtained a $+4$-spanner of size
$\onolog{n^{\frac{7}{5}}}$, with faster constructions subsequently
given by Al-Dhalaan~\cite{Dhalaan2021} and Qi~\cite{Qi2025}. Kadria and Lifshitz~\cite{KadLif2026} further improved
the logarithmic factor in the size bound. 
For $k\geq 2$ and $\varepsilon\in\paren{0,1}$, Elkin and
Peleg~\cite{ElkPel2004} constructed a
$\paren{\onepluseps,\beta}$-spanner of size
$\bigo{\beta n^{1+\frac{1}{k}}}$ with
$\beta=\paren{\mmax{8,\frac{\log k}{\varepsilon}}}^{\log k}$.
Thorup and Zwick~\cite{ThoZwi2006} obtained a
$+\paren{6^{k}-1}\cdot\delta^{1-\frac{1}{k}}$-emulator of size
$\onolog{n^{1+\frac{1}{2^{k+1}-1}}}$, where
$\delta=\dist{u,v}{G}$ is the distance between a pair of vertices.

\noindent\quad\textbf{Static weighted graphs.}
Ahmed, Bodwin, Sahneh, Kobourov and Spence~\cite{AhmBodSahKobSpe2020}
obtained a $+2W_{\max}$-spanner of size $\bigo{n^{\frac{3}{2}}}$ and
a $+4W_{\max}$-spanner of size $\onolog{n^{\frac{7}{5}}}$.
At the latter size, Ahmed, Bodwin, Hamm, Kobourov and
Spence~\cite{AhmBodHamKobSpe2021} improved the additive stretch to
$+4W_{1}$. Elkin, Gitlitz and Neiman~\cite{ElkGitNei2022,ElkGitNei2023} obtained a
$+2W_{1}$-spanner of size
$\onolog{n^{\frac{3}{2}}}$
and a $+4W_{1}$-emulator of size
$\onolog{n^{\frac{4}{3}}}$.
At the same size, La and Le~\cite{LaLe2024} obtained a
$+6W_{1}$-spanner.
Tzalik~\cite{Tzalik2026} constructed a
$\paren{k,\paren{k-1}\cdot W_{\max}}$-spanner of size
$\onolog{n^{1+\frac{1}{k}}}$ for every $k\geq 2$.
Roditty and Sapir~\cite{RodSap2026} generalized both results of
Elkin, Gitlitz and Neiman~\cite{ElkGitNei2023,ElkGitNei2022}
to a unified family of
$\paren{k-1,k\cdot W_{1}+\paren{k-4}\cdot W_{2}}$-emulators
(even $k\geq 4$) and
$\paren{k-2,\paren{k+1}\cdot W_{1}+\paren{k-3}\cdot W_{2}}$-emulators
(odd $k\geq 3$) of size $\onolog{n^{1+\frac{1}{k}}}$.

\noindent\quad\textbf{Dynamic graphs.}
For weighted graphs, Baswana, Khurana and Sarkar~\cite{BasKhuSar2012}
maintain a fully dynamic $\paren{2k-1}\paren{\onepluseps}$-spanner
of expected size
$\onolog{\frac{k}{\varepsilon}n^{1+\frac{1}{k}}}$.
Over $m$ edge deletions, their expected total update time is
$\onolog{\frac{k^{2}m}{\varepsilon}}$.
For unweighted graphs, Henzinger, Krinninger and
Nanongkai~\cite{HenKriNan2016,HenKriNan2014} maintain a decremental
$\paren{\onepluseps,2}$-emulator of size
$\onolog{n^{\frac{3}{2}}}$ and, more generally, a family of 
$\paren{\onepluseps,2\cdot\paren{1+\frac{2}{\varepsilon}}^{k-2}}$-emulators
of size $\onolog{n^{1+\frac{1}{k}}}$.
Van den Brand, Forster and Nazari~\cite{BraForNaz2022} maintain
a fully dynamic $\paren{\onepluseps,4}$-emulator of size
$\onolog{n^{\frac{4}{3}}}$. They also maintain a
$\paren{\onepluseps,\beta}$-emulator of size
$\onolog{n^{1+\frac{1}{k}}}$ with
$\beta=\bigo{\frac{1}{\varepsilon^{k}}}$.
Bergamaschi, Henzinger, Probst Gutenberg, Vassilevska Williams
and Wein~\cite{BerHenProVasWei2021} maintain a decremental
$\paren{\onepluseps,\beta}$-spanner of size
$\onolog{n^{1+\frac{1}{k}}}$ with
$\beta=2\cdot\paren{\frac{8}{\varepsilon}}^{k+1}$, whose total
update time is $\onolog{\beta mn^{\frac{1}{k}}}$.
We summarize these results in \tabref{known}.

\begin{table}[t]
\centering
\small
\setlength{\tabcolsep}{2.5pt}
\renewcommand{\arraystretch}{1.85}
\newcommand*{\knownhead}[1]{%
  \raisebox{0pt}[\dimexpr\height+3pt\relax][\dimexpr\depth+2pt\relax]{%
    \renewcommand{\arraystretch}{1}\bfseries
    \begin{tabular}{@{}c@{}}#1\end{tabular}}}
\resizebox{\linewidth}{!}{%
\begin{tabular}{|c|c|c|c|c|c|c|}
\hline
\knownhead{Structure} & \knownhead{Weighted} &
\knownhead{Multiplicative\\Stretch} & \knownhead{Additive\\Stretch} &
\knownhead{Size} & \knownhead{Total\\Update Time} & \knownhead{Reference} \\
\hline
Emulator & & $\onepluseps$ & $2$
 & $\onolog{n^{\frac{3}{2}}}$ & $\bigo{mn^{\frac{1}{2}}}$
 & \cite{HenKriNan2016,HenKriNan2014} \\ \hline
Emulator & & $\onepluseps$ & $4$
 & $\onolog{n^{\frac{4}{3}}}$ & $\bigo{n^{\omega}+mn^{1.407}}$
 & \cite{BraForNaz2022} \\ \hline
Emulator & & $\onepluseps$ & $\bigo{\frac{1}{\varepsilon^{k}}}$
 & $\onolog{n^{1+\frac{1}{k}}}$
 & $\onolog{n^{\omega}+m\cdot
        \max\bracce{n^{\frac{4}{3}+\frac{1}{k}},n^{1.407}}}$
 & \cite{BraForNaz2022} \\ \hline
Emulator & & $\onepluseps$ & $2\cdot\paren{1+\frac{2}{\varepsilon}}^{k-2}$
 & $\onolog{n^{1+\frac{1}{k}}}$ & $\bigo{mn^{\frac{1}{k}}}$
 & \cite{HenKriNan2014} \\ \hline
Spanner & & $\onepluseps$ & $2\cdot\paren{\frac{8}{\varepsilon}}^{k+1}$
 & $\onolog{n^{1+\frac{1}{k}}}$ & $\onolog{mn^{\frac{1}{k}}}$
 & \cite{BerHenProVasWei2021} \\ \hline
Spanner & & $2k-1$ & $0$
 & $\onolog{n^{1+\frac{1}{k}}}$ & $\onolog{m}$
 & \cite{BasKhuSar2012,ForGor2019} \\ \hline
Spanner & $\checkmark$ & $\paren{2k-1}\paren{\onepluseps}$ & $0$
 & $\onolog{n^{1+\frac{1}{k}}}$ & $\onolog{m}$
 & \cite{BasKhuSar2012,AbrDurKouKriPen2016} \\ \hline
Spanner & $\checkmark$ & $2^{O\paren{k^{6}}}$, $k\geq 512$ & $0$
 & $\onolog{n^{1+O\paren{\frac{1}{k}}}}$
 & $\tilde O \paren{mn^{O\paren{\frac{1}{k}}}}$ & \cite{ChuPar2025} \\ \hline
\end{tabular}
}
\caption{Known spanners and emulators for the decremental setting.}
\label{tab:known}
\end{table}

\noindent\quad\textbf{Decremental APASP.}
Koveshi, Roditty and Sapir~\cite{KovRodSap2026} studied the
\textbf{A}ll-\textbf{P}airs \textbf{A}pproximate \textbf{S}hortest
\textbf{P}aths (\emph{APASP}) problem in decremental weighted graphs.
They obtained a $\paren{\onepluseps,2W_{1}+2W_{2}}$-APASP algorithm
with $\onolog{\frac{n^{\frac{7}{3}}}{\varepsilon^{9}}}$ expected
total update time.
They first consider paths of bounded weight. To handle arbitrary
distances, they adapt the decremental hopset of {\L}\k{a}cki and
Nazari~\cite{LacNaz2022} to obtain paths with few hops in their
subgraphs. Bernstein's weight scaling~\cite{Bernstein2009} then
bounds the weight of each such path at the appropriate distance scale.
In our general construction, we use the static hierarchy of Roditty
and Sapir~\cite{RodSap2026} to choose the emulator edges and the
decremental APASP techniques of Koveshi, Roditty and
Sapir~\cite{KovRodSap2026} to maintain their weights under edge
deletions.

\subsection{Organization}\label{organization}

In \secref{toolkit} we introduce our notation and the
decremental data structures used in our constructions, most notably are the tools we use from the world of
decremental weighted APASP in \secref{apasp}.
In \secref{unbounded} we present multiple tools we use to extend
our constructions to unbounded depth.

Our first result appears in \secref{+2W1}, where we give a $\paren{\onepluseps,2W_{1}}$-emulator
of size $\onolog{n^{\frac{3}{2}}}$. In \secref{2w1:spanner}
we discuss the difference between maintaining a spanner and
maintaining an emulator in the decremental setting.

In \secref{+6W1} we give a
$\paren{\onepluseps,4W_{1}}$-emulator and a
$\paren{\onepluseps,4W_{1}+2W_{2}}$-emulator, both of size
$\onolog{n^{\frac{4}{3}}}$, that differ in their total update times.
In \secref{(3,6W1)}, we give two
$\paren{3+\varepsilon,4W_{1}}$-emulators of expected size
$\onolog{n^{\frac{5}{4}}}$ that differ in their total
update times.

In \secref{gen} we generalize our results to a family of
$\paren{
2\cdot\floor{\frac{k}{2}}-1+\varepsilon,\,
2\cdot\ceil{\frac{k}{2}}\cdot W_{1}
+\mmax{0,2\cdot\ceil{\frac{k}{2}}-4}\cdot W_{2}
}$-emulators of size $\onolog{kn^{1+\frac{1}{k}}}$,
for any integer $5\leq k\in\bigo{\sqrt{\log n}}$. 

In each of these four sections, we first consider paths of
depth at most $\tau$ and then extend our constructions to
arbitrary distances. In each case, the size and additive stretch
are preserved, and the multiplicative stretch increases by at
most $\varepsilon$.

\section{Toolkit}\label{toolkit}

\subsection{Graphs and Sampling}\label{defs}

Let $G=\paren{V,E,\weight}$ be a weighted undirected graph undergoing
edge deletions, with $n=\abs{V}$ vertices and $m=\abs{E}$ initial
edges. We assume that the edge weights are polynomially bounded
 integers in $\bracke{1,W_{\max}}$. 
For $u\in V$, let $E\paren{u}$ be the set of edges incident to $u$.

For a path $P$, let $\weight{P}=\sum_{e\in P}\weight{e}$ and let
$W_{i}\paren{P}$ be the weight of its $i^{\textnormal{th}}$ heaviest
edge. If $P$ has fewer than $i$ edges, we set $W_{i}\paren{P}=0$.
We denote some path between $u$ and $v$ by $P_{u,v}$ and a shortest path
between $u$ and $v$ by $u\squiggly v$. Hence,
$\dist{u,v}{G}=\weight{u\squiggly v}$.
For two vertices $x$ and $y$ appearing in this order along $P_{u,v}$,
let $P_{x,y}$ be the subpath of $P_{u,v}$ from $x$ to $y$. For shortest paths, we write $u\squiggly v = u\squiggly x \squiggly y \squiggly v$. 

For $E'\subseteq E$, let $\sizeindex{P_{u,v}}{E'}$ be the number
of edges of $P_{u,v}$ outside $E'$. If $\sizeindex{P_{u,v}}{E'}\geq 1$, let $\rightabovearrow{P_{u,v}}{E'}$ and
$\leftabovearrow{P_{u,v}}{E'}$ be the first and last such edges,
respectively, when traversing $P_{u,v}$ from $u$ to $v$. 

We start with $S_{0}=V$. For $i\in\bracke{k-1}$, we form $S_{i}$
by sampling each vertex of $S_{i-1}$ independently with probability
$q\in\paren{0,1}$. We set $S_{k}=\varnothing$. Hence:
$
V=S_{0}\supseteq S_{1}\supseteq\ldots\supseteq S_{k-1}
\supseteq S_{k}=\varnothing
$. For $u\in V$ and $S\subseteq V$, let
$\dist{u,S}{G}=\min_{s\in S}\dist{u,s}{G}$ and let  $\piv[i]{u}$ be a closest
vertex to $u$ in $S_{i}$, which we call the \emph{pivot} of $u$
at index $i$.
Among ties, we choose a vertex from the highest
index~\cite{ThoZwi2005,CheLanPelRod2010,KovRodSap2026},
breaking any remaining ties by a fixed ordering of $V$.
Lastly, for $u\in V$ and $0\leq i<j\leq k$, we define a \emph{bunch}
of $u$ with respect to $S_{i}$ and $S_{j}$ as follows:
$
\ball{u}{i}{j}
=\bracce{w\in S_{i}\midline\dist{u,w}{G}<\dist{u,S_{j}}{G}}
$.  Similarly, for $w\in S_{i}\setminus S_{j}$, we define the
\emph{cluster} of $w$ with respect to $S_{i}$ and $S_{j}$ as follows:
$
\cluster{w}{i,j}
=\bracce{u\in V\midline w\in\ball{u}{i}{j}}
$. If $j=i+1$, we simply write $\cluster{w}{i}$.

We sample the hierarchy once at initialization. At each time $t$,
all notation for paths, edge weights, incident edges, distances,
pivots, bunches and clusters refers to the current graph $G_{t}$. We omit
the time index when it is clear from context.

\subsection{Known Decremental Tools}\label{decremental}
An Even--Shiloach tree (\emph{ES-tree}) rooted at a vertex $s$ is a data structure that maintains 
exact distances from $s$ up to depth $\tau$ under edge
deletions in $\onolog{m\tau+n}$ total update
time~\cite{EveShi1981,King1999}. 
In our auxiliary graphs, an edge may also be inserted or its weight
may increase. On these graphs we use the \emph{Monotone ES-trees}
of Henzinger, Krinninger and Nanongkai~\cite{HenKriNan2016}.
For each vertex $v$, a Monotone ES-tree rooted at $s$ maintains
a distance estimate $\level{s}{v}$, which we call the
\emph{level} of $v$.

\begin{lemma}[{\cite[Algorithm~2 and Observation~3.9]{HenKriNan2016}}]
\label{lem:prelim:monotone-es-properties}
Let $H$ be a graph with positive integer edge weights undergoing
edge deletions, edge insertions and edge weight increases.
Consider a Monotone ES-tree rooted at $s$ up to depth $\tau$.
Initially, $\level{s}{v}=\dist{s,v}{H}$ for every $v$ with
$\dist{s,v}{H}\leq\tau$. Over all updates, $\level{s}{v}$ never
decreases and $\dist{s,v}{H}\leq\level{s}{v}$.
At any time, every vertex $v$ below the root satisfies:
$$
\level{s}{v}\geq
\min_{a\in N_{H}\paren{v}}
\paren{\level{s}{a}+\weight{a,v}{H}}
$$
Whenever the level of $v$ increases, it is set to the
above minimum~\cite[Algorithm~4]{LacNaz2022}.
\end{lemma}

The total update time depends on the number of distinct edges $\mathcal{E}\paren{H}$ that appear in the
auxiliary graph $H$ and the number of weight updates $\mathcal{W}\paren{H}$ to those edges:

\begin{lemma}[{\cite[Lemma~3.15]{HenKriNan2016}}]
\label{lem:prelim:monotone-es-update-time}
Let $\mathcal{E}\paren{H}$ be the number of distinct edges to ever
be present in $H$, including its initial edges, and let
$\mathcal{W}\paren{H}$ be the number of edge updates to $H$.
A Monotone ES-tree rooted at $s$ up to depth $\tau\geq 1$ can be
maintained in
$\onolog{\tau\cdot\mathcal{E}\paren{H}+\mathcal{W}\paren{H}+n}$
total update time.
\end{lemma}

We maintain the first-order bunches $\ball{v}{i}{i+1}$ by maintaining a
\emph{cluster} rooted at each vertex of $S_{i}\setminus S_{i+1}$.
The cluster rooted at $w$ contains the vertices whose bunch
contains $w$, up to the given depth.

\begin{lemma}[{\cite[Lemmas~9 and~25]{LacNaz2022}}]
\label{lem:prelim:ln-bounded-cluster-maintenance}
Let $0\leq i\leq k-2$ and $\tau\geq 1$. For each
$w\in S_{i}\setminus S_{i+1}$, we can maintain the cluster:
$$
\cluster{w}
=\bracce{v\in V\midline
w\in\ball{v}{i}{i+1}\text{ and }\dist{v,w}{G}\leq \tau}
$$
and the distance from $w$ to each vertex in $\cluster{w}$.
Over all deletions and all cluster trees at index $i$, the
adjacency list of each vertex is scanned
$\bigo{\frac{\tau}{q}}$ times in expectation.
\end{lemma}

For second-order bunches $\ball{v}{i}{i+2}$ with $i+2\leq k-1$,
we apply \lemref{prelim:ln-bounded-cluster-maintenance} to
$S_{i}$ and $S_{i+2}$. Since each vertex of $S_{i}$ belongs to
$S_{i+2}$ independently with probability $q^{2}$, the adjacency
list of each vertex is scanned $\bigo{\frac{\tau}{q^{2}}}$
times in expectation.
Lastly, for bunches $\ball{v}{i}{k}$, since $S_{k}=\varnothing$,
we simply maintain an ES-tree rooted at each vertex of $S_{i}$
up to depth $\tau$.

\subsection{Decremental Weighted APASP}
\label{apasp}

We use the hierarchy-induced edge sets of Koveshi, Roditty and
Sapir~\cite{KovRodSap2026}. Whenever an edge of weight at most
$\tau$ is missing from such a set, its weight bounds the distances
from both endpoints to their pivots. We use this property to
bound the cost of traversing around a missing edge. We start with tools for bounded-depth and later discuss the unbounded-depth tools in \secref{unbounded}.

\begin{lemma}[{\cite[Lemmas~2.3 and~5.2, Corollary~5.5]{KovRodSap2026}}]
\label{lem:prelim:hierarchy-induced-edges}
Let $\tau\geq 1$ be an integer and let $S$ be obtained by sampling
each vertex of $V$ independently with probability $q$. Define:
$$
E_{S}^{\tau}=\bracce{\paren{u,v}\in E\midline
\weight{u,v}\leq\tau\text{ and }
\weight{u,v}<\mmax{\dist{u,S}{G},\dist{v,S}{G}}}
$$
For every $u$ with $\dist{u,S}{G}\leq\tau$, let $\piv[S]{u}$
be the pivot of $u$. The graph
$\paren{V,E_{S}^{\tau}\cup E\paren{\piv[S]{u}}}$ preserves
$\dist{u,\piv[S]{u}}{G}$ exactly. For every
$\paren{u,v}\in E\setminus E_{S}^{\tau}$ with
$\weight{u,v}\leq\tau$, we have:
$$
\mmax{\dist{u,S}{G},\dist{v,S}{G}}\leq\weight{u,v}
$$
At any time, the expected size of $E_{S}^{\tau}$ is
$\bigo{\frac{n}{q}}$. Over all deletions, the expected number
of distinct edges to ever be present in $E_{S}^{\tau}$ is
$\bigo{\frac{n\tau}{q}}$ and the expected total update time is
$\bigo{m\tau+\frac{n\tau\log n}{q}}$.
\end{lemma}

We maintain an edge from each vertex to each of its pivots within
depth $\tau$. Applying the analysis of Koveshi, Roditty and
Sapir~\cite{KovRodSap2026} to a  hierarchy $S_{0},\ldots,S_{k}$ gives the
following bound on the number of distinct pivot edges:

\begin{lemma}[Adapted from {\cite[Lemmas~9.9 and~9.10]{KovRodSap2026}}]
\label{lem:prelim:D-size-general}
For $1\leq i\leq k-1$, define:
$$
D_{i}=\bracce{\paren{u,\piv[i]{u}}\midline
u\in V\text{ and }\dist{u,S_{i}}{G}\leq\tau}
\qquad\text{and}\qquad
D=\mcup{D_{i}}{i=1}{k-1}
$$
Over all updates, the expected number of distinct edges to ever
be present in $D$ is:
$$
\onolog{k^{3}\tau\cdot\paren{\frac{n}{q}+n^{2}q^{k-1}}}
$$
\end{lemma}

We next consider the weights assigned to shortcuts between sampled
vertices. In the bounded depth construction of Koveshi, Roditty and
Sapir~\cite{KovRodSap2026}, the bound on the additive stretch of
a Monotone ES-tree rooted at $w\in S_{i}$ depends on the index $i$.

\begin{lemma}[{\cite[Lemma~9.2]{KovRodSap2026}}]
\label{lem:prelim:k-level-hierarchy-bound}
Consider the trees maintained by Algorithm~7 of~\cite{KovRodSap2026}.
At any time $t$, let $w\in S_{i}$ for $0\leq i\leq k-1$, let
$u\in V$ and let $P_{w,u}$ be a path in $G_{t}$ with
$\weight{P_{w,u}}\leq\tau$. Then:
$$
\level[t]{w}{u}
\leq\weight{P_{w,u}}
+2\cdot\paren{k-i-1}\cdot W_{1}\paren{P_{w,u}}
$$
\end{lemma}

Let $w\in S_{i}$ and $u\in S_{j}$. We apply
\lemref{prelim:k-level-hierarchy-bound} with $w$ as the root
if $i\geq j$ and with $u$ as the root otherwise.
In either case, we get:
$$
\mmin{\level[t]{w}{u},\level[t]{u}{w}}
\leq\weight{P_{w,u}}
+2\cdot\paren{k-\mmax{i,j}-1}\cdot W_{1}\paren{P_{w,u}}
$$

\section{Unbounded Depth Extensions}
\label{unbounded}

We now present the tools we use to remove the depth bound $\tau$
in the proofs of \thmrefs{+2W1:unbounded}{gen:unbounded}.
Throughout this section, let $\varepsilon\in\paren{0,1}$.

\subsection{Approximate Pivots}\label{pivots}

For bounded depth, each vertex $u$ keeps the edges $\paren{u,v}$
with $\weight{u,v}\leq\tau$ and $\weight{u,v}<\dist{u,S}{G}$
(See: \lemref{prelim:hierarchy-induced-edges}).
For unbounded depth, we use the approximate pivots of
Koveshi, Roditty and Sapir~\cite{KovRodSap2026}.
We first recall how they use $d\bracke{u,S}$ to define
$E_{S}\paren{u}$.

\begin{lemma}[{\cite[Corollary~6.1]{KovRodSap2026}}]
\label{lem:prelim:modified-es-unbounded}
Let $2\leq k\in\bigo{\sqrt{\log n}}$ and sample each vertex
of $V$ independently into $S$ with probability $\theta\in\paren{0,1}$.
We can maintain an estimate $d\bracke{u,S}$ for each $u\in V$
and a pivot $\piv[S]{u}\in S$ such that:
$$
\dist{u,\piv[S]{u}}{G}
\leq d\bracke{u,S}
\leq\paren{\onepluseps}\cdot\dist{u,S}{G}
$$
Define:
$$
E_{S}\paren{u}
=\bracce{\paren{u,v}\in E\midline\weight{u,v}<d\bracke{u,S}}
\qquad\text{and}\qquad
E_{S}=\mcup{E_{S}\paren{u}}{u\in V}
$$
For every pivot $\piv[S]{u}$, the  edge set
$E_{S}\cup E\paren{\piv[S]{u}}$ contains a shortest path
in $G$ between $u$ and $\piv[S]{u}$.
\end{lemma}

Suppose a path in $G$ uses an edge $\paren{x,y}\notin E_{S}$.
Since $\paren{x,y}$ belongs to neither $E_{S}\paren{x}$ nor
$E_{S}\paren{y}$, we get:
$$
d\bracke{x,S}\leq\weight{x,y}
\qquad\text{and}\qquad
d\bracke{y,S}\leq\weight{x,y}
$$

\begin{figure}[H]
\centering
\begin{tikzpicture}[
  emulator figure=4mm,
  scale=1,
  arrow scale=1
]

\foreach \p/\dx in {L/0,R/6.2}{
  \begin{scope}[xshift=\dx cm]
    \node[vertex] (\p-x) at (0,0)      {$x$};
    \node[vertex] (\p-y) at (2.8,0)    {$y$};
    \node[vertex] (\p-a) at (.45,1.5)  {$a$};
    \node[vertex] (\p-b) at (2.35,1.5) {$b$};

    \draw (\p-a) --
      node[lab,above=2pt] {$3$} (\p-b);

    \draw (\p-b) --
      node[lab,right=3pt] {$2$} (\p-y);
  \end{scope}
}

\draw (L-x) --
  node[lab,left=3pt] {$2$} (L-a);

\draw[missing]
  (L-x) -- node[lab,above=3pt] {$4$} (L-y);

\deletionarrow{4.5}{.65}{x,a}

\draw[route]
  (R-x) -- node[lab,above=3pt] {$4$} (R-y);

\node at (1.4,-.65)
  {$\paren{x,y}\notin E_{S}$};

\node at (7.6,-.65)
  {$\paren{x,y}\in E_{S}$};

\end{tikzpicture}

\caption{Let $S=\bracce{a,b}$. Before the deletion,
$d\bracke{x,S},d\bracke{y,S}\leq 2\cdot\paren{\onepluseps}<4$,
so $\paren{x,y}\notin E_{S}$ (red).
Deleting $\paren{x,a}$ increases $\dist{x,S}{G}$ from $2$ to $6$.
Hence $d\bracke{x,S}\geq 6$ and $\paren{x,y}$ enters $E_{S}$ (blue).}
\label{fig:edgeInsertion}
\end{figure}
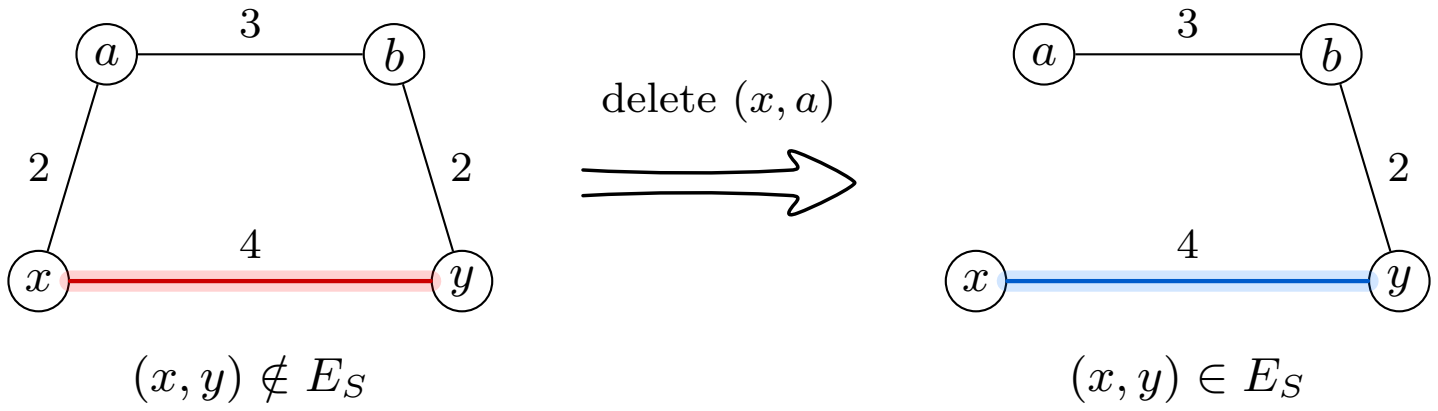

Thus, when we replace $\paren{x,y}$ by a detour through a pivot,
we can bound the distance to the pivot at either endpoint by
$\weight{x,y}$. Observe that deleting an edge from $G$ may cause another edge
to enter $E_{S}$ (See: \figref{edgeInsertion}).

As in the bounded depth case, we want every edge
$\paren{u,v}$ kept by $u$ to satisfy
$\weight{u,v}<\dist{u,S}{G}$. We therefore use
$\frac{d\bracke{u,S}}{\onepluseps}$ as the threshold,
since it is at most $\dist{u,S}{G}$.

For ease of reading, we slightly abuse notation and
continue to write $E_{S}\paren{u}$ and $E_{S}$ for
the resulting edge sets:
$$
E_{S}\paren{u}=
\bracce{\paren{u,v}\in E\midline
\paren{\onepluseps}\cdot\weight{u,v}<d\bracke{u,S}}
\qquad\text{and}\qquad
E_{S}=\mcup{E_{S}\paren{u}}{u\in V}
$$

\begin{lemma}[{Adapted from \cite[Lemmas~5.2 and~5.3, Corollary~6.1]{KovRodSap2026}}]
\label{lem:prelim:pivot-bounds}
Let $k$, $\theta$ and $S$ be as in
\lemref{prelim:modified-es-unbounded}.
At any fixed time, the expected size of
$E_{S}\paren{u}$ is $\onolog{\frac{1}{\theta}}$
for every $u\in V$. Thus, the expected size of
$E_{S}$ is $\onolog{\frac{n}{\theta}}$.

We maintain the approximate pivots using a hopset with
hopbound $\beta_{\mathrm{piv}}=
\paren{\bigo{\frac{k\log n}{\varepsilon}}}^{2k+1}$.
Over all updates, the expected number of distinct edges
to ever be present in $E_{S}$ is
$\onolog{\frac{\beta_{\mathrm{piv}}}{\varepsilon}
\cdot\frac{n}{\theta}}$.
The expected total update time of maintaining
$E_{S}$ and the approximate pivots is
$\onolog{\frac{\beta_{\mathrm{piv}}}{\varepsilon}\cdot
\paren{mn^{\frac{1}{k}}+\frac{n}{\theta}}}$.
\end{lemma}

\begin{proof}
Fix $u\in V$ and order its incident edges by weight, breaking
ties independently of $S$. At any fixed time, if $u$ keeps
at least $j$ edges, the first $j$ surviving edges in this
order all lead to vertices outside $S$. This happens with
probability at most
$\paren{1-\theta}^{j}$, giving an expected size of
$\bigo{\frac{1}{\theta}}$ for $E_{S}\paren{u}$.
Since the adversary is oblivious, a union bound over the
$m+1$ graphs gives an expected maximum size of
$\onolog{\frac{1}{\theta}}$.

By the discussion preceding Corollary~6.1
of~\cite{KovRodSap2026}, $d\bracke{u,S}$ never decreases
and changes $\onolog{\frac{\beta_{\mathrm{piv}}}{\varepsilon}}$
times. Between consecutive changes, no edge can enter
$E_{S}\paren{u}$. Thus, including the initial
edges and summing over all $u\in V$, we get the claimed
bound on the number of distinct edges.

As $d\bracke{u,S}$ increases, we scan the ordered list at $u$
only once. Thus, sorting and scanning all the lists takes
$\onolog{m+n}$ time. The total update time follows
from~\cite[Corollary~6.1]{KovRodSap2026}.
\end{proof}

Since the estimates never decrease, each edge entering
$E_{S}$ remains there until it is deleted from $G$.
Applying the definition at both endpoints, we get:

\begin{corollary}
\label{cor:prelim:surviving-edges}
For every $\paren{x,y}\in E\setminus E_{S}$, we have:
$$
\mmax{\dist{x,S}{G},\dist{y,S}{G}}
\leq\mmax{d\bracke{x,S},d\bracke{y,S}}
\leq\paren{\onepluseps}\cdot\weight{x,y}
$$
The expected number of insertions into and deletions from
$E_{S}$, including the initial edges, is
$\onolog{\frac{\beta_{\mathrm{piv}}}{\varepsilon}
\cdot\frac{n}{\theta}}$.
\end{corollary}

In our hierarchy, each vertex of $S_{i-1}$ is sampled into $S_{i}$
independently with probability $q=n^{-\frac{1}{k}}$.
Hence, each vertex of $V$ belongs to $S_{i}$ with probability
$q^{i}$. We can therefore apply
\lemref{prelim:modified-es-unbounded} and
\lemref{prelim:pivot-bounds} with $\theta=q^{i}$
for each $i\in\bracke{k-1}$.
We  denote the approximate pivot of $u$ in
$S_{i}$ by $\piv[i]{u}$ and set $E_{i}=E_{S_{i}}$ and $E_{k}=E$.

Observe that the pivot $\piv[i]{u}$ may change even when
$d\bracke{u,S_{i}}$ remains \textbf{unchanged}.
In Algorithm~8 of~\cite{KovRodSap2026}, Koveshi, Roditty and Sapir
maintain an \emph{auxiliary pivot} $\auxpiv[i]{u}$ for each
vertex $u$ and each sampled set $S_{i}$. The auxiliary pivot
$\auxpiv[i]{u}$ is a fixed vertex representing the current
pivot $\piv[i]{u}\in S_{i}$. Thus, even when $\piv[i]{u}$ changes,
the endpoints of the edge $\paren{u,\auxpiv[i]{u}}$ in their
Monotone ES-tree remain unchanged.

In our emulator, we maintain the edge $\paren{u,\piv[i]{u}}$
with weight at most $d\bracke{u,S_{i}}$, so that upon
reaching $\piv[i]{u}$ we can use any shortcut incident to it.

\subsection{Hopset Construction}\label{hopset}

In our auxiliary Monotone ES-trees, we would like to replace a
subpath $P_{u,v}\subseteq E_{i+1}$ by a path from $u$ to $v$
with few edges and weight at most
$\paren{\onepluseps}\cdot\weight{P_{u,v}}$.
To this end, we augment $E_{i+1}$ with shortcuts.

Recall that deleting an edge from $G$ may cause another edge
to enter $E_{i+1}$ (See: \figref{edgeInsertion}).
We therefore need the same guarantee for paths containing
newly inserted edges. Koveshi, Roditty and Sapir~\cite{KovRodSap2026}
show how to maintain a single set of shortcuts $F_{\mathrm{hop}}$
for all the edge sets $E_{1},\ldots,E_{k}$ under these updates.

For a weighted graph $K$, let $\hopdist{u,v}{h}{K}$ be the
minimum weight of a path between $u$ and $v$ in $K$ using
at most $h$ edges.

\begin{theorem}[{\cite[Theorem~9]{KovRodSap2026}}]
\label{thm:prelim:hopset-on-es-dense}
Let $2\leq k\in\bigo{\sqrt{\log n}}$ and let
$q=n^{-\frac{1}{k}}$. We can maintain a set of weighted shortcuts
$F_{\mathrm{hop}}$ with hopbound
$\beta=\bigo{\paren{\frac{k\log n}{\varepsilon}}^{k}}$
such that for every $0\leq i<k$ and every path
$P_{u,v}\subseteq E_{i+1}$, we have:
$$
\dist{u,v}{G}
\leq\hopdist{u,v}{\beta}{E_{i+1}\cup F_{\mathrm{hop}}}
\leq\paren{\onepluseps}\cdot\weight{P_{u,v}}
$$
The expected total update time is
$\onolog{k\cdot\frac{\beta}{\varepsilon}\cdot n^{2+\frac{1}{k}}}$.
Over all updates, the expected number of distinct edges to ever
be present in $F_{\mathrm{hop}}$ is
$\onolog{kn^{1+\frac{1}{k}}}$.
\end{theorem}

Notice, however, that for $0\leq i<k-1$, the set $F_{\mathrm{hop}}$
need not be a hopset for $\paren{V,E_{i+1}}$.
Indeed, the weight of a shortcut $\paren{x,y}\in F_{\mathrm{hop}}$
may be smaller than $\dist{x,y}{E_{i+1}}$, but is always at least
$\dist{x,y}{G}$. This suffices since our emulator approximates
distances in $G$.

By the proof of~\cite[Lemma~6.5]{KovRodSap2026}, the
alternative path uses only edges of $P_{u,v}$ and
$F_{\mathrm{hop}}$. Thus, the guarantee holds also for
the edge sets $E_{i+1}$ of \lemref{prelim:pivot-bounds}.

In each auxiliary Monotone ES-tree, we use at most $\beta$ edges
of $E_{i+1}\cup F_{\mathrm{hop}}$ to replace $P_{u,v}$.
Including the pivot and shortcut edges at its ends, we get a path
with at most $h=\beta+\bigo{1}$ edges.

\subsection{Weight Scaling}\label{scaling}

Even a path consisting of a single edge may have weight $W_{\max}$.
We use Bernstein's weight scaling~\cite{Bernstein2009} to bound
the depth of our Monotone ES-trees by
$\bigo{\frac{h}{\varepsilon}}$.

\begin{lemma}[{Adapted from \cite[Theorem~4.1]{Bernstein2009}}]
\label{lem:prelim:bernstein-rounding}
Let $K$ be a graph with  edge weights in $\bracke{1,nW_{\max}}$ and let $h\geq 1$. For each scale
$1\leq r\leq\ceil{\log_{2}\paren{nW_{\max}}}+1$, let
$\alpha_{r}=\frac{\varepsilon\cdot 2^{r-1}}{h}$.
Let $K^{r}$ be the scaled graph obtained from $K$ as follows.
We first discard all edges of weight greater than
$2^{r}$. For each remaining edge $e$, we round its weight up to
a multiple of $\alpha_{r}$ and divide by $\alpha_{r}$, giving it
the integer weight
$\weight{e}{K^{r}}=\ceil{\tfrac{\weight{e}{K}}{\alpha_{r}}}$.

Let $P$ be a path in $K$ with at most $h$ edges and
$2^{r-1}\leq\weight{P}{K}\leq 2^{r}$. Then $P$ is a path in
$K^{r}$ and we have:
$$
\weight{P}{K}
\leq\alpha_{r}\cdot\weight{P}{K^{r}}
\leq\paren{\onepluseps}\cdot\weight{P}{K}
\qquad\text{and}\qquad
\weight{P}{K^{r}}\leq\frac{2h}{\varepsilon}+h
$$
\end{lemma}

\begin{proof}
Since $\weight{P}{K}\leq 2^{r}$, every edge of $P$ is kept in
$K^{r}$. Rounding increases the weight of each edge by less than
$\alpha_{r}$. Since $P$ has at most $h$ edges, we get:
$$
\weight{P}{K}
\leq\alpha_{r}\cdot\weight{P}{K^{r}}
\leq\weight{P}{K}+h\cdot\alpha_{r}
=\weight{P}{K}+\varepsilon\cdot 2^{r-1}
\leq\paren{\onepluseps}\cdot\weight{P}{K}
$$
For the second bound, we divide
$\alpha_{r}\cdot\weight{P}{K^{r}}\leq 2^{r}+h\cdot\alpha_{r}$
by $\alpha_{r}$. Hence:
$$
\weight{P}{K^{r}}
\leq\frac{\weight{P}{K}}{\alpha_{r}}+h
\leq\frac{2^{r}}{\alpha_{r}}+h
=\frac{2h}{\varepsilon}+h
$$
\end{proof}

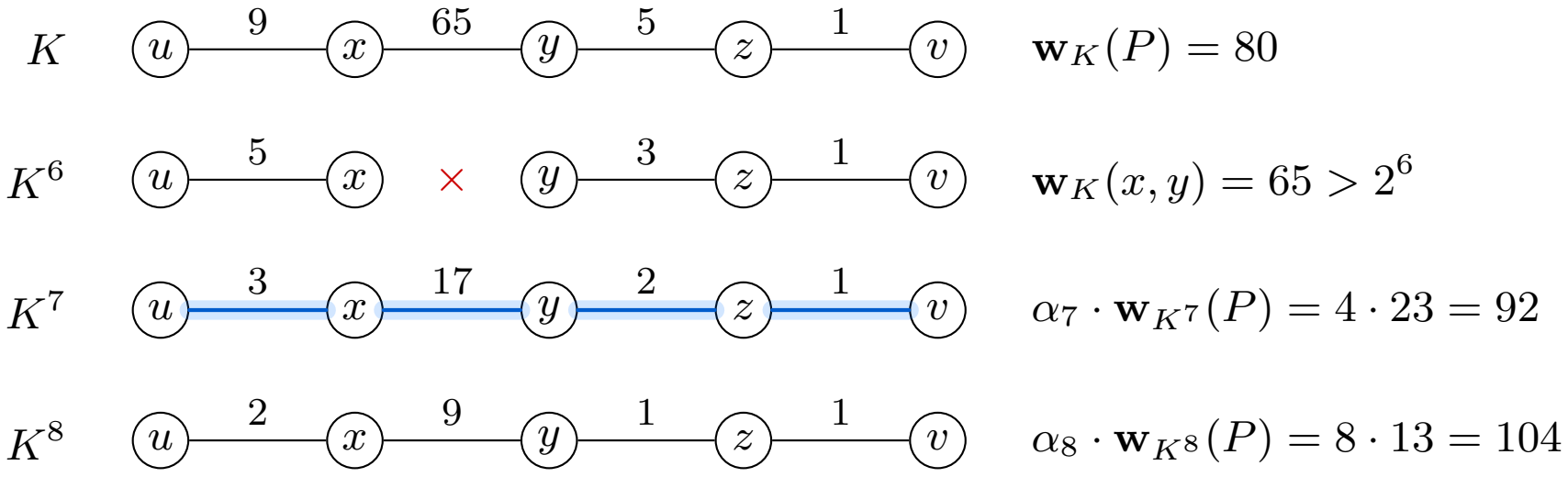
\begin{figure}[H]
\centering
\begin{tikzpicture}[
  emulator figure=4mm,
  scale=1
]

\foreach \row/\a/\b/\c/\d/\edgeStyle in
  {0/9/65/5/1/black,1/5/0/3/1/black,
   2/3/17/2/1/route,3/2/9/1/1/black}{
  \begin{scope}[yshift={-\row*0.94cm}]
    \foreach \j/\name in {0/u,1/x,2/y,3/z,4/v}{
      \node[vertex] (\name) at (1.4*\j,0) {$\name$};
    }

    \draw[\edgeStyle] (u) --
      node[lab,above=2pt] {$\a$} (x);

    \ifnum\row=1
      \path (x) --
        node[text=red!80!black] {$\times$} (y);
    \else
      \draw[\edgeStyle] (x) --
        node[lab,above=2pt] {$\b$} (y);
    \fi

    \draw[\edgeStyle] (y) --
      node[lab,above=2pt] {$\c$} (z);

    \draw[\edgeStyle] (z) --
      node[lab,above=2pt] {$\d$} (v);
  \end{scope}
}

\node[anchor=east] at (-.55,0)     {$K$};
\node[anchor=east] at (-.55,-.94)  {$K^{6}$};
\node[anchor=east] at (-.55,-1.88) {$K^{7}$};
\node[anchor=east] at (-.55,-2.82) {$K^{8}$};

\node[anchor=west] at (6.15,0)
  {$\weight{P}{K}=80$};

\node[anchor=west] at (6.15,-.94)
  {$\weight{x,y}{K}=65>2^{6}$};

\node[anchor=west] at (6.15,-1.88)
  {$\alpha_{7}\cdot\weight{P}{K^{7}}=4\cdot23=92$};

\node[anchor=west] at (6.15,-2.82)
  {$\alpha_{8}\cdot\weight{P}{K^{8}}=8\cdot13=104$};

\end{tikzpicture}

\caption{Let $h=4$ and $\varepsilon=\frac{1}{4}$.
Since $2^{6}\leq\weight{P}{K}=80\leq 2^{7}$, we use scale $7$
(blue). At scale $6$ we discard $\paren{x,y}$. At scale $8$,
$P$ has smaller weight than in $K^{7}$, but after scaling back
we get $104>\paren{\onepluseps}\cdot\weight{P}{K}=100$.}
\label{fig:weightScaling}
\end{figure}

Observe that at a smaller scale we may discard an edge of $P$,
whereas at a larger scale rounding may increase the weight of $P$
by more than $\varepsilon\cdot\weight{P}{K}$
(See: \figref{weightScaling}).

By \lemref{prelim:bernstein-rounding}, at the appropriate scale
$r$ we have $\weight{P}{K^{r}}\leq\frac{2h}{\varepsilon}+h
\leq\frac{4h}{\varepsilon}$. Thus, for each scale $r$, we maintain
a Monotone ES-tree rooted at $s$ in $K^{r}$ up to depth
$\ceil{\frac{4h}{\varepsilon}}$. Let $\level[r]{s}{v}$ be the
level of $v$ in this tree. We scale back the levels and take
the minimum over all scales:
$$
\level{s}{v}=\min_{r}\paren{\alpha_{r}\cdot\level[r]{s}{v}}
$$
By \lemref{prelim:monotone-es-update-time}, the total update time
of a single tree on $K^{r}$ is
$\onolog{\frac{h}{\varepsilon}\cdot\mathcal{E}\paren{K^{r}}
+\mathcal{W}\paren{K^{r}}+n}$.

Recall that inserting an edge into $K^{r}$ may decrease
$\dist{s,v}{K^{r}}$ while $\level[r]{s}{v}$ remains unchanged.
We therefore bound $\level[r]{s}{v}$ separately in the stretch
analysis of each construction.

\subsection{Multiple SSASPs}\label{ssasp}

In our main constructions, we maintain distances from
each $s\in T$ to all vertices of $G$, where $T=S_{k-1}$
for $k\leq 4$ and $T=S_{k-2}$ for $k\geq 5$.
For bounded depth, we maintain an ES-tree rooted at each
$s\in T$ up to the required depth.

For unbounded depth, we run the decremental
\textbf{S}ingle-\textbf{S}ource \textbf{A}pproximate
\textbf{S}hortest \textbf{P}aths (\emph{SSASP}) algorithm of
{\L}\k{a}cki and Nazari~\cite{LacNaz2022} from each $s\in T$.
All the sources in $T$ share a single hopset on $G$.
We denote this hopset by $F_{\mathrm{hop}}^{G}$ and its hopbound
by $\beta_{G}$. The parameter $k'$ in the following theorem
can be chosen independently of the parameter $k$ of our hierarchy.

\begin{theorem}[{\cite[Theorem~1]{LacNaz2022}}]
\label{thm:prelim:decremental-hopset}
Let $k'\geq 1$ be an integer and let
$\frac{2}{2^{k'}-1}<\rho<1$.
There is a decremental algorithm that maintains a
$\paren{\beta_{G},\onepluseps}$-hopset $F_{\mathrm{hop}}^{G}$
for $G$ of size $\onolog{n^{1+\frac{1}{2^{k'}-1}}}$
with hopbound:
$$
\beta_{G}=
\paren{\bigo{\frac{\log n}{\varepsilon}\cdot
\paren{k'+\frac{1}{\rho}}}}^{k'+\frac{1}{\rho}+1}
$$
For every $u,v\in V$, we have:
$$
\dist{u,v}{G}
\leq\hopdist{u,v}{\beta_{G}}{G\cup F_{\mathrm{hop}}^{G}}
\leq\paren{\onepluseps}\cdot\dist{u,v}{G}
$$
The expected total update time is
$\onolog{\frac{\beta_{G}}{\varepsilon}\cdot
\paren{m+n^{1+\frac{1}{2^{k'}-1}}}\cdot n^{\rho}}$.
\end{theorem}

Let $K=G\cup F_{\mathrm{hop}}^{G}$.
For each scale $r$, we obtain $K^{r}$ by scaling the
edge weights of $K$ with scaling factor $\alpha_{r}$
as in \secref{scaling}.
For each $s\in T$, we maintain a Monotone ES-tree rooted
at $s$ in $K^{r}$ up to depth $\tau_{r}$.
We denote the level of $v$ in this tree by
$\levelt[r]{s}{v}$ and set it to $\infty$ for vertices
outside the tree.
Since all sources share the same hopset, only the cost
of maintaining the trees is multiplied by $\abs{T}$.

\begin{corollary}[{\cite[Theorem~17]{LacNaz2022}}]
\label{cor:prelim:decremental-sssp}
Let $T\subseteq V$ be a set of sources. With the parameters of
\thmref{prelim:decremental-hopset}, we can maintain an estimate
$d\bracke{s,v}$ for every $s\in T$ and $v\in V$ such that:
$$
\dist{s,v}{G}
\leq d\bracke{s,v}
=\min_{r}\paren{\alpha_{r}\cdot\levelt[r]{s}{v}}
\leq\paren{\onepluseps}\cdot\dist{s,v}{G}
$$
In addition to the cost of maintaining $F_{\mathrm{hop}}^{G}$,
the scaled trees for all $s\in T$ take
$\onolog{\abs{T}\cdot\frac{\beta_{G}}{\varepsilon}\cdot
\paren{m+n^{1+\frac{1}{2^{k'}-1}}}}$ expected total update time.
\end{corollary}

{\L}\k{a}cki and Nazari~\cite{LacNaz2022} use
$\frac{\varepsilon}{3}$ for both the hopset and the rounding.
Thus, after scaling back, the multiplicative stretch is at most
$\paren{1+\frac{\varepsilon}{3}}^{2}\leq\onepluseps$.

In \secref{6w1:unbounded}, we also need to bound the number
of changes to the distance estimates and to the hopset.

\begin{observation}[{\cite[Section~3.2 and Theorems~16 and~17]{LacNaz2022}}]
\label{obv:prelim:scaled-trees}
In \corref{prelim:decremental-sssp}, let $k'=3$,
$\rho=\frac{1}{3}$ and $\frac{1}{\varepsilon}\leq\log^{O\paren{1}}n$.
For every $v\in V$, each estimate $d\bracke{s,v}$ and the
minimum $\min_{s\in T}d\bracke{s,v}$ change $\onolog{1}$
times over all updates.
The expected number of updates to $F_{\mathrm{hop}}^{G}$,
including its initial edges and all weight changes, is
$\onolog{n^{\frac{8}{7}}}$.
\end{observation}

\begin{proof}
At scale $r$, all sources use the same scaling factor
$\alpha_{r}$ and depth $\tau_{r}$.
Thus, over all sources and all updates,
$\alpha_{r}\cdot\levelt[r]{s}{v}$ takes at most
$\tau_{r}+2$ distinct values, including $\infty$.
Since the levels never decrease, both $d\bracke{s,v}$
and $\min_{s\in T}d\bracke{s,v}$ change at most
$\sum_{r}\paren{\tau_{r}+2}=\onolog{1}$ times.

{\L}\k{a}cki and Nazari~\cite[Section~3.2]{LacNaz2022}
count each weight change as a deletion and an insertion.
In the proof of their Theorem~16, they bound the expected
number of insertions by
$\onolog{n^{1+\frac{1}{2^{k'}-1}}}
=\onolog{n^{\frac{8}{7}}}$.
By \thmref{prelim:decremental-hopset}, the same bound
holds for the initial size of the hopset.
Each deletion removes an edge present at initialization
or inserted later.
\end{proof}

\subsection{Approximate Bunches and Clusters}\label{clusters}

Let $Y\subseteq X\subseteq V$, $v\in V$ and $w\in X\setminus Y$
such that $v$ can reach $w$ in $G$.
For bounded depth, whenever $w\notin\specball{v}{X}{Y}$,
we   bound  the distance between $v$ and its
 pivot $\piv[Y]{v}$ in $Y$ with
$
\dist{v,\piv[Y]{v}}{G}
=\dist{v,Y}{G}
\leq\dist{v,w}{G}
$.
For unbounded depth, we allow $w$ to be missing from the
approximate bunch of $v$ even when $w$ is closer to $v$ than
any vertex of $Y$, provided that
$\dist{v,Y}{G}\leq\paren{\onepluseps}\cdot\dist{v,w}{G}$.

\begin{lemma}[{Adapted from \cite[Theorem~21]{LacNaz2022}}]
\label{lem:prelim:ln-approx-cluster-maintenance}
Let $X\subseteq V$ and sample each vertex of $X$ independently
into $Y$ with probability $\theta\in\paren{0,1}$.
For every $v\in V$, we can maintain an approximate bunch
$\widetilde{B}\paren{v}\subseteq X\setminus Y$ such that:
$$
\bracce{w\in X\setminus Y\midline
\paren{\onepluseps}\cdot\dist{v,w}{G}<\dist{v,Y}{G}}
\subseteq\widetilde{B}\paren{v}
$$
For each $w\in\widetilde{B}\paren{v}$, we maintain a weight
$d\bracke{v,w}$ for the edge $\paren{v,w}$ such that:
$$
\dist{v,w}{G}
\leq d\bracke{v,w}
\leq\paren{\onepluseps}\cdot\dist{v,w}{G}
$$
Given the hopset $F_{\mathrm{hop}}^{G}$ and the scaled graphs
of \secref{ssasp}, the expected total update time for this
sampling step is
$\onolog{\frac{\beta_{G}}{\varepsilon}\cdot\frac{m}{\theta}}$.
\end{lemma}

\begin{proof}
For each $w\in X\setminus Y$, we maintain an approximate cluster
$\widetilde{C}\paren{w}$ rooted at $w$. We put $w$ in the
approximate bunch $\widetilde{B}\paren{v}$ of $v$ if and only if
$v\in\widetilde{C}\paren{w}$.

Dory, Forster, Nazari and de Vos~\cite[Lemma~2.1]{DorForNazVos2026}
give the bunch inclusion and the distance estimate for $X=V$.
For general $X$, we restrict the roots of the cluster trees to
$X\setminus Y$, but each tree still runs on all of $G$.
Thus, for each $w\in X\setminus Y$, the same argument compares
$\dist{v,w}{G}$ with $\dist{v,Y}{G}$ and gives the stated
inclusion and the estimate $d\bracke{v,w}$ for each
$w\in\widetilde{B}\paren{v}$.

At depth $\tau$, the expected number of scans of the adjacency
list of each vertex over all cluster trees is
$\bigo{\frac{\tau}{\theta}}$~\cite[Lemma~9]{LacNaz2022}.
At each scale $r$, we use the union of the restricted
hopsets up to scale $r$, as in the proof of
\cite[Theorem~21]{LacNaz2022}.
Applying their analysis at depth
$\bigo{\frac{\beta_{G}}{\varepsilon}}$ gives
$\onolog{\frac{\beta_{G}}{\varepsilon}\cdot\frac{m}{\theta}}$
expected total update time for this sampling step.

\end{proof}

\begin{figure}[H]
\centering
\begin{tikzpicture}[
  emulator figure=4mm,
  scale=1
]

\path[bunch]
  (-1.98,1.00)
  .. controls (-1.98,1.39) and (-1.62,1.48) .. (-1.23,1.55)
  .. controls (-.72,1.64) and (-.47,2.01) .. (.02,2.01)
  .. controls (.69,2.01) and (.68,.98) .. (.01,.98)
  .. controls (-.50,.98) and (-.78,.77) .. (-1.17,.59)
  .. controls (-1.60,.39) and (-1.98,.58) .. cycle;

\begin{scope}[xshift=5.6cm]
  \path[bunch]
    (-1.98,1.00)
    .. controls (-1.98,1.33) and (-1.73,1.48) .. (-1.43,1.48)
    .. controls (-1.15,1.48) and (-.94,1.29) .. (-.98,1.02)
    .. controls (-1.02,.73) and (-1.26,.52) .. (-1.57,.52)
    .. controls (-1.84,.52) and (-1.98,.73) .. cycle;
\end{scope}

\foreach \panel/\dx in {L/0,R/5.6}{
  \begin{scope}[xshift=\dx cm]
    \node[vertex] (\panel-v) at (0,0)    {$v$};
    \node[vertex] (\panel-x) at (-1.5,1) {$x$};
    \node[vertex] (\panel-w) at (0,1.5)  {$w$};
    \node[vertex] (\panel-y) at (1.5,1)  {$y$};

    \draw[route] (\panel-v) --
      node[lab,below=3pt] {$3$} (\panel-x);

    \draw (\panel-v) --
      node[lab,below=3pt] {$6$} (\panel-y);
  \end{scope}
}

\draw[route] (L-v) --
  node[lab,right=2pt] {$4$} (L-w);

\draw (R-v) --
  node[lab,right=2pt] {$4$} (R-w);

\node at (0,-.65)
  {$\specball{v}{X}{Y}=\bracce{x,w}$};

\node at (5.6,-.65)
  {$\widetilde{B}\paren{v}=\bracce{x}$};

\end{tikzpicture}

\caption{Let $X=\bracce{x,w,y}$, $Y=\bracce{y}$ and
$\varepsilon=\frac{1}{2}$. The shaded regions show the exact
bunch of $v$ (left) and a possible approximate bunch of $v$ (right).
Since $\paren{\onepluseps}\cdot\dist{v,x}{G}=\frac{9}{2}<6$,
$x$ must belong to $\widetilde{B}\paren{v}$.
Since $\paren{\onepluseps}\cdot\dist{v,w}{G}=6=\dist{v,Y}{G}$,
the vertex $w$ may be omitted. In the example on the right,
$v\in\widetilde{C}\paren{x}$ and $v\notin\widetilde{C}\paren{w}$.}
\label{fig:approxBunch}
\end{figure}
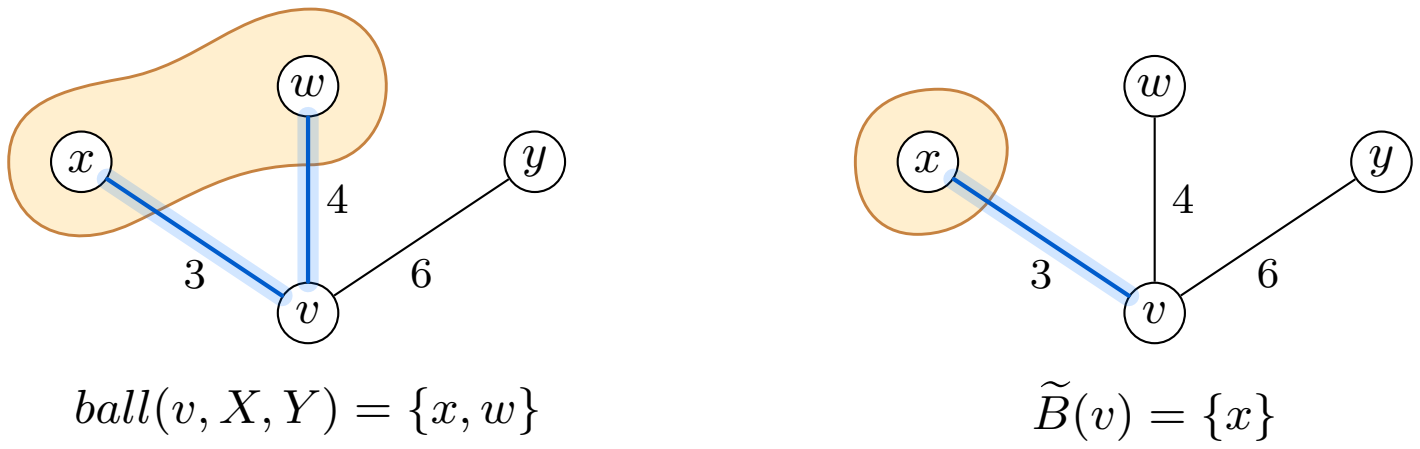

Observe that $w$ may belong to the exact bunch
$\specball{v}{X}{Y}$ of $v$ and still be missing from
$\widetilde{B}\paren{v}$ (See: \figref{approxBunch}).

Consider a $w\in X\setminus Y$ and $w\notin\widetilde{B}\paren{v}$.  By  \lemref{prelim:ln-approx-cluster-maintenance}, it holds that: $
\dist{v,Y}{G}\leq\paren{\onepluseps}\cdot\dist{v,w}{G}
$. When $Y$ is a sampled set in our hierarchy, we can maintain the
approximate pivot $\piv[Y]{v}$ of $v$ in $Y$ by
\lemref{prelim:modified-es-unbounded}.
Thus, for the weight of the pivot edge
$\paren{v,\piv[Y]{v}}$, we get:
$
\dist{v,\piv[Y]{v}}{G}
\leq d\bracke{v,Y}
\leq\paren{\onepluseps}\cdot\dist{v,Y}{G}
\leq\paren{\onepluseps}^{2}\cdot\dist{v,w}{G}
$.

For first-order bunches we take $X=S_{i}$ and $Y=S_{i+1}$,
so $\theta=q$ for $0\leq i\leq k-2$.
For second-order bunches in \secref{gen} we take $X=S_{i}$
and $Y=S_{i+2}$, so $\theta=q^{2}$ for $1\leq i\leq k-3$.
For an efficient emulator size, we retain the second-order bunch edges only at vertices of $S_{1}$.
At $i=k-2$, since $S_{k}=\varnothing$, the required pairs
already belong to $S_{1}\times S_{k-2}$.
We obtain their weights from the distance estimates rooted
at vertices of $S_{k-2}$
(See: \corref{prelim:decremental-sssp}).

In \secref{6w1:unbounded}, we maintain a min-heap
$\mathcal{Q}\paren{s,s'}$ for each pair of distinct
vertices $s,s'\in S_{1}$.
For each $\paren{x,y}\in E$ with $\piv[1]{x}=s$ and
$\piv[1]{y}=s'$, we keep $\paren{x,y}$ in
$\mathcal{Q}\paren{s,s'}$.
Thus, whenever $\piv[1]{v}$ changes, we may have to
update the heap entries of all edges incident to $v$,
even if $d\bracke{v,S_{1}}$ remains unchanged.

\begin{lemma}
\label{lem:prelim:pivot-changes}
Let $q=n^{-\frac{1}{3}}$ and $\lambda=1+\eta$,
where $\eta\in\paren{0,1}$ and
$\frac{1}{\eta}\leq\log^{O\paren{1}}n$.
We maintain the estimates of \corref{prelim:decremental-sssp}
with $T=S_{2}$ and accuracy $\eta$, using the parameters
of \obvref{prelim:scaled-trees}.

Using these estimates, for each $v\in V$ we can maintain
an approximate pivot $\piv[1]{v}\in S_{1}$ and an
estimate $d\bracke{v,S_{1}}$ such that:
$$
\dist{v,\piv[1]{v}}{G}
\leq d\bracke{v,S_{1}}
\leq\lambda^{2}\cdot\dist{v,S_{1}}{G}
$$
The estimate $d\bracke{v,S_{1}}$ never decreases and
changes $\onolog{1}$ times over all updates.
For each $v\in V$, the expected number of changes to
$\piv[1]{v}$ is $\onolog{\frac{1}{q}}$.
The additional expected total update time is
$\onolog{\frac{m}{q}+n^{2}}$.
\end{lemma}

\begin{proof}
We apply \lemref{prelim:ln-approx-cluster-maintenance}
with $X=S_{1}$, $Y=S_{2}$, $\theta=q$ and accuracy $\eta$.

Fix $v\in V$ and let:
$$
R\paren{v}=\frac{1}{\lambda}\cdot
\min_{z\in S_{2}}d\bracke{z,v}
$$
By \corref{prelim:decremental-sssp}, we have:
$$
R\paren{v}\leq\dist{v,S_{2}}{G}
\leq\lambda\cdot R\paren{v}
$$
By \obvref{prelim:scaled-trees}, $R\paren{v}$ changes
$\onolog{1}$ times over all updates.

Consider an interval during which $R\paren{v}$ remains
unchanged. At the beginning of this interval, we keep
each $w\in\widetilde{B}\paren{v}$ with
$d\bracke{v,w}<R\paren{v}$.
We remove $w$ if it leaves $\widetilde{B}\paren{v}$
or if $d\bracke{v,w}\geq R\paren{v}$.
We do not add any vertices until $R\paren{v}$ changes.

For each such $w$, we round the largest estimate
$d\bracke{v,w}$ obtained so far in this interval up to
a power of $\lambda$, leaving zero unchanged.
Since distances in $G$ can only increase, the resulting
weight is at least $\dist{v,w}{G}$ and at most
$\lambda^{2}\cdot\dist{v,w}{G}$.

We keep these vertices in a heap with their rounded
weights as keys. We also keep each $z\in S_{2}$ in
the heap with key $d\bracke{z,v}$.
We choose a vertex of minimum key as $\piv[1]{v}$,
breaking ties as in \secref{defs}.
We first prove the two bounds with $d\bracke{v,S_{1}}$
equal to the current minimum key.

Let $w$ be a closest vertex to $v$ in $S_{1}$.
We distinguish between two cases:

\begin{itemize}

\item[$\bullet$]
\dashuline{\case{A}: $R\paren{v}\leq
\lambda\cdot\dist{v,w}{G}$}
\par\nobreak\noindent
By considering the vertices of $S_{2}$ alone, we get:
$$
d\bracke{v,S_{1}}
\leq\min_{z\in S_{2}}d\bracke{z,v}
=\lambda\cdot R\paren{v}
\leq\lambda^{2}\cdot\dist{v,w}{G}
$$

\item[$\bullet$]
\dashuline{\case{B}: $R\paren{v}>
\lambda\cdot\dist{v,w}{G}$}
\par\nobreak\noindent
Since $R\paren{v}$ remained unchanged and distances
in $G$ can only increase, throughout the interval
up to the current time we had:
$$
\lambda\cdot\dist{v,w}{G}
<R\paren{v}\leq\dist{v,S_{2}}{G}
$$
By \lemref{prelim:ln-approx-cluster-maintenance},
$w$ belonged to $\widetilde{B}\paren{v}$ throughout
this period with
$d\bracke{v,w}\leq\lambda\cdot\dist{v,w}{G}<R\paren{v}$.
Thus, we kept $w$ at the beginning of the interval
and have not removed it since.
Hence:
$$
d\bracke{v,S_{1}}\leq
\lambda^{2}\cdot\dist{v,w}{G}
$$

\end{itemize}

We keep $\piv[1]{v}$ as the vertex attaining the current
minimum and set $d\bracke{v,S_{1}}$ to the largest minimum
key attained so far, over all intervals.
Since $\dist{v,S_{1}}{G}$ never decreases, both bounds
still hold.

The minimum key is either zero, a power of $\lambda$ or
$\lambda\cdot R\paren{v}$.
Since the edge weights are polynomially bounded and
$\frac{1}{\eta}\leq\log^{O\paren{1}}n$, there are only
$\onolog{1}$ possible rounded weights.
Also, by \obvref{prelim:scaled-trees}, $R\paren{v}$
changes $\onolog{1}$ times.
Hence, $d\bracke{v,S_{1}}$ increases $\onolog{1}$ times.

It remains to bound the number of changes to $\piv[1]{v}$.
At the beginning of each interval, every vertex we
keep from $\widetilde{B}\paren{v}$ belongs to
$\ball{v}{1}{2}$.
Conditioned on $S_{1}$, at any fixed time the probability
that $\abs{\ball{v}{1}{2}}\geq j$ is at most
$\paren{1-q}^{j}$, since none of the $j$ closest vertices
of $S_{1}$ to $v$ can belong to $S_{2}$.
Taking a union bound over the $m+1$ graphs gives an
expected maximum bunch size of $\onolog{\frac{1}{q}}$.

Each rounded weight increases $\onolog{1}$ times
per interval. Also,
$\expectation{\abs{S_{2}}}=nq^{2}=\frac{1}{q}$
and, by \obvref{prelim:scaled-trees}, each estimate
$d\bracke{z,v}$ changes $\onolog{1}$ times.
Since there are $\onolog{1}$ intervals, the expected
number of changes to $\piv[1]{v}$ is
$\onolog{\frac{1}{q}}$.

Lastly, by \lemref{prelim:ln-approx-cluster-maintenance},
maintaining the approximate bunches takes
$\onolog{\frac{m}{q}}$ expected total update time.
At the beginning of each interval, we can scan all of
$S_{1}$, taking $\onolog{n^{2}}$ total time over all
vertices and all intervals.
Following each deletion, we process the changes to
the bunch entries and distance estimates using their
values at the end of the update.
Each such change requires at most a logarithmic number
of operations in addition to the time spent maintaining
these entries.
Hence, the additional expected total update time is
$\onolog{\frac{m}{q}+n^{2}}$.

\end{proof}

\subsection{Removing the Depth Bound}\label{lift}
Since every shortest path in $G$ has weight at most
$\paren{n-1}\cdot W_{\max}$, we could set $\tau=nW_{\max}$
in each of our bounded depth constructions.
However, this would give a total update time bound of
$\onolog{mnW_{\max}+n}$, even for a single ES-tree in $G$
(See: \secref{decremental}), which is highly inefficient.

We keep the same hierarchy $S_{0},\ldots,S_{k}$.
For each $i\in\bracke{k-1}$, we can use
\lemref{prelim:modified-es-unbounded} to estimate
$\dist{v,S_{i}}{G}$ for every $v\in V$.
As in \secref{pivots}, we slightly abuse notation and
write $E_{i}=E_{S_{i}}$ for the edge sets of
\lemref{prelim:pivot-bounds}.

To maintain distance estimates for all pairs in $T\times V$, we
replace the ES-tree rooted at each $s\in T$ in $G$ by the
decremental SSASP algorithm of {\L}\k{a}cki and
Nazari~\cite{LacNaz2022}.  In our main constructions,
$T=S_{k-1}$ for $k\leq 4$
and $T=S_{k-2}$ for $k\geq 5$ (See: \secref{ssasp}).
All sources in $T$ share the same hopset $F_{\mathrm{hop}}^{G}$.
Whenever we use bunches, we use the same hopset to maintain
the approximate bunches and clusters of \secref{clusters}.

In constructions that use auxiliary Monotone ES-trees,
we also have to remove their depth bound. Recall that applying Bernstein's weight
scaling~\cite{Bernstein2009} with accuracy $\eta\in\paren{0,1}$
to a path with $h$ edges gives a depth bound of
$\bigo{\frac{h}{\eta}}$ (See: \secref{scaling}).
However, even a shortest path in $G$ may have $n-1$ edges.

We therefore first reduce the number of edges on the path.
Consider an auxiliary graph $K$ containing
$E_{i+1}\cup F_{\mathrm{hop}}$ and a subpath
$P_{x,y}\subseteq E_{i+1}$.
By \thmref{prelim:hopset-on-es-dense}, applied with accuracy
$\eta$, we can replace $P_{x,y}$ by a path from $x$ to $y$
in $E_{i+1}\cup F_{\mathrm{hop}}$ with at most $\beta$ edges
and weight at most $\paren{1+\eta}\cdot\weight{P_{x,y}}$.
Including the pivot and shortcut edges at its ends, we get
a path with at most $h=\beta+\bigo{1}$ edges.

Let $P$ be the resulting path in $K$ and let $r$ be a scale
such that $2^{r-1}\leq\weight{P}{K}\leq 2^{r}$.
By \lemref{prelim:bernstein-rounding}, we get:
$$
\weight{P}{K^{r}}
\leq\frac{2h}{\eta}+h
\leq\frac{4h}{\eta}
$$
Thus, regardless of the weight of $P$, a depth of
$\ceil{\frac{4h}{\eta}}$ suffices at the appropriate scale.
We maintain a Monotone ES-tree up to this depth at each
of the $\bigo{\log\paren{nW_{\max}}}$ scales.
We then multiply the level of each vertex at scale $r$ by
$\alpha_{r}=\frac{\eta\cdot 2^{r-1}}{h}$ and take the minimum
over all scales.

For paths of arbitrary weight, we bound the same detours as
in the bounded depth analysis. Approximating the weights of
the shortcuts also affects the additive terms in the stretch.
However, since $W_{1}\paren{P_{u,v}}$ and $W_{2}\paren{P_{u,v}}$
are the weights of the two heaviest edges of $P_{u,v}$,
we have:
$$
\eta\cdot\paren{W_{1}\paren{P_{u,v}}+W_{2}\paren{P_{u,v}}}
\leq\eta\cdot\weight{P_{u,v}}
$$
In each construction, we choose the accuracy parameters so
that the total increase in the bound on $\dist{u,v}{H}$ is
at most $\varepsilon\cdot\weight{P_{u,v}}$.
Thus, we preserve the additive stretch and increase the
multiplicative stretch by at most $\varepsilon$.

\section{$\paren{\onepluseps,2W_{1}}$-Emulator}
\label{+2W1}

We maintain a decremental $\paren{\onepluseps,2W_{1}}$-emulator
of expected size $\onolog{n^{\frac{3}{2}}}$, proving \thmref{+2W1:unbounded}.
We first consider paths of bounded depth $\tau$, for which
our construction gives a $+2W_{1}$-emulator.

\subsection{Bounded Depth}
\label{2w1:bounded}

We sample each vertex of $V=S_{0}$ independently into $S_{1}$ with
probability $q=n^{-\frac{1}{2}}$ and include the edges of
$E_{1}=E_{S_{1}}^{\tau}$ in $H$ with their weights in $G$.
For each $s\in S_{1}$, we maintain an ES-tree rooted at $s$
over the entire edge set $E$ up to depth $3\tau$ from $s$. For every $v \in V$ within this
depth, the tree gives us
a shortcut $\paren{s,v}$ of weight
$d\bracke{s,v}=\dist{s,v}{G}$.
In particular, these shortcuts include the pivot edges
$\paren{v,\piv[1]{v}}$ for every $v\notin S_{1}$ with
$\dist{v,S_{1}}{G}\leq 3\tau$.
In \algref{+2W1_bounded}, we restrict both $D$ and
$V\times S_{1}$ to the pairs within this depth.

\begin{algorithm}[H]
\caption{Decremental $+2W_{1}$-emulator up to depth $\tau$}\label{alg:+2W1_bounded}

\KwIn{A weighted undirected graph $G = \paren{V, E, \weight}$ and a depth parameter $\tau$.}

\KwOut{A decremental $+2W_{1}$-emulator $H = \paren{V, F, \weight{}{H}}$ for pairs at distance $\leq \tau$.}

\medskip

Initialize $d\bracke{u,v} \leftarrow \weight{u,v}$ for $\paren{u,v} \in E$ and $\infty$ otherwise

Set $S_0 \leftarrow V$, $S_2 \leftarrow \varnothing$, $E_0 \leftarrow \varnothing$, $E_2 \leftarrow E$ and $q\leftarrow n^{-\frac{1}{2}}$

$S_1 \leftarrow \operatorname{sample}\paren{V, q}$

Maintain the hierarchy-induced edge set $E_1 \leftarrow E_{S_1}^\tau$

Maintain pivots $\piv[1]{u} \in S_1$ with tie breaking for each $u \in V$ up to depth $3\tau$, and set $D \leftarrow \mcup{\bracce{\paren{u, \piv[1]{u}}}}{u \in V}$

\ForEach{$u \in S_1$}{
    Maintain an ES-Tree on $G$ up to depth $3\tau$ and update $d$ accordingly
}

Set $F \leftarrow D \cup E_1 \cup \paren{V \times S_1}$

\ForEach{$\paren{u,v} \in F \cap E$}{
    $\weight{u,v}{H} \leftarrow \mmin{\weight{u,v},d\bracke{u,v}}$
}

\ForEach{$\paren{u,v} \in F \setminus E$}{
    $\weight{u,v}{H} \leftarrow d\bracke{u,v}$
}

\Return $H = \paren{V, F, \weight{}{H}}$

\end{algorithm}

A deletion may change the parent of $v$ in the tree rooted
at $s$ without changing $\dist{s,v}{G}$. In this case, both
the shortcut $\paren{s,v}$ and its weight remain unchanged.

Observe that even when $\paren{s,v}\in E$, the weight of
$\paren{s,v}$ in $H$ may be smaller than its weight in $G$.
To see why this is necessary, let $H'$ be obtained from $H$
by assigning every edge of $F\cap E$ its weight in $G$.

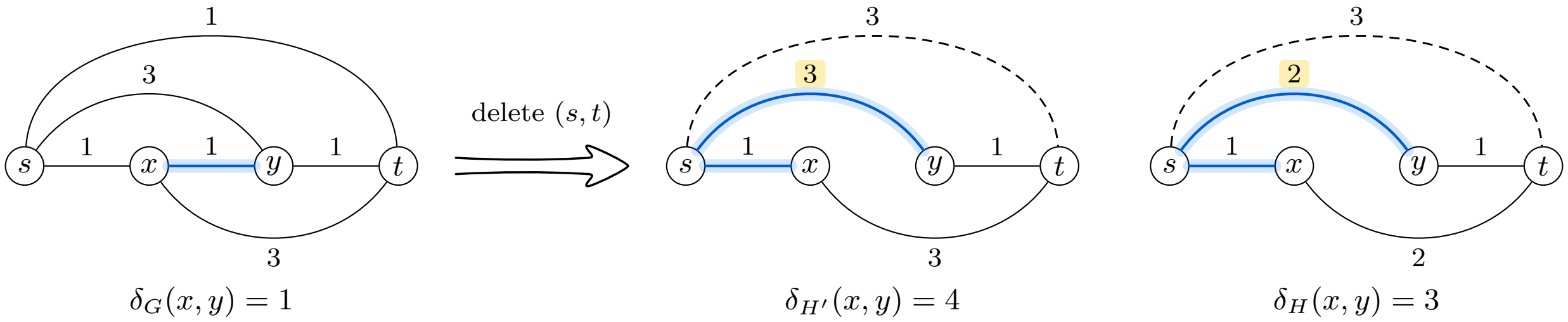
\begin{figure}[!htbp]
\centering
\begin{tikzpicture}[
  emulator figure=4mm,
  scale=1,
  arrow scale=1
]

\foreach \p/\dx/\cost in {G/0/3,A/6.9/3,B/11.95/2}{
  \begin{scope}[xshift=\dx cm]

    \foreach \v/\pos in {s/0,x/1.3,y/2.6,t/3.9}
      \node[vertex] (\p-\v) at (\pos,0) {$\v$};

    \draw (\p-y) --
      node[lab,above=2pt] {$1$} (\p-t);

    \draw (\p-x) to[lower]
      node[lab,below=2pt] {$\cost$} (\p-t);

  \end{scope}
}

\draw (G-s) --
  node[lab,above=2pt] {$1$} (G-x);

\draw[route] (G-x) --
  node[lab,above=2pt] {$1$} (G-y);

\draw (G-s) to[upper]
  node[lab,above=2pt] {$3$} (G-y);

\draw (G-s) to[outerarc]
  node[lab,above=2pt] {$1$} (G-t);

\foreach \p/\cost in {A/3,B/2}{

  \draw[plain shortcut=.55pt] (\p-s) to[outerarc]
    node[lab,above=2pt] {$3$} (\p-t);

  \draw[route] (\p-x) --
    node[lab,above=2pt] {$1$} (\p-s);

  \draw[route] (\p-s) to[upper]
    node[changed,above=1.5pt] {$\cost$} (\p-y);
}

\node at (1.95,-1.42)
  {$\dist{x,y}{G}=1$};

\node at (8.85,-1.42)
  {$\dist{x,y}{H'}=4$};

\node at (13.90,-1.42)
  {$\dist{x,y}{H}=3$};

\deletionarrow[xshift=.90cm,yshift=-.65cm]{4.5}{.65}{s,t}

\end{tikzpicture}

\caption{Let $S_{1}=\bracce{s,t}$ and $\tau=3$.
After the deletion, $\paren{s,t}$ (dashed) belongs to
$F\setminus E$ and has weight $3$.}
\label{fig:shortcutWeight}
\end{figure}

In \figref{shortcutWeight}, we have
$\dist{x,S_{1}}{G}=\dist{y,S_{1}}{G}=\weight{x,y}=1$,
so $\paren{x,y}\notin E_{1}$.
Prior to deleting $\paren{s,t}$, the path
$x\straight s\straight t\straight y$ has weight $3$ in both
$H$ and $H'$.

After the deletion, $x\straight s\straight y$ is a shortest
path between $x$ and $y$ in both graphs.
Although $\paren{x,y}\notin F$, the ES-tree rooted at $s$
runs over the entire edge set $E$ and hence uses the shortest
path $s\straight x\straight y$ in $G$.
Thus, $\weight{s,y}{H}=\dist{s,y}{G}=2$, whereas
$\weight{s,y}{H'}=\weight{s,y}=3$.
Consequently, $\dist{x,y}{H}=3$, while
$\dist{x,y}{H'}=4>\dist{x,y}{G}+2W_{1}=3$.

In the above example, going from $x$ to $y$ through
$s=\piv[1]{x}$ costs us an additional $2\cdot\weight{x,y}$.
We now show that even when several edges of a shortest path
$u\squiggly v$ lie outside $E_{1}$, a single detour through
a pivot suffices to obtain
$\dist{u,v}{H}\leq\dist{u,v}{G}+2W_{1}$
for every pair $u,v\in V$ at distance at most $\tau$.

Recall that when a deletion changes a shortest path
$u\squiggly v$, the bound
$\dist{u,v}{G}+2W_{1}\paren{u\squiggly v}$
may decrease even as $\dist{u,v}{G}$ increases
(See: \figref{monotonictyChallenge}).
Since $G$ is decremental, the new shortest path was already
present prior to the deletion, with the same weight and the
same $W_{1}$. We therefore prove the following stronger
statement for every path $P_{u,v}$ of bounded depth $\tau$.

\begin{lemma}
\label{lem:+2W1:approx}
At any time $t\geq 0$, for every path $P_{u,v}$ in $G$ with
$\weight{P_{u,v}}\leq\tau$, the emulator $H$ maintained by
\algref{+2W1_bounded} satisfies:
$$
\dist{u,v}{G,t}\leq\dist{u,v}{H,t}
\leq\weight{P_{u,v}}+2W_{1}\paren{P_{u,v}}
$$
\end{lemma}

\begin{figure}[H]
\centering
\begin{tikzpicture}[
  emulator figure=4mm,
  scale=1,
  waves=4
]

\foreach \name/\pos in {u/0,x/1.45,y/3.15,v/4.6}
  \node[vertex] (L-\name) at (\pos,0) {$\name$};

\node[vertex] (L-s) at (2.3,1.5) {$s$};

\drawsubpath{L-u}{L-x}{P_{u,x}}

\draw[missing] (L-x) --
  node[lab,below=3pt] {$\weight{x,y}$} (L-y);

\drawsubpath{L-y}{L-v}{P_{y,v}}

\draw[shortcut]
  (L-x) --
  node[lab,above left] {$\dist{x,s}{G}$} (L-s) --
  node[lab,above right] {$\dist{s,y}{G}$} (L-y);

\node at (2.3,-.85) {\case{B}};

\begin{scope}[xshift=6.4cm]

  \foreach \name/\pos in {u/0,x/1.2,y/2.6,z/4,w/5.4,v/6.6}
    \node[vertex] (R-\name) at (\pos,0) {$\name$};

  \node[vertex] (R-s) at ([yshift=1.5cm]R-x.center) {$s$};

  \drawsubpath{R-u}{R-x}{P_{u,x}}

  \draw[missing] (R-x) --
    node[lab,below=3pt] {$\weight{x,y}$} (R-y);

  \drawsubpath{R-y}{R-z}{P_{y,z}}

  \draw[missing] (R-z) --
    node[lab,below=3pt] {$\weight{z,w}$} (R-w);

  \drawsubpath{R-w}{R-v}{P_{w,v}}

  \draw[shortcut]
    (R-x) --
    node[lab,left=3pt] {$\dist{x,s}{G}$} (R-s) --
    node[lab,above=5pt] {$\dist{s,v}{G}$} (R-v);

  \node at (3.3,-.85) {\case{C}};

\end{scope}

\end{tikzpicture}

\caption{The first missing edge
$\paren{x,y}=\rightabovearrow{P_{u,v}}{E_{1}}$
is shown in red. In \case{C}, we also show the last
missing edge
$\paren{z,w}=\leftabovearrow{P_{u,v}}{E_{1}}$
in red. The dashed shortcuts through $s=\piv[1]{x}$
replace $\paren{x,y}$ in \case{B} and $P_{x,v}$
in \case{C}.}
\label{fig:2w1:first-missing-edge}
\end{figure}
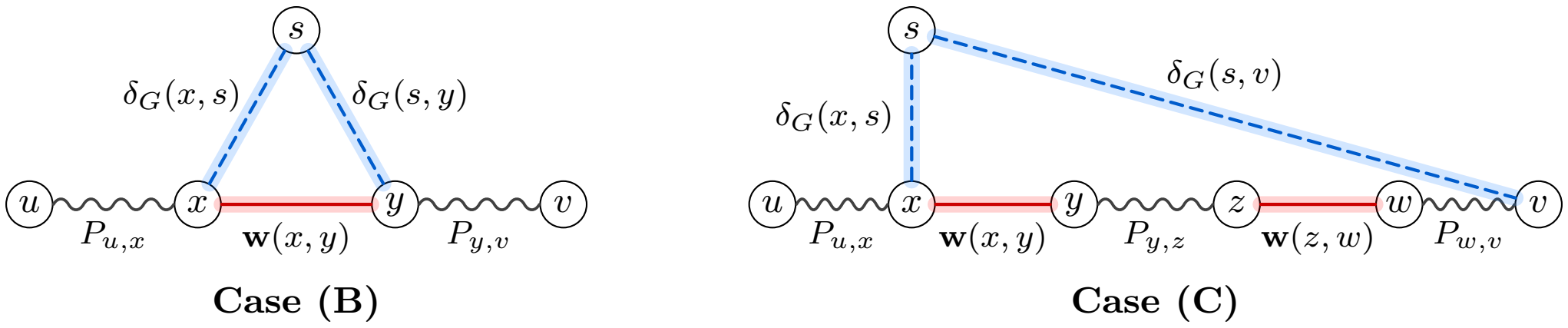

\begin{proof}
Fix any time $t\geq 0$ and any path $P_{u,v}$ of weight at
most $\tau$ in $G$ at time $t$. Throughout the proof, all edge
sets, pivots and distances are taken at time $t$, and we omit
$t$ from the notation.

Every edge of $H$ has weight at least the distance between
its endpoints in $G$ (here, we only use regular ES-trees, not Monotone ES-trees). Hence, $\dist{u,v}{G}\leq\dist{u,v}{H}$.
For the upper bound, we distinguish between three cases
according to the number of edges of $P_{u,v}$ outside $E_{1}$.

\begin{itemize}

\item[$\bullet$]
\dashuline{\case{A}: $\sizeindex{P_{u,v}}{E_{1}}=0$}
\par\nobreak\noindent
Every edge of $P_{u,v}$ belongs to $E_{1}$. We follow
$P_{u,v}$ in $H$ at a cost of at most $\weight{P_{u,v}}$.

\item[$\bullet$]
\dashuline{\case{B}: $\sizeindex{P_{u,v}}{E_{1}}=1$}
\par\nobreak\noindent
Let $\paren{x,y}=\rightabovearrow{P_{u,v}}{E_{1}}$ and let
$s=\piv[1]{x}$. Both $P_{u,x}$ and $P_{y,v}$ lie in $E_{1}$.
We follow $P_{u,x}$ to $x$, replace $\paren{x,y}$ by
$x\straight s\straight y$ and follow $P_{y,v}$ to $v$
(See: \figref{2w1:first-missing-edge}).

Since $\weight{x,y}\leq\tau$, by
\lemref{prelim:hierarchy-induced-edges} we have
$\dist{x,s}{G}\leq\weight{x,y}$. Furthermore,
$\dist{s,y}{G}\leq\dist{s,x}{G}+\weight{x,y}\leq 2\tau$.
Thus, the ES-tree rooted at $s$ gives us the exact weights
of both shortcuts. We get:
\begin{alignat*}{1}
\dist{u,v}{H}
&\leq \textubrace{
    \weight{P_{u,x}}+\dist{x,s}{G}
    +\dist{s,y}{G}+\weight{P_{y,v}}
}{Our preceding discussion}
\leq \textubrace{
    \weight{P_{u,v}}+2\cdot\dist{x,s}{G}
}{Triangle inequality}\\
&\leq \textubrace{
    \weight{P_{u,v}}+2\cdot\weight{x,y}
}{\lemref{prelim:hierarchy-induced-edges}}
\leq \textubrace{
    \weight{P_{u,v}}+2W_{1}\paren{P_{u,v}}
}{$\weight{x,y}\leq W_{1}$}
\end{alignat*}

\item[$\bullet$]
\dashuline{\case{C}: $\sizeindex{P_{u,v}}{E_{1}}\geq 2$}
\par\nobreak\noindent
Let $\paren{x,y}=\rightabovearrow{P_{u,v}}{E_{1}}$ and
$\paren{z,w}=\leftabovearrow{P_{u,v}}{E_{1}}$.
Assume w.l.o.g. that $\weight{x,y}\leq\weight{z,w}$,
as otherwise we traverse $P_{u,v}$ from $v$ to $u$.
Since the two edges are distinct,
$\weight{x,y}\leq W_{2}\paren{P_{u,v}}$.

Let $s=\piv[1]{x}$. We follow $P_{u,x}$ to $x$ and take
$x\straight s\straight v$ (See: \figref{2w1:first-missing-edge}).
As in \case{B}, we have $\dist{x,s}{G}\leq\weight{x,y}$.
Going from $s$ to $x$ and then following $P_{x,v}$
gives $\dist{s,v}{G}\leq\dist{s,x}{G}+\weight{P_{x,v}}\leq 2\tau$.
Thus, the ES-tree rooted at $s$ gives us the exact weights
of both shortcuts. We get:
\begin{alignat*}{1}
\dist{u,v}{H}
&\leq \textubrace{
    \weight{P_{u,x}}+\dist{x,s}{G}+\dist{s,v}{G}
}{Our preceding discussion}
\leq \textubrace{
    \weight{P_{u,v}}+2\cdot\dist{x,s}{G}
}{Triangle inequality}\\
&\leq \textubrace{
    \weight{P_{u,v}}+2\cdot\weight{x,y}
}{\lemref{prelim:hierarchy-induced-edges}}
\leq \textubrace{
    \weight{P_{u,v}}+2W_{2}\paren{P_{u,v}}
}{$\weight{x,y}\leq\weight{z,w}$}
\end{alignat*}

\end{itemize}
\end{proof}

We now bound the size of $H$, the number of distinct edges to
ever be present in $H$ and the total update time of
\algref{+2W1_bounded}.

\begin{theorem}
\label{thm:+2W1:bounded}
Let $G=\paren{V,E,\weight}$ be a weighted undirected graph
undergoing edge deletions and let $\tau\geq 1$ be a depth
parameter. \algref{+2W1_bounded} maintains a $+2W_{1}$-emulator
$H$ up to depth $\tau$ of expected size
$\onolog{n^{\frac{3}{2}}}$ in
$\onolog{\tau mn^{\frac{1}{2}}}$ expected total update time.
Over all updates, the expected number of distinct edges to ever
be present in $H$ is $\onolog{\tau n^{\frac{3}{2}}}$.
\end{theorem}

\begin{proof}
The stretch follows by applying \lemref{+2W1:approx} to a
shortest path $u\squiggly v$ for every pair $u,v\in V$ with
$\dist{u,v}{G}\leq\tau$. Any shortest path $u\squiggly v$ at current time $t$ was a path $P_{u,v}$ at prior times. Hence, the guarantee of \lemref{+2W1:approx} applies also to that path as well.

We sample $S_{1}$ only once, with probability $q=n^{-\frac{1}{2}}$.
Every shortcut to ever be present in $H$, including every
pivot edge, belongs to $V\times S_{1}$. Thus, over all updates,
the expected number of distinct shortcuts is at most:
$$
n\cdot\expectation{\abs{S_{1}}}=n^{2}q=n^{\frac{3}{2}}
$$
By \lemref{prelim:hierarchy-induced-edges}, at any time the
expected size of $E_{1}$ is
$\bigo{\frac{n}{q}}=\bigo{n^{\frac{3}{2}}}$.
Also, over all updates, the expected number of distinct edges to
ever be present in $E_{1}$ is
$\bigo{\frac{\tau n}{q}}=\bigo{\tau n^{\frac{3}{2}}}$.
This gives both size bounds.

For the total update time, each ES-tree rooted at $s\in S_{1}$ runs over $E$ up to depth
$3\tau$ and takes $\onolog{\tau m}$ total update time.
Since $\expectation{\abs{S_{1}}}=n^{\frac{1}{2}}$, maintaining
all these trees takes $\onolog{\tau mn^{\frac{1}{2}}}$
expected total update time.

For each vertex $v$, we maintain a heap containing
$d\bracke{s,v}$ for every $s\in S_{1}$ whose ES-tree reaches
$v$. The vertex $s$ attaining the minimum is $\piv[1]{v}$,
breaking ties as in \secref{defs}. Each change to a distance
maintained by an ES-tree requires a single heap update.

Lastly, by \lemref{prelim:hierarchy-induced-edges}, maintaining
$E_{1}$ over the vertices $u\in V$ takes
$\onolog{\tau m+\frac{\tau m}{q}}=\onolog{\tau mn^{\frac{1}{2}}}$
expected total update time.
Whenever an edge enters or leaves $E_{1}$, a pivot changes
or a distance $d\bracke{s,v}$ changes, we update the
corresponding edges in $H$.
Hence, the expected total update time is
$\onolog{\tau mn^{\frac{1}{2}}}$.

\end{proof}

\subsection{Spanner or Emulator}
\label{2w1:spanner}

For the static setting, Elkin, Gitlitz and
Neiman~\cite{ElkGitNei2023} obtained a $+2W_{1}$-spanner
of size $\onolog{n^{\frac{3}{2}}}$, whereas in
\secref{2w1:bounded} we obtained a decremental
$+2W_{1}$-emulator of the same expected size, for pairs up to depth
$\tau$.

To see how we can obtain a spanner from our emulator for the special case of $k=2$, think of every shortcut $\paren{s,v}\in S_{1}\times V$. It has weight  $\dist{s,v}{G}$. In other words, we can simply add to the spanner the edges of
a shortest path $s\squiggly v$ in $G$.

However, adding the edges of a shortest path for each shortcut
separately may result in too many edges.
Observe that for a fixed $s\in S_{1}$, a single shortest path
tree rooted at $s$ in $G$ gives us a shortest path from $s$
to every $v\in V$. Thus, we can replace all the shortcuts
in $\bracce{s}\times V$ by at most $n-1$ edges of $G$.
Since $\expectation{\abs{S_{1}}}=n^{\frac{1}{2}}$, the expected
number of edges contributed by all these trees is at most:
$$
\paren{n-1}\cdot\expectation{\abs{S_{1}}}
=\paren{n-1}\cdot n^{\frac{1}{2}}
\leq n^{\frac{3}{2}}
$$
Together with the edges of $E_{1}$, we replace the emulator by  a spanner of
expected size $\bigo{n^{\frac{3}{2}}}$. As we replaced each edge by a corresponding shortest path, we retain the  $+2W_{1}$-stretch.

In \algref{+2W1_bounded}, we already maintain an ES-tree
rooted at each $s\in S_{1}$. An immediate question that one might ask is: 
\emph{can we simply replace the shortcuts from $s$ by the
edges of this shortest paths tree and obtain a spanner?}

For a fixed time $t$, the answer is yes.
We keep $E_{1}$ and, for each $s\in S_{1}$, add the edges
of the ES-tree rooted at $s$ up to depth $3\tau$.
Every shortcut $\paren{s,v}$ used in the proof of
\lemref{+2W1:approx} can be replaced by a shortest path
of the same weight from $s$ to $v$ in this tree.
Hence, we obtain a $+2W_{1}$-spanner up to depth $\tau$.

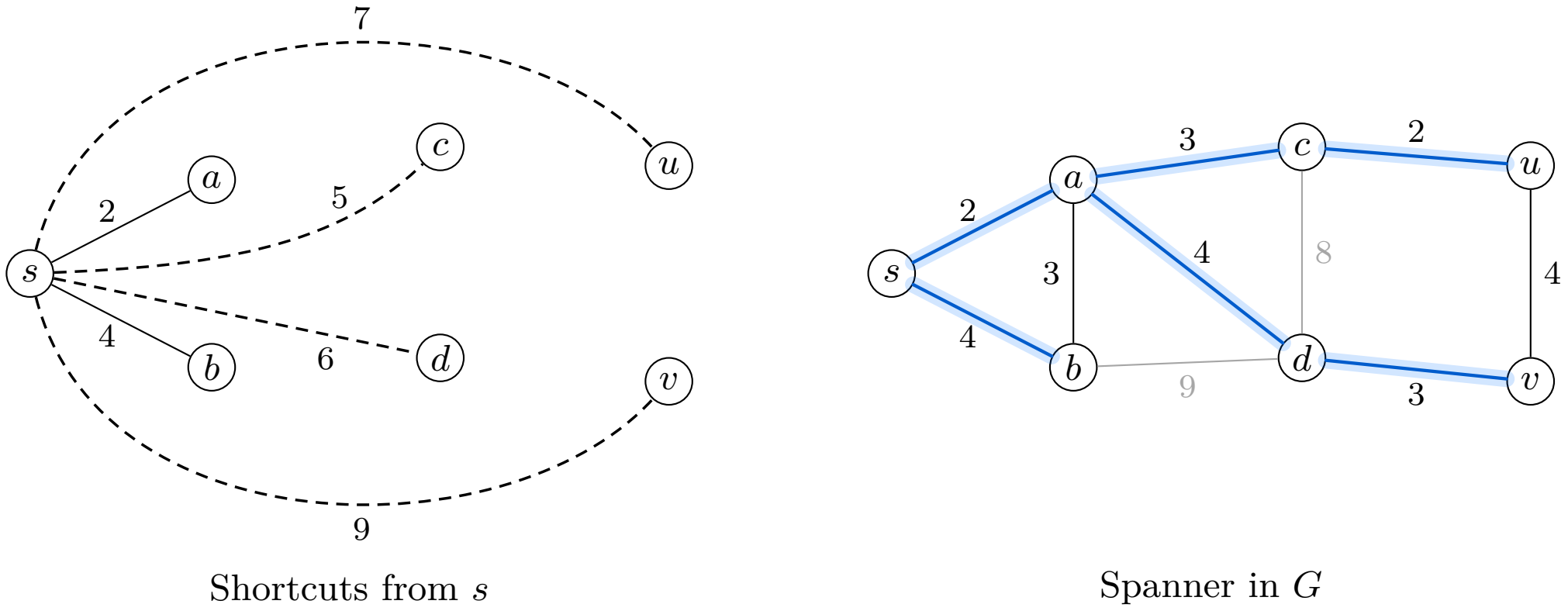
\begin{figure}[H]
\centering
\begin{tikzpicture}[
  emulator figure=4mm,
  scale=1
]

\foreach \p/\dx in {L/0,R/7.35}{
  \begin{scope}[xshift=\dx cm]

    \node[vertex] (\p-s) at (0,0)        {$s$};
    \node[vertex] (\p-a) at (1.55,.80)   {$a$};
    \node[vertex] (\p-b) at (1.55,-.80)  {$b$};
    \node[vertex] (\p-c) at (3.50,1.08)  {$c$};
    \node[vertex] (\p-d) at (3.50,-.72)  {$d$};
    \node[vertex] (\p-u) at (5.45,.92)   {$u$};
    \node[vertex] (\p-v) at (5.45,-.92)  {$v$};

  \end{scope}
}

\draw (L-s) --
  node[lab,above left] {$2$} (L-a);

\draw (L-s) --
  node[lab,below left] {$4$} (L-b);

\draw[plain shortcut] (L-s)
  .. controls (1.5,.06) and (2.6,.2) ..
  node[lab,pos=.72,above=2pt] {$5$} (L-c);

\draw[plain shortcut] (L-s) --
  node[lab,pos=.75,below=2pt] {$6$} (L-d);

\draw[plain shortcut] (L-s)
  .. controls (.60,2.38) and (4.1,2.4) ..
  node[lab,pos=.56,above=2pt] {$7$} (L-u);

\draw[plain shortcut] (L-s)
  .. controls (.60,-2.38) and (4.1,-2.4) ..
  node[lab,pos=.56,below=2pt] {$9$} (L-v);

\draw (R-a) --
  node[lab,left=2pt] {$3$} (R-b);

\draw (R-u) --
  node[lab,right=2pt] {$4$} (R-v);

\draw[black!35] (R-b) --
  node[lab,below=2pt] {$9$} (R-d);

\draw[black!35] (R-c) --
  node[lab,right=2pt] {$8$} (R-d);

\draw[route] (R-s) --
  node[lab,above left] {$2$} (R-a);

\draw[route] (R-s) --
  node[lab,below left] {$4$} (R-b);

\draw[route] (R-a) --
  node[lab,above=2pt] {$3$} (R-c);

\draw[route] (R-a) --
  node[lab,above right] {$4$} (R-d);

\draw[route] (R-c) --
  node[lab,above=2pt] {$2$} (R-u);

\draw[route] (R-d) --
  node[lab,below=2pt] {$3$} (R-v);

\node at (2.725,-2.68) {Shortcuts from $s$};
\node at (10.075,-2.68) {Spanner in $G$};

\end{tikzpicture}

\caption{The tree rooted at $s$ (blue) realizes all six shortcuts.
The spanner also contains the two black edges.}
\label{fig:2w1:static-spanner}
\end{figure}

For example, let $S_{1}=\bracce{s}$ and $\tau=10$ as in
\figref{2w1:static-spanner}. We replace the shortcut
$\paren{s,u}$ of weight $7$ by
$s\straight a\straight c\straight u$ and the shortcut
$\paren{s,v}$ of weight $9$ by
$s\straight a\straight d\straight v$.
The two paths share the edge $\paren{s,a}$, which we add
only once. The same tree gives us shortest paths from $s$
to $a,b,c$ and $d$. We also keep the two edges of $E_{1}$
outside the tree, namely $\paren{a,b}$ and $\paren{u,v}$.

In the decremental setting, however, we are also interested
in the number of distinct edges to ever be present in the
spanner. While each tree contains at most $n-1$ edges at
any given time, its edges may change following a deletion.

\begin{figure}[!htbp]
\centering
\begin{tikzpicture}[
  emulator figure=4mm,
  scale=1,
  arrow scale=1
]

\foreach \p/\dx/\top/\bottom in
  {L/0/marked/vertex,R/6.2/vertex/marked}{
  \begin{scope}[xshift=\dx cm]

    \node[vertex] (\p-s) at (0,0)        {$s$};
    \node[vertex] (\p-v) at (3.2,0)      {$v$};
    \node[\top] (\p-a) at (1.6,1.05)     {$a$};
    \node[\bottom] (\p-b) at (1.6,-1.05) {$b$};

    \draw[plain shortcut] (\p-s) --
      node[lab,above=2pt] {$7$} (\p-v);

  \end{scope}
}

\draw[route] (L-s) --
  node[lab,above left] {$2$} (L-a) --
  node[lab,above right] {$5$} (L-v);

\draw (L-s) --
  node[lab,below left] {$4$} (L-b) --
  node[lab,below right] {$3$} (L-v);

\deletionarrow[xshift=.20cm,yshift=-.65cm]{4.5}{.65}{a,v}

\draw (R-s) --
  node[lab,above left] {$2$} (R-a);

\draw[route] (R-s) --
  node[lab,below left] {$4$} (R-b) --
  node[lab,below right] {$3$} (R-v);

\end{tikzpicture}

\caption{Deleting $\paren{a,v}$ changes the parent of $v$ from
$a$ to $b$. The dashed shortcut $\paren{s,v}$ retains the weight $7$.}
\label{fig:2w1:parent-change}
\end{figure}
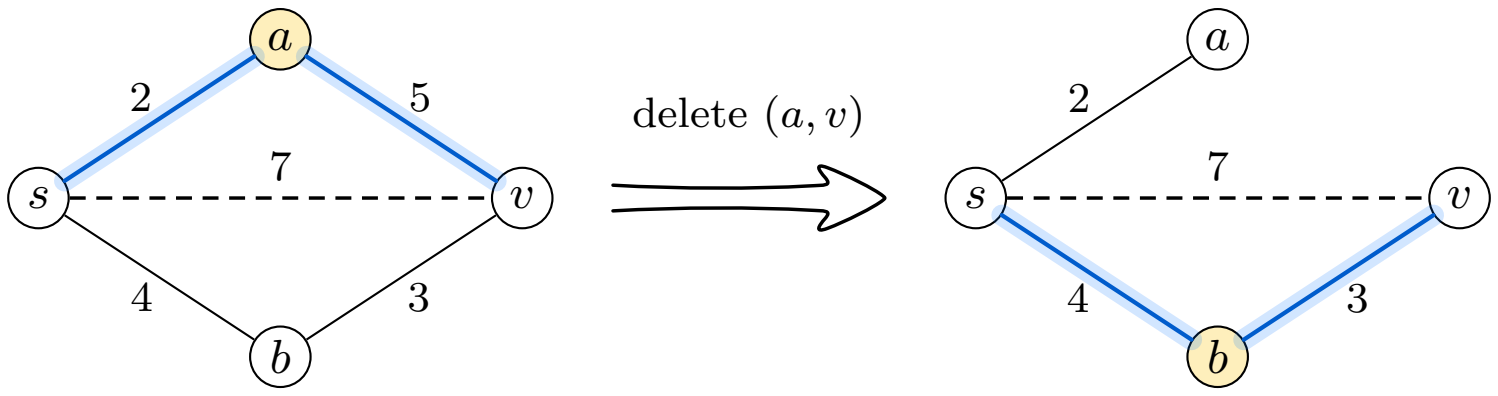

For example, consider \figref{2w1:parent-change}.
Both $s\straight a\straight v$ and $s\straight b\straight v$
are shortest paths of weight $7$.
Suppose that $a$ is the parent of $v$ in the ES-tree rooted
at $s$. Upon deleting $\paren{a,v}$, the parent of $v$
changes from $a$ to $b$, although $\dist{s,v}{G}$ remains $7$.
The emulator continues to use the same shortcut
$\paren{s,v}$ of weight $7$.

For each $s\in S_{1}$ and $v\in V\setminus\bracce{s}$,
the distance $\dist{s,v}{G}$ can take at most $3\tau$
different integer values within the depth of the tree.
Summing over all such pairs, we get at most
$3\tau\cdot\paren{n-1}\cdot\abs{S_{1}}$ distinct distance
values, counting each value once per pair.
Yet, as demonstrated in \figref{2w1:parent-change}, a single
distance value may correspond to several distinct parent
edges. Thus, the above argument does not give us a
corresponding bound on the number of distinct edges to ever
be present in the spanner. Since all these edges belong to
the initial graph, an immediate upper bound is $m$.

In the emulator, on the other hand, we count the pair
$\paren{s,v}$ only once, regardless of how often the parent
of $v$ changes or how often $\dist{s,v}{G}$ increases.
Since we sample $S_{1}$ only once, all shortcuts to ever
be present in $H$ belong to the same set $S_{1}\times V$.
 By
\lemref{prelim:hierarchy-induced-edges}, including the edges of $E_{1}$, we get the following
upper bound on the expected number of distinct edges to ever
be present in $H$:

$$
\textubrace{
    n\cdot\expectation{\abs{S_{1}}}
}{Shortcuts}
+\textubrace{
    \bigo{\mmin{m,\frac{\tau n}{q}}}
}{Edges of $E_{1}$}
=\bigo{\tau n^{\frac{3}{2}}}
$$

\subsection{Unbounded Depth}
\label{2w1:unbounded}

In \algref{+2W1_bounded}, we bound the distance of reaching the pivot $s=\piv[1]{x}$ by the weight of the first missing
edge $\paren{x,y}$. We then use the ES-tree rooted at $s$
to return to the path, either at $y$ or at $v$
(See: \figref{2w1:first-missing-edge}).
For paths of bounded depth $\tau$, both vertices are
within distance $2\tau$ of $s$. For unbounded paths, however,
they may lie beyond the depth of the tree.

We extend \algref{+2W1_bounded} to paths of unbounded depth
by approximating the weights of the shortcuts in
$S_{1}\times V$ and maintaining approximate pivots
as presented\footnote{At this point, we highly encourage the reader to go back to \secref{unbounded}. This will be a major assistance in understanding what we perform now.} in \secref{lift}. 

If $m\leq n^{\frac{3}{2}}$, we simply maintain the entire graph $H=G$.
Assume henceforth that $m>n^{\frac{3}{2}}$.
As in \secref{2w1:bounded}, we sample each vertex of
$V=S_{0}$ independently into $S_{1}$ with probability
$q=n^{-\frac{1}{2}}$.

Let $\varepsilon'=\frac{\varepsilon}{5}$.
For each $s\in S_{1}$, we use \corref{prelim:decremental-sssp}
with accuracy $\varepsilon'$ to maintain the weights
$d\bracke{s,v}$ of the shortcuts $\paren{s,v}\in S_{1}\times V$.

We apply \lemref{prelim:modified-es-unbounded} with $k=2$,
$\theta=q$ and accuracy $\varepsilon'$ to maintain, for each
$u\in V$, a pivot $\piv[1]{u}\in S_{1}$ and an estimate
$d\bracke{u,S_{1}}$ such that:
$$
\dist{u,\piv[1]{u}}{G}
\leq d\bracke{u,S_{1}}
\leq\paren{1+\varepsilon'}\cdot\dist{u,S_{1}}{G}
$$
Recall that in \algref{+2W1_bounded}, each vertex $u$
keeps the edges $\paren{u,v}$ of weight at most $\tau$
and strictly less than $\dist{u,S_{1}}{G}$.
For unbounded depth, we remove the restriction on the weight
and use $\frac{d\bracke{u,S_{1}}}{1+\varepsilon'}$ in place
of $\dist{u,S_{1}}{G}$. Thus, we maintain:
$$
E_{1}=E_{S_{1}}=
\bracce{\paren{x,y}\in E\midline
\paren{1+\varepsilon'}\cdot\weight{x,y}<
\mmax{d\bracke{x,S_{1}},d\bracke{y,S_{1}}}}
$$

As in \algref{+2W1_bounded}, whenever several weights
are available for the same edge, we take their minimum.
In particular, for a pivot edge $\paren{u,\piv[1]{u}}$,
we also consider the estimate $d\bracke{u,S_{1}}$.

\begin{algorithm}[t]
\caption{Decremental $\paren{1+\varepsilon,2W_{1}}$-emulator for Unbounded Depth}\label{alg:+2W1_unbounded}

\KwIn{A  weighted undirected graph $G = \paren{V, E, \weight}$ and an error parameter $\varepsilon \in \paren{0, 1}$.}

\KwOut{A decremental $\paren{1+\varepsilon, 2W_{1}}$-emulator $H = \paren{V, F, \weight{}{H}}$ for  unbounded distances.}

\medskip

Set $\varepsilon' \leftarrow \frac{\varepsilon}{5}$, $k \leftarrow 2$ and $q\leftarrow n^{-\frac{1}{2}}$

Initialize $d\bracke{u,v} \leftarrow \weight{u,v}$ for $\paren{u,v} \in E$ and $\infty$ otherwise

Set $S_0 \leftarrow V$, $S_2 \leftarrow \varnothing$, $E_0 \leftarrow \varnothing$, $E_2 \leftarrow E$

$S_1 \leftarrow \operatorname{sample}\paren{V, q}$

Maintain $\piv[1]{u}\in S_{1}$ and $d\bracke{u,S_{1}}$
for each $u\in V$ using \lemref{prelim:modified-es-unbounded}
with parameters $k$, $\theta=q$ and $\varepsilon'$

Maintain $E_{1}\leftarrow E_{S_{1}}$ using
\lemref{prelim:pivot-bounds}

Set $D \leftarrow \mcup{\bracce{\paren{u, \piv[1]{u}}}}{u \in V}$

Maintain a $\paren{\beta_G,1+\frac{\varepsilon'}{3}}$-hopset
$F_{\mathrm{hop}}^{G}$ on $G$ using
\thmref{prelim:decremental-hopset} with parameters
$k'=3$ and $\rho=\frac{1}{2}$

\ForEach{$u \in S_{1}$}{
    Maintain a decremental $\paren{1+\varepsilon'}$-SSASP
from $u$ using \corref{prelim:decremental-sssp}
and update $d\bracke{u,\cdot}$ accordingly
}

Set $F \leftarrow D \cup E_1 \cup \paren{V \times S_1}$

\ForEach{$\paren{u,v} \in F \cap E$}{
    $\weight{u,v}{H} \leftarrow \mmin{\weight{u,v},d\bracke{u,v}}$
}

\ForEach{$\paren{u,v} \in F \setminus E$}{
    $\weight{u,v}{H} \leftarrow d\bracke{u,v}$
}

\ForEach{$\paren{u,\piv[1]{u}} \in D$}{
    $\weight{u,\piv[1]{u}}{H} \leftarrow \mmin{\weight{u,\piv[1]{u}}{H},d\bracke{u,S_1}}$
}

\Return $H = \paren{V, F, \weight_{H}}$

\end{algorithm}

Recall that in the proof of \lemref{+2W1:approx} we return
to the path at $y$ in \case{B} and at $v$ in \case{C}.
We bound the cost of both detours as follows.

Let $P_{x,b}$ be a path starting with $\paren{x,y}\notin E_{1}$
and let $s=\piv[1]{x}$. By \corref{prelim:surviving-edges},
we have:
$$
\dist{x,s}{G}\leq d\bracke{x,S_{1}}
\leq\paren{1+\varepsilon'}\cdot\weight{x,y}
$$
To bound $\dist{s,b}{G}$, we go from $s$ to $x$ and then
follow $P_{x,b}$. Thus, we get:
\begin{alignat}{1}
d\bracke{x,S_{1}}+d\bracke{s,b}
&\leq \textubrace{
    d\bracke{x,S_{1}}+\paren{1+\varepsilon'}\cdot
    \paren{\dist{s,x}{G}+\weight{P_{x,b}}}
}{\corref{prelim:decremental-sssp} and triangle inequality}
\notag\\
&\leq \textubrace{
    \paren{1+\varepsilon'}\cdot\weight{P_{x,b}}
    +\paren{1+\varepsilon'}\cdot\paren{2+\varepsilon'}
    \cdot\weight{x,y}
}{$\dist{s,x}{G}\leq d\bracke{x,S_{1}}\leq
  \paren{1+\varepsilon'}\cdot\weight{x,y}$}
\notag\\
&\leq \textubrace{
    \paren{\onepluseps}\cdot\weight{P_{x,b}}
    +2\cdot\weight{x,y}
}{$\weight{x,y}\leq\weight{P_{x,b}}$ and
  $4\varepsilon'+\paren{\varepsilon'}^{2}\leq\varepsilon$}
\label{eqn:pivotDetour}
\end{alignat}

\begin{lemma}
\label{lem:+2W1:unbounded:approx}
At any time $t\geq 0$, for every path $P_{u,v}$ in $G$,
the emulator $H$ maintained by \algref{+2W1_unbounded}
satisfies:
$$
\dist{u,v}{G,t}\leq\dist{u,v}{H,t}
\leq\paren{\onepluseps}\cdot\weight{P_{u,v}}
+2W_{1}\paren{P_{u,v}}
$$
\end{lemma}

\begin{proof}
    Fix any time $t\geq 0$ and any path $P_{u,v}$ in $G$
at time $t$. Throughout the proof, all edge sets, pivots
and distances are taken at time $t$, and we omit $t$
from the notation.

By \lemref{prelim:modified-es-unbounded}
and \corref{prelim:decremental-sssp}, every edge of $H$
has weight at least the distance between its endpoints
in $G$. Hence, $\dist{u,v}{G}\leq\dist{u,v}{H}$. For the upper bound, we consider the same three cases
as in \lemref{+2W1:approx}:

\begin{itemize}
\item[$\bullet$]
\dashuline{\case{A}: $\sizeindex{P_{u,v}}{E_{1}}=0$}
\par\nobreak\noindent
$P_{u,v}\subseteq E_{1}$.
We follow $P_{u,v}$ in $H$ at a cost of at most
$\weight{P_{u,v}}$.

\item[$\bullet$]
\dashuline{\case{B}: $\sizeindex{P_{u,v}}{E_{1}}=1$}
\par\nobreak\noindent
Let $\paren{x,y}=\rightabovearrow{P_{u,v}}{E_{1}}$
and let $s=\piv[1]{x}$.
Both $P_{u,x},P_{y,v}\subseteq E_{1}$.
We follow $P_{u,x}$ to $x$, replace $\paren{x,y}$ by
$x\straight s\straight y$ and follow $P_{y,v}$ to $v$
(See: \figref{2w1:first-missing-edge}).
We get:
\begin{alignat*}{1}
\dist{u,v}{H}
&\leq \textubrace{
    \weight{P_{u,x}}+d\bracke{x,S_{1}}
    +d\bracke{s,y}+\weight{P_{y,v}}
}{Our preceding discussion}\\
&\leq \textubrace{
    \weight{P_{u,x}}+\paren{3+\varepsilon}\cdot\weight{x,y}
    +\weight{P_{y,v}}
}{\eqnref{pivotDetour} with $P_{x,y}=\bracce{\paren{x,y}}$}\\
&= \textubrace{
    \weight{P_{u,v}}+\paren{2+\varepsilon}\cdot\weight{x,y}
}{$P_{u,v}=P_{u,x}\circ\bracce{\paren{x,y}}\circ P_{y,v}$}\\
&\leq \textubrace{
    \paren{\onepluseps}\cdot\weight{P_{u,v}}
    +2W_{1}\paren{P_{u,v}}
}{$\weight{x,y}\leq W_{1}\paren{P_{u,v}}\leq\weight{P_{u,v}}$}
\end{alignat*}

\item[$\bullet$]
\dashuline{\case{C}: $\sizeindex{P_{u,v}}{E_{1}}\geq 2$}
\par\nobreak\noindent
Let $\paren{x,y}=\rightabovearrow{P_{u,v}}{E_{1}}$ and
$\paren{z,w}=\leftabovearrow{P_{u,v}}{E_{1}}$.
Assume w.l.o.g. that $\weight{x,y}\leq\weight{z,w}$,
as otherwise we replace the roles of $u$ and $v$.
Since $\paren{x,y}\neq\paren{z,w}$,
$\weight{x,y}\leq W_{2}\paren{P_{u,v}}$.

Let $s=\piv[1]{x}$. We follow $P_{u,x}$ to $x$ and take
$x\straight s\straight v$ (See: \figref{2w1:first-missing-edge}).
We get:
\begin{alignat*}{1}
\dist{u,v}{H}
&\leq \textubrace{
    \weight{P_{u,x}}+d\bracke{x,S_{1}}+d\bracke{s,v}
}{Our preceding discussion}\\
&\leq \textubrace{
    \weight{P_{u,x}}+\paren{\onepluseps}\cdot\weight{P_{x,v}}
    +2\cdot\weight{x,y}
}{\eqnref{pivotDetour} with $b=v$}\\
&\leq \textubrace{
    \paren{\onepluseps}\cdot\weight{P_{u,v}}
    +2W_{2}\paren{P_{u,v}}
}{$P_{u,v}=P_{u,x}\circ P_{x,v}$ and
  $\weight{x,y}\leq W_{2}\paren{P_{u,v}}$}
\end{alignat*}

Since $W_{2}\paren{P_{u,v}}\leq W_{1}\paren{P_{u,v}}$,
the claim follows.

\end{itemize}

\end{proof}

We now bound the size of $H$, the number of distinct edges
to ever be present in $H$ and the total update time of
\algref{+2W1_unbounded}.

\showmainresult{+2W1:unbounded}

\begin{proof}
The stretch follows by applying
\lemref{+2W1:unbounded:approx} to a shortest path
$u\squiggly v$ for every pair $u,v\in V$.

As in \secref{2w1:bounded}, we sample $S_{1}$ only once.
Every shortcut to ever be present in $H$, including every
pivot edge, belongs to $S_{1}\times V$. Thus, over all
updates, the expected number of distinct shortcuts is at most
$n\cdot\expectation{\abs{S_{1}}}=n^{\frac{3}{2}}$.

By \lemref{prelim:pivot-bounds} with $k=2$, $\theta=q$
and accuracy $\varepsilon'=\frac{\varepsilon}{5}$,
the expected size of $E_{1}$ at any fixed time is
$\onolog{\frac{n}{q}}=\onolog{n^{\frac{3}{2}}}$.
Including the shortcuts, the expected size of $H$ is
therefore $\onolog{n^{\frac{3}{2}}}$.

Since $\beta_{\mathrm{piv}}=\onolog{\frac{1}{\varepsilon^{5}}}$,
the expected number of distinct edges to ever be present
in $E_{1}$ is
$\onolog{\frac{\beta_{\mathrm{piv}}}{\varepsilon'}
\cdot\frac{n}{q}}=\onolog{\frac{n^{\frac{3}{2}}}{\varepsilon^{6}}}$.
The same bound holds for $H$ after including the shortcuts.

By \lemref{prelim:pivot-bounds}, maintaining
$E_{1}$ and the approximate pivots takes
$\onolog{\frac{\beta_{\mathrm{piv}}}{\varepsilon'}\cdot
\paren{mn^{\frac{1}{2}}+\frac{n}{q}}}$ expected total update time.
Since $q=n^{-\frac{1}{2}}$ and $m>n^{\frac{3}{2}}$, we get
$\onolog{\frac{mn^{\frac{1}{2}}}{\varepsilon^{6}}}$
expected total update time.

It remains to bound the time spent maintaining the weights
of the shortcuts in $S_{1}\times V$.
Recall that all the sources in $S_{1}$ share a single
hopset $F_{\mathrm{hop}}^{G}$ (See: \secref{ssasp}).
We construct this hopset independently of the sampling of
$S_{1}$, using \thmref{prelim:decremental-hopset} with
$k'=3$ and $\rho=\frac{1}{2}$.
Thus, $1+\frac{1}{2^{k'}-1}=\frac{8}{7}$ and
$k'+\frac{1}{\rho}+1=6$, giving us
$\beta_{G}=\onolog{\frac{1}{\varepsilon^{6}}}$.

Since $n^{\frac{8}{7}}<n^{\frac{3}{2}}<m$, by
\thmref{prelim:decremental-hopset}, maintaining
$F_{\mathrm{hop}}^{G}$ takes
$\onolog{\frac{mn^{\frac{1}{2}}}{\varepsilon^{7}}}$
expected total update time.
By \corref{prelim:decremental-sssp}, for each $s\in S_{1}$,
maintaining the approximate distances from $s$ takes an
additional $\onolog{\frac{m}{\varepsilon^{7}}}$
expected total update time.
Since $\expectation{\abs{S_{1}}}=n^{\frac{1}{2}}$, maintaining
all the SSASPs takes
$\onolog{\frac{mn^{\frac{1}{2}}}{\varepsilon^{7}}}$
expected total update time.

Lastly, whenever an edge enters or leaves $E_{1}$, a pivot
changes, a pivot estimate changes or a distance
$d\bracke{s,v}$ changes, we update the corresponding edges
in $H$. Hence, the expected total update time remains
$\onolog{\frac{mn^{\frac{1}{2}}}{\varepsilon^{7}}}$.

\end{proof}

We remark that our choice of $q=n^{-\frac{1}{2}}$ is exactly in order to balance the two terms
$\frac{n}{q}$ and $n^{2}q$ in the size bound of $H$.

\section{$\paren{\onepluseps,4W_{1}+2W_{2}}$-Emulator}
\label{+6W1}

We present two decremental emulators of expected size
$\onolog{n^{\frac{4}{3}}}$.
We start with bounded depth $\tau$, where our first
construction maintains a $+4W_{1}+2W_{2}$-emulator in
$\onolog{\tau^{2}n^{\frac{7}{3}}}$ expected total update time.
In \secref{6w1:unbounded}, we extend this construction to
unbounded depth, proving \thmref{+6W1:unbounded}.
Lastly, in \secref{6w1:direct}, we reduce the additive
stretch to $4W_{1}$ at the cost of a larger total update
time for dense graphs.

\subsection{Bounded Depth}
\label{6w1:bounded}

To reduce the expected size of $E_{1}=E_{S_{1}}^{\tau}$ to
$\bigo{n^{\frac{4}{3}}}$, we sample each vertex of $V=S_{0}$
independently into $S_{1}$ with probability $q=n^{-\frac{1}{3}}$.
However, keeping all the shortcuts in $S_{1}\times V$ as in
\secref{2w1:bounded} would give us $n^{\frac{5}{3}}$ pairs
in expectation.

We therefore sample each vertex of $S_{1}$ independently
into $S_{2}$ with the same probability $q=n^{-\frac{1}{3}}$ and keep the shortcuts
in $S_{1}\times S_{1}$ and $S_{2}\times V$, each of expected
size $\bigo{n^{\frac{4}{3}}}$.

In \secref{2w1:bounded}, upon reaching the pivot of $x$ at
the first edge $\paren{x,y}$ of $P_{u,v}$ outside $E_{1}$,
we could take a shortcut directly to $v$. Here, we take a
shortcut to the pivot of $w$ at the last edge $\paren{z,w}$
outside $E_{1}$, go from this pivot to $w$ and follow
$P_{w,v}$ to $v$.

For $i\in\bracce{1,2}$, we maintain the pivot edges in
$D_{i}$ up to depth $6\tau$ with their exact distances in
$G$ and set $D=D_{1}\cup D_{2}$. We choose the fixed
ordering of $V$ used to break ties in \secref{defs}
uniformly at random at initialization, independently of
the sampled sets.

For each $s\in S_{2}$, we maintain an ES-tree rooted at $s$
over the entire edge set $E$ up to depth $6\tau$. This gives
us the exact weights of the shortcuts in $S_{2}\times V$
within this depth.

To maintain the weights of the shortcuts in $S_{1}\times S_{1}$,
we also maintain $E_{2}=E_{S_{2}}^{2\tau}$. For each
$s\in S_{1}$, we maintain a Monotone ES-tree rooted at $s$
up to depth $6\tau$ in the graph:
$$
F_{2}\paren{s}=\paren{V,E_{2}\cup\paren{S_{2}\times V}
\cup D\cup E\paren{s}}
$$
For each auxiliary edge in $F_{2}\paren{s}$, we take the
minimum of its current weights in this union.
Following each deletion in $G$, we first insert the new
edges of $F_{2}\paren{s}$ and then process weight increases
and deletions. Whenever the weight of an auxiliary edge
decreases, we insert the copy of smaller weight before
deleting the previous one.

For each $s,s'\in S_{1}$, we have two estimates for
$\dist{s,s'}{G}$, namely $\level{s}{s'}$ and
$\level{s'}{s}$.

\begin{algorithm}[t]
\small
\setstretch{1.15}
\DontPrintSemicolon

\caption{Decremental  $+4W_{1}+2W_{2}$-emulator up to depth $\tau$}
\label{alg:+6W1_bounded}
\KwIn{A weighted undirected graph $G = \paren{V, E, \weight}$ and a depth parameter $\tau$.}
\KwOut{A decremental $+4W_{1}+2W_{2}$-emulator up to depth $ \tau$.}

\medskip

Initialize $d\bracke{u,v} \leftarrow \weight{u,v}$ for $\paren{u,v} \in E$ and $\infty$ otherwise

Set $S_0 \leftarrow V$, $S_3 \leftarrow \varnothing$, $E_0 \leftarrow \varnothing$, $E_3 \leftarrow E$ and $q\leftarrow n^{-\frac{1}{3}}$

$S_1 \leftarrow \operatorname{sample}\paren{V, q}$

$S_2 \leftarrow \operatorname{sample}\paren{S_1, q}$

\ForEach{$i\in\bracce{1,2}$}{
  Maintain  $\piv[i]{v} \in S_{i}$ for each $v \in V$ up to depth $6\tau$, breaking ties as in \secref{defs}

    Maintain $D_i \leftarrow \bracce{\paren{v,\piv[i]{v}} \midline v\in V\wedge \dist{v,S_i}{G}\leq 6\tau}$

    For each $\paren{v,\piv[i]{v}}\in D_i$, maintain $d\bracke{v,\piv[i]{v}}\leftarrow\dist{v,S_i}{G}$
}
Maintain $D\leftarrow D_{1}\cup D_{2}$

Maintain $E_{1}\leftarrow E_{S_{1}}^{\tau}$ and $E_{2}\leftarrow E_{S_{2}}^{2\tau}$

\ForEach{ $\paren{x,y}\in E$ such that $\piv[1]{x}\neq\piv[1]{y}$}{
  $s\leftarrow\piv[1]{x}$, $s'\leftarrow\piv[1]{y}$

  Keep $\paren{x,y}$ in the heap $\mathcal{Q}\paren{s,s'}$ with the key
  $\dist{s,x}{G}+\weight{x,y}+\dist{y,s'}{G}$
}
\ForEach{$s\in S_{2}$}{
  Maintain an ES-tree from $s$ in $G$ to depth $6\tau$ and update $d$ accordingly 
}
\ForEach{$s\in S_{1}$}{
  $F_{2}\paren{s}\leftarrow\paren{V,E_{2}\cup\paren{S_{2}\times V}\cup D\cup E\paren{s}}$
  
  Assign each auxiliary edge the minimum of its current weights in this union

    Maintain a Monotone ES-Tree rooted at $s$ over $F_{2}\paren{s}$ up to depth $6\tau$ with levels $\level{s}{\cdot}$ 
  
}
Set $F\leftarrow E_{1}\cup D\cup\paren{S_{1}\times S_{1}}\cup\paren{V\times S_{2}}$

\ForEach{$\paren{u,v}\in F$}{

$\weight{u,v}{H}\leftarrow
    \mincases[1.5pt]{
        \minrow{\paren{u,v}\in E}
               {\weight{u,v}}
        \minrow{\paren{u,v}\in D\cup\paren{V\times S_{2}}}
               {d\bracke{u,v}}
        \minrow{\,u,v\in S_{1}}
               {\mmin{\level{u}{v},\level{v}{u},\min\mathcal{Q}\paren{u,v}}}
    }$

}

\Return $H=\paren{V,F,\weight_{H}}$ 
\end{algorithm}

Suppose that $\paren{x,y}$ is the only edge of $P_{u,v}$
outside $E_{1}$. Let $s=\piv[1]{x}$ and $s'=\piv[1]{y}$.
We would like to bound the weight of $\paren{s,s'}$ in $H$
by the weight of $s\squiggly x\straight y\squiggly s'$ in $G$.
However, after a deletion, $\paren{x,y}$ may enter $E_{2}$
while both $\level{s}{s'}$ and $\level{s'}{s}$ retain their
previous values.

\begin{figure}[H]
\centering
\begin{tikzpicture}[
  emulator figure=4mm,
  scale=1,
  waves=4
]

\foreach \p/\dx in {L/0,R/5.55}{
  \begin{scope}[xshift=\dx cm]
    \node[vertex] (\p-u) at (0,0)       {$u$};
    \node[vertex] (\p-x) at (1.12,0)    {$x$};
    \node[vertex] (\p-y) at (3.18,0)    {$y$};
    \node[vertex] (\p-v) at (4.30,0)    {$v$};
    \node[vertex] (\p-s) at (1.12,1.12) {$s$};
    \node[vertex] (\p-t) at (3.18,1.12) {$s'$};
  \end{scope}
}

\drawsubroute[black!75]{L-u.east}{L-x.west}{}
\drawsubroute[black!75]{L-y.east}{L-v.west}{}

\drawsubroute{L-s.south}{L-x.north}{
  node[lab,left=3pt] {$\dist{s,x}{G}$}}

\draw[route] (L-x) --
  node[lab,below=2pt] {$\weight{x,y}$} (L-y);

\drawsubroute{L-y.north}{L-t.south}{
  node[lab,right=3pt] {$\dist{y,s'}{G}$}}

\drawsubroute{R-u.east}{R-x.west}{
  node[lab,below=3pt] {$P_{u,x}$}}

\draw[shortcut] (R-x) -- (R-s);

\draw[shortcut] (R-s) --
  node[lab,above] {$\weight{s,s'}{H}$} (R-t);

\draw[shortcut] (R-t) -- (R-y);

\drawsubroute{R-y.east}{R-v.west}{
  node[lab,below=3pt] {$P_{y,v}$}}

\node at (2.15,-.73) {Route defining the heap key};
\node at (7.70,-.73) {Route in $H$};

\end{tikzpicture}

\caption{The only edge of $P_{u,v}$ outside $E_{1}$ is
$\paren{x,y}$. For $s=\piv[1]{x}$ and $s'=\piv[1]{y}$,
the highlighted route on the left gives the key
$\dist{s,x}{G}+\weight{x,y}+\dist{y,s'}{G}$.
On the right, $\weight{s,s'}{H}$ is at most this key.
The detour adds at most $4\weight{x,y}$ to
$\weight{P_{u,v}}$.}
\label{fig:6w1:heap}
\end{figure}
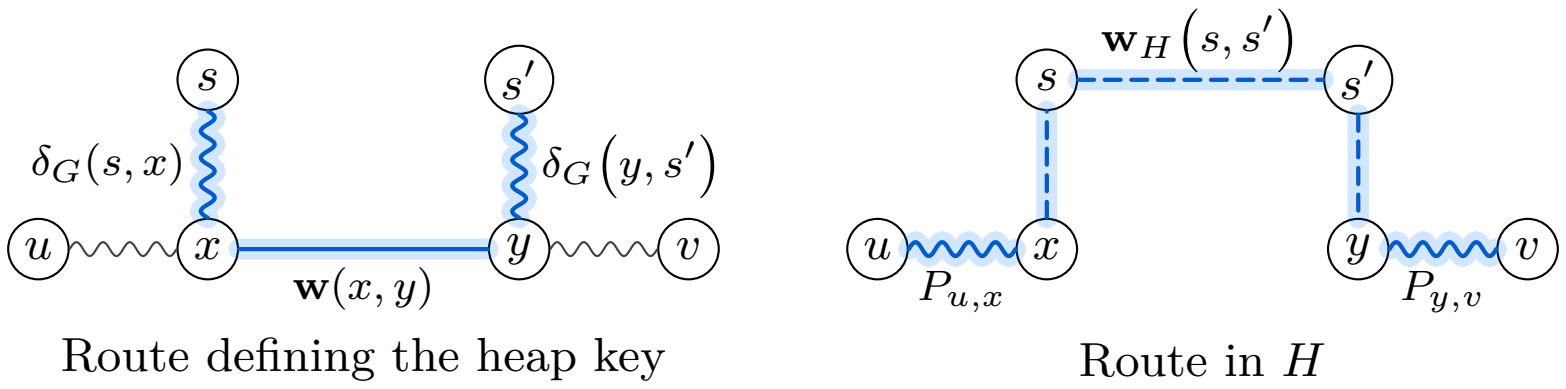

We therefore maintain a min-heap $\mathcal{Q}\paren{s,s'}$
for each pair of distinct vertices $s,s'\in S_{1}$.
For each edge $\paren{x,y}\in E$ whose pivots $s=\piv[1]{x}$
and $s'=\piv[1]{y}$ are distinct and within the maintained
depth, we keep $\paren{x,y}$ in $\mathcal{Q}\paren{s,s'}$
with key (See: \figref{6w1:heap}):
$$
\dist{s,x}{G}+\weight{x,y}+\dist{y,s'}{G}
$$

We include in $H$ the edges of $E_{1}$, the pivot edges in
$D$ and the shortcuts in $S_{1}\times S_{1}$ and $S_{2}\times V$
within the maintained depth.
As in \algref{+2W1_bounded}, for each $\paren{u,v}\in F$,
we take the minimum of its available weights, including
$\weight{u,v}$ whenever $\paren{u,v}\in E$.
For $s,s'\in S_{1}$, these weights also include
$\level{s}{s'}$, $\level{s'}{s}$ and the minimum key in
$\mathcal{Q}\paren{s,s'}$. We omit shortcuts of weight greater than
$6\tau$.

When at least two edges of $P_{u,v}$ lie outside $E_{1}$,
we use the level of one pivot in the Monotone ES-tree
rooted at the other. As we argue below, the path between
these pivots may weigh up to $2\tau$, which is why we
maintain $E_{2}$ up to depth $2\tau$.

\begin{lemma}[{Adapted from \cite[Observation~8.2]{KovRodSap2026}}]
\label{lem:+6W1:s1-level-overhead}
At any time $t\geq 0$, for every $s\in S_{1}$, $z\in V$
and path $R_{s,z}$ in $G$ with $\weight{R_{s,z}}\leq 2\tau$:
$$
\level[t]{s}{z}\leq\weight{R_{s,z}}+2W_{1}\paren{R_{s,z}}
$$
\end{lemma}

We apply Observation~8.2 of Koveshi, Roditty and Sapir~\cite{KovRodSap2026} with
depth parameter $2\tau$. The same argument applies to
$F_{2}\paren{s}$, as it only requires the edges of $E_{2}$
and the shortcuts in $S_{2}\times V$ with their exact
weights in $G$.

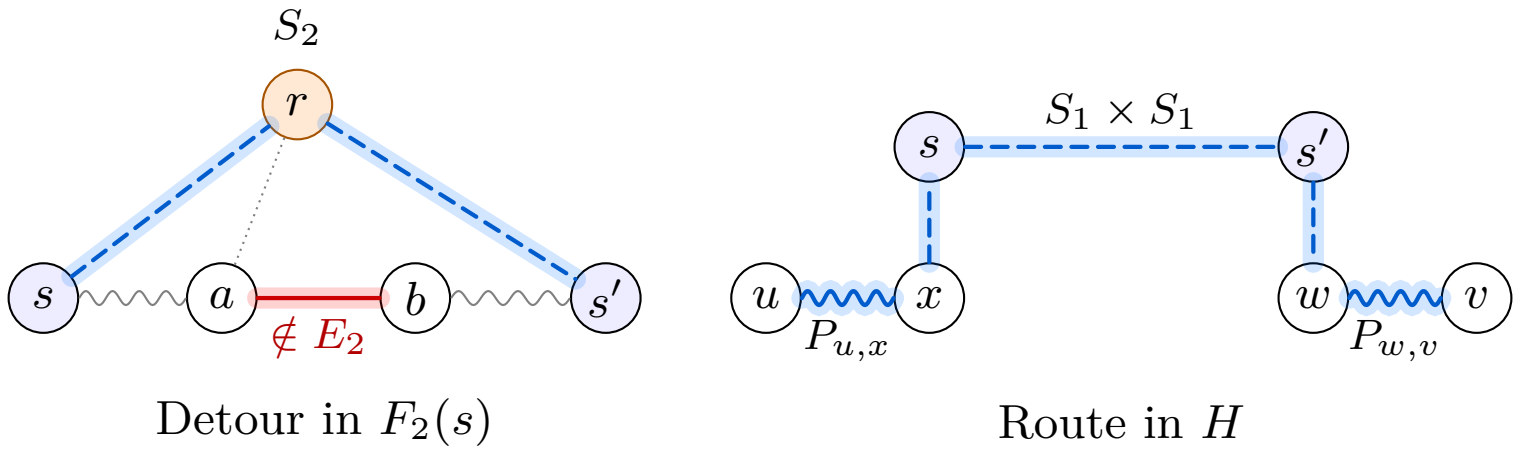
\begin{figure}[H]
\centering
\begin{tikzpicture}[
  emulator figure=4.6mm,
  scale=1,
  waves=4
]

\node[sample] (l) at (0,0)          {$s$};
\node[vertex] (a) at (1.18,0)      {$a$};
\node[vertex] (b) at (2.46,0)      {$b$};
\node[sample] (h) at (3.72,0)      {$s'$};
\node[top sample] (r) at (1.68,1.28) {$r$};

\drawsubroute[gray]{l.east}{a.west}{}

\draw[missing] (a) --
  node[lab,below=2pt,text=red!70!black]
  {$\notin E_{2}$} (b);

\drawsubroute[gray]{b.east}{h.west}{}

\draw[gray,densely dotted] (a) -- (r);

\draw[shortcut] (l) -- (r);
\draw[shortcut] (r) -- (h);

\node[font=\footnotesize,anchor=south]
  at (1.68,1.55) {$S_{2}$};

\node at (1.86,-.82)
  {Detour in $F_{2}\paren{s}$};

\node[vertex] (u) at (4.78,0) {$u$};
\node[vertex] (x) at (5.86,0) {$x$};
\node[vertex] (w) at (8.40,0) {$w$};
\node[vertex] (v) at (9.48,0) {$v$};

\node[sample] (sl) at (5.86,1) {$s$};
\node[sample] (sr) at (8.40,1) {$s'$};

\drawsubroute{u.east}{x.west}{
  node[lab,below=3pt] {$P_{u,x}$}}

\draw[shortcut] (x) -- (sl);

\draw[shortcut] (sl) --
  node[lab,above=2pt] {$S_{1}\times S_{1}$} (sr);

\draw[shortcut] (sr) -- (w);

\drawsubroute{w.east}{v.west}{
  node[lab,below=3pt] {$P_{w,v}$}}

\node at (7.13,-.82) {Route in $H$};

\end{tikzpicture}

\caption{The edge $\paren{a,b}$ lies outside $E_{2}$.
The two shortcuts through $r=\piv[2]{a}$ bound
$\level{s}{s'}$ and hence $\weight{s,s'}{H}$.
Dashed blue lines denote shortcuts.}
\label{fig:6w1:level-two-detour}
\end{figure}

To see where the additive stretch of $2W_{1}$ comes from,
consider the following two cases:

\begin{itemize}

\item[$\bullet$]
\dashuline{\case{A}: $\sizeindex{R_{s,z}}{E_{2}}=0$}
\par\nobreak\noindent
At time $t=0$, since $R_{s,z}\subseteq E_{2}$, we have
$\level[0]{s}{z}\leq\weight{R_{s,z}}$.
For $t>0$, although $R_{s,z}\subseteq E_{2}$ at time $t$,
some of its edges may have been outside $E_{2}$ at prior
times. Upon entering $E_{2}$, these edges cannot decrease
the levels of their endpoints.

Let $a$ be the last vertex along $R_{s,z}$ whose level did
not increase upon the $t^{\textnormal{th}}$ deletion.
The additive stretch of $2W_{1}\paren{R_{s,a}}$ may already
be present in $\level[t-1]{s}{a}$.
Since we insert the new edges of $E_{2}$ before processing
weight increases and deletions, every vertex following $a$
can use its predecessor on $R_{a,z}$ when its level increases.
Thus, following $R_{a,z}$ adds at most $\weight{R_{a,z}}$
to the level of $a$ (See: \figref{lastUnchanged}).

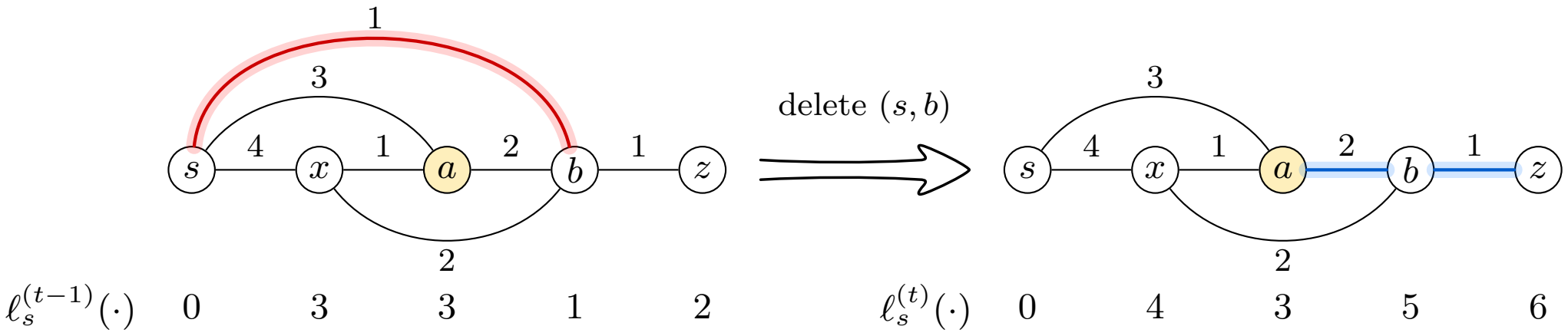
\begin{figure}[!htbp]
\centering
\begin{tikzpicture}[
  emulator figure=4mm,
  scale=1,
  arrow scale=1
]

\foreach \p/\dx in {L/0,R/7.2}{
  \begin{scope}[xshift=\dx cm]

    \node[vertex] (\p-s) at (0,0)   {$s$};
    \node[vertex] (\p-x) at (1.1,0) {$x$};
    \node[marked] (\p-a) at (2.2,0) {$a$};
    \node[vertex] (\p-b) at (3.3,0) {$b$};
    \node[vertex] (\p-z) at (4.4,0) {$z$};

    \draw (\p-s) --
      node[lab,above=2pt] {$4$} (\p-x) --
      node[lab,above=2pt] {$1$} (\p-a);

    \draw (\p-s) to[out=54,in=126]
      node[lab,above=1pt] {$3$} (\p-a);

    \draw (\p-x) to[out=-52,in=-128]
      node[lab,below=1pt] {$2$} (\p-b);

  \end{scope}
}

\draw (L-a) --
  node[lab,above=2pt] {$2$} (L-b) --
  node[lab,above=2pt] {$1$} (L-z);

\draw[highlight=red]
  (L-s) to[out=84,in=103]
  node[lab,above=1pt] {$1$} (L-b);

\deletionarrow[xshift=1.30cm,yshift=-.65cm]{4.5}{.65}{s,b}

\draw[route]
  (R-a) --
  node[lab,above=2pt] {$2$} (R-b) --
  node[lab,above=2pt] {$1$} (R-z);

\node[anchor=east] at (-.35,-1.18)
  {$\level[t-1]{s}{\cdot}$};

\node[anchor=east] at (6.85,-1.18)
  {$\level[t]{s}{\cdot}$};

\foreach \i/\old/\new in {0/0/0,1/3/4,2/3/3,3/1/5,4/2/6}{
  \node at ({1.1*\i},-1.18) {$\old$};
  \node at ({7.2+1.1*\i},-1.18) {$\new$};
}

\end{tikzpicture}

\caption{Deleting $\paren{s,b}$ increases the levels of $x$,
$b$ and $z$. The last vertex of $R_{s,z}$ whose level
remains unchanged is $a$. The suffix $R_{a,z}$ is shown
in blue.}
\label{fig:lastUnchanged}
\end{figure}

\item[$\bullet$]
\dashuline{\case{B}: $\sizeindex{R_{s,z}}{E_{2}}\geq 1$}
\par\nobreak\noindent
Let $\paren{a,b}=\rightabovearrow{R_{s,z}}{E_{2}}$ and
$r=\piv[2]{a}$. Since $\weight{a,b}\leq 2\tau$, by
\lemref{prelim:hierarchy-induced-edges} we have
$\dist{a,r}{G}\leq\weight{a,b}$.
Going through $r$ costs us at most an additional
$2\cdot\dist{a,r}{G}\leq 2W_{1}\paren{R_{s,z}}$
(See: \figref{6w1:level-two-detour} for $z=s'$).

Both shortcuts $s\straight r\straight z$ are within depth
$6\tau$ and have been present since initialization, as
distances in $G$ can only increase.

\end{itemize}

We now bound the additive stretch of \algref{+6W1_bounded}.
As in \lemref{+2W1:approx}, we prove the bound for every
path $P_{u,v}$ of bounded depth $\tau$. We further show
that at initialization we obtain additive stretch $4W_{1}$.

\begin{lemma}
\label{lem:+6W1:bounded-approx}
At any time $t\geq 0$, for every path $P_{u,v}$ in $G$ with
$\weight{P_{u,v}}\leq\tau$, the emulator $H$ maintained by
\algref{+6W1_bounded} satisfies:
$$
\dist{u,v}{G,t}\leq\dist{u,v}{H,t}
\leq\weight{P_{u,v}}+4W_{1}\paren{P_{u,v}}
+2W_{2}\paren{P_{u,v}}
$$
At time $t=0$, we further have
$\dist{u,v}{H,0}\leq\weight{P_{u,v}}+4W_{1}\paren{P_{u,v}}$.
\end{lemma}

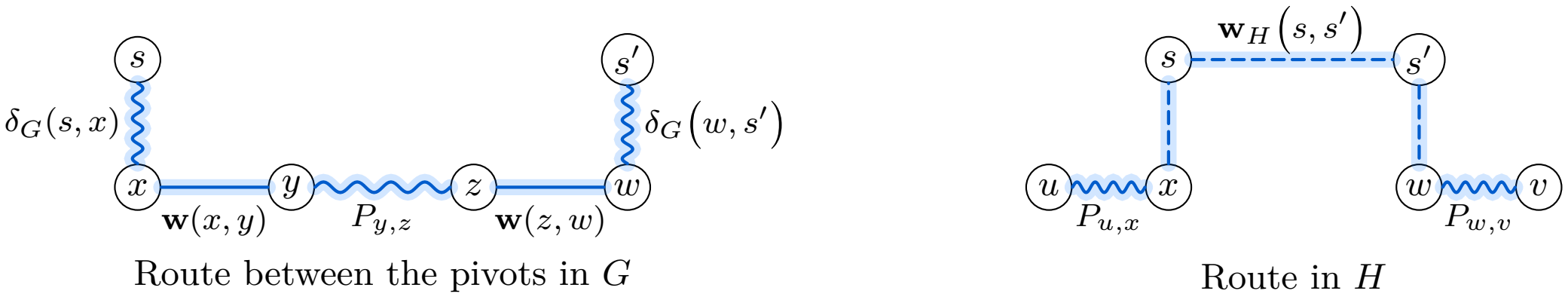
\begin{figure}[H]
\centering
\begin{tikzpicture}[
  emulator figure=4mm,
  scale=1,
  waves=4
]

\foreach \name/\pos in {x/0,y/1.35,z/2.95,w/4.3}
  \node[vertex] (L-\name) at (\pos,0) {$\name$};

\node[vertex] (L-s) at (0,1.12)   {$s$};
\node[vertex] (L-t) at (4.3,1.12) {$s'$};

\drawsubroute{L-s.south}{L-x.north}{
  node[lab,left=3pt] {$\dist{s,x}{G}$}}

\draw[route] (L-x) --
  node[lab,below=3pt] {$\weight{x,y}$} (L-y);

\drawsubroute{L-y.east}{L-z.west}{
  node[lab,below=3pt] {$P_{y,z}$}}

\draw[route] (L-z) --
  node[lab,below=3pt] {$\weight{z,w}$} (L-w);

\drawsubroute{L-w.north}{L-t.south}{
  node[lab,right=3pt] {$\dist{w,s'}{G}$}}

\node at (2.15,-.78)
  {Route between the pivots in $G$};

\begin{scope}[xshift=8cm]

  \foreach \name/\pos in {u/0,x/1.05,w/3.25,v/4.3}
    \node[vertex] (R-\name) at (\pos,0) {$\name$};

  \node[vertex] (R-s) at (1.05,1.12) {$s$};
  \node[vertex] (R-t) at (3.25,1.12) {$s'$};

  \drawsubroute{R-u.east}{R-x.west}{
    node[lab,below=3pt] {$P_{u,x}$}}

  \draw[shortcut] (R-x) -- (R-s);

  \draw[shortcut] (R-s) --
    node[lab,above] {$\weight{s,s'}{H}$} (R-t);

  \draw[shortcut] (R-t) -- (R-w);

  \drawsubroute{R-w.east}{R-v.west}{
    node[lab,below=3pt] {$P_{w,v}$}}

  \node at (2.15,-.78) {Route in $H$};

\end{scope}

\end{tikzpicture}

\caption{The first and last edges of $P_{u,v}$ outside
$E_{1}$ are $\paren{x,y}$ and $\paren{z,w}$.
For $s=\piv[1]{x}$ and $s'=\piv[1]{w}$, the tree bounds
$\weight{s,s'}{H}$ by the weight of the left route plus
$2W_{1}\paren{P_{u,v}}$.
The right route uses this shortcut in $H$.
If the missing edges are consecutive, $y=z$.}
\label{fig:6w1:2W2}
\end{figure}

\begin{proof}
Fix any time $t\geq 0$ and any path $P_{u,v}$ of weight
at most $\tau$ in $G$ at time $t$. Throughout the proof,
all edge sets, pivots and distances are taken at time $t$,
and we omit $t$ from the notation.

Each input edge, pivot edge, shortcut from $S_{2}$ and
heap key has the weight of a walk in $G$.
By \lemref{prelim:monotone-es-properties}, for every
$s,s'\in S_{1}$, we have
$\level{s}{s'}\geq\dist{s,s'}{F_{2}\paren{s}}
\geq\dist{s,s'}{G}$, where the last inequality follows
since each edge of $F_{2}\paren{s}$ also has the weight
of a walk in $G$. Taking the minimum of the available
weights for each pair gives
$\dist{u,v}{G}\leq\dist{u,v}{H}$.

For the upper bound, we distinguish between three cases
according to the number of edges of $P_{u,v}$ outside $E_{1}$.
Whenever the two pivots coincide, we omit the shortcut
between them.

\begin{itemize}

\item[$\bullet$]
\dashuline{\case{A}: $\sizeindex{P_{u,v}}{E_{1}}=0$}
\par\nobreak\noindent
$P_{u,v}\subseteq E_{1}$.
We follow $P_{u,v}$ in $H$ at a cost of at most
$\weight{P_{u,v}}$.

\item[$\bullet$]
\dashuline{\case{B}: $\sizeindex{P_{u,v}}{E_{1}}=1$}
\par\nobreak\noindent
Let $\paren{x,y}=\rightabovearrow{P_{u,v}}{E_{1}}$ and let
$s=\piv[1]{x}$ and $s'=\piv[1]{y}$.
Both $P_{u,x},P_{y,v}\subseteq E_{1}$.
Since $\weight{x,y}\leq\tau$, by
\lemref{prelim:hierarchy-induced-edges} we have
$\dist{x,s}{G},\dist{y,s'}{G}\leq\weight{x,y}$.

We follow $P_{u,x}$ to $x$, replace $\paren{x,y}$ by
$x\straight s\straight s'\straight y$ and follow $P_{y,v}$
to $v$ (See: \figref{6w1:heap}).
By the choice of the heap keys, we have
$\dist{s,s'}{H}\leq
d\bracke{x,S_{1}}+\weight{x,y}+d\bracke{y,S_{1}}$.
Thus, we get:
\begin{alignat*}{1}
\dist{u,v}{H}
&\leq \textubrace{
    \weight{P_{u,x}}+2\cdot\dist{x,s}{G}
    +\weight{x,y}+2\cdot\dist{y,s'}{G}+\weight{P_{y,v}}
}{Our preceding discussion}\\
&= \textubrace{
    \weight{P_{u,v}}+2\cdot\dist{x,s}{G}
    +2\cdot\dist{y,s'}{G}
}{$P_{u,v}=P_{u,x}\circ\bracce{\paren{x,y}}\circ P_{y,v}$}\\
&\leq \textubrace{
    \weight{P_{u,v}}+4\cdot\weight{x,y}
}{\lemref{prelim:hierarchy-induced-edges}}
\leq \textubrace{
    \weight{P_{u,v}}+4W_{1}\paren{P_{u,v}}
}{$\weight{x,y}\leq W_{1}$}
\end{alignat*}

\item[$\bullet$]
\dashuline{\case{C}: $\sizeindex{P_{u,v}}{E_{1}}\geq 2$}
\par\nobreak\noindent
Let $\paren{x,y}=\rightabovearrow{P_{u,v}}{E_{1}}$ and
$\paren{z,w}=\leftabovearrow{P_{u,v}}{E_{1}}$.
Let $s=\piv[1]{x}$ and $s'=\piv[1]{w}$.
Both $P_{u,x},P_{w,v}\subseteq E_{1}$.
As in \case{B}, we have
$\dist{x,s}{G}\leq\weight{x,y}$ and
$\dist{w,s'}{G}\leq\weight{z,w}$.

To bound the weight of $\paren{s,s'}$ in $H$, we first
consider the walk in $G$ obtained by following a shortest
path $s\squiggly x$, then $P_{x,w}$ and then a shortest
path $w\squiggly s'$ (See: \figref{6w1:2W2}).
Removing cycles gives a path $R_{s,s'}$ of weight:
\begin{alignat*}{1}
\weight{R_{s,s'}}
&\leq \textubrace{
    \dist{s,x}{G}+\weight{P_{x,w}}+\dist{w,s'}{G}
}{Our preceding discussion}
\leq \textubrace{
    \weight{x,y}+\weight{P_{x,w}}+\weight{z,w}
}{\lemref{prelim:hierarchy-induced-edges}}\\
&\leq \textubrace{
    2\cdot\weight{P_{x,w}}
}{$\paren{x,y}\neq\paren{z,w}$}
\leq \textubrace{
    2\tau
}{$P_{x,w}\subseteq P_{u,v}$}
\end{alignat*}

Every edge of $s\squiggly x$ weighs at most $\weight{x,y}$
and every edge of $w\squiggly s'$ weighs at most
$\weight{z,w}$. The remaining edges belong to $P_{x,w}$.
Hence, $W_{1}\paren{R_{s,s'}}\leq W_{1}\paren{P_{u,v}}$.
For $s\neq s'$, by \lemref{+6W1:s1-level-overhead},
we get:
\begin{alignat*}{1}
\weight{s,s'}{H}
&\leq \textubrace{
    \level{s}{s'}
}{\algref{+6W1_bounded}}
\leq \textubrace{
    \weight{R_{s,s'}}+2W_{1}\paren{R_{s,s'}}
}{\lemref{+6W1:s1-level-overhead}}\\
&\leq \textubrace{
    \dist{s,x}{G}+\weight{P_{x,w}}+\dist{w,s'}{G}
    +2W_{1}\paren{P_{u,v}}
}{Our preceding discussion}
\end{alignat*}

In $H$, we follow $P_{u,x}$ to $x$, take
$x\straight s\straight s'\straight w$ and follow $P_{w,v}$
to $v$. We count each pivot distance twice, once in the
bound on $\weight{s,s'}{H}$ and once on the path in $H$.
Thus, we get:
\begin{alignat*}{1}
\dist{u,v}{H}
&\leq \textubrace{
    \weight{P_{u,v}}+2\cdot\dist{x,s}{G}
    +2\cdot\dist{w,s'}{G}+2W_{1}\paren{P_{u,v}}
}{$P_{u,v}=P_{u,x}\circ P_{x,w}\circ P_{w,v}$}\\
&\leq \textubrace{
    \weight{P_{u,v}}+2\cdot\paren{\weight{x,y}+\weight{z,w}}
    +2W_{1}\paren{P_{u,v}}
}{\lemref{prelim:hierarchy-induced-edges}}\\
&\leq \textubrace{
    \weight{P_{u,v}}+4W_{1}\paren{P_{u,v}}
    +2W_{2}\paren{P_{u,v}}
}{$\paren{x,y}\neq \paren{z,w}$ }
\end{alignat*}

\end{itemize}

In \case{A} and \case{B}, we obtained additive stretch
at most $4W_{1}\paren{P_{u,v}}$ for every $t\geq 0$.
It remains to consider \case{C} at time $t=0$.
We distinguish between two subcases according to whether
$P_{u,v}$ contains an edge outside $E_{2}$.

\begin{itemize}

\item[$\bullet$]
\dashuline{\case{C}{1}: $\sizeindex{P_{u,v}}{E_{2}}=0$}
\par\nobreak\noindent
Since $P_{x,w}\subseteq E_{2}$, the graph $F_{2}\paren{s}$
contains the entire subpath $P_{x,w}$ and both pivot edges
$\paren{s,x}$ and $\paren{w,s'}$.
At initialization, the Monotone ES-tree rooted at $s$
gives the exact distance to $s'$ in $F_{2}\paren{s}$.
Hence, we can omit the additive term
$2W_{1}\paren{P_{u,v}}$ contributed by
\lemref{+6W1:s1-level-overhead}.
The same calculation as in \case{C} gives additive stretch
at most
$2W_{1}\paren{P_{u,v}}+2W_{2}\paren{P_{u,v}}
\leq 4W_{1}\paren{P_{u,v}}$.

\item[$\bullet$]
\dashuline{\case{C}{2}: $\sizeindex{P_{u,v}}{E_{2}}\geq 1$}
\par\nobreak\noindent
Let $\paren{a,b}=\rightabovearrow{P_{u,v}}{E_{2}}$
and $r=\piv[2]{a}$. Since $\dist{a,r}{G}\leq\weight{a,b}$,
we have $\dist{u,r}{G}+\dist{r,v}{G}\leq
\weight{P_{u,v}}+2\cdot\weight{a,b}\leq 3\tau$.
Thus, the ES-tree rooted at $r$ gives us both shortcuts
$u\straight r\straight v$ with their exact weights.
We get:
\begin{alignat*}{1}
\dist{u,v}{H}
&\leq \textubrace{
    \dist{u,r}{G}+\dist{r,v}{G}
}{Our preceding discussion}
\leq \textubrace{
    \weight{P_{u,v}}+2\cdot\dist{a,r}{G}
}{Triangle inequality}\\
&\leq \textubrace{
    \weight{P_{u,v}}+2W_{1}\paren{P_{u,v}}
}{$\dist{a,r}{G}\leq\weight{a,b}\leq W_{1}\paren{P_{u,v}}$}
\end{alignat*}

\end{itemize}
\end{proof}

We now bound the size of $H$, the number of distinct edges
to ever be present in $H$ and the total update time of
\algref{+6W1_bounded}.

\begin{theorem}
\label{thm:+6W1:bounded}
Let $G=\paren{V,E,\weight}$ be a weighted undirected graph
undergoing edge deletions and let $\tau\geq 1$ be a depth
parameter. \algref{+6W1_bounded} maintains a
$+4W_{1}+2W_{2}$-emulator $H$ up to depth $\tau$ of
expected size $\onolog{n^{\frac{4}{3}}}$ in
$\onolog{\tau^{2}n^{\frac{7}{3}}}$ expected total update time.
Over all updates, the expected number of distinct edges to ever
be present in $H$ is $\onolog{\tau n^{\frac{4}{3}}}$.
\end{theorem}

\begin{proof}
The stretch follows by applying \lemref{+6W1:bounded-approx}
to a  $u\squiggly v$ for every pair $u,v\in V$
with $\dist{u,v}{G}\leq\tau$.
As for the size and total update time, recall that we sample $S_{1}$ and $S_{2}$ only once. Each vertex of $V$
belongs to $S_{1}$ with probability $q=n^{-\frac{1}{3}}$
and to $S_{2}$ with probability $q^{2}$. Thus, we get:
$$
\expectation{\abs{S_{1}}}=n^{\frac{2}{3}}
\qquad
\expectation{\abs{S_{2}}}=n^{\frac{1}{3}}
\qquad
\expectation{\abs{S_{1}}^{2}}
=\paren{nq}^{2}+nq\paren{1-q}
=\onolog{n^{\frac{4}{3}}}
$$
Hence, over all updates, the expected number of distinct
shortcuts to ever be present in $S_{1}\times S_{1}$ and
$S_{2}\times V$ is at most:
$$
\expectation{\abs{S_{1}}^{2}}
+n\cdot\expectation{\abs{S_{2}}}
=\onolog{n^{\frac{4}{3}}}
$$

At any time, each vertex contributes at most two pivot edges
to $D$ and, by \lemref{prelim:hierarchy-induced-edges}, the
expected size of $E_{1}$ is
$\onolog{\frac{n}{q}}=\onolog{n^{\frac{4}{3}}}$.
Over all updates, the expected number of distinct edges to ever
be present in $E_{1}$ is
$\onolog{\frac{\tau n}{q}}=\onolog{\tau n^{\frac{4}{3}}}$.
By \lemref{prelim:D-size-general} with $k=3$ and depth $6\tau$,
the corresponding bound for $D$ is
$\onolog{\tau\cdot\paren{\frac{n}{q}+n^{2}q^{2}}}
=\onolog{\tau n^{\frac{4}{3}}}$.
This gives both size bounds.

For the total update time, we first bound the number of times
an edge $\paren{x,y}$ changes heaps or its key changes within
the same heap. For either to occur, the pivot of $x$ or $y$
in $S_{1}$ must change or the distance to one of these
pivots must increase.

Fix the sampled sets, the deletion sequence and a vertex
$v\in V$. We first bound the number of times $\piv[2]{v}$
changes while $\dist{v,S_{2}}{G}$ remains unchanged.

Suppose that $v$ has $j$ closest vertices in $S_{2}$.
Since distances in $G$ can only increase, this set of
closest vertices can only shrink.
The next vertex to leave this set is determined by the
deletion sequence, whereas $\piv[2]{v}$ is determined by
the random ordering of $V$. Thus, the probability that
the next vertex to leave the set is $\piv[2]{v}$ is
$\frac{1}{j}$. If several vertices leave the set upon the
same deletion, we consider them one at a time in an
arbitrary fixed order.
Hence, the expected number of pivot changes at a given
distance is at most:
$$
\sum_{j=1}^{n}\frac{1}{j}=\bigo{\log n}=\onolog{1}
$$

For $\piv[1]{v}$, recall that whenever
$\dist{v,S_{1}}{G}=\dist{v,S_{2}}{G}$, we have
$\piv[1]{v}=\piv[2]{v}$ (See: \secref{defs}).
Once $\dist{v,S_{2}}{G}>\dist{v,S_{1}}{G}$, we choose
$\piv[1]{v}$ from $S_{1}\setminus S_{2}$.
As long as $\dist{v,S_{1}}{G}$ remains unchanged, we can
move from choosing pivots in $S_{2}$ to choosing pivots in
$S_{1}\setminus S_{2}$ at most once.
Applying the same argument to each of these two sets,
the expected number of pivot changes at a given distance
is again $\onolog{1}$.

Since there are at most $6\tau+1$ integer distances within
the maintained depth, for each $i\in\bracce{1,2}$,
$\piv[i]{v}$ or its distance changes $\onolog{\tau}$
times in expectation.

For each $i\in\bracce{1,2}$, we maintain a multi-source
ES-tree in $G$ rooted at the vertices of $S_{i}$ up to
depth $6\tau$. For each $v\notin S_{i}$ within this depth,
we maintain a heap containing the pivots $\piv[i]{a}$ of
its neighbors $a$ satisfying:
$$
\dist{a,S_{i}}{G}+\weight{a,v}=\dist{v,S_{i}}{G}
$$
The first pivot in this heap according to the ordering of
\secref{defs} is $\piv[i]{v}$.
Following a deletion, we first update the distances and then
the pivots of the affected vertices in increasing order of
distance from $S_{i}$. Since
$\dist{a,S_{i}}{G}<\dist{v,S_{i}}{G}$, we update
$\piv[i]{a}$ before using it at $v$.

Whenever $\piv[i]{v}$ or its distance changes, we scan the
edges incident to $v$ and update the corresponding heap entries.
For $i=1$, in the same scan we also update the heaps
$\mathcal{Q}\paren{s,s'}$ to which these edges belong.
Whenever an edge is deleted from $G$, we remove its entry
from the corresponding heap, if present.
Charging each scan to the initial degree of $v$, maintaining
the pivots and the heaps takes $\onolog{\tau m+n}$ expected
total update time.

By \lemref{prelim:hierarchy-induced-edges} with sampling
probabilities $q$ and $q^{2}$ and depths $\tau$ and $2\tau$,
respectively, maintaining $E_{1}$ and $E_{2}$ takes
$\onolog{\tau m+\tau n^{\frac{5}{3}}}$ expected total update
time.

Each ES-tree rooted at $s\in S_{2}$ runs over $E$ up to depth
$6\tau$. Since $\expectation{\abs{S_{2}}}=n^{\frac{1}{3}}$,
maintaining all these trees takes
$\onolog{\paren{\tau m+n}\cdot n^{\frac{1}{3}}}$ expected
total update time.

It remains to bound the total update time of the Monotone
ES-trees rooted at the vertices of $S_{1}$.
Fix $s\in V$ and condition on $s\in S_{1}$.
Each vertex other than $s$ still belongs to $S_{2}$
independently with probability $q^{2}$, whereas $s$ belongs
to $S_{2}$ with probability $q$.
Increasing the sampling probability of $s$ can only decrease
the distances to $S_{2}$ and hence can only decrease the
number of distinct edges to ever be present in $E_{2}$.

By \lemref{prelim:hierarchy-induced-edges}, the expected
number of distinct edges to ever be present in $E_{2}$ is
therefore at most
$\onolog{\frac{\tau n}{q^{2}}}=\onolog{\tau n^{\frac{5}{3}}}$.
Once an edge enters $E_{2}$, it remains there until its
deletion from $G$, since distances to $S_{2}$ can only increase.

Under the same conditioning, we have
$\expectation{\abs{S_{2}}\midline s\in S_{1}}
=\paren{n-1}q^{2}+q=\onolog{n^{\frac{1}{3}}}$.
Each shortcut in $S_{2}\times V$ takes at most $6\tau+1$
distinct integer weights within the maintained depth.
Thus, maintaining the weights of these shortcuts gives us
$\onolog{\tau n^{\frac{4}{3}}}$ expected updates to
$F_{2}\paren{s}$.

By our preceding bound on the number of pivot changes,
which holds for any fixed sampled sets, we have
$\onolog{\tau n}$ expected updates to $D$.
Lastly, $E\paren{s}$ contains at most $n-1$ edges, each
deleted at most once. Altogether, we get:
$$
\expectation{\mathcal{E}\paren{F_{2}\paren{s}}\midline s\in S_{1}},
\quad
\expectation{\mathcal{W}\paren{F_{2}\paren{s}}\midline s\in S_{1}}
\in\onolog{\tau n^{\frac{5}{3}}}
$$

By \lemref{prelim:monotone-es-update-time} with depth $6\tau$,
the Monotone ES-tree rooted at $s$ takes
$\onolog{\tau^{2}n^{\frac{5}{3}}}$ expected total update time
conditioned on $s\in S_{1}$.
Since each $s\in V$ belongs to $S_{1}$ with probability $q$,
the expected total update time of all these trees is:
$$
nq\cdot\onolog{\tau^{2}n^{\frac{5}{3}}}
=\onolog{\tau^{2}n^{\frac{7}{3}}}
$$

Whenever one of the available weights of a pair changes,
we update the minimum for this pair in $H$.
Since $m\leq n^{2}$, the expected total update time is
$\onolog{\tau^{2}n^{\frac{7}{3}}}$.

\end{proof}

Recall that at initialization we obtain a $+4W_{1}$-emulator
of expected size $\onolog{n^{\frac{4}{3}}}$.
In \secref{2w1:spanner}, we obtained a spanner of the same
expected size as our emulator by replacing all the shortcuts
from each sampled vertex by the edges of a single shortest
path tree rooted at that vertex.
\emph{Can we apply the same argument here and obtain a
$+4W_{1}$-spanner of expected size $\onolog{n^{\frac{4}{3}}}$?}

For the shortcuts in $S_{2}\times V$, the expected number
of edges contributed by all these trees is at most:
$$
\paren{n-1}\cdot\expectation{\abs{S_{2}}}
\leq n^{\frac{4}{3}}
$$
For the shortcuts in $S_{1}\times S_{1}$, we only need
shortest paths between vertices of $S_{1}$. However, these
paths may go through vertices outside $S_{1}$.
Thus, keeping a shortest path tree rooted at each $s\in S_{1}$
gives us an upper bound of:
$$
\paren{n-1}\cdot\expectation{\abs{S_{1}}}
\leq n^{\frac{5}{3}}
$$

In fact, obtaining a $+4W_{1}$-spanner of size
$\onolog{n^{\frac{4}{3}}}$ is impossible even in the
static setting~\cite{Sapir2027A}. 

\subsection{Unbounded Depth}
\label{6w1:unbounded}

In \secref{6w1:bounded}, when only one edge of $P_{u,v}$
was missing from $E_{1}$, we used the minimum key in
$\mathcal{Q}\paren{s,s'}$ to bound the weight of the
shortcut between the two pivots.
When at least two edges were missing, we used
\lemref{+6W1:s1-level-overhead} to bound this weight.
We keep the heaps and show how to obtain a similar
guarantee for paths of unbounded depth.

As in \secref{6w1:bounded}, we sample each vertex of
$V=S_{0}$ independently into $S_{1}$ with probability
$q=n^{-\frac{1}{3}}$ and each vertex of $S_{1}$
independently into $S_{2}$ with the same probability $q$.
Let $\varepsilon'=\frac{\varepsilon}{12}$ and
$\lambda=1+\frac{\varepsilon'}{4}$.
Observe that $\lambda^{3}\leq 1+\varepsilon'$.

From each $z\in S_{2}$, we maintain a decremental
$\lambda$-SSASP in $G$ by \corref{prelim:decremental-sssp}
with $k'=3$ and $\rho=\frac{1}{3}$.
All these sources share a single hopset
$F_{\mathrm{hop}}^{G}$, constructed independently of
the sampled sets.
We write $d\bracke{z,v}=d\bracke{v,z}$ for the estimate
from $z$ to $v$, taking the smaller estimate when both
endpoints belong to $S_{2}$.

For each $v\in V$, we choose $\piv[2]{v}$ to minimize
$d\bracke{z,v}$ over $z\in S_{2}$, breaking ties as in
\secref{defs}, and set
$d\bracke{v,S_{2}}=d\bracke{\piv[2]{v},v}$.

Recall that changing $\piv[1]{v}$ may require moving
every edge incident to $v$ from one heap to another.
We therefore maintain $\piv[1]{v}$ and $d\bracke{v,S_{1}}$
by \lemref{prelim:pivot-changes} with $\eta=\lambda-1$.

For $i\in\bracce{1,2}$, we use $d\bracke{v,S_{i}}$ both
as the weight of the pivot edge $\paren{v,\piv[i]{v}}$
in $D_{i}$ and to determine which edges $v$ keeps in $E_{i}$.
As in \secref{pivots}, we divide each estimate by its
approximation factor. Thus, the thresholds at $v$ for
$E_{1}$ and $E_{2}$ are
$\frac{d\bracke{v,S_{1}}}{\lambda^{2}}$ and
$\frac{d\bracke{v,S_{2}}}{\lambda}$, respectively.

For every $\paren{x,y}\in E\setminus E_{1}$, we get:
\begin{equation}
\label{eqn:6w1:pivot}
\dist{x,\piv[1]{x}}{G}
\leq d\bracke{x,S_{1}}
\leq\lambda^{2}\cdot\weight{x,y}
\leq\paren{1+\varepsilon'}\cdot\weight{x,y}
\end{equation}
The same holds for $y$.

For each $\paren{x,y}\in E$ with
$s=\piv[1]{x}\neq\piv[1]{y}=s'$, we keep
$\paren{x,y}$ in $\mathcal{Q}\paren{s,s'}$ with key:
$$
d\bracke{x,S_{1}}+\weight{x,y}+d\bracke{y,S_{1}}
$$

It remains to maintain the weights of the shortcuts
in $S_{1}\times S_{1}$.
Running a decremental SSASP from each $s\in S_{1}$
over the entire edge set $E$ would take too much time
for dense graphs.
As in \secref{6w1:bounded}, we would like to maintain
the trees over $E_{2}$.

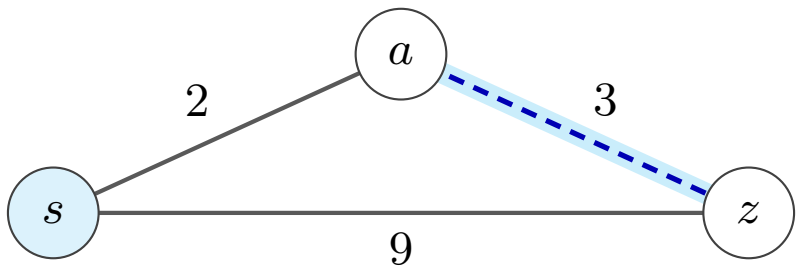
\begin{figure}[H]
\centering
\begin{tikzpicture}[
  x=1cm,y=1cm,font=\small,
  vertex/.style={
    circle,draw=black!75,fill=white,minimum size=6mm,inner sep=1pt
  },
  old edge/.style={draw=black!65,line width=.8pt},
  new edge/.style={
    draw=blue!70!black,densely dashed,line width=1pt,
    preaction={draw=cyan!45,draw opacity=.4,line width=4pt}
  },
  cost/.style={font=\small,fill=white,inner sep=1.5pt}
]
\coordinate (S) at (0,0);
\coordinate (A) at (2.3,1.05);
\coordinate (Z) at (4.6,0);

\draw[old edge] (S)--node[cost,above left=2pt] {$2$} (A);
\draw[old edge] (S)--node[cost,below=2pt] {$9$} (Z);
\draw[new edge] (A)--node[cost,above right=2pt] {$3$} (Z);

\node[vertex,fill=cyan!12] at (S) {$s$};
\node[vertex] at (A) {$a$};
\node[vertex] at (Z) {$z$};
\end{tikzpicture}
\caption{Inserting the dashed edge (because other vertices changed pivots) gives a path of  weight
$5$ from $s$ to $z$. The level at $z$ does not decrease and remains $9$.}
\label{fig:6w1:stretched-edge}
\end{figure}

However, an edge may enter $E_{2}$ following a deletion
in $G$. Even if this edge gives a shorter path from the
root to one of its endpoints, the level of this endpoint
need not decrease (See: \figref{6w1:stretched-edge}).

Consider a path $R_{s,s'}$ whose edges weigh at most $B$.
Suppose that an edge $\paren{a,v}$ of this path is missing
from $E_{2}$. By the definition of $E_{2}$, we have:
$$
\dist{v,S_{2}}{G}\leq\lambda\cdot\weight{a,v}
\leq\lambda B
$$
Thus, going from $s$ to $v$ through a closest vertex
to $v$ in $S_{2}$ costs us at most an additional
$2\lambda B$.
We use this observation to bound the levels in our
Monotone ES-trees following each deletion.

For each $s\in S_{1}\setminus S_{2}$ and
$v\in V\setminus S_{2}$, we keep each $z\in S_{2}$ in
a heap $\mathcal{Q}_{2}\paren{s,v}$ with key
$d\bracke{s,z}+d\bracke{z,v}$.

For $s\in S_{1}$ and $v\in V$, let $a_{s}\paren{v}$
denote the value assigned to $a$ in \algref{+6W1_unbounded}.
We take:
$$
a_{s}\paren{v}=
\begin{cases}
d\bracke{s,v}
    & s\in S_{2}\vee v\in S_{2}\\
\min\mathcal{Q}_{2}\paren{s,v}
    & \text{otherwise}
\end{cases}
$$
Thus, for every $z\in S_{2}$, we have:
\begin{equation}
\label{eqn:6w1:throughS2}
\dist{s,v}{G}\leq a_{s}\paren{v}
\leq\lambda\cdot\paren{\dist{s,z}{G}+\dist{z,v}{G}}
\end{equation}

For each power $B=\lambda^{j}$, where
$0\leq j\leq\ceil{\log_{\lambda}W_{\max}}$,
let $G_{B}$ be the subgraph of $G$ consisting of all
edges of weight at most $B$.
We maintain a hopset $F_{\mathrm{hop}}^{G_{B}}$ on
$G_{B}$ by \thmref{prelim:decremental-hopset} with
$k'=3$, $\rho=\frac{1}{3}$ and accuracy
$\frac{\lambda-1}{3}$.
All roots in $S_{1}$ share this hopset.

\begin{algorithm}[H]
\small
\setstretch{1.05}
\DontPrintSemicolon

\caption{Decremental $\paren{1+\varepsilon,4W_{1}+2W_{2}}$-emulator for unbounded depth}
\label{alg:+6W1_unbounded}

\KwIn{A weighted undirected graph $G=\paren{V,E,\weight}$ and an error parameter
$\varepsilon\in\paren{0,1}$.}

\KwOut{A decremental $\paren{\onepluseps,4W_{1}+2W_{2}}$-emulator
$H=\paren{V,F,\weight_{H}}$.}

\medskip

Initialize $d\bracke{u,v}\leftarrow\weight{u,v}$ for $\paren{u,v}\in E$ and $\infty$ otherwise

Set $S_{0}\leftarrow V$, $S_{3}\leftarrow\varnothing$, $E_{0}\leftarrow\varnothing$, $E_{3}\leftarrow E$ and $q\leftarrow n^{-\frac{1}{3}}$

Set $\varepsilon'\leftarrow\frac{\varepsilon}{12}$, $\lambda\leftarrow 1+\frac{\varepsilon'}{4}$, $k'\leftarrow 3$ and $\rho\leftarrow\frac{1}{3}$

$S_{1}\leftarrow\operatorname{sample}\paren{V,q}$

$S_{2}\leftarrow\operatorname{sample}\paren{S_{1},q}$

Maintain $F_{\mathrm{hop}}^{G}$ independently of $S_{1},S_{2}$
by \thmref{prelim:decremental-hopset} with $k'$, $\rho$
and accuracy $\frac{\lambda-1}{3}$

\ForEach{$z\in S_{2}$}{
  Maintain a decremental $\lambda$-SSASP from $z$ in $G$
  by \corref{prelim:decremental-sssp}
}

For each $\paren{z,v}\in S_{2}\times V$, maintain
$d\bracke{z,v}$ as the minimum of its current SSASP estimates

\ForEach{$v\in V$}{
  $\piv[2]{v}\leftarrow\argmin\limits_{z\in S_{2}}d\bracke{z,v}$,
  $d\bracke{v,S_{2}}\leftarrow d\bracke{\piv[2]{v},v}$,
  breaking ties as in \secref{defs}

  Maintain $\piv[1]{v}$ by \lemref{prelim:pivot-changes}
  with $\eta=\lambda-1$

  $d\bracke{v,S_{1}}\leftarrow$ the running maximum of
  the minimum key in the heap of $v$
}

\ForEach{$i\in \bracce{1,2}$}{
Maintain $D_{i}\leftarrow
\bracce{\paren{v,\piv[i]{v}}\midline v\in V}$

Maintain
$d\bracke{v,\piv[i]{v}}\leftarrow d\bracke{v,S_{i}}$
}

Maintain $D\leftarrow D_{1}\cup D_{2}$

Maintain $E_{1}\leftarrow E_{S_{1}}$ and $E_{2}\leftarrow E_{S_{2}}$
with thresholds $\frac{d\bracke{v,S_{1}}}{\lambda^{2}}$
and $\frac{d\bracke{v,S_{2}}}{\lambda}$ at $v$, respectively

\ForEach{$\paren{x,y}\in E$ such that $\piv[1]{x}\neq\piv[1]{y}$}{
  $s\leftarrow\piv[1]{x}$, $s'\leftarrow\piv[1]{y}$

  Keep $\paren{x,y}$ in the heap $\mathcal{Q}\paren{s,s'}$
  with key $d\bracke{x,S_{1}}+\weight{x,y}+d\bracke{y,S_{1}}$
}

\ForEach{$\paren{s,v}\in\paren{S_{1}\setminus S_{2}}\times
\paren{V\setminus S_{2}}$}{
  For each $z\in S_{2}$, keep $z$ in the heap
  $\mathcal{Q}_{2}\paren{s,v}$ with key
  $d\bracke{s,z}+d\bracke{z,v}$
}

\ForEach{$j\in\bracce{0,\ldots,\ceil{\log_{\lambda}W_{\max}}}$}{
  $B\leftarrow\lambda^{j}$,
  $G_{B}\leftarrow
  \paren{V,\bracce{e\in E\midline\weight{e}\leq B},\weight}$

  Maintain $F_{\mathrm{hop}}^{G_{B}}$ by
  \thmref{prelim:decremental-hopset} with $k'$, $\rho$
  and accuracy $\frac{\lambda-1}{3}$

  $K_{B}\leftarrow G_{B}\cup F_{\mathrm{hop}}^{G_{B}}$,
  $h\leftarrow\beta_{G_{B}}$

  \ForEach{scale $r$ of \lemref{prelim:bernstein-rounding}
  with hopbound $h$ and accuracy $\frac{\lambda-1}{3}$}{
    $\alpha_{r}\leftarrow
    \frac{\paren{\lambda-1}\cdot 2^{r-1}}{3h}$,
    $\tau_{r}\leftarrow\ceil{\frac{12h}{\lambda-1}}$

    \ForEach{$s\in S_{1}$}{
      Keep all hopset edges of $K_{B}^{r}$ and its input
      edges in $E_{2}$ to form $K_{B}^{r}\paren{s}$

      \ForEach{$v\in V$}{
        $a\leftarrow\min\mathcal{Q}_{2}\paren{s,v}$
        if $s,v\notin S_{2}$ and
        $a\leftarrow d\bracke{s,v}$ otherwise

        Include $\paren{s,v}$ with weight
        $c_{s}\paren{v}\leftarrow
        \mmax{1,\ceil{\frac{a-2\lambda^{2}B}
        {\lambda\cdot\alpha_{r}}}}$
      }

      Assign each auxiliary edge the minimum of its current weights

      Maintain a Monotone ES-tree from $s$ in
      $K_{B}^{r}\paren{s}$ to depth $\tau_{r}$
      with levels $\level[B,r]{s}{\cdot}$

      Process insertions, including cheaper copies,
      before weight increases and deletions
    }
  }
}

\ForEach{$s,s'\in S_{1}$ }{
  Maintain $\widehat d\bracke{s,s'}\leftarrow
  \min\limits_{B,r}\lambda\cdot
  \paren{\alpha_{r}\cdot\level[B,r]{s}{s'}+2\lambda B}$
}

Set $F\leftarrow E_{1}\cup D\cup
\paren{S_{1}\times S_{1}}\cup\paren{V\times S_{2}}$

\ForEach{$\paren{u,v}\in F$}{

 $\weight{u,v}{H}\leftarrow
    \mincases[1.5pt]{
        \minrow{\paren{u,v}\in E}
               {\weight{u,v}}
        \minrow{\paren{u,v}\in D\cup\paren{V\times S_{2}}}
               {d\bracke{u,v}}
        \minrow{\,u,v\in S_{1}}
               {\mmin{\widehat d\bracke{u,v},
                      \widehat d\bracke{v,u},
                      \min\mathcal{Q}\paren{u,v}}}
    }$

}

\Return $H=\paren{V,F,\weight_{H}}$
\end{algorithm}

Let $K_{B}=G_{B}\cup F_{\mathrm{hop}}^{G_{B}}$.
For each scale $r$, let $K_{B}^{r}$ be the scaled graph
of $K_{B}$ with scaling factor $\alpha_{r}$ and depth
$\tau_{r}$ as in \secref{ssasp}, using SSASP accuracy
$\lambda-1$.

Fix $B$, $r$ and $s\in S_{1}$.
We form $K_{B}^{r}\paren{s}$ by keeping all the
hopset edges of $K_{B}^{r}$ and only those edges of
$G_{B}$ in $K_{B}^{r}$ that belong to $E_{2}$.
For each $v\neq s$, we also include an auxiliary
edge $\paren{s,v}$ of weight:
\begin{equation}
\label{eqn:6w1:auxiliary}
c_{s}\paren{v}=
\mmax{
    1,
    \ceil{\frac{a_{s}\paren{v}-2\lambda^{2}B}
    {\lambda\cdot\alpha_{r}}}
}
\end{equation}
For each auxiliary edge, we take the minimum of
its available weights.

We maintain a Monotone ES-tree rooted at $s$ in
$K_{B}^{r}\paren{s}$ up to depth $\tau_{r}$, with
levels $\level[B,r]{s}{v}$.
Following each deletion in $G$, we first insert the
new edges of $K_{B}^{r}\paren{s}$ and then process
weight increases and deletions.
Whenever the weight of an auxiliary edge decreases,
we insert the copy of smaller weight before deleting
the previous one.

Recall that going through a closest vertex to $v$
in $S_{2}$ may cost us an additional $2\lambda B$.
We account for this additional weight when scaling
back the levels.
Indeed, since all the edges of
\eqnref{6w1:auxiliary} are incident to $s$, a simple
path starting at $s$ uses at most one such edge.

Thus, for each two distinct vertices $s,s'\in S_{1}$,
we set:
$$
\widehat d\bracke{s,s'}=
\min_{B,r}
\lambda\cdot\paren{
    \alpha_{r}\cdot\level[B,r]{s}{s'}+2\lambda B
}
$$

We include in $H$ the edges of $E_{1}$, the pivot
edges in $D_{1}$ and the shortcuts in $S_{1}\times S_{1}$
and $S_{2}\times V$.
The latter already include all the pivot edges in $D_{2}$.

As in \algref{+6W1_bounded}, for each $\paren{u,v}\in F$,
we take the minimum of its available weights, including
$\weight{u,v}$ whenever $\paren{u,v}\in E$.
For $s,s'\in S_{1}$, these weights also include
$\widehat d\bracke{s,s'}$, $\widehat d\bracke{s',s}$
and the minimum key in $\mathcal{Q}\paren{s,s'}$.

We next prove the analogue of
\lemref{+6W1:s1-level-overhead} for unbounded depth.

\begin{lemma}
\label{lem:+6W1:middle}
At any time $t\geq 0$, for every two distinct vertices
$s,s'\in S_{1}$ and every path $R_{s,s'}$ in $G$,
we have:
$$
\dist{s,s'}{G}
\leq\widehat d\bracke{s,s'}
\leq\paren{1+\varepsilon'}\cdot
\paren{\weight{R_{s,s'}}+2W_{1}\paren{R_{s,s'}}}
$$
\end{lemma}

\begin{proof}
Fix $B$, $r$ and $s\in S_{1}$.
For the lower bound on the distance, consider a shortest path between
$s$ and $s'$ in $K_{B}^{r}\paren{s}$.
After scaling back, every edge of $G_{B}$ and every
hopset edge weighs at least the distance in $G$
between its endpoints.
If the path uses an auxiliary edge $\paren{s,v}$
of \eqnref{6w1:auxiliary}, it is the first edge of
the path and we have:
\begin{alignat*}{1}
\dist{s,v}{G}
&\leq\textubrace{
    a_{s}\paren{v}
}{\eqnref{6w1:throughS2}}
\leq\textubrace{
    \lambda\cdot\paren{
        \alpha_{r}\cdot c_{s}\paren{v}+2\lambda B
    }
}{\eqnref{6w1:auxiliary}}
\end{alignat*}
Since the remaining edges of the path belong to
$K_{B}^{r}$, by the triangle inequality we get:
\begin{alignat*}{1}
\dist{s,s'}{G}
&\leq\textubrace{
    \lambda\cdot\paren{
        \alpha_{r}\cdot\dist{s,s'}{K_{B}^{r}\paren{s}}
        +2\lambda B
    }
}{Our preceding discussion}\\
&\leq\textubrace{
    \lambda\cdot\paren{
        \alpha_{r}\cdot\level[B,r]{s}{s'}+2\lambda B
    }
}{\lemref{prelim:monotone-es-properties}}
\end{alignat*}
Taking the minimum over all $B$ and $r$ gives
the lower bound.

For the upper bound, recall that we obtained
$K_{B}^{r}\paren{s}$ from $K_{B}^{r}$ by removing
the edges of $G_{B}$ outside $E_{2}$ and adding the
auxiliary edges of \eqnref{6w1:auxiliary}.

Consider the Monotone ES-tree rooted at $s$ in
$K_{B}^{r}$ used in \corref{prelim:decremental-sssp}.
We use this tree only in the proof.
For brevity, denote the level of $v$ in this tree by
$\levelt{s}{v}$ and its level in our tree in
$K_{B}^{r}\paren{s}$ by $\level{s}{v}$.

We claim that at all times, for every $v\in V$:
$$
\level{s}{v}\leq\levelt{s}{v}
$$

By \lemref{prelim:monotone-es-properties}, every
vertex $v$ below the root in the former tree has
a neighbor $a$ in $K_{B}^{r}$ such that:
$$
\levelt{s}{a}+\weight{a,v}{K_{B}^{r}}
\leq\levelt{s}{v}
$$

We first show that $v$ also has a neighbor $b$ in
$K_{B}^{r}\paren{s}$ such that:
\begin{equation}
\label{eqn:6w1:predecessor}
\levelt{s}{b}+\weight{b,v}{K_{B}^{r}\paren{s}}
\leq\levelt{s}{v}
\end{equation}

We distinguish between two cases according to whether
we kept the edge $\paren{a,v}$ attaining the above
bound in $K_{B}^{r}$.

\begin{itemize}

\item[$\bullet$]
\dashuline{\case{A}: We kept $\paren{a,v}$}
\par\nobreak\noindent
We take $b=a$, since
$\weight{a,v}{K_{B}^{r}\paren{s}}
\leq\weight{a,v}{K_{B}^{r}}$.

\item[$\bullet$]
\dashuline{\case{B}: We removed $\paren{a,v}$}
\par\nobreak\noindent
Since we kept all the hopset edges, $\paren{a,v}$
is an edge of $G_{B}$ outside $E_{2}$.
Let $z$ be a closest vertex to $v$ in $S_{2}$.
By the definition of $E_{2}$, we have
$\dist{v,z}{G}\leq\lambda\cdot\weight{a,v}
\leq\lambda B$
(See: \figref{6w1:comparison}).
Going through $v$ to bound $\dist{s,z}{G}$,
we get:
\begin{alignat*}{1}
a_{s}\paren{v}
&\leq\textubrace{
    \lambda\cdot\paren{\dist{s,z}{G}+\dist{z,v}{G}}
}{\eqnref{6w1:throughS2}}
\leq\textubrace{
    \lambda\cdot\paren{
        \dist{s,v}{G}+2\cdot\dist{v,z}{G}
    }
}{Triangle inequality}\\
&\leq\textubrace{
    \lambda\cdot\paren{\dist{s,v}{G}+2\lambda B}
}{$\dist{v,z}{G}\leq\lambda B$}
\leq\textubrace{
    \lambda\cdot\paren{
        \alpha_{r}\cdot\levelt{s}{v}+2\lambda B
    }
}{$\dist{s,v}{G}\leq\dist{s,v}{G_{B}}
\leq\alpha_{r}\cdot\levelt{s}{v}$}
\end{alignat*}

Rearranging and recalling that $\levelt{s}{v}$ is
a positive integer, we get:
$$
\ceil{\frac{a_{s}\paren{v}-2\lambda^{2}B}
{\lambda\cdot\alpha_{r}}}
\leq\levelt{s}{v}
$$
Thus, by \eqnref{6w1:auxiliary},
$c_{s}\paren{v}\leq\levelt{s}{v}$ and we take $b=s$.

\end{itemize}

\begin{figure}[H]
\centering
\begin{tikzpicture}[
  emulator figure=4mm,
  scale=1,
  waves=4
]

\node[sample] (L-s) at (0,0)   {$s$};
\node[vertex] (L-a) at (1.9,0) {$a$};
\node[vertex] (L-v) at (3.6,0) {$v$};

\drawsubroute{L-s.east}{L-a.west}{}

\draw[missing] (L-a) --
  node[lab,above=3pt] {$\notin E_{2}$} (L-v);

\node at (1.8,-.66) {In $K_{B}^{r}$};

\node[sample] (M-s) at (4.9,0)       {$s$};
\node[vertex] (M-v) at (8.5,0)       {$v$};
\node[top sample] (M-z) at (6.7,1.2) {$z$};

\drawsubroute{M-s.34}{M-z.214}{
  node[lab,above left] {$\dist{s,z}{G}$}
}

\drawsubroute{M-z.326}{M-v.146}{
  node[lab,above right] {$\leq\lambda B$}
}

\drawsubroute[pathpart]{M-s.east}{M-v.west}{}

\node at (6.7,-.66) {In $G$};

\node[sample] (R-s) at (9.8,0)  {$s$};
\node[vertex] (R-v) at (13.4,0) {$v$};

\draw[shortcut] (R-s) --
  node[lab,above=3pt] {$c_{s}\paren{v}$} (R-v);

\node at (11.6,-.66) {In $K_{B}^{r}\paren{s}$};

\end{tikzpicture}

\caption{In \case{B}, $\paren{a,v}\notin E_{2}$ implies
$\dist{v,S_{2}}{G}\leq\lambda B$.
The detour through $z\in S_{2}$ bounds the weight
of the dashed auxiliary edge.}
\label{fig:6w1:comparison}
\end{figure}
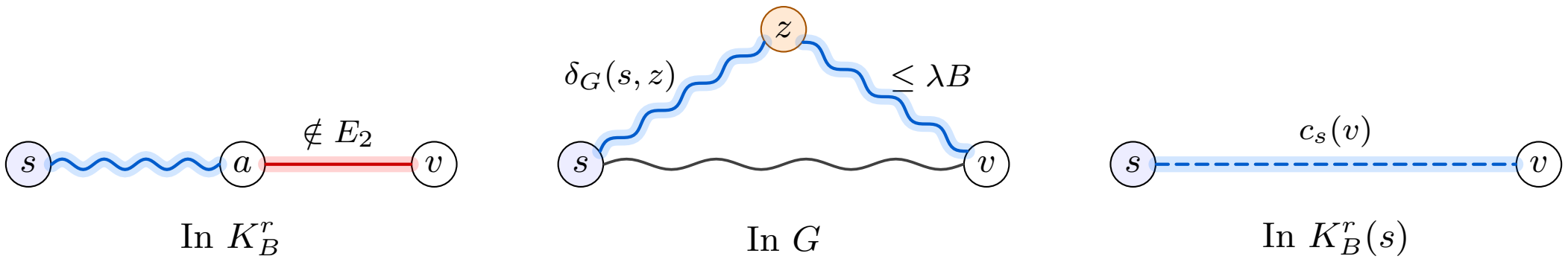

We now prove our claim by induction on the number
of deletions.

At initialization, repeatedly following the edges
of \eqnref{6w1:predecessor} from $v$ leads to $s$,
since the levels $\levelt{s}{\cdot}$ strictly decrease
along these edges.
Summing \eqnref{6w1:predecessor} along the resulting
path gives a path of weight at most $\levelt{s}{v}$
in $K_{B}^{r}\paren{s}$.
Since our tree initially gives exact distances up to
depth $\tau_{r}$, we get
$\level{s}{v}\leq\levelt{s}{v}$.

Suppose that the claim holds prior to the
$t^{\textnormal{th}}$ deletion.
For the remainder of the argument, let
$\levelt{s}{v}$ denote the level of $v$ in the
tree over $K_{B}^{r}$ following this deletion.

Since these levels never decrease, prior to updating
our tree we still have
$\level{s}{v}\leq\levelt{s}{v}$ for every $v\in V$.

Suppose towards a contradiction that $v$ is the first
vertex whose level in our tree increases beyond
$\levelt{s}{v}$.
Let $b$ be the neighbor of $v$ given by
\eqnref{6w1:predecessor} following the deletion.

Since we process all insertions first, the edge
$\paren{b,v}$ was already present at the time of this
increase, with weight at most its weight following
the update.
Moreover, by our choice of $v$, we still had
$\level{s}{b}\leq\levelt{s}{b}$.

Thus, at the time of this increase, the candidate
level of $v$ through $b$ was at most:
\begin{alignat*}{1}
\level{s}{b}+\weight{b,v}{K_{B}^{r}\paren{s}}
&\leq\textubrace{
    \levelt{s}{b}+\weight{b,v}{K_{B}^{r}\paren{s}}
}{Our choice of $v$}
\leq\textubrace{
    \levelt{s}{v}
}{\eqnref{6w1:predecessor}}
\end{alignat*}
By \lemref{prelim:monotone-es-properties}, the level
of $v$ could not have increased beyond
$\levelt{s}{v}$, a contradiction.

It remains to choose $B$.
Let $B$ be the smallest power of $\lambda$ at least
$W_{1}\paren{R_{s,s'}}$.
Then $R_{s,s'}$ is a path in $G_{B}$ and
$B\leq\lambda\cdot W_{1}\paren{R_{s,s'}}$.

Taking the minimum over all scales of $G_{B}$,
we get:
\begin{alignat*}{1}
\widehat d\bracke{s,s'}
&\leq\textubrace{
    \lambda\cdot\paren{
        \lambda\cdot\dist{s,s'}{G_{B}}+2\lambda B
    }
}{Our claim and \corref{prelim:decremental-sssp}}\\
&\leq\textubrace{
    \lambda^{2}\cdot\weight{R_{s,s'}}
    +2\lambda^{3}\cdot W_{1}\paren{R_{s,s'}}
}{$R_{s,s'}\subseteq G_{B}$ and
  $B\leq\lambda\cdot W_{1}\paren{R_{s,s'}}$}\\
&\leq\textubrace{
    \paren{1+\varepsilon'}\cdot
    \paren{\weight{R_{s,s'}}+2W_{1}\paren{R_{s,s'}}}
}{$\lambda^{3}\leq 1+\varepsilon'$}
\end{alignat*}

\end{proof}

We now use \lemref{+6W1:middle} to bound the cost of
the detour between the first and last edges of $P_{u,v}$
outside $E_{1}$. If only one edge is missing, the key
of this edge in the corresponding heap suffices.

\begin{lemma}
\label{lem:+6W1:unbounded:approx}
At any time $t\geq 0$, for every path $P_{u,v}$ in $G$,
the emulator $H$ maintained by \algref{+6W1_unbounded}
satisfies:
$$
\dist{u,v}{G}\leq\dist{u,v}{H}
\leq\paren{\onepluseps}\cdot\weight{P_{u,v}}
+4W_{1}\paren{P_{u,v}}+2W_{2}\paren{P_{u,v}}
$$
\end{lemma}

\begin{proof}
Fix a time $t\geq 0$ and a path $P_{u,v}$ in $G$.
Let $W_{i}=W_{i}\paren{P_{u,v}}$ for $i\in\bracce{1,2}$
and omit $t$ from the notation.
By \corref{prelim:decremental-sssp} and
\lemref{prelim:pivot-changes}, each shortcut from
$S_{2}$ and each pivot edge weighs at least the
distance in $G$ between its endpoints.
The same holds for each heap key by the triangle
inequality and for $\widehat d\bracke{s,s'}$ by
\lemref{+6W1:middle}. Thus,
$\dist{u,v}{G}\leq\dist{u,v}{H}$.

For the upper bound, we distinguish between three
cases according to the number of edges of $P_{u,v}$
outside $E_{1}$:

\begin{itemize}
   \item[$\bullet$]
\dashuline{\case{A}: $\sizeindex{P_{u,v}}{E_{1}}=0$}
\par\nobreak\noindent
We follow $P_{u,v}$ in $H$ at a cost of at most
$\weight{P_{u,v}}$.

\item[$\bullet$]
\dashuline{\case{B}: $\sizeindex{P_{u,v}}{E_{1}}=1$}
\par\nobreak\noindent
Let $\paren{x,y}=\rightabovearrow{P_{u,v}}{E_{1}}$
and let $s=\piv[1]{x}$ and $s'=\piv[1]{y}$.
Both $P_{u,x},P_{y,v}\subseteq E_{1}$.
We follow $P_{u,x}$ to $x$, replace $\paren{x,y}$
by $x\straight s\straight s'\straight y$ and follow
$P_{y,v}$ to $v$ (See: \figref{6w1:heap}, right).
For $s\neq s'$, the key of $\paren{x,y}$ in
$\mathcal{Q}\paren{s,s'}$ bounds the weight of
$\paren{s,s'}$ by
$d\bracke{x,S_{1}}+\weight{x,y}+d\bracke{y,S_{1}}$. Thus, we get:
\begin{alignat*}{1}
\dist{u,v}{H}
&\leq\textubrace{
    \weight{P_{u,x}}+2\cdot d\bracke{x,S_{1}}
    +\weight{x,y}+2\cdot d\bracke{y,S_{1}}
    +\weight{P_{y,v}}
}{Our preceding discussion}\\
&\leq\textubrace{
    \weight{P_{u,v}}
    +4\cdot\paren{1+\varepsilon'}\cdot\weight{x,y}
}{\eqnref{6w1:pivot} and
  $P_{u,v}=P_{u,x}\circ\bracce{\paren{x,y}}\circ P_{y,v}$}\\
&\leq\textubrace{
    \paren{\onepluseps}\cdot\weight{P_{u,v}}+4W_{1}
}{$4\varepsilon'\leq\varepsilon$ and
  $\weight{x,y}\leq W_{1}\leq\weight{P_{u,v}}$}
\end{alignat*} 

\item[$\bullet$]
\dashuline{\case{C}: $\sizeindex{P_{u,v}}{E_{1}}\geq 2$}
\par\nobreak\noindent
Let $\paren{x,y}=\rightabovearrow{P_{u,v}}{E_{1}}$
and $\paren{z,w}=\leftabovearrow{P_{u,v}}{E_{1}}$.
Let $s=\piv[1]{x}$ and $s'=\piv[1]{w}$.
Both $P_{u,x},P_{w,v}\subseteq E_{1}$.

We first bound the total weight of the two pivot edges:
\begin{alignat*}{1}
d\bracke{x,S_{1}}+d\bracke{w,S_{1}}
&\leq\textubrace{
    \paren{1+\varepsilon'}\cdot
    \paren{\weight{x,y}+\weight{z,w}}
}{\eqnref{6w1:pivot}}
\leq\textubrace{
    \paren{1+\varepsilon'}\cdot\paren{W_{1}+W_{2}}
}{$\paren{x,y}\neq\paren{z,w}$}
\end{alignat*}

As in \secref{6w1:bounded}, consider the walk in $G$
obtained by following a shortest path $s\squiggly x$,
then $P_{x,w}$ and then a shortest path $w\squiggly s'$
(See: \figref{6w1:2W2}, left).

Removing cycles gives a path $R_{s,s'}$ such that:
\begin{alignat*}{1}
\weight{R_{s,s'}}
&\leq\textubrace{
    \dist{s,x}{G}+\weight{P_{x,w}}+\dist{w,s'}{G}
}{Our preceding discussion}\\
&\leq\textubrace{
    \weight{P_{x,w}}
    +\paren{1+\varepsilon'}\cdot\paren{W_{1}+W_{2}}
}{Our bound on the two pivot edges}
\end{alignat*}

By \eqnref{6w1:pivot}, each of the two shortest paths
weighs at most $\paren{1+\varepsilon'}\cdot W_{1}$.
Hence:
$$
W_{1}\paren{R_{s,s'}}
\leq\paren{1+\varepsilon'}\cdot W_{1}
$$

We can now bound the weight of the shortcut between
the two pivots:
\begin{alignat*}{1}
\weight{s,s'}{H}
&\leq\textubrace{
    \paren{1+\varepsilon'}\cdot
    \paren{\weight{R_{s,s'}}+2W_{1}\paren{R_{s,s'}}}
}{\lemref{+6W1:middle}}\\
&\leq\textubrace{
    \paren{1+\varepsilon'}^{2}\cdot
    \paren{\weight{P_{x,w}}+3W_{1}+W_{2}}
}{Our preceding discussion}
\end{alignat*}

Lastly, we follow $P_{u,x}$ to $x$, take
$x\straight s\straight s'\straight w$ and follow
$P_{w,v}$ to $v$ (See: \figref{6w1:2W2}, right).
Thus, we get:
\begin{alignat*}{1}
\dist{u,v}{H}
&\leq\textubrace{
    \weight{P_{u,x}}+d\bracke{x,S_{1}}
    +\weight{s,s'}{H}+d\bracke{w,S_{1}}
    +\weight{P_{w,v}}
}{Our preceding discussion}\\
&\leq\textubrace{
    \paren{1+\varepsilon'}^{2}\cdot
    \paren{\weight{P_{u,v}}+4W_{1}+2W_{2}}
}{Our three bounds and
  $P_{u,v}=P_{u,x}\circ P_{x,w}\circ P_{w,v}$}\\
&\leq\textubrace{
    \paren{1+\frac{\varepsilon}{5}}\cdot
    \paren{\weight{P_{u,v}}+4W_{1}+2W_{2}}
}{$\varepsilon'=\frac{\varepsilon}{12}$ and $\varepsilon<1$}\\
&\leq\textubrace{
    \paren{\onepluseps}\cdot\weight{P_{u,v}}
    +4W_{1}+2W_{2}
}{$4W_{1}+2W_{2}\leq 4\cdot\weight{P_{u,v}}$}
\end{alignat*}

\end{itemize}

\end{proof}

We now bound the size of $H$, the number of distinct
edges to ever be present in $H$ and the total update
time of \algref{+6W1_unbounded}.

\showmainresult{+6W1:unbounded}

\begin{proof}
The stretch follows by applying
\lemref{+6W1:unbounded:approx} to a shortest path
$u\squiggly v$ for each pair $u,v\in V$ at the current time. As for the size and the total update time, recall that we sample $S_{1}$ and $S_{2}$ only once. As in
\secref{6w1:bounded}, the expected number of distinct
shortcuts in $S_{1}\times S_{1}$ and $S_{2}\times V$
together is at most:
$$
\expectation{\abs{S_{1}}^{2}}
+n\cdot\expectation{\abs{S_{2}}}
=\onolog{n^{\frac{4}{3}}}
$$

By \lemref{prelim:pivot-changes}, the expected number
of distinct pivot edges to ever be present in $D_{1}$
is $\onolog{\frac{n}{q}}=\onolog{n^{\frac{4}{3}}}$.
For $i\in\bracce{1,2}$, the threshold at $v$ is at most
$\dist{v,S_{i}}{G}$. Thus, as in the proof of
\lemref{prelim:pivot-bounds}, the expected maximum number
of edges kept by $v$ in $E_{i}$ is $\onolog{\frac{1}{q^{i}}}$.

By \lemref{prelim:pivot-changes} and
\obvref{prelim:scaled-trees}, each threshold is
nondecreasing and changes $\onolog{1}$ times.
An edge can enter $E_{i}$ only when a threshold increases
and remains there until it is deleted from $G$.
Including the initial edges and summing over all $v\in V$,
the expected number of updates to $E_{i}$ is
$\onolog{\frac{n}{q^{i}}}$.
For $i=1$, this gives $\onolog{n^{\frac{4}{3}}}$,
completing both size bounds.

For the total update time, we sort the incident edges
of each vertex by weight. As the thresholds increase,
we scan each list once for $E_{1}$ and once for $E_{2}$.
Given the estimates, this takes $\onolog{m+n}$ total time.

Since $\expectation{\abs{S_{2}}}=n^{\frac{1}{3}}$,
by \thmref{prelim:decremental-hopset} and
\corref{prelim:decremental-sssp} with $k'=3$ and
$\rho=\frac{1}{3}$, maintaining $F_{\mathrm{hop}}^{G}$
and the SSASPs from all $z\in S_{2}$ takes
$\onolog{\paren{m+n^{\frac{8}{7}}}\cdot n^{\frac{1}{3}}}
=\onolog{n^{\frac{7}{3}}}$ expected total update time.

For each $v\in V$, we keep each $z\in S_{2}$ in a heap
with key $d\bracke{z,v}$. The vertex attaining the minimum
is $\piv[2]{v}$. By \obvref{prelim:scaled-trees}, each key
changes $\onolog{1}$ times. Thus, maintaining these heaps
and $D_{2}$ takes $\onolog{n\cdot\expectation{\abs{S_{2}}}}
=\onolog{n^{\frac{4}{3}}}$ expected total update time.

By \lemref{prelim:pivot-changes}, maintaining the pivots
in $S_{1}$ and their estimates takes an additional
$\onolog{\frac{m}{q}+n^{2}}$ expected total update time.
Whenever $\piv[1]{v}$ or $d\bracke{v,S_{1}}$ changes,
we update the entries of the surviving edges incident
to $v$ in the heaps $\mathcal{Q}\paren{s,s'}$.
Since we expect $\onolog{\frac{1}{q}}$ such changes
per vertex, summing the initial degrees gives
$\onolog{\frac{m}{q}}=\onolog{n^{\frac{7}{3}}}$
expected total update time for all these heaps.

Each heap $\mathcal{Q}_{2}\paren{s,v}$ contains one
entry $d\bracke{s,z}+d\bracke{z,v}$ for each $z\in S_{2}$.
By \obvref{prelim:scaled-trees}, each entry changes
$\onolog{1}$ times.
Since we sample each vertex of $S_{1}$ into $S_{2}$
with probability $q$, the expected total update time
for these heaps is:
$$
\onolog{n\cdot\expectation{\abs{S_{1}}\cdot\abs{S_{2}}}}
=\onolog{nq\cdot\expectation{\abs{S_{1}}^{2}}}
=\onolog{n^{2}}
$$

It remains to bound the total update time of the
Monotone ES-trees rooted at the vertices of $S_{1}$.
Recall that for each power $B=\lambda^{j}$, we maintain
a hopset on the subgraph $G_{B}$ consisting of the edges
of $G$ of weight at most $B$.
We first bound the total update time for one such graph
$G_{B}$ and then sum over all $j$.
All roots in $S_{1}$ share $F_{\mathrm{hop}}^{G_{B}}$.
By \thmref{prelim:decremental-hopset}, maintaining this
hopset takes $\onolog{n^{\frac{7}{3}}}$ expected total
update time.

For each scale $r$, we count the updates to the three
types of edges in $K_{B}^{r}\paren{s}$ over all
$s\in S_{1}$, including the initial edges:

\begin{itemize}

\item[$\bullet$]
\dashuline{Edges of $E_{2}$}
\par\nobreak\noindent
As shown above,
the expected number of updates to $E_{2}$ is
$\onolog{\frac{n}{q^{2}}}=\onolog{n^{\frac{5}{3}}}$.
Each update affects at most $\abs{S_{1}}$ trees.
Since $\abs{S_{1}}=\bigo{n^{\frac{2}{3}}}$ w.h.p.
and each edge enters and leaves $E_{2}$ at most once,
we get $\onolog{n^{\frac{7}{3}}}$ expected updates
over all roots.

\item[$\bullet$]
\dashuline{Edges of $F_{\mathrm{hop}}^{G_{B}}$}
\par\nobreak\noindent
By \obvref{prelim:scaled-trees}, the expected number of
updates to $F_{\mathrm{hop}}^{G_{B}}$ is
$\onolog{n^{\frac{8}{7}}}$.
Even counting each update for all $n$ possible roots
gives only $\onolog{n^{\frac{15}{7}}}$ expected updates.

\item[$\bullet$]
\dashuline{Auxiliary edges of \eqnref{6w1:auxiliary}}
\par\nobreak\noindent
The weight $c_{s}\paren{v}$ changes only when
$a_{s}\paren{v}$ changes.
Each SSASP estimate changes $\onolog{1}$ times by
\obvref{prelim:scaled-trees}. For the remaining pairs,
we bounded the expected number of heap updates by
$\onolog{n^{2}}$ above.
Thus, we get $\onolog{n^{2}}$ expected updates over
all roots.

\end{itemize}

Since both the number of scales and the depth $\tau_{r}$
at each scale are polylogarithmic, by
\lemref{prelim:monotone-es-update-time}, maintaining all
the Monotone ES-trees for $G_{B}$ takes
$\onolog{n^{\frac{7}{3}}}$ expected total update time.

Each level $\level[B,r]{s}{s'}$ changes at most
$\tau_{r}+1$ times. Upon each change, we update the
corresponding candidate for $\widehat d\bracke{s,s'}$.
As in \secref{6w1:bounded}, we update the weight of
each affected edge in $H$ in logarithmic time.

Lastly, since $\frac{1}{\lambda-1}\leq\log^{O\paren{1}}n$,
summing over the $1+\ceil{\log_{\lambda}W_{\max}}$
powers of $\lambda$ gives
$\onolog{n^{\frac{7}{3}}\cdot\log W_{\max}}$
expected total update time.

\end{proof}

\subsection{$\paren{\onepluseps,4W_{1}}$-Emulator}
\label{6w1:direct}

In \secref{6w1:bounded}, we obtained additive stretch
$4W_{1}$ at initialization and $4W_{1}+2W_{2}$ following
each deletion. Recall that in \case{C} of the proof of
\lemref{+6W1:bounded-approx}, the two pivot detours contributed
at most $2W_{1}+2W_{2}$ to the additive stretch, whereas
using $\level{s}{s'}$ to bound $\weight{s,s'}{H}$ contributed
an additional $2W_{1}$.

Since $2W_{1}+2W_{2}\leq 4W_{1}$, it suffices to avoid
the additional $2W_{1}$ in the bound on $\weight{s,s'}{H}$.
We therefore ponder:
\emph{can we maintain an additive stretch of $4W_{1}$ following
each deletion, without increasing the expected size of $H$?}

For bounded depth, similarly to \secref{2w1:bounded}, we maintain
an ES-tree rooted at each $s\in S_{1}$ over the entire
edge set $E$. As we show below, a depth of $3\tau$
suffices to obtain the exact distances between the pivots.

For unbounded depth, we reach $S_{1}$ from each end
of the missing subpath by a single edge of $G$ and
approximate the distance between the two sampled vertices.

\begin{remark}
\label{rem:+6W1:sparse}
Let $G=\paren{V,E,\weight}$ be a weighted undirected graph
undergoing edge deletions and let $\tau\geq 1$ be a depth
parameter. We maintain a $+4W_{1}$-emulator up to depth
$\tau$ in $\onolog{\tau mn^{\frac{2}{3}}}$ expected total
update time. For unbounded depth and
$\varepsilon\in\paren{0,1}$ with
$\frac{1}{\varepsilon}\leq\log^{O\paren{1}}n$, we maintain a
$\paren{\onepluseps,4W_{1}}$-emulator in
$\onolog{mn^{\frac{2}{3}+o\paren{1}}\cdot\log W_{\max}}$ expected total update time.
Both emulators have expected size $\onolog{n^{\frac{4}{3}}}$.
\end{remark}

\begin{proof}
As in \secref{6w1:bounded}, we sample each vertex of $V$
independently into $S_{1}$ with probability $q=n^{-\frac{1}{3}}$.

\medskip
\noindent\quad\textbf{Bounded depth.}
We keep $E_{1}=E_{S_{1}}^{\tau}$, the pivot edges in $D_{1}$
and the shortcuts in $S_{1}\times S_{1}$.
For each $s\in S_{1}$, we maintain an ES-tree rooted at $s$
in $G$ up to depth $3\tau$. These trees give us the exact
weights of both the pivot edges and the shortcuts within
this depth. Thus, we can omit $S_{2}$ and the heaps
$\mathcal{Q}\paren{s,s'}$ of \algref{+6W1_bounded}.

Fix any time $t\geq 0$ and a path $P_{u,v}$ in $G$ with
$\weight{P_{u,v}}\leq\tau$. If
$\sizeindex{P_{u,v}}{E_{1}}=0$, we simply follow
$P_{u,v}$ in $H$.
Otherwise, let $\paren{x,y}=\rightabovearrow{P_{u,v}}{E_{1}}$,
$\paren{z,w}=\leftabovearrow{P_{u,v}}{E_{1}}$,
$s=\piv[1]{x}$ and $s'=\piv[1]{w}$.
Going through $x$ and $w$ to bound $\dist{s,s'}{G}$, we get:
\begin{alignat*}{1}
\dist{s,s'}{G}
&\leq \textubrace{
    \dist{s,x}{G}+\weight{P_{x,w}}+\dist{w,s'}{G}
}{Triangle inequality}\\
&\leq \textubrace{
    \weight{x,y}+\weight{P_{x,w}}+\weight{z,w}
}{\lemref{prelim:hierarchy-induced-edges}}
\leq \textubrace{
    3\tau
}{$\weight{P_{u,v}}\leq\tau$}
\end{alignat*}

If $\paren{x,y}\neq\paren{z,w}$, both edges belong to
$P_{x,w}$, so $\weight{x,y}+\weight{z,w}\leq\weight{P_{x,w}}$.
In this case, a depth of $2\tau$ suffices
(See: \figref{6w1:2W2}). However, if
$\paren{x,y}=\paren{z,w}$, we count the same edge three
times in the upper bound, and the distance between the two
pivots may indeed be $3\tau$ (See: \figref{6w1:one-missing}).

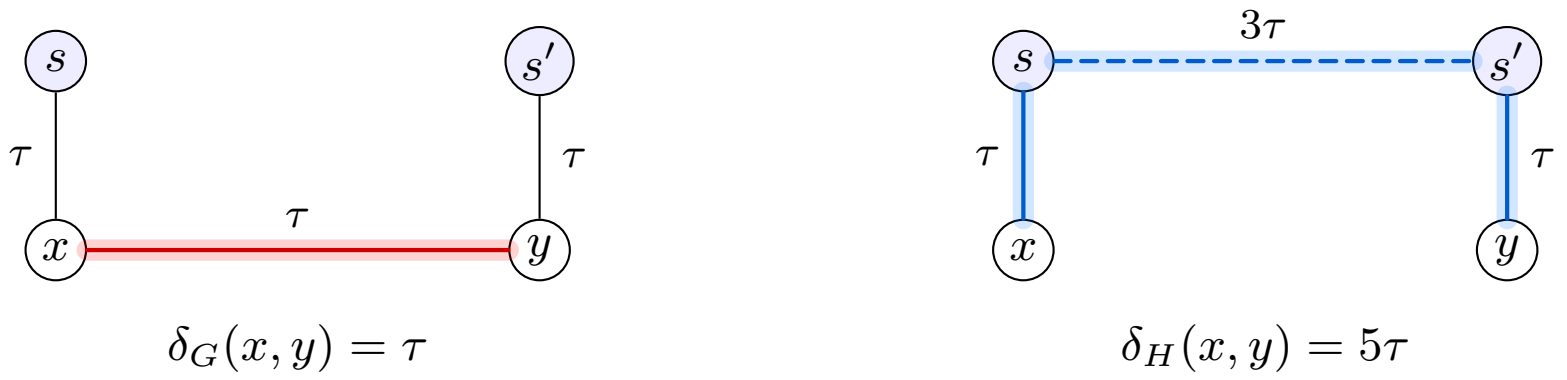
\begin{figure}[H]
\centering
\begin{tikzpicture}[
  emulator figure=4mm,
  scale=1
]

\foreach \p/\dx in {L/0,R/6.4}{
  \begin{scope}[xshift=\dx cm]
    \node[vertex] (\p-x) at (0,0)      {$x$};
    \node[vertex] (\p-y) at (3.2,0)    {$y$};
    \node[sample] (\p-s) at (0,1.25)   {$s$};
    \node[sample] (\p-t) at (3.2,1.25) {$s'$};
  \end{scope}
}

\draw (L-x) --
  node[lab,left=3pt] {$\tau$} (L-s);

\draw (L-y) --
  node[lab,right=3pt] {$\tau$} (L-t);

\draw[missing] (L-x) --
  node[lab,above=3pt] {$\tau$} (L-y);

\node at (1.6,-.65) {$\dist{x,y}{G}=\tau$};

\draw[route] (R-x) --
  node[lab,left=3pt] {$\tau$} (R-s);

\draw[route] (R-y) --
  node[lab,right=3pt] {$\tau$} (R-t);

\draw[shortcut] (R-s) --
  node[lab,above=3pt] {$3\tau$} (R-t);

\node at (8,-.65) {$\dist{x,y}{H}=5\tau$};

\end{tikzpicture}

\caption{Let $S_{1}=\bracce{s,s'}$. The edge $\paren{x,y}$ (red)
lies outside $E_{1}$ and the shortcut $\paren{s,s'}$ (dashed)
has weight $3\tau$.}
\label{fig:6w1:one-missing}
\end{figure}

In either case, we follow $P_{u,x}$ to $x$, take
$x\straight s\straight s'\straight w$ and follow $P_{w,v}$
to $v$. 
Since the ES-tree rooted at $s$ gives us $\dist{s,s'}{G}$
exactly, we get:
\begin{alignat*}{1}
\dist{u,v}{H}
&\leq \textubrace{
    \weight{P_{u,v}}+2\cdot\dist{x,s}{G}
    +2\cdot\dist{w,s'}{G}
}{Our preceding discussion}\\
&\leq \textubrace{
    \weight{P_{u,v}}+2\cdot\paren{\weight{x,y}+\weight{z,w}}
}{\lemref{prelim:hierarchy-induced-edges}}
\leq \textubrace{
    \weight{P_{u,v}}+4W_{1}\paren{P_{u,v}}
}{$\weight{x,y},\weight{z,w}\leq W_{1}$}
\end{alignat*}
When $\paren{x,y}\neq\paren{z,w}$, we obtain the stronger
additive stretch of $2W_{1}\paren{P_{u,v}}+2W_{2}\paren{P_{u,v}}$.

As in the proof of \thmref{+6W1:bounded}, both $E_{1}$ and
$S_{1}\times S_{1}$ have expected size $\onolog{n^{\frac{4}{3}}}$.
Since $\abs{D_{1}}\leq n$, the expected size of $H$ is
$\onolog{n^{\frac{4}{3}}}$.

For the time bounds, we may assume that $m\geq n$, as otherwise
$G$ itself suffices.
By \lemref{prelim:hierarchy-induced-edges}, maintaining
$E_{1}$ takes $\onolog{\tau m+\tau n^{\frac{4}{3}}}$
expected total update time.
As in \secref{2w1:bounded}, we maintain the pivots using
the ES-trees, each of which takes $\onolog{\tau m}$ total
update time.
Since $\expectation{\abs{S_{1}}}=n^{\frac{2}{3}}$, the expected
total update time is $\onolog{\tau mn^{\frac{2}{3}}}$.

\medskip
\noindent\quad\textbf{Unbounded depth.}
For bounded depth, we used the exact distances
$\dist{x,s}{G}$, $\dist{s,s'}{G}$ and $\dist{s',w}{G}$.
For unbounded depth, we would like to approximate only
$\dist{s,s'}{G}$. To this end, we reach $S_{1}$ from each
of $x$ and $w$ by a single edge of $G$. Here, $s$ and $s'$
need not be the pivots of $x$ and $w$.

We order the edges of $G$ by nondecreasing weight, breaking
ties independently of $S_{1}$. At each vertex $x\in V$, we
list its incident edges in this order.
We keep all surviving edges up to and including the first
edge $\paren{x,s}$ with $s\in S_{1}$. If $x$ has no surviving
neighbor in $S_{1}$, we keep all its incident edges.
Let $E'_{1}$ be the union of the edges kept by all vertices.

In \figref{6w1:direct-shortcut}, $x$ initially keeps
$\paren{x,a}$ and $\paren{x,s}$. Upon deleting $\paren{x,s}$,
$s'$ becomes the first sampled neighbor of $x$. Thus, $x$
also keeps $\paren{x,b}$, although $b\notin S_{1}$.

\begin{figure}[H]
\centering
\begin{tikzpicture}[
  emulator figure=4mm,
  scale=1,
  arrow scale=1
]

\foreach \p/\dx in {L/0,R/7.4}{
  \begin{scope}[xshift=\dx cm]

    \node[vertex] (\p-x) at (0,0) {$x$};
    \node[vertex] (\p-a) at (-2.20,.85) {$a$};
    \node[sample,double] (\p-s) at (-1.20,1.70) {$s$};
    \node[vertex] (\p-b) at (0,2) {$b$};
    \node[sample,double] (\p-t) at (1.20,1.70) {$s'$};
    \node[vertex] (\p-c) at (2.20,.85) {$c$};

    \draw[route] (\p-x) --
      node[lab,pos=.58,below=3pt] {$2$} (\p-a);

    \draw (\p-x) --
      node[lab,pos=.58,below=3pt] {$12$} (\p-c);

  \end{scope}
}

\draw[route] (L-x) --
  node[lab,pos=.63,left=2pt] {$4$} (L-s);

\draw (L-x) --
  node[lab,pos=.58,right=2pt] {$6$} (L-b);

\draw (L-x) --
  node[lab,pos=.63,right=2pt] {$9$} (L-t);

\deletionarrow{3.7}{.85}{x,s}

\draw[route] (R-x) --
  node[lab,pos=.58,right=2pt] {$6$} (R-b);

\draw[route] (R-x) --
  node[lab,pos=.63,right=2pt] {$9$} (R-t);

\end{tikzpicture}

\caption{The neighbors of $x$ appear from left to right in
increasing order of edge weight. The sampled neighbors are
circled twice. Upon deleting $\paren{x,s}$, $x$ keeps all
surviving edges through $\paren{x,s'}$ (blue).}
\label{fig:6w1:direct-shortcut}
\end{figure}
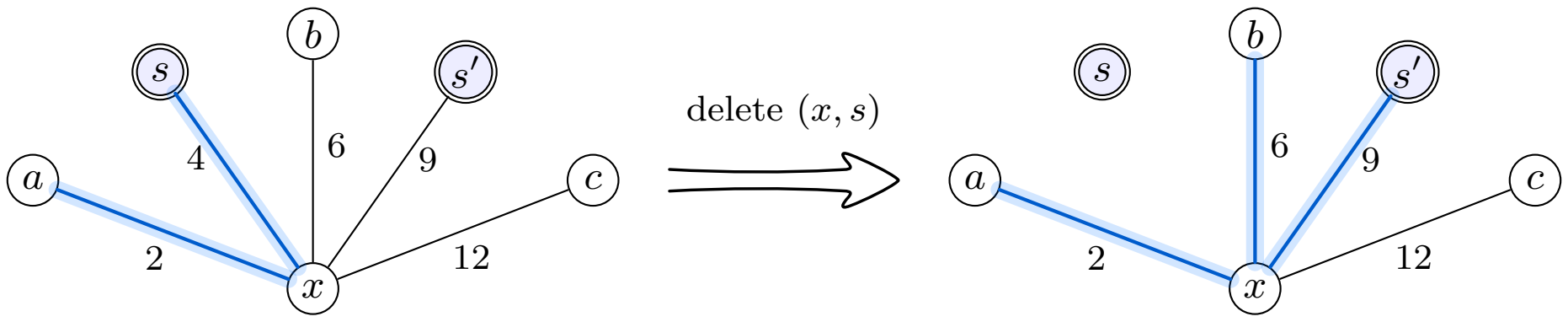

From each $s\in S_{1}$, we run the decremental SSASP
algorithm of Henzinger, Krinninger and
Nanongkai~\cite[Theorem~6.3]{HenKriNan2018} in $G$ with
accuracy $\frac{\varepsilon}{3}$.
We include in $H$ the edges of $E'_{1}$ with their weights
in $G$ and the shortcuts in $S_{1}\times S_{1}$ with the
estimates obtained by these SSASPs.
As before, for each pair we take the minimum of its
available weights.

Fix any time $t\geq 0$ and a path $P_{u,v}$ in $G$.
If $\sizeindex{P_{u,v}}{E'_{1}}=0$, we simply follow
$P_{u,v}$ in $H$.
Otherwise, let $\paren{x,y}=\rightabovearrow{P_{u,v}}{E'_{1}}$
and $\paren{z,w}=\leftabovearrow{P_{u,v}}{E'_{1}}$.
Since $x$ did not keep $\paren{x,y}$, its first sampled
neighbor $s$ precedes $y$ in its list. Thus,
$\paren{x,s}\in E'_{1}$ and $\weight{x,s}\leq\weight{x,y}$.
Similarly, $w$ has a sampled neighbor $s'$ with
$\paren{w,s'}\in E'_{1}$ and $\weight{w,s'}\leq\weight{z,w}$.

As in the bounded depth case, we get:
\begin{alignat*}{1}
\dist{s,s'}{G}
&\leq \textubrace{
    \weight{x,s}+\weight{P_{x,w}}+\weight{w,s'}
}{Triangle inequality}
\leq \textubrace{
    3\cdot\weight{P_{u,v}}
}{$\weight{x,s}\leq\weight{x,y}$ and $\weight{w,s'}\leq\weight{z,w}$}
\end{alignat*}
Thus, approximating $\dist{s,s'}{G}$ increases the weight
of the detour by at most
$\frac{\varepsilon}{3}\cdot\dist{s,s'}{G}
\leq\varepsilon\cdot\weight{P_{u,v}}$.

Following the same route as in the bounded depth case, we get:
\begin{alignat*}{1}
\dist{u,v}{H}
&\leq \textubrace{
    \weight{P_{u,v}}+2\cdot\weight{x,s}
    +2\cdot\weight{w,s'}+\varepsilon\cdot\weight{P_{u,v}}
}{Our preceding discussion}\\
&\leq \textubrace{
    \paren{\onepluseps}\cdot\weight{P_{u,v}}
    +2\cdot\paren{\weight{x,y}+\weight{z,w}}
}{$\weight{x,s}\leq\weight{x,y}$ and $\weight{w,s'}\leq\weight{z,w}$}\\
&\leq \textubrace{
    \paren{\onepluseps}\cdot\weight{P_{u,v}}
    +4W_{1}\paren{P_{u,v}}
}{$\weight{x,y},\weight{z,w}\leq W_{1}$}
\end{alignat*}

In both constructions, every edge of $H$ weighs at least
the distance in $G$ between its endpoints. Thus,
$\dist{u,v}{G}\leq\dist{u,v}{H}$.
Applying the respective upper bounds to a shortest path
$u\squiggly v$ gives both stretch guarantees.

At any fixed time, the edge in position $j$ in the list of
surviving edges at $x$ is kept by $x$ if and only if none
of the first $j-1$ neighbors belongs to $S_{1}$.
Since the deletion sequence is independent of $S_{1}$,
the expected number of edges kept by $x$ is at most:
$$
\sum_{j=1}^{\infty}\paren{1-q}^{j-1}
=\frac{1}{q}=n^{\frac{1}{3}}
$$
Including the shortcuts in $S_{1}\times S_{1}$, the expected
size of $H$ is at most:
$$
\frac{n}{q}+\expectation{\abs{S_{1}}^{2}}
=\onolog{n^{\frac{4}{3}}}
$$

Observe that over all updates, all $m$ edges may appear
in $E'_{1}$. Indeed, suppose we delete the edges in the
order used to construct the lists. Immediately before
each deletion, the edge to be deleted is first in the
lists of both its endpoints.

Each vertex scans its ordered list at most once, so sorting
and maintaining all the lists takes $\onolog{m}$ total time.
Whenever an estimate between two sampled vertices changes,
we update the weight of the corresponding shortcut in $H$.

By~\cite[Theorem~6.3]{HenKriNan2018}, for general
$\varepsilon\in\paren{0,1}$, the expected total update time
per source is:
$$
\bigo{m^{1+O\paren{
    \frac{\log^{\frac{5}{4}}\paren{\frac{3\log n}{\varepsilon}}}
         {\log^{\frac{1}{4}}n}}}
    \cdot\log W_{\max}+n}
$$
For 
$\frac{1}{\varepsilon}\leq\log^{O\paren{1}}n$, this gives
$\onolog{m^{1+o\paren{1}}\cdot\log W_{\max}}$ per source.
Since $\expectation{\abs{S_{1}}}=n^{\frac{2}{3}}$, the expected
total update time is $\onolog{mn^{\frac{2}{3}+o\paren{1}}\cdot \log W_{\max}}$.
\end{proof}

For $m=\onolog{n^{\frac{5}{3}}}$, the expected total update
time of our $\paren{\onepluseps,4W_{1}}$-emulator is
$\onolog{n^{\frac{7}{3}+o\paren{1}}\cdot\log W_{\max}}$. For denser graphs, we
can improve the total update time at the cost of an
additional $2W_{2}$ in the additive stretch, as we show
in \secref{6w1:unbounded}.

\section{$\paren{3+\varepsilon,4W_{1}}$-Emulators}
\label{(3,6W1)}

We give two decremental $\paren{3+\varepsilon,4W_{1}}$-emulators
of expected size $\onolog{n^{\frac{5}{4}}}$.
We first consider bounded depth $\tau$, for which we obtain
a $\paren{3,4W_{1}}$-emulator in
$\onolog{\tau\paren{m+n}n^{\frac{1}{4}}}$ expected total
update time.

In \secref{3_6w1:unbounded}, we extend this construction to
unbounded depth, proving \thmref{(3,6W1):unbounded}.
In \secref{3_6w1:direct}, we give a simpler construction
for sparse graphs, taking
$\onolog{\paren{m+n}n^{\frac{1}{2}}}$ expected total update
time for fixed $\varepsilon$.

\subsection{Bounded Depth}
\label{3_6w1:bounded}

As in \secref{6w1:bounded}, we would like to replace the
subpath between the first and last missing edges by a
detour through the pivots of its endpoints.

We sample $S_{1},S_{2}$ and $S_{3}$ as in \secref{defs}
with $q=n^{-\frac{1}{4}}$.
Since $\expectation{\abs{S_{1}}}=n^{\frac{3}{4}}$,
keeping $S_{1}\times S_{1}$ as in \secref{6w1:bounded}
would already take $\Theta\paren{n^{\frac{3}{2}}}$ edges
in expectation. Both $S_{1}\times S_{2}$ and
$S_{3}\times V$, however, have expected size
$\bigo{n^{\frac{5}{4}}}$.

Suppose we reach $s\in S_{1}$ and wish to return to our
path at $v$.
\emph{When can we afford to go through $\piv[2]{v}$?}
If $\dist{v,S_{2}}{G}\leq\dist{v,s}{G}$, then going
through $\piv[2]{v}$ costs us at most
$2\cdot\dist{v,S_{2}}{G}\leq2\cdot\dist{v,s}{G}$
in addition to $\dist{v,s}{G}$.
Otherwise, $s\in\ball{v}{1}{2}$ and we keep
$\paren{s,v}$. We use the same argument for
$S_{2}$ and $S_{3}$.
For $i\in\bracce{1,2}$, let:
$$
\bunch{v}{i}=
\bracce{a\in\ball{v}{i}{i+1}\midline
\dist{v,a}{G}\leq4\tau}
$$
Let $\bunch{v}{3}$ consist of the vertices of $S_{3}$
at distance at most $4\tau$ from $v$.
We maintain the first two bunches by
\lemref{prelim:ln-bounded-cluster-maintenance}
and the third by maintaining an ES-tree rooted at each
$z\in S_{3}$ in $G$ up to depth $4\tau$. 

Let:

$$
F'=\bracce{\paren{v,a}\midline v\in V,\,
a\in\bunch{v}{1}\cup\bunch{v}{2}\cup\bunch{v}{3}}
$$
For each $\paren{u,v}\in F'$, we set
$d\bracke{u,v}=\dist{u,v}{G}$.

The edges of $F'$ already include the pivot edges up to
depth $4\tau$. We first choose $\piv[3]{v}$ to be a closest
vertex to $v$ in $\bunch{v}{3}$.
For $i=2,1$, a closest vertex in $S_{i}$ either belongs to
$\bunch{v}{i}$ or is matched by $\piv[i+1]{v}$.
Thus, we minimize over
$\bunch{v}{i}\cup\bracce{\piv[i+1]{v}}$,
breaking ties as in \secref{defs}.
We write $d\bracke{v,S_{i}}=\dist{v,S_{i}}{G}$.

\begin{algorithm}[H]
\small
\setstretch{1.05}
\DontPrintSemicolon

\caption{Decremental $\paren{3,4W_{1}}$-emulator up to depth $\tau$}
\label{alg:(3,6W1)_bounded}

\KwIn{A weighted undirected graph $G=\paren{V,E,\weight}$
and a depth parameter $\tau$.}

\KwOut{A decremental $\paren{3,4W_{1}}$-emulator
$H=\paren{V,F,\weight_{H}}$ up to depth $\tau$.}

\medskip

Initialize $d\bracke{u,v}\leftarrow\weight{u,v}$
for $\paren{u,v}\in E$ and $\infty$ otherwise

Set $S_{0}\leftarrow V$, $S_{4}\leftarrow\varnothing$
and $q\leftarrow n^{-\frac{1}{4}}$

\For{$i\leftarrow1$ \KwTo $3$}{
  $S_{i}\leftarrow\operatorname{sample}\paren{S_{i-1},q}$
}

Maintain $E_{1}\leftarrow E_{S_{1}}^{\tau}$

\ForEach{$z\in S_{3}$}{
  Maintain an ES-tree rooted at $z$ in $G$ up to depth
  $4\tau$ and update $d$ and $\bunch{v}{3}$ accordingly
}

\ForEach{$i\in\bracce{1,2}$}{
  Maintain $\bunch{v}{i}$ for each $v\in V$ by
  \lemref{prelim:ln-bounded-cluster-maintenance}
  up to depth $4\tau$ and update $d$ accordingly
}

\ForEach{$v\in V$}{
  $\piv[3]{v}\leftarrow
  \argmin\limits_{z\in\bunch{v}{3}}d\bracke{z,v}$,
  $d\bracke{v,S_{3}}\leftarrow d\bracke{v,\piv[3]{v}}$,
  breaking ties as in \secref{defs}

  \ForEach{$i\in\bracce{2,1}$ in decreasing order}{
    Maintain $\piv[i]{v}$ minimizing $d\bracke{v,a}$ over
    $a\in\bunch{v}{i}\cup\bracce{\piv[i+1]{v}}$,
    breaking ties as in \secref{defs}

    $d\bracke{v,S_{i}}\leftarrow d\bracke{v,\piv[i]{v}}$
  }
}

Maintain $F'\leftarrow
\bracce{\paren{v,a}\midline v\in V,\,
a\in\bunch{v}{1}\cup\bunch{v}{2}\cup\bunch{v}{3}}$

\ForEach{$\paren{x,y}\in E$ in both orientations
with both pivots within depth $4\tau$}{
  $s\leftarrow\piv[1]{x}$, $r\leftarrow\piv[2]{y}$

  Keep $\paren{x,y}$ in $\mathcal{Q}\paren{s,r}$ with  the key
  $d\bracke{x,S_{1}}+\weight{x,y}+d\bracke{y,S_{2}}$
}

Set $F\leftarrow E_{1}\cup F'\cup
\bracce{\paren{s,r}\in S_{1}\times S_{2}
\midline\mathcal{Q}\paren{s,r}\neq\varnothing}$

\ForEach{$\paren{u,v}\in F$}{

  $\weight{u,v}{H}\leftarrow
    \mincases[1.5pt]{
      \minrow{\paren{u,v}\in E}
             {\weight{u,v}}
      \minrow{\paren{u,v}\in F'}
             {d\bracke{u,v}}
      \minrow{\mathcal{Q}\paren{u,v}\neq\varnothing}
             {\min\mathcal{Q}\paren{u,v}}
    }$
}

\Return $H=\paren{V,F,\weight_{H}}$

\end{algorithm}

We include $E_{1}=E_{S_{1}}^{\tau}$ with the weights in $G$.
To handle a single missing edge, we adapt the heaps of
\secref{6w1:bounded}. We keep a single heap for each
unordered pair $\paren{s,r}$ with $s\in S_{1}$ and
$r\in S_{2}$. For each  edge $\paren{x,y}\in E$, let $s=\piv[1]{x}$ and $r=\piv[2]{y}$.
When both pivots are within depth $4\tau$, we keep
$\paren{x,y}$ in $\mathcal{Q}\paren{s,r}$ with the   key:
$$
d\bracke{x,S_{1}}+\weight{x,y}+d\bracke{y,S_{2}}
$$
Each  heap supplies a shortcut of weight equal
to its minimum key. As before, we take the minimum
available weight for each pair.

In \secref{6w1:bounded}, when at least two edges were
missing, we maintained an auxiliary Monotone ES-tree
to estimate the distance between the two pivots.
Here, allowing a multiplicative stretch of $3$, we can
instead try to return to the original path at a vertex
near the middle of the missing subpath.

\begin{lemma}
\label{lem:(3,6W1):bounded-approx}
At any time $t\geq0$, for every path $P_{u,v}$ in $G$
with $\weight{P_{u,v}}\leq\tau$, we have:
$$
\dist{u,v}{G}\leq\dist{u,v}{H}
\leq3\cdot\weight{P_{u,v}}+4W_{1}\paren{P_{u,v}}
$$
\end{lemma}

\begin{proof}
Each edge of $F'$ has its exact weight and each heap key
is the weight of a walk in $G$.
Thus, $\dist{u,v}{G}\leq\dist{u,v}{H}$.
Now, fix a time $t\geq0$ and a path $P_{u,v}$ of weight at most
$\tau$. For brevity, let $W_{1}=W_{1}\paren{P_{u,v}}$
and omit $t$ from the notation. We consider our regular three possible cases:

\begin{itemize}

\item[$\bullet$]
\dashuline{\case{A}: $\sizeindex{P_{u,v}}{E_{1}}=0$}
\par\nobreak\noindent
We follow $P_{u,v}$ in $H$ at a cost of at most
$\weight{P_{u,v}}$.

\item[$\bullet$]
\dashuline{\case{B}: $\sizeindex{P_{u,v}}{E_{1}}=1$}
\par\nobreak\noindent
Let $\paren{x,y}=\rightabovearrow{P_{u,v}}{E_{1}}$
and $s=\piv[1]{x}$.
By \lemref{prelim:hierarchy-induced-edges},
$\dist{x,s}{G}\leq\weight{x,y}$.
Hence, $\dist{y,s}{G}\leq2\cdot\weight{x,y}$.

If $s\in\bunch{y}{1}$, we replace $\paren{x,y}$
by $x\straight s\straight y$ at a cost of at most
$3\cdot\weight{x,y}$.
Otherwise, $r=\piv[2]{y}$ is at least as close to $y$
as $s$ is (See: \figref{36w1_detour}).

\begin{figure}[H]
\centering
\begin{tikzpicture}[
  emulator figure=4mm,
  scale=1,
  waves=4,
  arrow scale=1
]

\foreach \p/\dx in {L/0,R/6}{
  \begin{scope}[xshift=\dx cm]

    \node[vertex] (\p-x) at (0,0) {$x$};
    \node[vertex] (\p-y) at (3.7,0) {$y$};

    \node[top sample] (\p-r) at (4.1,1.73) {$r$};

    \draw[missing] (\p-x) -- (\p-y);

  \end{scope}
}

\path[bunch] (1.9,1.25) ellipse (1.08 and .55);
\path[bunch] (8.45,1.25) ellipse (.54 and .55);

\foreach \p/\dx in {L/0,R/6}{
  \begin{scope}[xshift=\dx cm]

    \node[sample] (\p-s) at (1.25,1.25) {$s$};
    \node[sample] (\p-t) at (2.45,1.25) {$t$};

    \draw[plain shortcut,gray] (\p-t) -- (\p-y);

    \draw[shortcut] (\p-x) -- (\p-s);

  \end{scope}
}

\draw[plain shortcut,gray] (L-y) -- (L-r);

\draw[shortcut] (L-s) -- (L-y);

\draw[shortcut] (R-s) to[upper] (R-r);

\draw[shortcut] (R-r) -- (R-y);

\node at (1.85,-.62) {$s\in\bunch{y}{1}$};

\node at (7.85,-.62) {$s\notin\bunch{y}{1}$};

\end{tikzpicture}

\caption{The shaded region is $\bunch{y}{1}$, with
$t=\piv[1]{y}$. When $s=\piv[1]{x}$ lies outside it,
we reach $y$ through $r=\piv[2]{y}$.}
\label{fig:36w1_detour}
\end{figure}
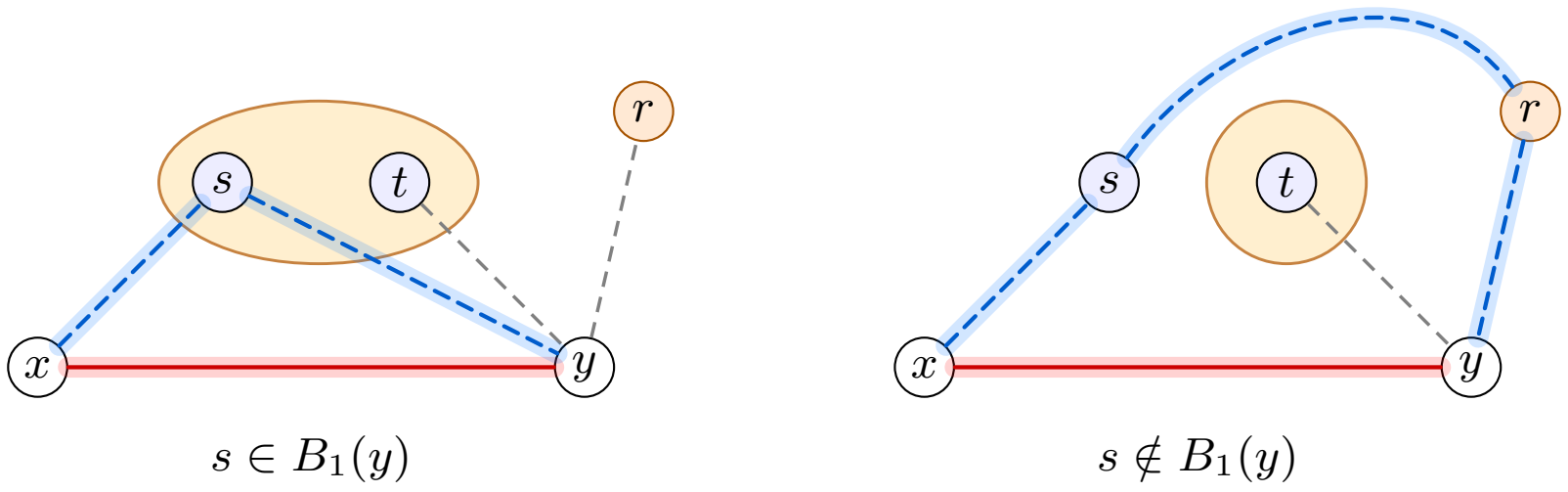

We take $x\straight s\straight r\straight y$
(See: \figref{36w1:heap-route}).
The key of $\paren{x,y}$ in $\mathcal{Q}\paren{s,r}$
bounds $\weight{s,r}{H}$ by
$\dist{x,s}{G}+\weight{x,y}+\dist{y,r}{G}$.
Hence:
\begin{alignat*}{1}
\dist{x,y}{H}
&\leq\textubrace{
    \weight{x,y}+2\cdot\dist{x,s}{G}
    +2\cdot\dist{y,r}{G}
}{Our preceding discussion}
\leq\textubrace{
    7\cdot\weight{x,y}
}{$\dist{x,s}{G}\leq\weight{x,y}$ and
  $\dist{y,r}{G}\leq2\cdot\weight{x,y}$}
\end{alignat*}

Since $7\cdot\weight{x,y}\leq3\cdot\weight{x,y}+4W_{1}$,
following $P_{u,x}$ and $P_{y,v}$ gives the desired bound.

\begin{figure}[H]
\centering
\begin{tikzpicture}[
  emulator figure=4mm,
  scale=1,
  waves=4,
  arrow scale=1
]

\foreach \p/\dx in {L/0,R/6}{
  \begin{scope}[xshift=\dx cm]

    \node[vertex] (\p-x) at (0,0) {$x$};
    \node[vertex] (\p-y) at (2.85,0) {$y$};

    \node[sample] (\p-s) at (0,1.4) {$s$};
    \node[top sample] (\p-r) at (2.85,1.4) {$r$};

    \draw[missing] (\p-x) -- (\p-y);

  \end{scope}
}

\drawsubroute[pathpart]{L-x.north}{L-s.south}{
  node[lab,left=3pt] {$d\bracke{x,S_{1}}$}
}

\drawsubroute[pathpart]{L-y.north}{L-r.south}{
  node[lab,right=3pt] {$d\bracke{y,S_{2}}$}
}

\node[lab] at (1.425,-.32) {$\weight{x,y}$};

\node[vertex] (u) at (4.55,0) {$u$};
\node[vertex] (v) at (10.3,0) {$v$};

\drawsubroute{u.east}{R-x.west}{
  node[lab,below=3pt] {$P_{u,x}$}
}

\drawsubroute{R-y.east}{v.west}{
  node[lab,below=3pt] {$P_{y,v}$}
}

\draw[shortcut] (R-x) -- (R-s);

\draw[shortcut] (R-s) --
  node[lab,above=3pt] {$\leq\min\mathcal{Q}\paren{s,r}$}
  (R-r);

\draw[shortcut] (R-r) -- (R-y);

\node at (1.425,-.84) {Key in $\mathcal{Q}\paren{s,r}$};

\node at (7.425,-.84) {Route in $H$};

\end{tikzpicture}

\caption{The edge $\paren{x,y}$ supplies a key for
$s=\piv[1]{x}$ and $r=\piv[2]{y}$.
The minimum key bounds $\weight{s,r}{H}$.}
\label{fig:36w1:heap-route}
\end{figure}
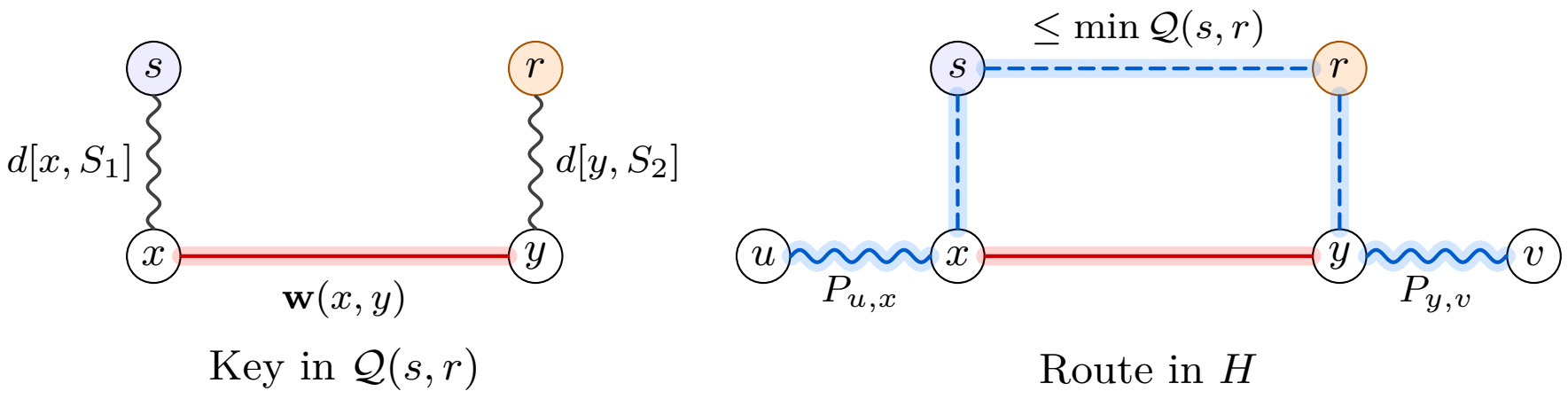

\item[$\bullet$]
\dashuline{\case{C}: $\sizeindex{P_{u,v}}{E_{1}}\geq2$}
\par\nobreak\noindent
Let $\paren{x,y}=\rightabovearrow{P_{u,v}}{E_{1}}$,
$\paren{z,w}=\leftabovearrow{P_{u,v}}{E_{1}}$
and let $s=\piv[1]{x}$ and $s'=\piv[1]{w}$.
By \lemref{prelim:hierarchy-induced-edges},
$\dist{x,s}{G}\leq\weight{x,y}$ and
$\dist{w,s'}{G}\leq\weight{z,w}$.
Since $P_{u,x},P_{w,v}\subseteq E_{1}$, it suffices
to replace $P_{x,w}$.
Let $L=\weight{P_{x,w}}$ and let $c$ be a vertex closest
to the weighted midpoint of $P_{x,w}$ along the path.

The midpoint lies on an edge of weight at most $W_{1}$,
so $c$ is within $\frac{W_{1}}{2}$ of it.
Thus, both $P_{x,c}$ and $P_{c,w}$ weigh at most
$M=\frac{L+W_{1}}{2}$.
We first try to reach $c$ from both $s$ and $s'$.
If this fails, we use the missing bunch edge at $c$
to bound the distance from $c$ to $S_{2}$
(See: \figref{36w1:middle-routes}).

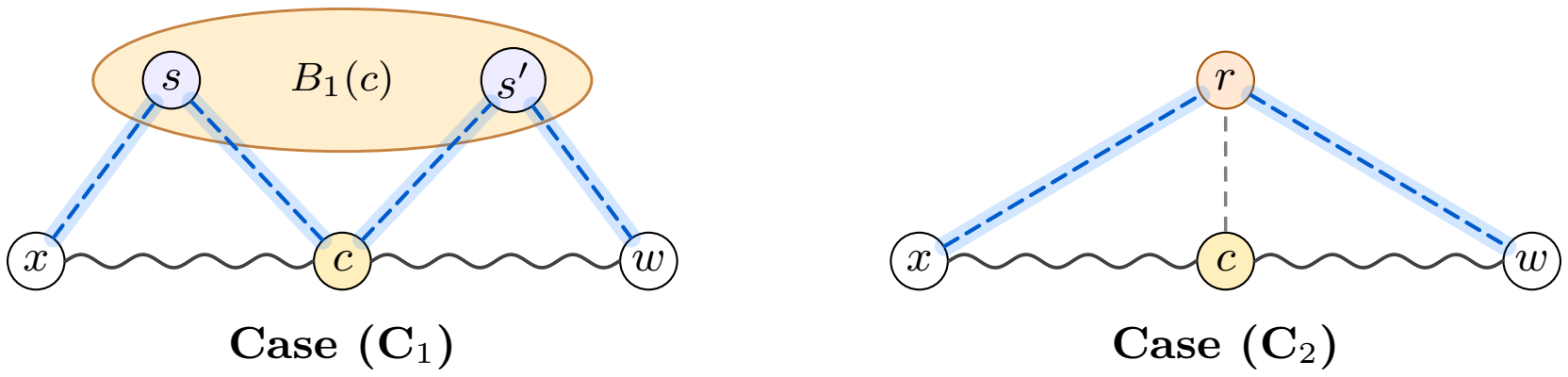
\begin{figure}[H]
\centering
\begin{tikzpicture}[
  emulator figure=4mm,
  scale=1,
  waves=4,
  arrow scale=1
]

\foreach \panel/\dx in {L/0,R/6.2}{
  \begin{scope}[xshift=\dx cm]

    \node[vertex] (\panel-x) at (0,0) {$x$};
    \node[marked] (\panel-c) at (2.15,0) {$c$};
    \node[vertex] (\panel-w) at (4.3,0) {$w$};

    \drawsubroute[pathpart]
      {\panel-x.east}{\panel-c.west}{}

    \drawsubroute[pathpart]
      {\panel-c.east}{\panel-w.west}{}

  \end{scope}
}

\path[bunch] (2.15,1.27) ellipse (1.75 and .5);

\node[sample] (s) at (.95,1.27) {$s$};
\node[sample] (t) at (3.35,1.27) {$s'$};

\node[lab] at (2.15,1.27) {$\bunch{c}{1}$};

\draw[shortcut] (L-x) -- (s);

\draw[shortcut] (s) -- (L-c);

\draw[shortcut] (L-c) -- (t);

\draw[shortcut] (t) -- (L-w);

\node[top sample] (r) at (8.35,1.27) {$r$};

\draw[plain shortcut,gray] (R-c) -- (r);

\draw[shortcut] (R-x) -- (r);

\draw[shortcut] (r) -- (R-w);

\node at (2.15,-.6) {\case{C}{1}};

\node at (8.35,-.6) {\case{C}{2}};

\end{tikzpicture}

\caption{On the left, both pivots lie in $\bunch{c}{1}$.
On the right, $r=\piv[2]{c}$ belongs to both
$\bunch{x}{2}$ and $\bunch{w}{2}$.}
\label{fig:36w1:middle-routes}
\end{figure}

\begin{itemize}

\item[$\bullet$]
\dashuline{\case{C}{1}: $s,s'\in\bunch{c}{1}$}
\par\nobreak\noindent
We take $x\straight s\straight c\straight s'\straight w$.
Going through $x$ to bound $\dist{s,c}{G}$ and through
$w$ to bound $\dist{c,s'}{G}$, we get:
\begin{alignat*}{1}
\dist{x,w}{H}
&\leq\textubrace{
    L+2\cdot\dist{x,s}{G}+2\cdot\dist{w,s'}{G}
}{Triangle inequality}\\
&\leq\textubrace{
    L+2\cdot\paren{\weight{x,y}+\weight{z,w}}
}{\lemref{prelim:hierarchy-induced-edges}}
\leq\textubrace{
    3L
}{$\paren{x,y}\neq\paren{z,w}$}
\end{alignat*}

\end{itemize}

In the remaining two cases, at least one of $s,s'$
is missing from $\bunch{c}{1}$.
Both are within distance $M+W_{1}\leq2\tau$ of $c$.
Hence, for $r=\piv[2]{c}$, we have:
$$
\dist{c,r}{G}\leq M+W_{1}
$$

\begin{itemize}

\item[$\bullet$]
\dashuline{\case{C}{2}: $r\in\bunch{x}{2}\cap\bunch{w}{2}$}
\par\nobreak\noindent
We take $x\straight r\straight w$ and get:
\begin{alignat*}{1}
\dist{x,w}{H}
&\leq\textubrace{
    L+2\cdot\dist{c,r}{G}
}{Triangle inequality}
\leq\textubrace{
    2L+3W_{1}
}{$\dist{c,r}{G}\leq M+W_{1}$}
\end{alignat*}

\item[$\bullet$]
\dashuline{\case{C}{3}: $r\notin\bunch{x}{2}\cap\bunch{w}{2}$}
\par\nobreak\noindent
Assume w.l.o.g. that $r\notin\bunch{x}{2}$,
as otherwise we replace the roles of $u$ and $v$.

Since $\dist{x,r}{G}\leq M+\dist{c,r}{G}\leq3\tau$,
for $b=\piv[3]{x}$ we get:
\begin{alignat*}{1}
\dist{x,b}{G}
&\leq\textubrace{
    \dist{x,r}{G}
}{$r\notin\bunch{x}{2}$}
\leq\textubrace{
    M+\dist{c,r}{G}
}{Triangle inequality}
\leq\textubrace{
    L+2W_{1}
}{$\dist{c,r}{G}\leq M+W_{1}$}
\end{alignat*}

We take $x\straight b\straight w$
(See: \figref{36w1:weighted-midpoint}).
Since $\dist{b,w}{G}\leq\dist{b,x}{G}+L\leq4\tau$,
the ES-tree rooted at $b$ supplies both shortcuts.
Thus:
\begin{alignat*}{1}
\dist{x,w}{H}
&\leq\textubrace{
    L+2\cdot\dist{x,b}{G}
}{Triangle inequality}
\leq\textubrace{
    3L+4W_{1}
}{$\dist{x,b}{G}\leq L+2W_{1}$}
\end{alignat*}

\end{itemize}

Following $P_{u,x}$ and $P_{w,v}$ completes the proof.

\end{itemize}
\end{proof}

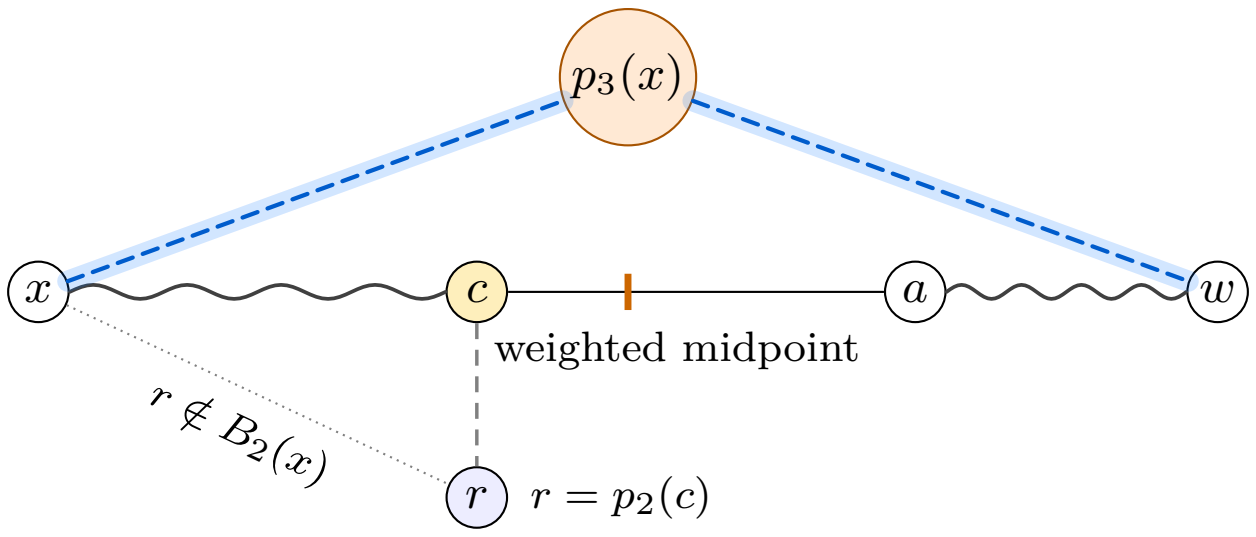
\begin{figure}[H]
\centering
\begin{tikzpicture}[
  emulator figure=4mm,
  scale=1,
  waves=4,
  arrow scale=1
]

\node[vertex] (x) at (0,0) {$x$};
\node[marked] (c) at (2.9,0) {$c$};
\node[vertex] (a) at (5.8,0) {$a$};
\node[vertex] (w) at (7.8,0) {$w$};

\drawsubroute[pathpart]{x.east}{c.west}{}

\draw (c) -- (a);

\drawsubroute[pathpart]{a.east}{w.west}{}

\draw[orange!80!black,line width=1.3pt]
  (3.9,.12) -- (3.9,-.12);

\node[lab] at (4.1,-.39) { $\,\,\,$ weighted midpoint};

\node[top sample] (z) at (3.9,1.42) {$\piv[3]{x}$};

\draw[shortcut] (x) -- (z);

\draw[shortcut] (z) -- (w);

\node[sample] (r) at (2.9,-1.36) {$r$};

\draw[plain shortcut,gray] (c) -- (r);

\node[lab,right=3pt] at (r.east) {$r=\piv[2]{c}$};

\draw[gray,densely dotted] (x) --
  node[lab,sloped,below=3pt,text=black]
  {$r\notin\bunch{x}{2}$} (r);

\end{tikzpicture}

\caption{The vertex $c$ is nearest to the weighted midpoint
of $P_{x,w}$. Since $r\notin\bunch{x}{2}$, we go through
$\piv[3]{x}$.}
\label{fig:36w1:weighted-midpoint}
\end{figure}

Recall that in \secref{6w1:bounded}, our bound on the weight
of $\paren{s,s'}$ included an additional $2W_{1}$ following
a deletion. Here, in \case{C}, we did not even use
$\paren{s,s'}$.
\emph{Could we have done the same in \secref{6w1:bounded}
and obtained a $+4W_{1}$-emulator?}

\begin{figure}[H]
\centering
\begin{tikzpicture}[
  emulator figure=4mm,
  scale=1,
  waves=4,
  arrow scale=1
]

\foreach \name/\i/\style/\letter in {
  x/0/vertex/x,
  y/1/sample/y,
  a/2/vertex/,
  b/3/vertex/,
  c/4/marked/c,
  d/5/vertex/,
  e/6/vertex/,
  z/7/sample/z,
  w/8/vertex/w
}{
  \node[\style] (\name) at (1.15*\i,0) {$\letter$};
}

\foreach \a/\b in {x/y,y/a,a/b,b/c,c/d,d/e,e/z,z/w}{
  \draw (\a) -- node[lab,below=2pt] {$1$} (\b);
}

\node[top sample] (r) at (4.6,1.8) {$r$};

\draw (c) -- node[lab,right=2pt] {$3$} (r);

\draw[shortcut] (x) --
  node[changed,above=3pt] {$7$} (r);

\draw[shortcut] (r) --
  node[changed,above=3pt] {$7$} (w);

\end{tikzpicture}

\caption{The detour through $r=\piv[2]{c}$ costs $14$,
whereas $\dist{x,w}{G}+4W_{1}=12$.}
\label{fig:36w1:midpoint-detour}
\end{figure}
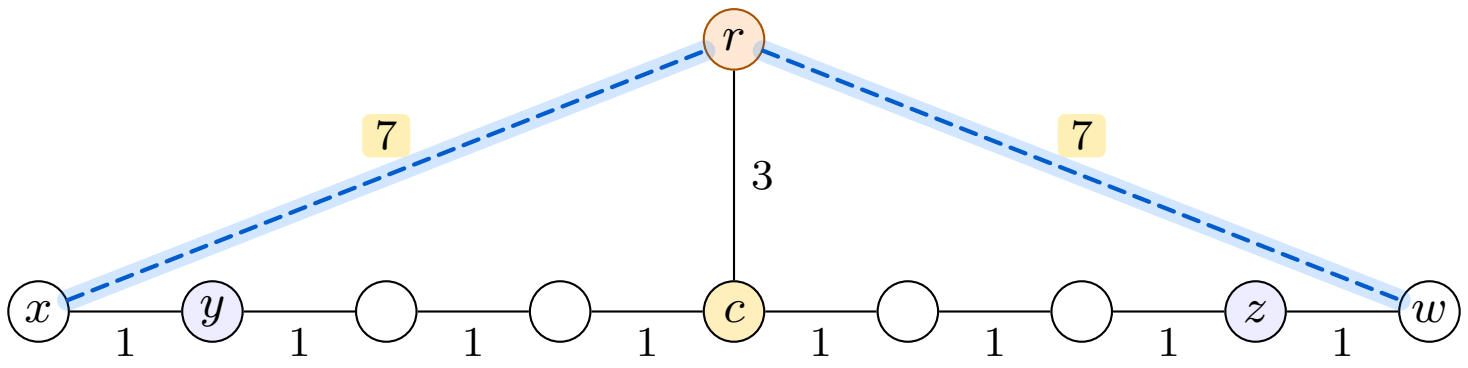

Consider the graph in \figref{36w1:midpoint-detour},
where $S_{1}=\bracce{y,z,r}$ and $S_{2}=\bracce{r}$.
Since $y,z$ and $r$ are all at distance $3$ from $c$,
neither $y$ nor $z$ belongs to $\ball{c}{1}{2}$.
Going through $r$ as in \case{C}{2} costs $7+7=14$.
Since $W_{1}=W_{2}=1$, this is precisely
$\dist{x,w}{G}+4W_{1}+2W_{2}$, whereas we would
like to pay at most $\dist{x,w}{G}+4W_{1}=12$.

In \secref{6w1:direct}, we obtained additive stretch
$4W_{1}$ by maintaining distances from every $s\in S_{1}$
over $E$, at the cost of a larger total update time for
dense graphs. Here, allowing a multiplicative stretch of
$3$ lets us take even the detour of \case{C}{3} and
still obtain the desired additive stretch of $4W_{1}$.

We now bound the expected size of $H$, the expected number
of distinct edges to ever be present in $H$ and the expected
total update time of \algref{(3,6W1)_bounded}.

\begin{theorem}
\label{thm:(3,6W1):bounded}
Let $G=\paren{V,E,\weight}$ be a weighted undirected graph
undergoing edge deletions and let $\tau\geq1$ be a depth
parameter. \algref{(3,6W1)_bounded} maintains a
$\paren{3,4W_{1}}$-emulator up to depth $\tau$ of expected
size $\onolog{n^{\frac{5}{4}}}$ in
$\onolog{\tau\paren{m+n}n^{\frac{1}{4}}}$ expected total
update time. Over all updates, the expected number of
distinct edges to ever be present in $H$ is
$\onolog{\tau n^{\frac{5}{4}}}$.
\end{theorem}

\begin{proof}
The stretch follows by applying
\lemref{(3,6W1):bounded-approx} to a shortest path
$u\squiggly v$ of weight at most $\tau$.
As for the size and the total update time, recall that 
we sample $S_{1},S_{2}$ and $S_{3}$ only once.
The heaps contribute at most
$\expectation{\abs{S_{1}}\cdot\abs{S_{2}}}
=q\cdot\expectation{\abs{S_{1}}^{2}}
=\onolog{n^{\frac{5}{4}}}$
distinct pairs in expectation.

For each $v$, the expected size of each of its first two
bunches is at most $\frac{1}{q}$ and
$\expectation{\abs{S_{3}}}=\frac{1}{q}$.
Thus, $\expectation{\abs{F'}}=\bigo{\frac{n}{q}}$.
By \lemref{prelim:hierarchy-induced-edges}, the same holds
for $E_{1}$. This gives the expected size of $H$.

Fix $v$, $i\in\bracce{1,2}$ and an integer $a\leq4\tau$.
Consider the vertices of $S_{i}$ within distance $a$ of $v$.
This set can only shrink.
A vertex at distance $a$ can belong to $\bunch{v}{i}$
only once the set contains no vertex of $S_{i+1}$.

In reverse order of departure from this set, the remaining
vertices precede the first sampled vertex.
Their expected number is at most $\frac{1}{q}$, since
the deletion sequence is independent of the sampling.
Each such vertex contributes at most one interval at
distance $a$.

Summing over $a$ gives $\onolog{\frac{\tau}{q}}$
expected changes at $v$, including weight changes.
The same holds for $\bunch{v}{3}$ since each distance
changes at most $4\tau+1$ times within the maintained depth.
Together with \lemref{prelim:hierarchy-induced-edges},
this gives the claimed bound on distinct edges.

For the total update time, by
\lemref{prelim:ln-bounded-cluster-maintenance},
maintaining the first two bunches takes
$\onolog{\frac{\tau\paren{m+n}}{q}}$
expected total update time.
The ES-trees from $S_{3}$ and the maintenance of $E_{1}$
fit the same bound.

We store only the current entries of $d$, with default
value $\infty$. Each change to a bunch entry takes
logarithmic time in the heaps at $v$.
Whenever a pivot or its distance changes, we update the
keys of the edges incident to $v$. Upon deleting an edge,
we remove its entries from the corresponding heaps.

Since there are $\onolog{\frac{\tau}{q}}$ expected changes
per vertex, summing the initial degrees gives
$\onolog{\frac{\tau m}{q}}$ expected total time for
maintaining the heaps $\mathcal{Q}\paren{s,r}$.
Hence, the expected total update time is
$\onolog{\tau\paren{m+n}n^{\frac{1}{4}}}$.

\end{proof}

\subsection{Unbounded Depth}
\label{3_6w1:unbounded}

Recall why we considered the bunch of $c$ in \case{C}
of \lemref{(3,6W1):bounded-approx}.
Either we could reach $c$ from both pivots, or a missing
bunch edge gave us a bound on the distance from $c$ to
$\piv[2]{c}$.
For unbounded depth, we need both guarantees for each
of the two approximate bunches.

We keep the hierarchy of \secref{3_6w1:bounded} with
$q=n^{-\frac{1}{4}}$.
Set $\eta=\frac{\varepsilon}{128}$ and $\lambda=1+\eta$.
We maintain a single hopset $F_{\mathrm{hop}}^{G}$
independently of the samples by
\thmref{prelim:decremental-hopset} with $k'=4$,
$\rho=\frac{1}{4}$ and accuracy $\frac{\eta}{3}$.

The SSASPs from $S_{3}$ and both applications of
\lemref{prelim:ln-approx-cluster-maintenance} share this
hopset and use accuracy $\eta$. For the latter, we take
$X=S_{i}$, $Y=S_{i+1}$ and $\theta=q$ for
$i\in\bracce{1,2}$.

Following each deletion, we use the final estimates and
bunches of that update, starting at $S_{3}$ and proceeding
to $S_{1}$.
We round the SSASP estimates up to powers of $\lambda$,
leaving zero unchanged.
For each $v$, their minimum gives $d\bracke{v,S_{3}}$
and a minimizer gives $\piv[3]{v}$, breaking ties as in
\secref{defs}.

To bound the number of distinct edges, we allow a vertex
to enter $\bunch{v}{i}$ only when the estimate for
$S_{i+1}$ increases, as in \lemref{prelim:pivot-changes}.

Rounding the estimates from $S_{3}$ gives a factor of
$\lambda^{2}$. Each subsequent sampling step costs us
another factor of $\lambda$.
Thus, to keep only vertices of the exact bunch, for
$i=2,1$ we set:
$$
R_{i}\paren{v}=
\frac{d\bracke{v,S_{i+1}}}{\lambda^{4-i}}
$$

At the beginning of each interval during which
$R_{i}\paren{v}$ remains unchanged, we keep in
$\bunch{v}{i}$ all vertices reported at $v$ with estimate
smaller than $R_{i}\paren{v}$.
We remove a vertex when it leaves the reported bunch or
its estimate reaches $R_{i}\paren{v}$.
We add no vertices until $R_{i}\paren{v}$ increases.

For each remaining vertex, we round its largest estimate
since the beginning of the interval up to a power of
$\lambda$. We keep these vertices in a heap with their
rounded weights as keys.
We also keep $\piv[i+1]{v}$ in the heap with key
$d\bracke{v,S_{i+1}}$.

We choose $\piv[i]{v}$ to attain the minimum, breaking
ties as in \secref{defs}, and set $d\bracke{v,S_{i}}$
to the running maximum of this minimum.

\begin{lemma}
\label{lem:36w1:pivots}
At any time, for each $v\in V$ and
$i\in\bracce{1,2,3}$, we have:
$$
\dist{v,\piv[i]{v}}{G}
\leq d\bracke{v,S_{i}}
\leq\lambda^{5-i}\cdot\dist{v,S_{i}}{G}
$$
For $i\in\bracce{1,2}$,
$\bunch{v}{i}\subseteq\ball{v}{i}{i+1}$.
Moreover, for every $a\in S_{i}\setminus\bunch{v}{i}$,
we have:
$$
d\bracke{v,S_{i+1}}
\leq\lambda^{5-i}\cdot\dist{v,a}{G}
$$
\end{lemma}

\begin{proof}
Every rounded weight lies between the current distance
and $\lambda^{2}$ times this distance, since distances
in $G$ can only increase.
This proves the pivot bound for $i=3$.

Suppose the pivot bound holds for $i+1$.
Then $R_{i}\paren{v}\leq\dist{v,S_{i+1}}{G}$, so every
vertex we keep belongs to the exact bunch.

Suppose that $\lambda\cdot\dist{v,a}{G}<R_{i}\paren{v}$.
Since $\dist{v,a}{G}$ can only increase, this inequality
held throughout the current interval up to the present
time. By \lemref{prelim:ln-approx-cluster-maintenance},
$a$ was reported with estimate below $R_{i}\paren{v}$
throughout this interval.

Thus, for $a\in S_{i}\setminus\bunch{v}{i}$, we get:
\begin{alignat*}{1}
d\bracke{v,S_{i+1}}
&=\textubrace{
    \lambda^{4-i}\cdot R_{i}\paren{v}
}{Definition of $R_{i}\paren{v}$}
\leq\textubrace{
    \lambda^{5-i}\cdot\dist{v,a}{G}
}{Our preceding discussion}
\end{alignat*}

Now take a closest vertex $a$ to $v$ in $S_{i}$.
If $a\in\bunch{v}{i}$, its rounded weight is at most
$\lambda^{2}\cdot\dist{v,S_{i}}{G}$.
Otherwise, the key of $\piv[i+1]{v}$ is at most
$\lambda^{5-i}\cdot\dist{v,S_{i}}{G}$.

In either case, the minimum key is at most
$\lambda^{5-i}\cdot\dist{v,S_{i}}{G}$.
The same holds for its running maximum since
$\dist{v,S_{i}}{G}$ never decreases.
Lastly, the current key of $\piv[i]{v}$ is at least
$\dist{v,\piv[i]{v}}{G}$, giving the lower bound.
\end{proof}

\begin{figure}[H]
\centering
\begin{tikzpicture}[
  emulator figure=4mm,
  scale=1,
  waves=4,
  arrow scale=1
]

\path[bunch] (6.6,0) ellipse (.5 and .43);

\foreach \p/\dx in {L/0,R/6.6}{
  \begin{scope}[xshift=\dx cm]

    \node[sample] (\p-b) at (0,0) {$b$};
    \node[vertex] (\p-v) at (1.65,0) {$v$};

    \node[top sample] (\p-a) at (3.3,.83) {$a$};
    \node[top sample] (\p-z) at (3.3,-.83) {$z$};

    \draw (\p-v) --
      node[lab,above=2pt] {$6$} (\p-z);

    \draw (\p-a) --
      node[lab,right=2pt] {$5$} (\p-z);

  \end{scope}
}

\draw (L-b) --
  node[lab,above=2pt] {$4$} (L-v);

\draw[missing] (L-v) --
  node[lab,above=2pt] {$2$} (L-a);

\deletionarrow{4.95}{0}{v,a}

\draw[route] (R-b) --
  node[lab,above=2pt] {$4$} (R-v);

\node at (1.65,-1.43) {$R_{2}\paren{v}<4$};

\node at (8.25,-1.43) {$R_{2}\paren{v}>5$};

\end{tikzpicture}

\caption{Let $S_{3}=\bracce{a,z}$ and
$S_{2}=S_{3}\cup\bracce{b}$.
Deleting $\paren{v,a}$ raises $\dist{v,S_{3}}{G}$
from $2$ to $6$. Vertex $b$ enters $\bunch{v}{2}$
at distance $4$.}
\label{fig:36w1:radius}
\end{figure}
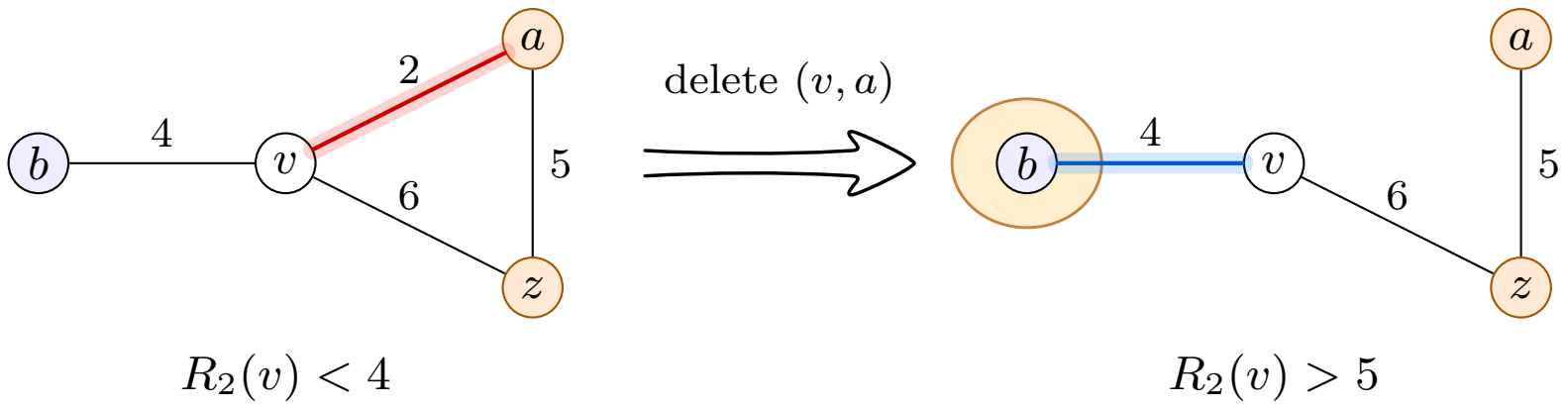

In \figref{36w1:radius}, $b$ enters $\bunch{v}{2}$
although its distance from $v$ remains unchanged.

As in \secref{pivots}, we keep the edges of weight
strictly below $\frac{d\bracke{v,S_{1}}}{\lambda^{4}}$
at $v$ to form $E_{1}$.
Thus, for every $\paren{x,y}\in E\setminus E_{1}$,
we have:
\begin{equation}
\label{eqn:36w1:missing}
\mmax{d\bracke{x,S_{1}},d\bracke{y,S_{1}}}
\leq\lambda^{4}\cdot\weight{x,y}
\end{equation}

We keep the rounded weights of all bunch edges and
all shortcuts from $S_{3}$ and maintain the same heaps
$\mathcal{Q}\paren{s,r}$ as in \secref{3_6w1:bounded}.

Here $\bunch{v}{3}=S_{3}$. As before, $F'$ contains
every pivot edge. Its rounded weight is at most
$d\bracke{v,S_{i}}$ for the pivot $\piv[i]{v}$,
even when this pivot comes from the next sampled set.

For each $\paren{u,v}\in F'$, let $d\bracke{u,v}$ be
the minimum of its current rounded weights.
We retain the individual keys in the heaps used to
choose the pivots.

\begin{algorithm}[!htbp]
\small
\setstretch{1.05}
\DontPrintSemicolon

\caption{Decremental $\paren{3+\varepsilon,4W_{1}}$-emulator
for unbounded depth}
\label{alg:(3,6W1)_unbounded}

\KwIn{A weighted undirected graph $G=\paren{V,E,\weight}$
and an error parameter $\varepsilon\in\paren{0,1}$.}

\KwOut{A decremental $\paren{3+\varepsilon,4W_{1}}$-emulator
$H=\paren{V,F,\weight_{H}}$.}

\medskip

Initialize $d\bracke{u,v}\leftarrow\weight{u,v}$
for $\paren{u,v}\in E$ and $\infty$ otherwise

Set $S_{0}\leftarrow V$, $S_{4}\leftarrow\varnothing$
and $q\leftarrow n^{-\frac{1}{4}}$

Set $\eta\leftarrow\frac{\varepsilon}{128}$
and $\lambda\leftarrow1+\eta$

\For{$i\leftarrow1$ \KwTo $3$}{
  $S_{i}\leftarrow\operatorname{sample}\paren{S_{i-1},q}$
}

Maintain $F_{\mathrm{hop}}^{G}$ independently of the samples
by \thmref{prelim:decremental-hopset} with $k'=4$,
$\rho=\frac{1}{4}$ and accuracy $\frac{\eta}{3}$

\ForEach{$z\in S_{3}$}{
  Maintain a decremental $\lambda$-SSASP from $z$ in $G$
  by \corref{prelim:decremental-sssp}

  Round each estimate up to a power of $\lambda$
  and update $d$ accordingly
}

\ForEach{$v\in V$}{
  $\piv[3]{v}\leftarrow
  \argmin\limits_{z\in S_{3}}d\bracke{z,v}$,
  $d\bracke{v,S_{3}}\leftarrow d\bracke{v,\piv[3]{v}}$,
  breaking ties as in \secref{defs}
}

\ForEach{$i\in\bracce{2,1}$ in decreasing order}{
  Maintain the reported bunches by
  \lemref{prelim:ln-approx-cluster-maintenance}
  with $X=S_{i}$, $Y=S_{i+1}$, $\theta=q$
  and accuracy $\eta$

  \ForEach{$v\in V$}{
    Maintain $R_{i}\paren{v}\leftarrow
    \frac{d\bracke{v,S_{i+1}}}{\lambda^{4-i}}$

    Initially and at each increase of $R_{i}\paren{v}$,
    keep in $\bunch{v}{i}$ the reported vertices
    with estimate below $R_{i}\paren{v}$

    Remove $a$ from $\bunch{v}{i}$ when it leaves the
    reported bunch or its estimate reaches $R_{i}\paren{v}$

    For each $a\in\bunch{v}{i}$, round its largest estimate
    in this interval up to a power of $\lambda$

    Keep each $a\in\bunch{v}{i}$ with its rounded weight
    and $\piv[i+1]{v}$ with key $d\bracke{v,S_{i+1}}$
    in a heap

    Maintain $\piv[i]{v}$ attaining the minimum,
    breaking ties as in \secref{defs}

    $d\bracke{v,S_{i}}\leftarrow$ the running maximum
    of the minimum key
  }
}

Maintain $E_{1}\leftarrow E_{S_{1}}$ with threshold
$\frac{d\bracke{v,S_{1}}}{\lambda^{4}}$ at $v$

Maintain $F'\leftarrow
\bracce{\paren{v,a}\midline v\in V,\,
a\in\bunch{v}{1}\cup\bunch{v}{2}\cup S_{3}}$

For each $\paren{u,v}\in F'$, maintain $d\bracke{u,v}$
as its minimum current rounded weight

\ForEach{$\paren{x,y}\in E$ in both orientations}{
  $s\leftarrow\piv[1]{x}$, $r\leftarrow\piv[2]{y}$

  Keep $\paren{x,y}$ in $\mathcal{Q}\paren{s,r}$ with the  key
  $d\bracke{x,S_{1}}+\weight{x,y}+d\bracke{y,S_{2}}$
}

Set $F\leftarrow E_{1}\cup F'\cup
\bracce{\paren{s,r}\in S_{1}\times S_{2}
\midline\mathcal{Q}\paren{s,r}\neq\varnothing}$

\ForEach{$\paren{u,v}\in F$}{

  $\weight{u,v}{H}\leftarrow
    \mincases[1.5pt]{
      \minrow{\paren{u,v}\in E}
             {\weight{u,v}}
      \minrow{\paren{u,v}\in F'}
             {d\bracke{u,v}}
      \minrow{\mathcal{Q}\paren{u,v}\neq\varnothing}
             {\min\mathcal{Q}\paren{u,v}}
    }$
}

\Return $H=\paren{V,F,\weight_{H}}$

\end{algorithm}

We next follow the same detours as in
\secref{3_6w1:bounded}. In \case{C}, we again choose $c$ closest to the weighted
midpoint of $P_{x,w}$, using the edge weights in $G$.

\begin{lemma}
\label{lem:(3,6W1):unbounded:approx}
At any time $t\geq0$, for every path $P_{u,v}$ in $G$,
we have:
$$
\dist{u,v}{G}\leq\dist{u,v}{H}
\leq\paren{3+\varepsilon}\cdot\weight{P_{u,v}}
+4W_{1}\paren{P_{u,v}}
$$
\end{lemma}

\begin{proof}
Every candidate weight is at least the distance between
its endpoints in $G$.
Thus, $\dist{u,v}{G}\leq\dist{u,v}{H}$.

Fix a time $t\geq0$ and a path $P_{u,v}$ in $G$.
For brevity, let $W_{1}=W_{1}\paren{P_{u,v}}$ and
$\gamma=\lambda^{4}$.
Each bunch edge and each shortcut from $S_{3}$ weighs
at most $\gamma$ times the corresponding distance.

We use the notation of the proof of
\lemref{(3,6W1):bounded-approx}.

\begin{itemize}

\item[$\bullet$]
\dashuline{\case{A}: $\sizeindex{P_{u,v}}{E_{1}}=0$}
\par\nobreak\noindent
We follow $P_{u,v}$ in $H$ at a cost of at most
$\weight{P_{u,v}}$.

\item[$\bullet$]
\dashuline{\case{B}: $\sizeindex{P_{u,v}}{E_{1}}=1$}
\par\nobreak\noindent
Let $\paren{x,y}=\rightabovearrow{P_{u,v}}{E_{1}}$
and $s=\piv[1]{x}$.
By \eqnref{36w1:missing},
$d\bracke{x,S_{1}}\leq\gamma\cdot\weight{x,y}$.
Hence, $\dist{y,s}{G}\leq2\gamma\cdot\weight{x,y}$.

If $s\in\bunch{y}{1}$, the route through $s$ costs at
most $3\gamma^{2}\cdot\weight{x,y}$.
Otherwise, by \lemref{36w1:pivots}, we have
$d\bracke{y,S_{2}}\leq\gamma\cdot\dist{y,s}{G}$
(See: \figref{36w1_detour}).

Let $r=\piv[2]{y}$. Using the key of $\paren{x,y}$
in $\mathcal{Q}\paren{s,r}$
(See: \figref{36w1:heap-route}), we get:
\begin{alignat*}{1}
\dist{x,y}{H}
&\leq\textubrace{
    \weight{x,y}+2\cdot d\bracke{x,S_{1}}
    +2\cdot d\bracke{y,S_{2}}
}{Key of $\paren{x,y}$}\\
&\leq\textubrace{
    7\gamma^{2}\cdot\weight{x,y}
}{$d\bracke{x,S_{1}}\leq\gamma\cdot\weight{x,y}$
  and $d\bracke{y,S_{2}}\leq2\gamma^{2}\cdot\weight{x,y}$}
\end{alignat*}

\item[$\bullet$]
\dashuline{\case{C}: $\sizeindex{P_{u,v}}{E_{1}}\geq2$}
\par\nobreak\noindent
Let $\paren{x,y}=\rightabovearrow{P_{u,v}}{E_{1}}$,
$\paren{z,w}=\leftabovearrow{P_{u,v}}{E_{1}}$
and let $s=\piv[1]{x}$ and $s'=\piv[1]{w}$.

As before, let $L=\weight{P_{x,w}}$,
$M=\frac{L+W_{1}}{2}$ and let $c$ be a vertex closest
to the weighted midpoint of $P_{x,w}$.

\begin{itemize}

\item[$\bullet$]
\dashuline{\case{C}{1}: $s,s'\in\bunch{c}{1}$}
\par\nobreak\noindent
We take $x\straight s\straight c\straight s'\straight w$
(See: \figref{36w1:middle-routes}).
By \eqnref{36w1:missing}, the two pivot estimates satisfy:
\begin{alignat*}{1}
d\bracke{x,S_{1}}+d\bracke{w,S_{1}}
&\leq\textubrace{
    \gamma\cdot\paren{\weight{x,y}+\weight{z,w}}
}{\eqnref{36w1:missing}}
\leq\textubrace{
    \gamma L
}{$\paren{x,y}\neq\paren{z,w}$}
\end{alignat*}
Hence:
\begin{alignat*}{1}
\dist{x,w}{H}
&\leq\textubrace{
    \gamma\cdot\paren{
    L+2\cdot d\bracke{x,S_{1}}
    +2\cdot d\bracke{w,S_{1}}}
}{Triangle inequality and the bunch estimates}
\leq\textubrace{
    3\gamma^{2}L
}{Our preceding bound}
\end{alignat*}

\end{itemize}

In the remaining two cases, a pivot missing from
$\bunch{c}{1}$ is within distance $M+\gamma W_{1}$
of $c$. Let $r=\piv[2]{c}$.
By \lemref{36w1:pivots}, we get:
\begin{alignat*}{1}
d\bracke{c,S_{2}}
&\leq\textubrace{
    \gamma\cdot\paren{M+\gamma W_{1}}
}{\lemref{36w1:pivots}}
\leq\textubrace{
    \gamma^{2}\cdot\paren{M+W_{1}}
}{$\gamma\geq1$}
\end{alignat*}

\begin{itemize}

\item[$\bullet$]
\dashuline{\case{C}{2}: $r\in\bunch{x}{2}\cap\bunch{w}{2}$}
\par\nobreak\noindent
We take $x\straight r\straight w$
(See: \figref{36w1:middle-routes}) and get:
\begin{alignat*}{1}
\dist{x,w}{H}
&\leq\textubrace{
    \gamma\cdot\paren{L+2\cdot d\bracke{c,S_{2}}}
}{Triangle inequality and the bunch estimates}\\
&\leq\textubrace{
    \gamma^{3}\cdot\paren{2L+3W_{1}}
}{$d\bracke{c,S_{2}}\leq\gamma^{2}\cdot
  \paren{M+W_{1}}$ and $2M=L+W_{1}$}
\end{alignat*}

\item[$\bullet$]
\dashuline{\case{C}{3}: $r\notin\bunch{x}{2}\cap\bunch{w}{2}$}
\par\nobreak\noindent
Assume w.l.o.g. that $r\notin\bunch{x}{2}$,
as otherwise we replace the roles of $u$ and $v$.
Then:
\begin{alignat*}{1}
d\bracke{x,S_{3}}
&\leq\textubrace{
    \gamma\cdot\paren{M+d\bracke{c,S_{2}}}
}{\lemref{36w1:pivots} and triangle inequality}\\
&\leq\textubrace{
    \gamma^{3}\cdot\paren{L+2W_{1}}
}{$d\bracke{c,S_{2}}\leq\gamma^{2}\cdot
  \paren{M+W_{1}}$ and $2M=L+W_{1}$}
\end{alignat*}

Let $b=\piv[3]{x}$. We take
$x\straight b\straight w$
(See: \figref{36w1:weighted-midpoint}) and get:
\begin{alignat*}{1}
\dist{x,w}{H}
&\leq\textubrace{
    \gamma\cdot\paren{L+2\cdot d\bracke{x,S_{3}}}
}{\corref{prelim:decremental-sssp} and rounding}
\leq\textubrace{
    \gamma^{4}\cdot\paren{3L+4W_{1}}
}{Our preceding bound}
\end{alignat*}

\end{itemize}

\end{itemize}

Lastly, since $\eta=\frac{\varepsilon}{128}$, we have:
$$
\gamma^{4}=\lambda^{16}
\leq\frac{1}{1-16\eta}
\leq1+\frac{\varepsilon}{7}
$$

Adding the weights of the prefix and suffix in $E_{1}$
to the bounds obtained in all three cases, we get:
\begin{alignat*}{1}
\dist{u,v}{H}
&\leq\textubrace{
    \gamma^{4}\cdot
    \paren{3\cdot\weight{P_{u,v}}+4W_{1}}
}{Our preceding discussion}\\
&\leq\textubrace{
    3\cdot\weight{P_{u,v}}+4W_{1}
    +\frac{\varepsilon}{7}\cdot
    \paren{3\cdot\weight{P_{u,v}}+4W_{1}}
}{$\gamma^{4}\leq1+\frac{\varepsilon}{7}$}\\
&\leq\textubrace{
    \paren{3+\varepsilon}\cdot\weight{P_{u,v}}+4W_{1}
}{$W_{1}\leq\weight{P_{u,v}}$}
\end{alignat*}
\end{proof}

We conclude by bounding the expected size of $H$, the
expected number of distinct edges to ever be present in
$H$ and the expected total update time of
\algref{(3,6W1)_unbounded}.

\showmainresult{(3,6W1):unbounded}

\begin{proof}
The stretch follows by applying
\lemref{(3,6W1):unbounded:approx} to a shortest path
$u\squiggly v$ for every pair $u,v\in V$ at the
current time.

As in \secref{3_6w1:bounded}, we sample the hierarchy
only once. Thus, the expected number of distinct pairs
in $S_{1}\times S_{2}$ and $S_{3}\times V$ together
is $\onolog{n^{\frac{5}{4}}}$.

The SSASP estimates are minima of nondecreasing scaled
levels. The estimates at the other two indices are
running maxima. Since we round to powers of $\lambda$
and the edge weights are polynomially bounded, each of
the three estimates $d\bracke{v,S_{i}}$ increases
$\onolog{\frac{1}{\eta}}$ times.

As in the proof of \lemref{prelim:pivot-changes},
the expected maximum size of each exact bunch is
$\onolog{\frac{1}{q}}$.
A vertex can enter $\bunch{v}{i}$ only at the beginning
of an interval of $R_{i}\paren{v}$.
Similarly, an edge can enter $E_{1}$ at $v$ only when
its threshold increases. Since this threshold is at most
$\dist{v,S_{1}}{G}$, the same sampling argument applies
to the edges kept at $v$ in $E_{1}$.

Thus, each set contributes $\onolog{\frac{n}{q}}$ edges
at any time and $\onolog{\frac{n}{q\eta}}$ distinct edges
over all updates, in expectation.
This gives an expected size of $\onolog{n^{\frac{5}{4}}}$
and an expected number of distinct edges of
$\onolog{\frac{n^{\frac{5}{4}}}{\varepsilon}}$.

For the total update time, since
$\expectation{\abs{S_{3}}}=n^{\frac{1}{4}}$ and
$\beta_{G}=\onolog{\frac{1}{\eta^{9}}}$,
by \thmref{prelim:decremental-hopset},
\corref{prelim:decremental-sssp} and
\lemref{prelim:ln-approx-cluster-maintenance},
maintaining the hopset, the SSASPs from $S_{3}$ and
both approximate bunches takes:
$$
\onolog{
    \frac{\paren{m+n^{\frac{16}{15}}}
    \cdot n^{\frac{1}{4}}}{\eta^{10}}
}
=\onolog{\frac{n^{\frac{9}{4}}}{\varepsilon^{10}}}
$$
expected total update time.

At each increase of $R_{i}\paren{v}$, we can scan
$S_{i}$, taking $\onolog{\frac{n^{2}}{\eta}}$
total time over all vertices and all intervals.
We process each change to a reported estimate in
logarithmic additional time.

Each rounded bunch key changes
$\onolog{\frac{1}{\eta}}$ times per interval.
Thus, including the entries from $S_{3}$, we have
$\onolog{\frac{1}{q\eta^{2}}}$ expected changes
per vertex. This also bounds the number of changes to
its pivots and their keys.

Whenever a pivot or its estimate changes, we update
the entries of the surviving edges incident to the
corresponding vertex.
Summing the initial degrees gives
$\onolog{\frac{m}{q\eta^{2}}}$ expected total time
for maintaining the heaps $\mathcal{Q}\paren{s,r}$.

Lastly, we maintain $E_{1}$ by scanning the incident
edges of each vertex in nondecreasing order of weight.
Since the thresholds never decrease, we scan each
list only once.
Hence, the expected total update time is
$\onolog{\frac{n^{\frac{9}{4}}}{\varepsilon^{10}}
\cdot\log W_{\max}}$.

\end{proof}

\subsection{Sparse Graphs}
\label{3_6w1:direct}

In \secref{3_6w1:bounded}, the heap of a pair
$\paren{s,r}\in S_{1}\times S_{2}$ gives a shortcut
only when an edge of $G$ supplies a key for this pair.
For sparse graphs, we can afford to maintain a tree
rooted at each $r\in S_{2}$ over the entire edge set $E$.
To that end, we consider:
\emph{what if we maintain the distance between every
$s\in S_{1}$ and $r\in S_{2}$ directly?}

This allows us to omit $S_{3}$ altogether.
Upon reaching $s\in S_{1}$, we can now return to a
vertex $w$ of our path through $\piv[2]{w}$ whenever
$s$ does not belong to the bunch of $w$.

\begin{remark}
\label{rem:(3,6W1):sparse}
Let $G=\paren{V,E,\weight}$ be a weighted undirected graph
undergoing edge deletions and let $\tau\geq1$ be a depth
parameter.
For bounded depth, we maintain a
$\paren{3,4W_{1}}$-emulator up to depth $\tau$ in
$\onolog{\tau\paren{m+n}n^{\frac{1}{2}}}$
expected total update time.
For unbounded depth and $\varepsilon\in\paren{0,1}$,
we maintain a $\paren{3+\varepsilon,4W_{1}}$-emulator in
$\onolog{\frac{\paren{m+n}n^{\frac{1}{2}}}{\varepsilon^{7}}
\cdot\log W_{\max}}$
expected total update time.
Both emulators have expected size
$\onolog{n^{\frac{5}{4}}}$.
\end{remark}

\begin{proof}
We use the same $q=n^{-\frac{1}{4}}$ and stop sampling
at $S_{2}$.
As in \secref{6w1:direct}, each vertex keeps the prefix
of its surviving incident edges in nondecreasing order
of weight, up to and including the first edge to a
neighbor in $S_{1}$. We denote their union by $E'_{1}$.

From each $r\in S_{2}$, we maintain distances in $G$.
For each $w\in V$, let $d\bracke{w,S_{2}}$ be the
minimum of the estimates at $w$ and let $\piv[2]{w}$
attain it, breaking ties as in \secref{defs}.
We include in $H$ the edges of $E'_{1}$, the pivot edges
to $S_{2}$, the shortcuts in $S_{1}\times S_{2}$ and
the bunch edges described below, taking the minimum
available weight for each pair.

\medskip
\noindent\quad\textbf{Bounded depth.}
We maintain an ES-tree rooted at each $r\in S_{2}$
in $G$ up to depth $4\tau$.
For each $w\in V$, we maintain:
$$
\bunch{w}{1}=
\bracce{s\in\ball{w}{1}{2}\midline
\dist{w,s}{G}\leq4\tau}
$$
with exact weights by
\lemref{prelim:ln-bounded-cluster-maintenance}.

\medskip
\noindent\quad\textbf{Unbounded depth.}
Let $\eta=\frac{\varepsilon}{16}$ and $\lambda=1+\eta$.
We maintain a decremental $\lambda$-SSASP from each
$r\in S_{2}$ and apply
\lemref{prelim:ln-approx-cluster-maintenance}
with $X=S_{1}$, $Y=S_{2}$, $\theta=q$ and accuracy $\eta$.

We keep a reported vertex $s$ in $\bunch{w}{1}$ whenever
$\lambda\cdot d\bracke{w,s}<d\bracke{w,S_{2}}$.
Since $d\bracke{w,S_{2}}\leq
\lambda\cdot\dist{w,S_{2}}{G}$,
every vertex we keep belongs to the exact bunch.
On the other hand, if
$d\bracke{w,S_{2}}>\lambda^{2}\cdot\dist{w,s}{G}$,
then $\lambda\cdot\dist{w,s}{G}<\dist{w,S_{2}}{G}$.
Hence, $s$ is reported and satisfies the above inequality.
Thus, whenever $s\notin\bunch{w}{1}$, we have:
\begin{equation}
\label{eqn:36w1:direct-bunch}
d\bracke{w,S_{2}}\leq\lambda^{2}\cdot\dist{w,s}{G}
\end{equation}

\medskip
\noindent\quad\textbf{Stretch.}
Fix a path $P_{u,v}$ in $G$, of weight at most $\tau$
in the bounded depth case.
If $P_{u,v}\subseteq E'_{1}$, we simply follow it in $H$.
Otherwise, let
$\paren{x,y}=\rightabovearrow{P_{u,v}}{E'_{1}}$
and $\paren{z,w}=\leftabovearrow{P_{u,v}}{E'_{1}}$.
Since $\paren{x,y}\notin E'_{1}$, the first sampled
neighbor $s$ of $x$ satisfies
$\paren{x,s}\in E'_{1}$ and
$\weight{x,s}\leq\weight{x,y}$.

Traversing through $x$ gives
$\dist{s,w}{G}\leq\weight{x,s}+\weight{P_{x,w}}$.
We take $\paren{x,s}$ and return to $w$ either directly
by its bunch edge or through $r=\piv[2]{w}$
(See: \figref{36w1:direct-route}).

\begin{figure}[H]
\centering
\begin{tikzpicture}[
  emulator figure=4mm,
  scale=1,
  waves=4,
  arrow scale=1
]

\foreach \a/\pos in {u/0,x/1.5,y/3,z/5.6,w/7.1,v/8.6}
  \node[vertex] (\a) at (\pos,0) {$\a$};

\node[sample] (s) at (2.15,1.45) {$s$};

\node[top sample] (r) at (6.45,1.45) {$r$};

\drawsubroute{u.east}{x.west}{
  node[lab,below=3pt] {$P_{u,x}$}
}

\draw[missing] (x) -- (y);

\drawsubroute[pathpart]{y.east}{z.west}{
  node[lab,below=3pt] {$P_{y,z}$}
}

\draw[missing] (z) -- (w);

\drawsubroute{w.east}{v.west}{
  node[lab,below=3pt] {$P_{w,v}$}
}

\draw[route] (x) --
  node[lab,left=3pt] {$\weight{x,s}$} (s);

\draw[shortcut] (s) --
  node[lab,above=3pt] {$S_{1}\times S_{2}$} (r);

\draw[shortcut] (r) -- (w);

\node[lab] at (4.3,.65) {$s\notin\bunch{w}{1}$};

\end{tikzpicture}

\caption{We take the input edge $\paren{x,s}$ to the first
sampled neighbor of $x$ and return to $w$ through
$r=\piv[2]{w}$.}
\label{fig:36w1:direct-route}
\end{figure}
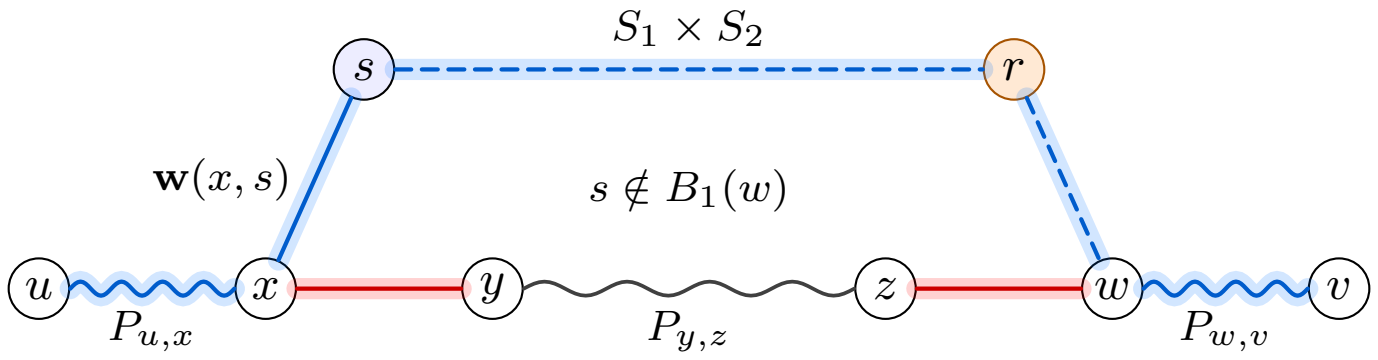

For bounded depth, take $\eta=0$ and $\lambda=1$.
Then $\dist{s,w}{G}\leq2\tau$.
If $s$ is missing from $\bunch{w}{1}$, then
$\dist{w,r}{G}\leq\dist{w,s}{G}\leq2\tau$ and
$\dist{s,r}{G}\leq4\tau$.
Thus, the tree rooted at $r$ reaches both $s$ and $w$,
and \eqnref{36w1:direct-bunch} holds with $\lambda=1$.

The bunch edge, when present, weighs at most
$\lambda\cdot\dist{s,w}{G}$.
Otherwise, going through $r$ gives:
\begin{alignat*}{1}
\dist{s,w}{H}
&\leq\textubrace{
    \lambda\cdot\dist{s,w}{G}
    +\paren{1+\lambda}\cdot d\bracke{w,S_{2}}
}{Triangle inequality through $w$}\\
&\leq\textubrace{
    \paren{\lambda+\lambda^{2}+\lambda^{3}}
    \cdot\dist{s,w}{G}
}{\eqnref{36w1:direct-bunch}}
\leq\textubrace{
    \paren{3+7\eta}\cdot\dist{s,w}{G}
}{$\lambda=1+\eta$ and $\eta\leq\frac{1}{16}$}
\end{alignat*}

In either case, we get:
\begin{alignat*}{1}
\dist{x,w}{H}
&\leq\textubrace{
    \weight{x,s}+\paren{3+7\eta}
    \cdot\paren{\weight{x,s}+\weight{P_{x,w}}}
}{Our preceding discussion}\\
&\leq\textubrace{
    \paren{3+14\eta}\cdot\weight{P_{x,w}}+4W_{1}
}{$\weight{x,s}\leq\weight{x,y}
  \leq\mmin{W_{1},\weight{P_{x,w}}}$}
\end{alignat*}

Following $P_{u,x}$ and $P_{w,v}$ gives the required
stretch since $14\eta\leq\varepsilon$ for unbounded depth.
All shortcut weights are at least the distances between
their endpoints in $G$.

\medskip
\noindent\quad\textbf{Size and total update time.}
Each prefix and each bunch has expected size at most
$\frac{1}{q}$. Together with $S_{1}\times S_{2}$ and
the pivot edges, this gives expected size
$\onolog{n^{\frac{5}{4}}}$.
Scanning the sorted incident lists once takes
$\onolog{m+n}$ total time.

For bounded depth, since
$\expectation{\abs{S_{2}}}=n^{\frac{1}{2}}$,
the ES-trees from $S_{2}$ take
$\onolog{\tau\paren{m+n}n^{\frac{1}{2}}}$
expected total update time.
By \lemref{prelim:ln-bounded-cluster-maintenance},
maintaining the bunches takes
$\onolog{\tau\paren{m+n}n^{\frac{1}{4}}}$
expected total update time.

For unbounded depth, $G$ itself suffices up to
$n^{\frac{5}{4}}$ initial edges.
For larger $m$, with $k'=3$, $\rho=\frac{1}{2}$ and
hopset accuracy $\frac{\eta}{3}$, we have
$\beta_{G}=\onolog{\frac{1}{\eta^{6}}}$.
By \thmref{prelim:decremental-hopset},
\corref{prelim:decremental-sssp} and
\lemref{prelim:ln-approx-cluster-maintenance},
the shared hopset, SSASPs and bunches take
$\onolog{\frac{mn^{\frac{1}{2}}}{\eta^{7}}
\cdot\log W_{\max}}$
expected total update time.

We check each reported change against the current
threshold. As in the proof of
\obvref{prelim:scaled-trees}, the minimum level over
all sources at a given scale never decreases and
takes $\onolog{\frac{\beta_{G}}{\eta}}$ values.
Thus, $d\bracke{w,S_{2}}$ changes
$\onolog{\frac{1}{\eta^{7}}}$ times.

Scanning $S_{1}$ at each such change takes
$\onolog{\frac{n^{\frac{7}{4}}}{\eta^{7}}}$
expected total time over all vertices.
Since $m\geq n^{\frac{5}{4}}$, this is within
the claimed bound.

\end{proof}

We observe that for a fixed $\varepsilon$, the two bounds on the expected
total update time agree at $m=n^{\frac{7}{4}}$.
For sparser graphs, \remref{(3,6W1):sparse} gives the
smaller bound.

On the other hand, \thmref{(3,6W1):unbounded} also
bounds the number of distinct edges to ever be present
in $H$. Indeed, deleting the edges in nondecreasing
order of weight, using the same tie breaking as in
$E'_{1}$, makes every edge appear in $E'_{1}$ before
it is deleted.

\section{The General $k$-Emulator}
\label{gen}

In \secref{3_6w1:direct}, we used a shortcut between
$S_{1}$ and $S_{2}$ to bypass the first and last missing
edges of a path. With $q=n^{-\frac{1}{k}}$, keeping
$S_{1}\times S_{2}$ costs us $\Theta\paren{n^{2-\frac{3}{k}}}$
edges in expectation. For $k=4$ this is precisely the size
we can afford. However, once $k\geq5$, it exceeds $n^{1+\frac{1}{k}}$.

Nonetheless, we can still afford $S_{1}\times S_{k-2}$. We would like to know:
\emph{how much does it cost us to reach $S_{k-2}$?}
Following  Roditty and Sapir~\cite{RodSap2026}, we use
second-order bunches to advance two indices at a time.
We first match their stretch and size up to depth $\tau$.
In \secref{gen:unbounded}, we remove the depth bound at
the cost of an additional $\varepsilon$ in the
multiplicative stretch, proving \thmref{gen:unbounded}.

\subsection{Bounded Depth}
\label{gen:bounded}

Let $5\leq k\in\bigo{\sqrt{\log n}}$. We sample
$S_{1},\ldots,S_{k-1}$ as in \secref{defs} with
probability $q=n^{-\frac{1}{k}}$ and maintain $E_{1}=E_{S_{1}}^{\tau}$.
Recall that if $\piv[i]{x}\notin\ball{w}{i}{i+1}$ then
$\dist{w,S_{i+1}}{G}\leq\dist{w,\piv[i]{x}}{G}$. However, advancing \qoute{one} index at a time in the hierarchy will turn to be inefficient. An immediate idea is therefore: 
\emph{can we advance two indices in the hierarchy at some point?}

To reach $S_{i+2}$ from $S_{i}$
we should maintain $\ball{w}{i}{i+2}$ at every $w$.
However, this would cost us up to $\bigo{\frac{n}{q^{2}}}$
edges in expectation, whereas we can afford only
$\bigo{\frac{n}{q}}$ per index.

\begin{figure}[!htbp]
\centering
\begin{tikzpicture}[emulator figure=4mm,scale=1,arrow scale=1]

\foreach \p/\dx/\j/\reach/\bs in
  {L/0/3/1.15/top sample,R/6.6/4/3.45/sample}{
  \begin{scope}[xshift=\dx cm]

    \path[bunch] (.64,0)
      .. controls (.64,.56) and (\reach+.48,.55) ..
      (\reach+.48,0)
      .. controls (\reach+.48,-.58) and (.64,-.53) ..
      cycle;

    \node[vertex] (t\p) at (0,0) {$t$};
    \node[sample] (a\p) at (1.15,0) {$a$};
    \node[\bs] (b\p) at (2.3,0) {$b$};
    \node[sample] (c\p) at (3.45,0) {$c$};
    \node[top sample] (r\p) at (4.6,0) {$r$};

    \draw (t\p)--(a\p)
          (a\p)--(b\p)
          (b\p)--(c\p)
          (c\p)--(r\p);

    \node at (2.3,-.83) {$\ball{t}{2}{\j}$};

  \end{scope}
}

\draw[shortcut] (tR) to[upper]
  node[lab,above=3pt] {$3$} (cR);

\end{tikzpicture}

\caption{For simplicity, edges have unit weight. Let
$S_{2}=\bracce{a,b,c,r}$, $S_{3}=\bracce{b,r}$ and
$S_{4}=\bracce{r}$. The threshold at $t$ increases from
$2$ to $4$, so $c$ joins the bunch.}
\label{fig:gen:two-orders}
\end{figure}
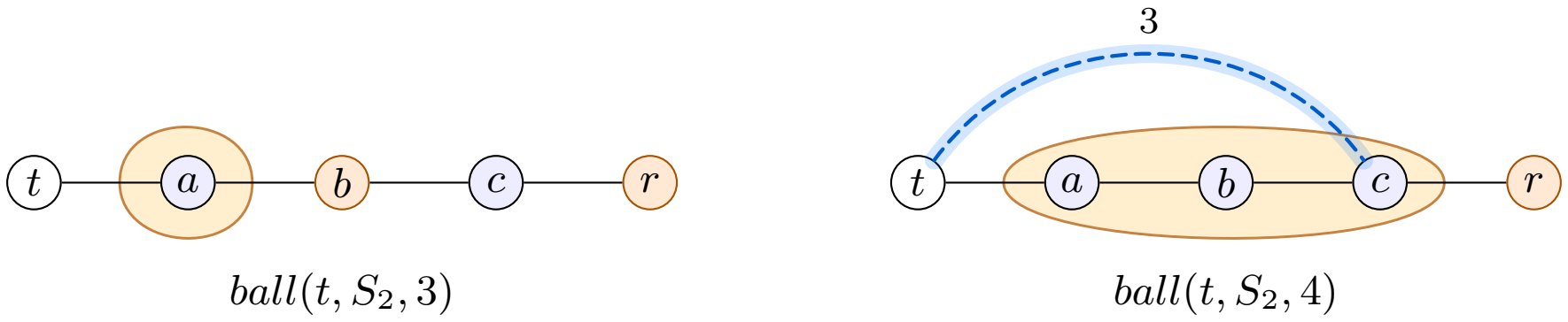

Instead, we first go from $w$ to $t=\piv[1]{w}$ and
consider the second-order bunch of $t$. Since $t\in S_{1}$,
this brings the expected number of edges down to
$\bigo{\frac{nq}{q^{2}}}=\bigo{\frac{n}{q}}$.
In \figref{gen:two-orders}, for example, $c$ is too far
from $t$ to belong to $\ball{t}{2}{3}$, but we can reach
it directly from $t$ using $\ball{t}{2}{4}$.

For $1\leq i<j\leq k-1$, let:
$$
\bunch{v}{i,j}=
\bracce{a\in\ball{v}{i}{j}\midline \dist{v,a}{G}\leq k\tau}
$$

We keep $\bunch{v}{i,i+1}$ at every $v\in V$ and
$\bunch{v}{i,i+2}$ at every $v\in S_{1}$, using
\lemref{prelim:ln-bounded-cluster-maintenance} with sampling
probabilities $q$ and $q^{2}$, respectively.

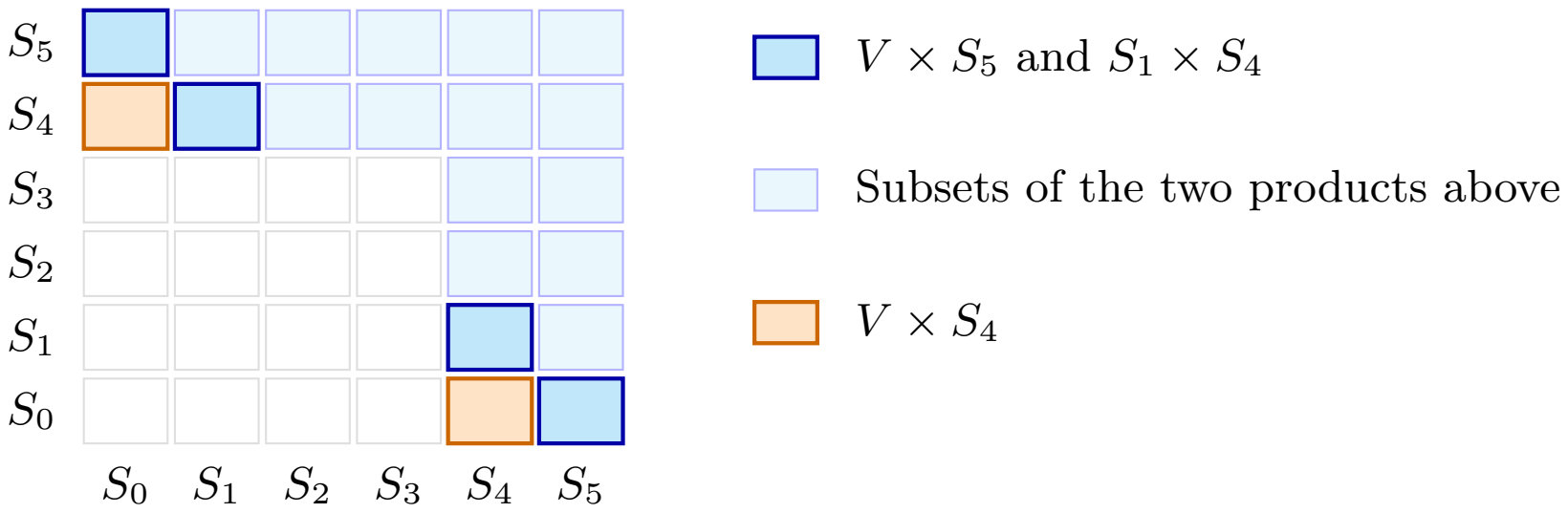
\begin{figure}[H]
\centering
\begin{tikzpicture}[
  emulator figure=4mm,
  scale=1,
  x=.63cm,
  y=.51cm,
  kept/.style={
    draw=blue!65!black,
    fill=cyan!22,
    line width=.8pt
  },
  inside/.style={
    draw=blue!30,
    fill=cyan!7
  },
  source/.style={
    draw=orange!80!black,
    fill=orange!22,
    line width=.8pt
  }
]

\foreach \i in {0,...,5}{
  \foreach \j in {0,...,5}{

    \pgfmathtruncatemacro{\hi}{max(\i,\j)}
    \pgfmathtruncatemacro{\total}{\i+\j}

    \begin{scope}[shift={(\j,\i)}]

      \ifnum\hi<4
        \draw[gray!25] (-.46,-.44) rectangle (.46,.44);
      \else\ifnum\total=4
        \draw[source] (-.46,-.44) rectangle (.46,.44);
      \else\ifnum\total=5
        \draw[kept] (-.46,-.44) rectangle (.46,.44);
      \else
        \draw[inside] (-.46,-.44) rectangle (.46,.44);
      \fi\fi\fi

    \end{scope}
  }

  \node[below] at (\i,-.52) {$S_{\i}$};
  \node[left] at (-.56,\i) {$S_{\i}$};
}

\begin{scope}[xshift=4.35cm]

  \foreach \y/\sty/\txt in {
    4.8/kept/{$V\times S_{5}$ and $S_{1}\times S_{4}$},
    3/inside/{Subsets of the two products above},
    1.2/source/{$V\times S_{4}$}}{

    \draw[\sty] (0,\y-.28) rectangle (.69,\y+.28);
    \node[anchor=west] at (.91,\y) {\txt};
  }

\end{scope}

\end{tikzpicture}

\caption{For $k=6$, cell $\paren{i,j}$ represents
$S_{i}\times S_{j}$. The trees from $S_{4}$ give us
$V\times S_{4}$ up to depth $6\tau$.
We keep the two products shown in blue.}
\label{fig:gen:product-levels}
\end{figure}

We maintain an ES-tree rooted at each $z\in S_{k-2}$ in
$G$ up to depth $k\tau$. Keeping a shortcut from every
such $z$ to every vertex in its tree could cost us
$\bigo{n^{1+\frac{2}{k}}}$ edges in expectation.
We keep the shortcuts to $S_{1}$ from every root and
the shortcuts to all vertices in the tree only from
roots in $S_{k-1}$ (See: \figref{gen:product-levels}).

Let $F'$ consist of these shortcuts and the two families
of bunch edges. As in \secref{3_6w1:bounded}, $F'$ already
contains the pivot edges up to depth $k\tau$.
We choose $\piv[k-1]{v}$ using
the trees rooted in $S_{k-1}$ and then, for decreasing $i$,
minimize over $\bunch{v}{i,i+1}\cup\bracce{\piv[i+1]{v}}$,
breaking ties as in \secref{defs}. We include $E_{1}\cup F'$
in $H$, taking the minimum available weight for each pair.

\begin{algorithm}[H]
\small
\setstretch{1.05}
\DontPrintSemicolon

\caption{Decremental emulator for general $k$ up to depth $\tau$}
\label{alg:gen_bounded}

\KwIn{A weighted undirected graph $G=\paren{V,E,\weight}$,
an integer $5\leq k\in\bigo{\sqrt{\log n}}$ and a depth parameter $\tau$.}

\KwOut{A decremental
$\paren{2\floor{\frac{k}{2}}-1,
2\ceil{\frac{k}{2}}W_{1}+\paren{2\ceil{\frac{k}{2}}-4}W_{2}}$-emulator
$H=\paren{V,F,\weight_{H}}$ up to depth $\tau$.}

\medskip

Initialize $d\bracke{u,v}\leftarrow\weight{u,v}$
for $\paren{u,v}\in E$ and $\infty$ otherwise

Set $S_{0}\leftarrow V$, $S_{k}\leftarrow\varnothing$
and $q\leftarrow n^{-\frac{1}{k}}$

\For{$i\leftarrow1$ \KwTo $k-1$}{
  $S_{i}\leftarrow\operatorname{sample}\paren{S_{i-1},q}$
}

Maintain $E_{1}\leftarrow E_{S_{1}}^{\tau}$

\ForEach{$z\in S_{k-2}$}{
  Maintain an ES-tree rooted at $z$ in $G$ up to depth
  $k\tau$ and update $d$ accordingly
}

\ForEach{$i\in\bracke{k-2}$}{
  Maintain $\bunch{v}{i,i+1}$ for each $v\in V$ by
  \lemref{prelim:ln-bounded-cluster-maintenance}
  up to depth $k\tau$ and update $d$ accordingly
}

\ForEach{$i\in\bracke{k-3}$}{
  Maintain $\bunch{v}{i,i+2}$ for each $v\in S_{1}$ by
  \lemref{prelim:ln-bounded-cluster-maintenance}
  with sampling probability $q^{2}$ up to depth $k\tau$
  and update $d$ accordingly
}

\ForEach{$v\in V$}{
  Maintain $\piv[k-1]{v}\leftarrow
  \argmin\limits_{z\in S_{k-1}}d\bracke{z,v}$ up to depth
  $k\tau$, breaking ties as in \secref{defs}

  \ForEach{$i\in\bracke{k-2}$ in decreasing order}{
    Maintain $\piv[i]{v}$ minimizing $d\bracke{v,a}$ over
    $a\in\bunch{v}{i,i+1}\cup\bracce{\piv[i+1]{v}}$,
    breaking ties as in \secref{defs}
  }
}

Maintain $F'\leftarrow
\bracce{\paren{v,a}\in\paren{V\times S_{k-1}}\cup
\paren{S_{1}\times S_{k-2}}\midline\dist{v,a}{G}\leq k\tau}$

For each maintained $\bunch{v}{i,j}$, include
$\paren{v,a}$ in $F'$ for each $a\in\bunch{v}{i,j}$

Set $F\leftarrow E_{1}\cup F'$

\ForEach{$\paren{u,v}\in F$}{
  $\weight{u,v}{H}\leftarrow
    \mincases[1.5pt]{
      \minrow{\paren{u,v}\in E}
             {\weight{u,v}}
      \minrow{\paren{u,v}\in F'}
             {d\bracke{u,v}}
    }$
}

\Return $H=\paren{V,F,\weight_{H}}$

\end{algorithm}

\begin{lemma}
\label{lem:gen:bounded-approx}
At any time $t\geq0$, for every path $P_{u,v}$ in $G$ of
weight at most $\tau$, we have:
$$
\dist{u,v}{G}\leq\dist{u,v}{H}
\leq\paren{2\floor{\frac{k}{2}}-1}\cdot\weight{P_{u,v}}
+2\ceil{\frac{k}{2}}\cdot W_{1}\paren{P_{u,v}}
+\paren{2\ceil{\frac{k}{2}}-4}\cdot W_{2}\paren{P_{u,v}}
$$
\end{lemma}

\begin{proof}
Each edge of $F'$ has its exact weight, so
$\dist{u,v}{G}\leq\dist{u,v}{H}$. Now fix a path $P_{u,v}$
of weight at most $\tau$ in the current graph and let
$W_{i}=W_{i}\paren{P_{u,v}}$ for $i\in\bracce{1,2}$.
We consider the usual three cases, adapting the detours
of Roditty and Sapir~\cite[Claims~6.2 and~6.4]{RodSap2026}.

\begin{itemize}

\item[$\bullet$]
\dashuline{\case{A}: $\sizeindex{P_{u,v}}{E_{1}}=0$}
\par\nobreak\noindent
We follow $P_{u,v}$ in $H$ at a cost of at most
$\weight{P_{u,v}}$.

\item[$\bullet$]
\dashuline{\case{B}: $\sizeindex{P_{u,v}}{E_{1}}=1$}
\par\nobreak\noindent
Let $\paren{x,y}=\rightabovearrow{P_{u,v}}{E_{1}}$.
For $i=1,\ldots,k-3$, we check whether
$\piv[i]{x}\in\bunch{y}{i,i+1}$ or
$\piv[i]{y}\in\bunch{x}{i,i+1}$.
We claim that at each index $i$ we reach, both
$\dist{x,S_{i}}{G}$ and $\dist{y,S_{i}}{G}$ are at most
$i\cdot\weight{x,y}$. The bound for $i=1$ follows
from \lemref{prelim:hierarchy-induced-edges}.
Suppose the bound holds at $i$. Then $\piv[i]{x}$ is
within $\paren{i+1}\cdot\weight{x,y}\leq k\tau$ of $y$.
If both tests fail, we get:
\begin{alignat*}{1}
\dist{y,S_{i+1}}{G}
&\leq\textubrace{
    \dist{y,\piv[i]{x}}{G}
}{$\piv[i]{x}\notin\bunch{y}{i,i+1}$}
\leq\textubrace{
    \weight{x,y}+\dist{x,S_{i}}{G}
}{Triangle inequality}
\leq\textubrace{
    \paren{i+1}\cdot\weight{x,y}
}{Induction hypothesis}
\end{alignat*}
The same holds for $x$.

If $\piv[i]{x}\in\bunch{y}{i,i+1}$, we replace $\paren{x,y}$
by $x\straight\piv[i]{x}\straight y$ at an additional cost
of at most $2i\cdot\weight{x,y}$, and similarly from $y$
(See: \figref{gen:one-missing}).

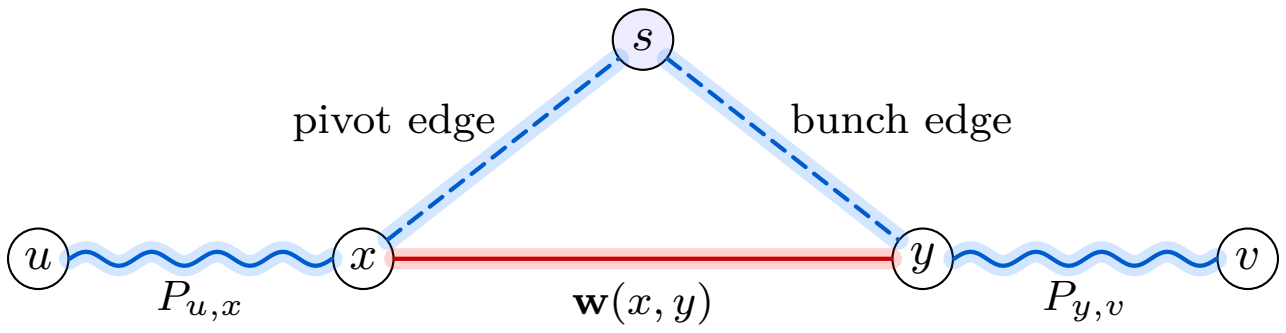
\begin{figure}[!htbp]
\centering
\begin{tikzpicture}[emulator figure=4mm,scale=1,waves=4]

\foreach \name/\pos in {u/0,x/2.15,y/5.85,v/8}
  \node[vertex] (\name) at (\pos,0) {$\name$};

\node[sample] (s) at (4,1.45) {$s$};

\drawsubroute{u.east}{x.west}{
  node[lab,below=3pt] {$P_{u,x}$}
}

\drawsubroute{y.east}{v.west}{
  node[lab,below=3pt] {$P_{y,v}$}
}

\draw[missing] (x)--
  node[lab,below=3pt] {$\weight{x,y}$} (y);

\draw[shortcut] (x)--
  node[lab,above left] {pivot edge} (s)--
  node[lab,above right] {bunch edge} (y);

\end{tikzpicture}

\caption{In \case{B}, $s=\piv[i]{x}$ belongs to
$\bunch{y}{i,i+1}$. We replace $\paren{x,y}$ by the
two shortcuts through $s$.}
\label{fig:gen:one-missing}
\end{figure}

If all these tests fail, we reach $i=k-2$. We then take
$x\straight\piv[k-2]{x}\straight\piv[1]{y}\straight y$.
The two pivot edges weigh at most
$\paren{k-1}\cdot\weight{x,y}$ together. Going through $x$
and $y$ therefore bounds the distance between the pivots
by $k\cdot\weight{x,y}\leq k\tau$, so the tree rooted at
$\piv[k-2]{x}$ supplies the middle shortcut.
Thus, in either case:
\begin{alignat*}{1}
\dist{u,v}{H}
&\leq\textubrace{
    \weight{P_{u,v}}+2\paren{k-1}\cdot\weight{x,y}
}{Our preceding discussion}\\
&\leq\textubrace{
    \paren{2\floor{\frac{k}{2}}-1}\cdot\weight{P_{u,v}}
    +2\ceil{\frac{k}{2}}\cdot W_{1}
}{$\weight{x,y}\leq W_{1}\leq\weight{P_{u,v}}$}
\end{alignat*}

\item[$\bullet$]
\dashuline{\case{C}: $\sizeindex{P_{u,v}}{E_{1}}\geq2$}
\par\nobreak\noindent
Let $\paren{x,y}=\rightabovearrow{P_{u,v}}{E_{1}}$,
$\paren{z,w}=\leftabovearrow{P_{u,v}}{E_{1}}$,
$s=\piv[1]{x}$ and $t=\piv[1]{w}$.
Since $P_{u,x},P_{w,v}\subseteq E_{1}$, it suffices to
replace $P_{x,w}$. Let $L=\weight{P_{x,w}}$,
$a=\weight{x,y}$ and $b=\weight{z,w}$.
By \lemref{prelim:hierarchy-induced-edges},
$\dist{x,s}{G}\leq a$ and $\dist{w,t}{G}\leq b$.

If $s\in\bunch{w}{1,2}$, we take $x\straight s\straight w$
at a cost of at most $L+2a$, and similarly for $t$ at $x$.
Otherwise, for $i=1,\ldots,k-3$, we check whether
$\piv[i]{x}\in\bunch{t}{i,i+2}$ or
$\piv[i]{w}\in\bunch{s}{i,i+2}$.
In the former case, we take
$x\straight\piv[i]{x}\straight t\straight w$.
In the latter, we take
$x\straight s\straight\piv[i]{w}\straight w$.

In either direction we pay for each pivot edge twice,
once to traverse it and once to bound the distance between
the pivots. We can therefore analyze both detours together.
Let
$$
T_{i}=\mmax{
    \dist{x,S_{i}}{G}+\dist{w,S_{1}}{G},
    \dist{w,S_{i}}{G}+\dist{x,S_{1}}{G}
}
$$
Either route costs at most $L+2T_{i}$. We start with
$T_{1}\leq a+b\leq L$. Since $s$ is within $L+a\leq 2\tau$
of $w$ and $s\notin\bunch{w}{1,2}$, we get
$\dist{w,S_{2}}{G}\leq L+a$. Similarly,
$\dist{x,S_{2}}{G}\leq L+b$, so
$T_{2}\leq L+2\mmax{a,b}\leq3L$.

We first show why depth $k\tau$ suffices. We prove by
induction that $T_{i}\leq\paren{i+1}L$ at each index we
reach. We have just seen this for $i=1,2$. Suppose the
bound holds at $i$. The distance between the two pivots in
either test is at most $L+T_{i}\leq\paren{i+2}L\leq k\tau$.

Suppose both tests fail.
Since $\piv[i]{x}\notin\bunch{t}{i,i+2}$, we can reach $S_{i+2}$
from $t$ at a cost of at most $\dist{t,\piv[i]{x}}{G}$
(See: \figref{gen:bunch-step}). Thus:
\begin{alignat*}{1}
\dist{w,S_{i+2}}{G}
&\leq\textubrace{
    \dist{w,t}{G}+\dist{t,\piv[i]{x}}{G}
}{$\piv[i]{x}\notin\bunch{t}{i,i+2}$}
\leq\textubrace{
    2\cdot\dist{w,t}{G}+L+\dist{x,S_{i}}{G}
}{Triangle inequality}
\end{alignat*}

\begin{figure}[!htbp]
\centering
\begin{tikzpicture}[emulator figure=4mm,scale=1,waves=4]

\foreach \p/\dx in {L/0,R/6.35}{
  \begin{scope}[xshift=\dx cm]

    \node[vertex] (\p-x) at (0,0) {$x$};
    \node[vertex] (\p-w) at (3.95,0) {$w$};

    \node[sample] (\p-p) at (.35,1.27) {$p$};
    \node[sample] (\p-t) at (3.6,1.27) {$t$};

    \drawsubpath{\p-x}{\p-w}{P_{x,w}}

  \end{scope}
}

\draw[shortcut] (L-x)--(L-p)--(L-t)--(L-w);

\node at (1.975,-.9)
  {$p\in\bunch{t}{i,i+2}$};

\node[top sample] (r) at (8.1,2.48) {$r$};

\draw[plain shortcut] (R-x)--(R-p);

\draw[gray,densely dotted,thick] (R-p)--
  node[lab,below=2pt,text=black]
  {$\dist{t,p}{G}$} (R-t);

\draw[shortcut] (R-w)--(R-t)--(r);

\node at (8.325,-.9)
  {$p\notin\bunch{t}{i,i+2}$};

\end{tikzpicture}

\caption{Let $p=\piv[i]{x}$ and $t=\piv[1]{w}$.
On the left we take $\paren{p,t}$. On the right we reach
$r=\piv[i+2]{t}$ from $t$ at a cost of at most
$\dist{t,p}{G}$.}
\label{fig:gen:bunch-step}
\end{figure}
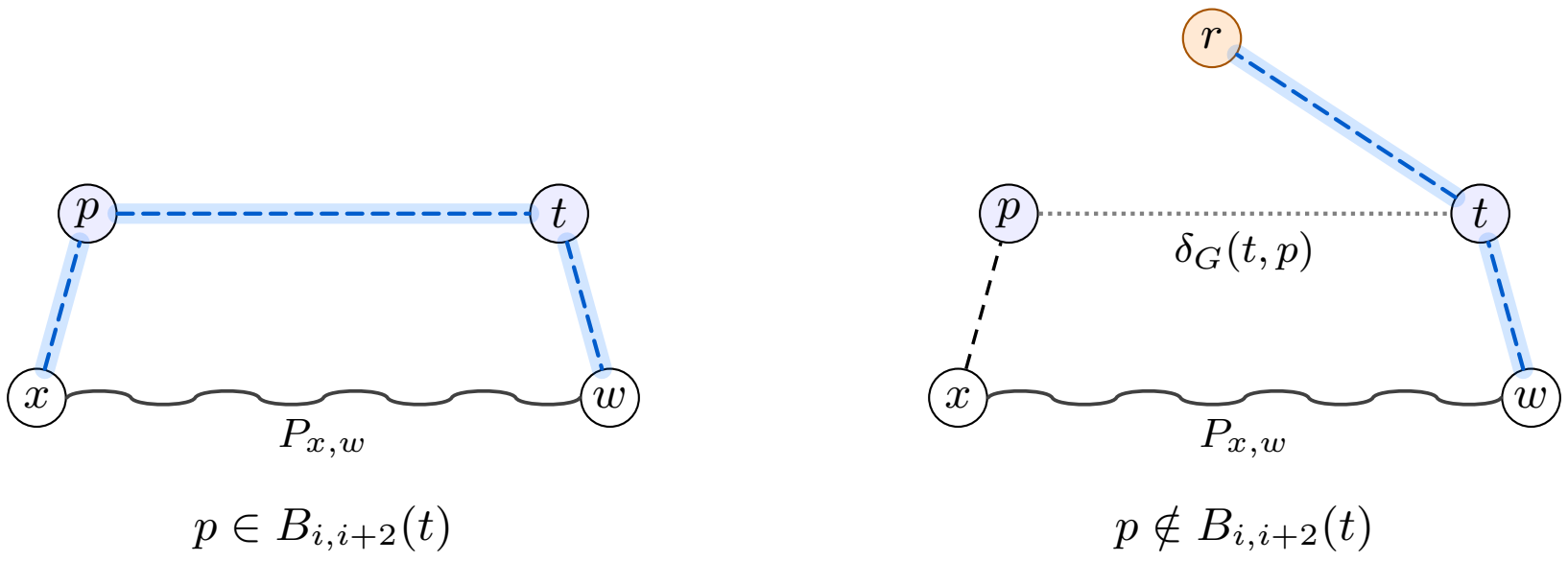

Adding $\dist{x,s}{G}$ to both sides, we can group
$\dist{x,S_{i}}{G}$ with one copy of $\dist{w,t}{G}$
to get at most $T_{i}$. The other copy and $\dist{x,s}{G}$
cost at most $a+b$. Interchanging $x$ and $w$ gives the
same bound in the other direction. Thus, whenever we reach
$i+2$, we have
\begin{equation}
\label{eqn:gen:step}
T_{i+2}\leq\textubrace{
    T_{i}+L+a+b
}{$\dist{x,s}{G}\leq a$ and $\dist{w,t}{G}\leq b$}
\end{equation}

Since $a+b\leq L$, this gives $T_{i+2}\leq\paren{i+3}L$,
as desired. Thus, even if all the tests fail, the two pivots
are within $k\tau$ of each other at the last index.
At $i=k-2$, the tree rooted at $\piv[k-2]{x}$ supplies
the middle edge directly (See: \figref{gen:several-missing}).

\begin{figure}[!htbp]
\centering
\begin{tikzpicture}[emulator figure=4mm,scale=1,waves=4]

\foreach \name/\pos in
  {u/0,x/1.6,y/3.1,z/5.4,w/6.9,v/8.5}
  \node[vertex] (\name) at (\pos,0) {$\name$};

\node[top sample] (p) at (2.55,1.45) {$p$};
\node[sample] (t) at (5.95,1.45) {$t$};

\drawsubroute{u.east}{x.west}{
  node[lab,below=3pt] {$P_{u,x}$}
}

\draw[missing] (x)--
  node[lab,below=3pt] {$\weight{x,y}$} (y);

\drawsubpath{y}{z}{P_{y,z}}

\draw[missing] (z)--
  node[lab,below=3pt] {$\weight{z,w}$} (w);

\drawsubroute{w.east}{v.west}{
  node[lab,below=3pt] {$P_{w,v}$}
}

\draw[shortcut] (x)--(p)--
  node[lab,above=3pt] {$S_{1}\times S_{k-2}$}
  (t)--(w);

\end{tikzpicture}

\caption{At $i=k-2$, the tree rooted at $p=\piv[k-2]{x}$
supplies the shortcut from $p$ to $t=\piv[1]{w}$.}
\label{fig:gen:several-missing}
\end{figure}
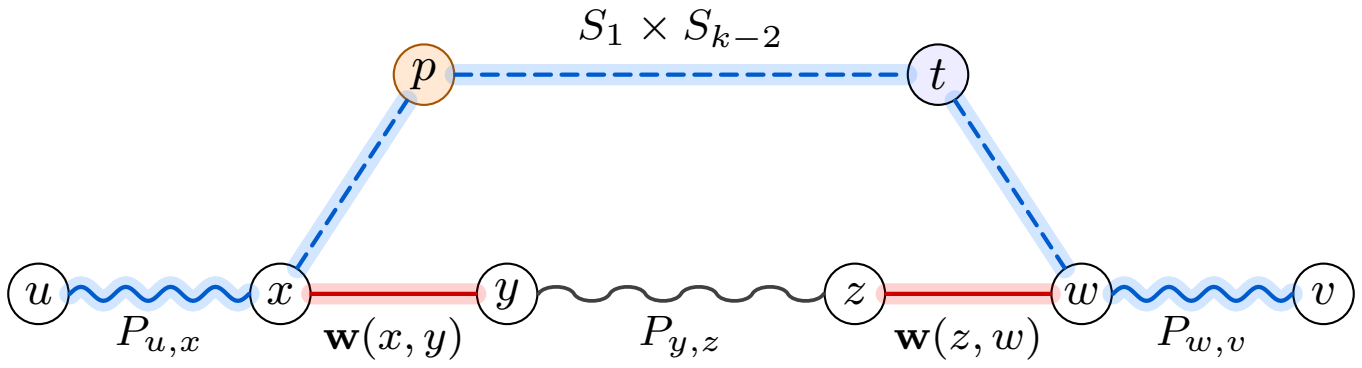

To obtain the additive stretch, recall that
$\paren{x,y}\neq\paren{z,w}$, so $a+b\leq W_{1}+W_{2}$.
Starting with $T_{1}\leq2W_{1}$ and $T_{2}\leq L+2W_{1}$,
each application of \eqnref{gen:step} adds at most
$L+W_{1}+W_{2}$. Thus:
\begin{equation}
\label{eqn:gen:two-pivots}
T_{i}\leq\textubrace{
    \floor{\frac{i}{2}}\cdot L
    +\paren{\ceil{\frac{i}{2}}+1}\cdot W_{1}
    +\paren{\ceil{\frac{i}{2}}-1}\cdot W_{2}
}{\eqnref{gen:step} and $a+b\leq W_{1}+W_{2}$}
\end{equation}
Indeed, for odd $i$ we start with $T_{1}$ and apply
\eqnref{gen:step} $\frac{i-1}{2}$ times. For even $i$ we
start with $T_{2}$ and apply it $\frac{i-2}{2}$ times
(See: \figref{gen:parity}).

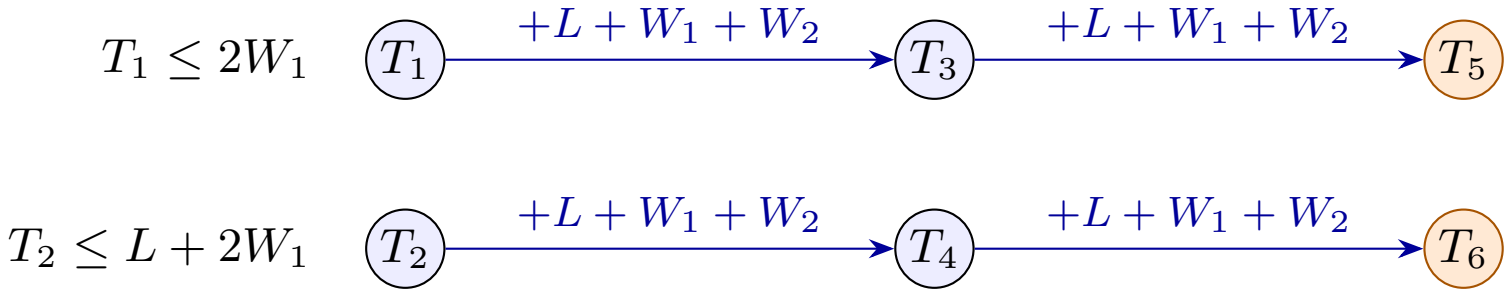
\begin{figure}[!htbp]
\centering
\begin{tikzpicture}[emulator figure=4mm,scale=1,arrow scale=1]

\foreach \i/\j/\k/\y/\bound in {
  1/3/5/1.25/{2W_{1}},
  2/4/6/0/{L+2W_{1}}}{

  \node[anchor=east] at (-.5,\y)
    {$T_{\i}\leq\bound$};

  \node[sample] (a\i) at (0,\y) {$T_{\i}$};
  \node[sample] (b\i) at (3.5,\y) {$T_{\j}$};
  \node[top sample] (c\i) at (7,\y) {$T_{\k}$};

  \draw[-{Stealth[scale=\arrowscale]},blue!60!black]
    (a\i)--
    node[lab,above=2pt] {$+L+W_{1}+W_{2}$}
    (b\i);

  \draw[-{Stealth[scale=\arrowscale]},blue!60!black]
    (b\i)--
    node[lab,above=2pt] {$+L+W_{1}+W_{2}$}
    (c\i);
}

\end{tikzpicture}

\caption{For $k=7$ we bound $T_{5}$ starting with $T_{1}$.
For $k=8$ we bound $T_{6}$ starting with $T_{2}$.
Each arrow adds at most $L+W_{1}+W_{2}$.}
\label{fig:gen:parity}
\end{figure}

Let $i$ be the index at which we take the middle shortcut.
Combining the two pivot edges with this shortcut gives
\begin{alignat*}{1}
\dist{x,w}{H}
&\leq\textubrace{
    L+2T_{i}
}{Our preceding discussion}\\
&\leq\textubrace{
    \paren{2\floor{\frac{k}{2}}-1}\cdot L
    +2\ceil{\frac{k}{2}}\cdot W_{1}
    +\paren{2\ceil{\frac{k}{2}}-4}\cdot W_{2}
}{\eqnref{gen:two-pivots} and $i\leq k-2$}
\end{alignat*}
Following $P_{u,x}$ and $P_{w,v}$ completes the proof.

\end{itemize}

\end{proof}

For even $k$, we thus obtain multiplicative stretch $k-1$
and additive stretch $kW_{1}+\paren{k-4}W_{2}$.
For odd $k$, these become $k-2$ and
$\paren{k+1}W_{1}+\paren{k-3}W_{2}$, respectively.

\begin{theorem}
\label{thm:gen:size_and_time}
Let $5\leq k\in\bigo{\sqrt{\log n}}$ and let $\tau\geq1$
be a depth parameter. \algref{gen_bounded} maintains a
$\paren{2\floor{\frac{k}{2}}-1,\,
2\ceil{\frac{k}{2}}W_{1}+\paren{2\ceil{\frac{k}{2}}-4}W_{2}}$-emulator
up to depth $\tau$ of expected size $\onolog{kn^{1+\frac{1}{k}}}$
in $\onolog{\tau\paren{m+n}n^{\frac{2}{k}}}$ expected total
update time. Over all updates, the expected number of distinct
edges to ever be present in $H$ is $\onolog{\tau n^{1+\frac{1}{k}}}$.
\end{theorem}

\begin{proof}
The stretch follows by applying \lemref{gen:bounded-approx}
to a shortest path of weight at most $\tau$.
We sample the hierarchy only once. The expected number of
pairs in the two products is at most:
$$
n\cdot\expectation{\abs{S_{k-1}}}
+q^{k-3}\cdot\expectation{\abs{S_{1}}^{2}}
=\bigo{\frac{n}{q}}
$$

Each vertex
of $S_{i}$ belongs to $S_{j}$ independently with probability
$q^{j-i}$. Thus, as in the proof of \lemref{prelim:pivot-bounds},
the expected maximum size of $\ball{v}{i}{j}$ over all
updates is $\onolog{\frac{1}{q^{j-i}}}$.
For the second-order bunches, $S_{1}$ is already fixed. Hence, the two families contribute at most
$\onolog{\frac{n}{q}+\frac{\expectation{\abs{S_{1}}}}{q^{2}}}
=\onolog{\frac{n}{q}}$ edges per index in expectation.

As long as $\dist{v,S_{j}}{G}$ remains unchanged, vertices
can only leave $\bunch{v}{i,j}$. Once this distance exceeds
$k\tau$, no further vertex can enter it. Thus, we count
the maximum size at most $k\tau+2$ times per bunch.
Together with \lemref{prelim:hierarchy-induced-edges}
for $E_{1}$, this gives both size bounds.

Since $\expectation{\abs{S_{k-2}}}=n^{\frac{2}{k}}$,
maintaining the ES-trees from $S_{k-2}$ takes
$\onolog{\paren{k\tau m+n}n^{\frac{2}{k}}}$ expected
total update time. By \lemref{prelim:ln-bounded-cluster-maintenance},
the expected number of scans of each adjacency list per
index is $\bigo{\frac{k\tau}{q}}$ for the first-order
bunches and $\bigo{\frac{k\tau}{q^{2}}}$ for the second.
As in \secref{3_6w1:bounded}, we store only the current
entries of $d$, with default value $\infty$. A change to a
tree distance or a bunch entry affects at most one pivot
heap per index at the same vertex. Since
$\frac{1}{q^{2}}=n^{\frac{2}{k}}$, the expected total
update time, including the maintenance of $E_{1}$, is
$\onolog{\tau\paren{m+n}n^{\frac{2}{k}}}$.

\end{proof}

\subsection{Unbounded Depth}
\label{gen:unbounded}

In \case{C} of \lemref{gen:bounded-approx}, a missing
second-order bunch edge allowed us to advance from $S_{i}$
to $S_{i+2}$. For unbounded depth, we pay a multiplicative
factor at each such step. We show that even after all these
steps we can keep the same additive stretch.

Set $\eta=\frac{\varepsilon}{4k^{3}}$ and $\lambda=1+\eta$.
As in \secref{3_6w1:unbounded}, we maintain one hopset
$F_{\mathrm{hop}}^{G}$ independently of the samples, using
\thmref{prelim:decremental-hopset} with $k'=k$,
$\rho=\frac{1}{k}$ and accuracy $\frac{\eta}{3}$.
The SSASPs from $S_{k-2}$ and both families of approximate
bunches share this hopset and use accuracy $\eta$.
We round the SSASP estimates up to powers of $\lambda$,
leaving zero unchanged.
For each $v$, their minimum over $S_{k-1}$ gives
$d\bracke{v,S_{k-1}}$ and a minimizer gives $\piv[k-1]{v}$.

We use \lemref{prelim:ln-approx-cluster-maintenance} with
$X=S_{i}$, $Y=S_{j}$ and $\theta=q^{j-i}$ for the same
two families of bunches as in \secref{gen:bounded}.
For $j=k-1,\ldots,1$, once we have $d\bracke{v,S_{j}}$,
we set
$$
R_{j}\paren{v}=\frac{d\bracke{v,S_{j}}}{\lambda^{k+1-j}}
$$
As we show below, $R_{j}\paren{v}\leq\dist{v,S_{j}}{G}$.
Thus, by keeping only vertices whose reported estimates
are below $R_{j}\paren{v}$, we can bound the size of
$\bunch{v}{i,j}$ by that of $\ball{v}{i}{j}$.

Initially and whenever $R_{j}\paren{v}$ increases, we
put all such vertices in $\bunch{v}{i,j}$. Until the
next increase, we only remove vertices. We remove $a$
when it leaves the reported bunch or its reported estimate
reaches $R_{j}\paren{v}$. For the weight of $\paren{v,a}$,
we round the largest estimate reported since this interval
began up to a power of $\lambda$.

\begin{figure}[!htbp]
\centering
\begin{tikzpicture}[emulator figure=4mm,scale=1,arrow scale=1]

\fill[blue!55!cyan,opacity=.15]
  (0,-.32) rectangle (4.5,.32);

\fill[orange!65!yellow,opacity=.26]
  (4.5,-.32) rectangle (7.7,.32);

\draw[-{Stealth[scale=\arrowscale]}] (0,0)--(11.25,0);

\foreach \x/\txt in {
  4.5/{\frac{R_{j}\paren{v}}{\lambda}},
  7.7/{R_{j}\paren{v}},
  10/{\dist{v,S_{j}}{G}}}{

  \draw[black!65] (\x,.35)--(\x,-.35)
    node[lab,below=3pt] {$\txt$};
}

\node[vertex] at (0,0) {$v$};

\node[sample] at (2.2,0) {$a$};
\node[sample] at (6.1,0) {$b$};
\node[sample] at (8.85,0) {$c$};

\node[lab,above] at (2.2,.38) {Always kept};
\node[lab,above] at (6.1,.38) {May be kept};
\node[lab,above] at (9.25,.38) {Discarded};

\end{tikzpicture}

\caption{All three vertices belong to $\ball{v}{i}{j}$.
The reported estimates of $b$ during the current interval
determine whether $b\in\bunch{v}{i,j}$.}
\label{fig:gen:threshold}
\end{figure}
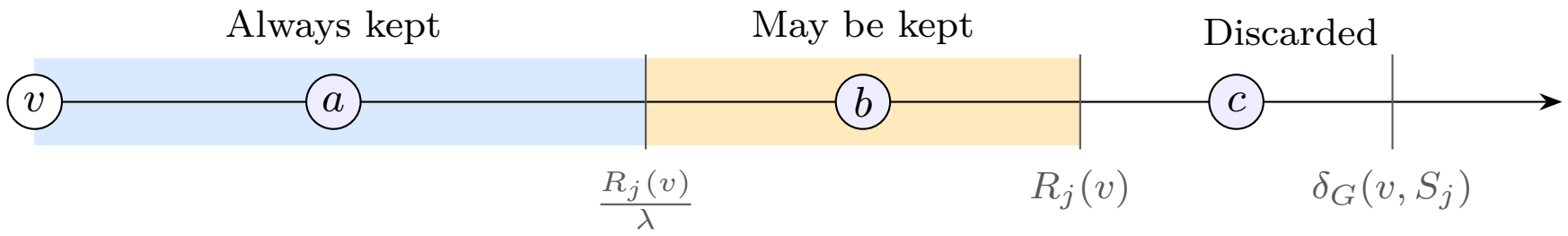

We first wonder \emph{which vertices are we sure to keep?}
As we show in \lemref{gen:pivots}, every vertex of $S_{i}$
at distance less than $\frac{R_{j}\paren{v}}{\lambda}$
from $v$ remains in the bunch (See: \figref{gen:threshold}).

\begin{algorithm}[H]
\small
\setstretch{1.05}
\DontPrintSemicolon

\caption{Decremental emulator for general $k$ and unbounded depth}
\label{alg:gen_unbounded}

\KwIn{A weighted undirected graph $G=\paren{V,E,\weight}$,
an integer $5\leq k\in\bigo{\sqrt{\log n}}$ and
an error parameter $\varepsilon\in\paren{0,1}$.}

\KwOut{A decremental
$\paren{2\floor{\frac{k}{2}}-1+\varepsilon,
2\ceil{\frac{k}{2}}W_{1}+\paren{2\ceil{\frac{k}{2}}-4}W_{2}}$-emulator
$H=\paren{V,F,\weight_{H}}$.}

\medskip

Initialize $d\bracke{u,v}\leftarrow\weight{u,v}$
for $\paren{u,v}\in E$ and $\infty$ otherwise

Set $S_{0}\leftarrow V$, $S_{k}\leftarrow\varnothing$
and $q\leftarrow n^{-\frac{1}{k}}$

Set $\eta\leftarrow\frac{\varepsilon}{4k^{3}}$
and $\lambda\leftarrow1+\eta$

\For{$i\leftarrow1$ \KwTo $k-1$}{
  $S_{i}\leftarrow\operatorname{sample}\paren{S_{i-1},q}$
}

Maintain $F_{\mathrm{hop}}^{G}$ independently of the samples
by \thmref{prelim:decremental-hopset} with $k'=k$,
$\rho=\frac{1}{k}$ and accuracy $\frac{\eta}{3}$

\ForEach{$z\in S_{k-2}$}{
  Maintain a decremental $\lambda$-SSASP from $z$ in $G$
  by \corref{prelim:decremental-sssp}

  Round each estimate up to a power of $\lambda$
}

\ForEach{$v\in V$}{
  Maintain $d\bracke{v,S_{k-1}}$ as the minimum rounded
  SSASP estimate from $S_{k-1}$ and $\piv[k-1]{v}$
  attaining it, breaking ties as in \secref{defs}
}

\ForEach{$j\in\bracce{2,\ldots,k-1}$ in decreasing order}{

  For each $v\in V$, maintain
  $R_{j}\paren{v}\leftarrow
  \frac{d\bracke{v,S_{j}}}{\lambda^{k+1-j}}$

  \ForEach{$i\in\bracce{j-1,j-2}$ with $i\geq1$}{

    Maintain the reported bunches by
    \lemref{prelim:ln-approx-cluster-maintenance}
    with $X=S_{i}$, $Y=S_{j}$, $\theta=q^{j-i}$
    and accuracy $\eta$

    $U\leftarrow V$ if $i=j-1$ and $U\leftarrow S_{1}$ otherwise

    \ForEach{$v\in U$}{

      Initially and at each increase of $R_{j}\paren{v}$,
      set $\bunch{v}{i,j}$ to the vertices whose
      reported estimates are below $R_{j}\paren{v}$

      Remove $a$ when it leaves the reported bunch or
      its reported estimate reaches $R_{j}\paren{v}$

      For each $a\in\bunch{v}{i,j}$, round its largest
      reported estimate in this interval up to a power of $\lambda$
    }
  }

  \ForEach{$v\in V$}{

    Keep each $a\in\bunch{v}{j-1,j}$ with its rounded weight
    and $\piv[j]{v}$ with the key $d\bracke{v,S_{j}}$ in a heap

    Maintain $\piv[j-1]{v}$ attaining the minimum,
    breaking ties as in \secref{defs}

    $d\bracke{v,S_{j-1}}\leftarrow$ the running maximum
    of the minimum key
  }
}

Maintain $E_{1}\leftarrow E_{S_{1}}$ with threshold
$\frac{d\bracke{v,S_{1}}}{\lambda^{k}}$ at $v$

Maintain $F'\leftarrow\paren{V\times S_{k-1}}\cup
\paren{S_{1}\times S_{k-2}}$

For each maintained $\bunch{v}{i,j}$, include
$\paren{v,a}$ in $F'$ for each $a\in\bunch{v}{i,j}$

For each $\paren{u,v}\in F'$, maintain $d\bracke{u,v}$
as its minimum current rounded weight

Set $F\leftarrow E_{1}\cup F'$

\ForEach{$\paren{u,v}\in F$}{
  $\weight{u,v}{H}\leftarrow
    \mincases[1.5pt]{
      \minrow{\paren{u,v}\in E}
             {\weight{u,v}}
      \minrow{\paren{u,v}\in F'}
             {d\bracke{u,v}}
    }$
}

\Return $H=\paren{V,F,\weight_{H}}$

\end{algorithm}

Having maintained the bunches with respect to $S_{j}$,
we can now choose $\piv[j-1]{v}$. As in
\secref{3_6w1:unbounded}, we keep the vertices of
$\bunch{v}{j-1,j}$ with their rounded weights and
$\piv[j]{v}$ with the key $d\bracke{v,S_{j}}$ in a heap.
The vertex attaining the minimum is $\piv[j-1]{v}$,
breaking ties as in \secref{defs}. We set
$d\bracke{v,S_{j-1}}$ to the running maximum of this
minimum. Following each deletion, we proceed from $j=k-1$
down to $j=2$, using the final estimates of that update.

At each $v$, we keep the incident edges of weight below
$R_{1}\paren{v}$ to form $E_{1}$. As in \secref{gen:bounded},
we take the union $F'$ of the bunch edges and the two
products, keeping the minimum rounded weight for each pair.
Each pivot edge comes from a first-order bunch or
$V\times S_{k-1}$ and weighs at most $d\bracke{v,S_{i}}$.

\begin{lemma}
\label{lem:gen:pivots}
For each $v\in V$ and $1\leq i\leq k-1$, we have:
$$
\dist{v,\piv[i]{v}}{G}\leq d\bracke{v,S_{i}}
\leq\lambda^{k+1-i}\cdot\dist{v,S_{i}}{G}
$$
For each bunch $\bunch{v}{i,j}$ we maintain,
$\bunch{v}{i,j}\subseteq\ball{v}{i}{j}$ and for every
$a\in S_{i}\setminus\bunch{v}{i,j}$, we have:
$$
d\bracke{v,S_{j}}\leq\lambda^{k+2-j}\cdot\dist{v,a}{G}
$$
\end{lemma}

\begin{proof}
Each reported estimate is at most $\lambda$ times the
corresponding distance. Since distances in $G$ can only
increase, the same holds for the largest estimate reported
so far in the current interval. Rounding costs us another
factor of $\lambda$. Thus, each rounded weight lies between
the current distance and $\lambda^{2}$ times this distance.

Taking the minimum over $S_{k-1}$ proves the pivot bound
for $i=k-1$. Suppose it holds at $j$. Then
$R_{j}\paren{v}\leq\dist{v,S_{j}}{G}$, so every vertex
we keep in $\bunch{v}{i,j}$ belongs to $\ball{v}{i}{j}$.

If $\lambda\cdot\dist{v,a}{G}<R_{j}\paren{v}$, the same
inequality held throughout the current interval since
distances in $G$ can only increase. Thus, by
\lemref{prelim:ln-approx-cluster-maintenance}, $a$ was
reported with estimate below $R_{j}\paren{v}$ throughout
this interval. For $a\in S_{i}\setminus\bunch{v}{i,j}$,
we therefore have
\begin{alignat*}{1}
d\bracke{v,S_{j}}
&=\textubrace{
    \lambda^{k+1-j}\cdot R_{j}\paren{v}
}{Definition of $R_{j}\paren{v}$}
\leq\textubrace{
    \lambda^{k+2-j}\cdot\dist{v,a}{G}
}{$R_{j}\paren{v}\leq\lambda\cdot\dist{v,a}{G}$}
\end{alignat*}

Now let $a$ be a closest vertex to $v$ in $S_{j-1}$.
If $a\in\bunch{v}{j-1,j}$, its key is at most
$\lambda^{2}\cdot\dist{v,a}{G}$. Otherwise, the key of
$\piv[j]{v}$ is at most $\lambda^{k+2-j}\cdot\dist{v,a}{G}$.
In either case the minimum key is at most
$\lambda^{k+2-j}\cdot\dist{v,S_{j-1}}{G}$. Since this
bound never decreases, it also bounds the running maximum.
The minimum key is at least $\dist{v,\piv[j-1]{v}}{G}$,
which proves the pivot bound at $j-1$.

\end{proof}

\begin{lemma}
\label{lem:gen:unbounded:approx}
At any time $t\geq0$, for every path $P_{u,v}$ in $G$,
we have:
\begin{alignat*}{1}
\dist{u,v}{G}\leq\dist{u,v}{H}
&\leq\paren{2\floor{\frac{k}{2}}-1+\varepsilon}
\cdot\weight{P_{u,v}}\\
&\quad+2\ceil{\frac{k}{2}}\cdot W_{1}\paren{P_{u,v}}
+\paren{2\ceil{\frac{k}{2}}-4}\cdot W_{2}\paren{P_{u,v}}
\end{alignat*}
\end{lemma}

\begin{proof}
Fix a path $P_{u,v}$ in the current graph and use the
notation of \lemref{gen:bounded-approx}. Each edge of $H$
weighs at least the distance in $G$ between its endpoints,
giving $\dist{u,v}{G}\leq\dist{u,v}{H}$.

Let $\gamma=\lambda^{k}$. By the choice of $R_{1}$,
for every $\paren{x,y}\in E\setminus E_{1}$ we have:
$$
\mmax{d\bracke{x,S_{1}},d\bracke{y,S_{1}}}
\leq\gamma\cdot\weight{x,y}
$$
By \lemref{gen:pivots}, going to a pivot after a failed
bunch test also costs us a factor of at most $\gamma$.
We show that the bound of \lemref{gen:bounded-approx}
increases by a factor of at most $\gamma^{k-1}$.

\begin{itemize}

\item[$\bullet$]
\dashuline{\case{A}: $\sizeindex{P_{u,v}}{E_{1}}=0$}
\par\nobreak\noindent
We follow $P_{u,v}$ as before.

\item[$\bullet$]
\dashuline{\case{B}: $\sizeindex{P_{u,v}}{E_{1}}=1$}
\par\nobreak\noindent
Let $\paren{x,y}$ be the missing edge.
If $\piv[i]{x}\notin\bunch{y}{i,i+1}$, then
$d\bracke{y,S_{i+1}}\leq\gamma\cdot
\paren{\weight{x,y}+d\bracke{x,S_{i}}}$.
The same holds with $x$ and $y$ interchanged. Starting
with the bound at $S_{1}$, we get by induction that both
estimates at index $i$ are at most
$\gamma^{i}\cdot i\cdot\weight{x,y}$.
The pivot edges of either detour in \case{B} of
\lemref{gen:bounded-approx} therefore cost at most
$\gamma^{k-2}\cdot\paren{k-1}\cdot\weight{x,y}$ together.
Since the remaining shortcut weighs at most $\lambda^{2}$
times the distance in $G$, we get:
\begin{alignat*}{1}
\dist{x,y}{H}
&\leq\textubrace{
    \lambda^{2}\cdot
    \paren{1+2\gamma^{k-2}\cdot\paren{k-1}}
    \cdot\weight{x,y}
}{Triangle inequality}
\leq\textubrace{
    \gamma^{k-1}\cdot\paren{2k-1}\cdot\weight{x,y}
}{$\lambda^{2}\leq\gamma$}
\end{alignat*}

\item[$\bullet$]
\dashuline{\case{C}: $\sizeindex{P_{u,v}}{E_{1}}\geq2$}
\par\nobreak\noindent
Recall that $L=\weight{P_{x,w}}$, $a=\weight{x,y}$ and
$b=\weight{z,w}$. Let $s=\piv[1]{x}$ and $t=\piv[1]{w}$.
If $s\in\bunch{w}{1,2}$, the detour through $s$ costs at
most $\lambda^{2}\cdot\paren{L+2\gamma a}$, and similarly
for $t$ at $x$.
Otherwise, define $T_{i}$ as in \case{C} of
\lemref{gen:bounded-approx}, replacing each
$\dist{v,S_{j}}{G}$ by $d\bracke{v,S_{j}}$.
We have $T_{1}\leq\gamma\cdot\paren{a+b}$.
Since $s\notin\bunch{w}{1,2}$,
$d\bracke{w,S_{2}}\leq\gamma\cdot\paren{L+\gamma a}$.
Together with the symmetric bound at $x$, this gives
$T_{2}\leq\gamma^{2}\cdot\paren{L+2W_{1}}$.

Suppose $\piv[i]{x}\notin\bunch{t}{i,i+2}$.
The missing bunch edge bounds the cost of reaching
$S_{i+2}$ from $t$. For the next test, however, we need
the cost of reaching $S_{i+2}$ from $w$
(See: \figref{gen:two-factors}). We get:
\begin{alignat*}{1}
d\bracke{w,S_{i+2}}
&\leq\textubrace{
    \gamma\cdot
    \paren{d\bracke{w,S_{1}}+d\bracke{t,S_{i+2}}}
}{\lemref{gen:pivots} and the triangle inequality}\\
&\leq\textubrace{
    \gamma^{2}\cdot
    \paren{2d\bracke{w,S_{1}}+L+d\bracke{x,S_{i}}}
}{\lemref{gen:pivots} at $t$}
\end{alignat*}

\begin{figure}[!htbp]
\centering
\begin{tikzpicture}[emulator figure=4mm,scale=1]

\node[vertex] (w) at (0,0) {$w$};

\node[sample] (t) at (2.2,1.25) {$t$};
\node[sample] (p) at (-1.2,1.25) {$p$};

\node[top sample] (r) at (7.1,1.25) {$r$};
\node[top sample] (rp) at (7.1,0) {$r'$};

\draw[gray,densely dotted,thick] (p)--
  node[lab,above=3pt,text=black]
  {$\dist{t,p}{G}$} (t);

\draw[shortcut] (w)--
  node[lab,below right] {$d\bracke{w,S_{1}}$} (t)--
  node[lab,above=3pt]
  {$d\bracke{t,S_{i+2}}\leq\gamma\cdot\dist{t,p}{G}$}
  (r);

\draw[plain shortcut] (w)--
  node[lab,below=3pt] {$d\bracke{w,S_{i+2}}$}
  (rp);

\end{tikzpicture}

\caption{Let $p=\piv[i]{x}$, $r=\piv[i+2]{t}$ and
$r'=\piv[i+2]{w}$. We pay one factor of $\gamma$ to reach
$r$ from $t$ and another to bound $d\bracke{w,S_{i+2}}$
using the route from $w$ through $t$ to $r$.}
\label{fig:gen:two-factors}
\end{figure}
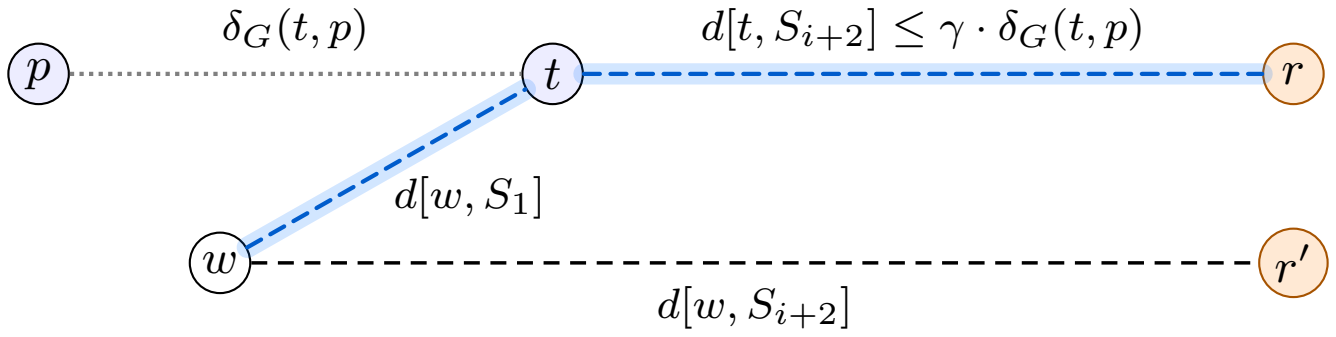

Adding $d\bracke{x,S_{1}}$ and using the symmetric bound,
we get $T_{i+2}\leq\gamma^{2}\cdot
\paren{T_{i}+L+\gamma\cdot\paren{a+b}}$. Hence:
\begin{alignat*}{1}
\frac{T_{i+2}}{\gamma^{i+2}}
&\leq\textubrace{
    \frac{T_{i}}{\gamma^{i}}+\frac{L}{\gamma^{i}}
    +\frac{a+b}{\gamma^{i-1}}
}{Dividing by $\gamma^{i+2}$}
\leq\textubrace{
    \frac{T_{i}}{\gamma^{i}}+L+a+b
}{$i\geq1$ and $\gamma\geq1$}
\end{alignat*}
This is precisely \eqnref{gen:step} for
$\frac{T_{i}}{\gamma^{i}}$. Thus, \eqnref{gen:two-pivots}
holds for $\frac{T_{i}}{\gamma^{i}}$ as well.
Taking the middle shortcut at index $i$ gives
\begin{alignat*}{1}
\dist{x,w}{H}
&\leq\textubrace{
    \lambda^{2}\cdot\paren{L+2T_{i}}
}{Triangle inequality}
\leq\textubrace{
    \gamma^{k-1}\cdot
    \paren{L+2\cdot\frac{T_{i}}{\gamma^{i}}}
}{$\lambda^{2}\gamma^{i}\leq\gamma^{k-1}$}
\end{alignat*}
Applying \eqnref{gen:two-pivots} to $\frac{T_{i}}{\gamma^{i}}$
gives the desired factor.

\end{itemize}

The prefix and suffix cost at most their weights in $G$.
It remains to absorb the factor $\gamma^{k-1}$ into the
multiplicative stretch. Since $W_{1}+W_{2}\leq\weight{P_{u,v}}$,
the upper bound in \lemref{gen:bounded-approx} is at most
$\paren{2k-1}\cdot\weight{P_{u,v}}$.
Moreover, $\gamma^{k-1}\leq\exp\paren{k^{2}\eta}
\leq1+2k^{2}\eta$. Thus the additional cost is at most
$4k^{3}\eta\cdot\weight{P_{u,v}}=\varepsilon\cdot\weight{P_{u,v}}$.

\end{proof}

We conclude by bounding the size and the total update time
of \algref{gen_unbounded}.

\showmainresult{gen:unbounded}

\begin{proof}
The stretch follows by applying \lemref{gen:unbounded:approx}
to a shortest path $u\squiggly v$ at the current time.
By \lemref{gen:pivots}, each bunch is contained in its exact
counterpart and $R_{1}\paren{v}\leq\dist{v,S_{1}}{G}$.
Thus, as in \thmref{gen:size_and_time}, the expected size of
$H$ is $\onolog{kn^{1+\frac{1}{k}}}$.

By \corref{prelim:decremental-sssp}, the SSASP estimates
are minima of scaled Monotone ES-tree levels and hence never
decrease. At the remaining indices we take running maxima.
Since we round to powers of $\lambda$ and the edge weights are
polynomially bounded, each $R_{j}\paren{v}$ increases
$\onolog{\frac{1}{\eta}}$ times. A vertex can enter
$\bunch{v}{i,j}$ only initially or when $R_{j}\paren{v}$ increases.
The same holds for edges entering $E_{1}$ at $v$.
Applying the maximum size bound from the proof of
\thmref{gen:size_and_time} to these intervals and counting
the two products only once, we get an expected total of
$\onolog{\frac{kn}{q\eta}}=\onolog{\frac{k^{4}}{\varepsilon}
\cdot n^{1+\frac{1}{k}}}$ distinct edges in $H$ over all updates.

For the total update time, recall that
$\expectation{\abs{S_{k-2}}}=\frac{1}{q^{2}}=n^{\frac{2}{k}}$.
By \thmref{prelim:decremental-hopset},
\corref{prelim:decremental-sssp} and
\lemref{prelim:ln-approx-cluster-maintenance}, maintaining
the shared hopset, the SSASPs and both families of
approximate bunches takes:
$$
\onolog{
    \frac{k\beta_{G}}{\eta}\cdot
    \paren{m+n^{1+\frac{1}{2^{k}-1}}}\cdot n^{\frac{2}{k}}
}
$$
expected total update time.

For each $\bunch{v}{i,j}$, we can scan $S_{i}$ at the
beginning of every interval of $R_{j}\paren{v}$.
Over all vertices and indices this takes
$\onolog{\frac{kn^{2}}{\eta}}$ total time.
Each change reported by a bunch or an SSASP affects at most
one pivot heap per index at the same vertex and thus takes
$\onolog{k}$ additional time.
Since $R_{1}\paren{v}$ never decreases, we maintain
$E_{1}$ by scanning the incident edges of each vertex
once in nondecreasing order of weight.

With $k'=k$ and $\rho=\frac{1}{k}$, we have
$\beta_{G}=\paren{\bigo{\frac{k\log n}{\eta}}}^{2k+1}$.
Since $k\in\bigo{\sqrt{\log n}}$, we have
$\paren{\log n}^{\bigo{k}}=n^{o\paren{1}}$.
Substituting $\eta=\frac{\varepsilon}{4k^{3}}$ gives:
$$
\frac{k\beta_{G}}{\eta}
\leq\frac{k^{8k+8}n^{o\paren{1}}}{\varepsilon^{2k+2}}
$$
Since $k\geq 5$, we have
$1+\frac{1}{2^{k}-1}+\frac{2}{k}\leq 2$.
Including the $\onolog{\frac{kn^{2}}{\eta}}$ time spent
scanning the sets $S_{i}$, we obtain the expected total
update time
$$
\onolog{
    \frac{k^{8k+8}n^{o\paren{1}}}{\varepsilon^{2k+2}}
    \cdot\paren{mn^{\frac{2}{k}}+n^{2}}
    \cdot\log W_{\max}
}
$$

\end{proof}

\clearpage
\renewcommand*{\bibfont}{\small}
\begingroup
\setlength{\emergencystretch}{2em}
\phantomsection
\printbibliography[heading=bibintoc]
\endgroup




\end{document}